\documentclass[prd,aps,amsfonts,eqsecnum,nofootinbib,notitlepage,longbibliography,10pt,superscriptaddress]{revtex4-1}

\usepackage{tikz}
\usetikzlibrary{arrows.meta,calc,shapes.geometric}
\usepackage{graphicx}
\usepackage{array}[=2016-10-06]
\usepackage{tabularx}
\usepackage{braket}
\usepackage{amssymb,mathtools}
\usepackage{amsmath}
\usepackage{bm}
\usepackage[driverfallback=dvipdfm]{hyperref}
\hypersetup{colorlinks=true,breaklinks,urlcolor=blue,linkcolor=blue,citecolor=blue}

\newcommand{\comment}[1]{}

\usepackage[dvipsnames]{xcolor}
\definecolor{ginger}{rgb}{0.69, 0.4, 0.0}

\newcommand{\lr}[1]{\left( #1\right)}
\newcommand{\mlr}[1]{\left[ #1\right]}
\newcommand{\glr}[1]{\left\{ #1\right\}}
\newcommand{\alr}[1]{\left\langle #1\right\rangle}
\newcommand{\norm}[1]{\left\lVert#1\right\rVert}
\newcommand{\abs}[1]{\left\lvert#1\right\rvert}

\newcommand{\ii}{\mathrm{i}}
\newcommand{\ee}{\mathrm{e}}
\newcommand{\dd}{\mathrm{d}}
\newcommand{\tr}[1]{\mathrm{Tr}\lr{#1}}
\newcommand{\trace}{\mathrm{Tr}}

\newcommand{\where}{\quad {\rm where}\quad}
\newcommand{\order}{\mathrm{O}}

\newcommand{\CC}{\mathcal{C}}

\newcommand{\cM}{\mathcal{M}}

\newcommand{\cL}{\mathcal{L}}

\newcommand{\poly}[1]{\mathrm{poly}\lr{#1} }

\newcommand{\OO}{\mathcal{O}}
\newcommand{\cU}{\mathcal{U}}
\newcommand{\cD}{\mathcal{D}}
\newcommand{\cP}{\mathcal{P}}

\newcommand{\kpsi}{\ket{\psi}}

\newcommand{\bz}{{\bm{z}}}
\newcommand{\pushright}[1]{\ifmeasuring@#1\else\omit\hfill$\displaystyle{#1}$\fi\ignorespaces}
\newcommand{\mytag}[1]{\tag*{\llap{$\lr{#1}$}}}
\newcommand{\bl}{\bm{\lambda}}

\makeatletter
\renewcommand{\p@subsection}{}
\renewcommand{\p@subsubsection}{}
\makeatother

\usepackage{amsthm}
\newtheorem{thm}{Theorem}
\numberwithin{thm}{section}
\newtheorem{cor}[thm]{Corollary}
\newtheorem{lem}[thm]{Lemma}

\newtheorem{prop}[thm]{Proposition}
\newtheorem{eg}[thm]{Example}

\newtheorem{defn}[thm]{Definition}

\begin{document} 

\title{Provably stable quantum thermal phases of matter}
\author{Chao Yin}\email{chaoyin@stanford.edu}
\affiliation{Department of Physics, Stanford University, Stanford, California 94305, USA}

\author{Yaodong Li}
\affiliation{Department of Physics, Stanford University, Stanford, California 94305, USA}

\affiliation{Department of Mechanical Engineering \& Department of Physics, University of Washington, Seattle, WA 98195}

\author{Vedika Khemani}
\affiliation{Department of Physics, Stanford University, Stanford, California 94305, USA}

\author{Tibor Rakovszky}
\affiliation{Department of Theoretical Physics, Institute of Physics,
Budapest University of Technology and Economics, M\H{u}egyetem rkp. 3., H-1111 Budapest, Hungary}
\affiliation{HUN-REN-BME Quantum Error Correcting Codes and Non-equilibrium Phases Research Group,
Budapest University of Technology and Economics,
M\H{u}egyetem rkp. 3., H-1111 Budapest, Hungary}

\date{\today}

\begin{abstract}
We prove the stability of ground-state order to both nonzero temperature and arbitrary weak local Hamiltonian perturbations for a class of quantum stabilizer Hamiltonians that includes the four-dimensional toric code and certain quantum LDPC codes.  We identify sufficient conditions for such stability that build on two  local-topological-order-type conditions familiar from ground-state stability — local indistinguishability of ground states, and consistency between local and global ground spaces — supplemented by a third condition requiring that small connected components of excitations be  removable by operators acting locally in their vicinity. These conditions yield a convergent series expansion for the quantum
partition function, which establishes three complementary manifestations of phase stability: analyticity of the free energy, robustness of bottlenecks in Hilbert space giving rise to long-lived passive memories, and, in finite spatial dimensions, equivalence of thermal states  via two-way local quantum channel circuits. Our proof extends classical cluster-expansion methods to quantum systems via
a spacetime path-integral representation of the partition function, an approach that also furnishes an alternative proof of ground-state stability. 
Our results provide a unified framework for understanding the robustness of low-temperature quantum phases of matter and passive quantum memories.
\end{abstract}

\maketitle

\tableofcontents

\section{Introduction}

Understanding the properties of physical systems in thermal equilibrium is one, if not the, central goal of classical and quantum statistical physics. A fundamental observation in this regard is that such equilibrium states of macroscopic many-body systems can be classified into distinct phases of matter, such that systems within the same phase exhibit the same qualitative long-range behavior for a variety of physical observables. This naturally leads to the quest of classifying different kinds of phases which has been one of the main endeavors of condensed matter physics, leading to a rich tapestry of different phases, organized around the notions of symmetry and topology~\cite{sachdev2023quantum,wen2017colloquium}. 

Underlying these ideas are the notions of stability and universality: deep inside the phase, the long-range properties of the system should be insensitive to small changes in various microscopic parameters, such as temperature and the values of coupling constants (with possible constraints imposed by symmetry considerations). A natural question is to ask about the physical mechanisms that lead to such stability against small perturbations. A particularly well developed theory exists in the cases of phases of matter at zero temperature~\cite{quasiadiab05,TQO10}.
Firstly, these works showed how the existence of a robust spectral gap implies that long-range properties of the system's ground state have to be qualitatively similar, tying the robustness of phases of matter to the robustness of the gap~\cite{quasiadiab05}. Secondly, they provided sufficient conditions for certain families of Hamiltonians for the spectral gap to be robust to arbitrary weak local perturbations~\cite{TQO10}. In particular, this result establishes that various known examples of models exhibiting topological order in their ground states give rise to robust zero temperature phases, as expected. 

The situation at finite temperatures is less well understood. As these correspond to finite energy densities, the spectral gap loses its significance and one needs a different 
language
to formalize the stability of phases. Various solvable models are known to exhibit non-trivial ordering at low but finite temperatures. This includes standard classical symmetry breaking orders, 
where Ising model is a paradigmatic example,
but also thermally stable versions of classical and quantum topological order.
The simplest and most well-known version of the latter is the ``loop-loop'' version of the four-dimensional toric code~\cite{q_memory02,alicki2010thermal,hastings2011topological}.
As these examples are all known to be robust to (symmetry-preserving, in the case of usual SSB) perturbations at zero temperatures, it is natural to expect that the same robustness extends to finite temperatures below the critical temperature. 
For classical systems, contour and cluster expansions, most notably Pirogov--Sinai theory \cite{pirogovsinai75,pirogovsinai76,pirogovsinai_Zahradnik84}, provide a well-developed framework for establishing such stability at sufficiently low nonzero temperature. Extensions of this framework to weak quantum perturbations establish the stability of low-temperature phase diagrams for suitable classical reference Hamiltonians~\cite{stab_quantum_Ginibre69,borgs1996low,stability_continuoustime96,stability_continoustime96_2,gamarnik2024slow}. 
These can, in some cases, capture the persistence of conventional symmetry-breaking order, but do not establish the robustness of topological order or of quantum memories. Recent work has also studied stability for classical lattice gauge models \cite{3dgauge_slowmix26,3dgauge_averaging26,stab_gauge_watanabe,stab_gauge_watanabe1}, which establishes thermodynamic and local-channel stability under weak quantum perturbations~\cite{stab_gauge_watanabe,stab_gauge_watanabe1}. Nevertheless, a general stability theorem for quantum topological thermal phases, applicable in particular to the 4D loop-loop toric code, has remained unavailable.

In this work, we fill this gap by providing a set of sufficient conditions for low temperature phases to be robust against weak, but otherwise arbitrary, local perturbations. In particular, our results rigorously establish that the 4D loop-loop toric code defines an absolutely stable phase of matter, namely that there is a finite region in the phase diagram labeled by temperature and perturbation strength around the zero temperature fixed point, where the free energy is analytic and all states belong to the same phase.  The conditions of stability we establish extend those of Ref. \cite{TQO10} to finite temperatures in the special case of stabilizer models: apart from the two ``topological quantum order'' conditions needed to establish ground state stability, 
we include a third condition on the nature of excitations, needed to control their proliferation at finite temperatures. Intuitively, this condition amounts to the requirement that excitations form extended objects (loops, surfaces etc.), as opposed to the point-like excitations characteristic of e.g. 2D topological order.
On a technical level, our proof leverages the techniques of cluster expansions widely used in rigorous results of classical statistical mechanics~\cite{lattice_textbook}. We extend these cluster expansions to the quantum regime by writing the quantum partition function as a discretized path integral in (Euclidean) space-time and re-organizing it into the form of a ``space-time cluster expansion''.
The stabilizerness of the underlying Hamiltonian is used to give a clear definition of local excitations and their space-time histories, which are arranged into space-time clusters. We use our assumptions to show that the contributions of far-separated clusters factorize and to show that the weight of each cluster decays exponentially in its size, yielding a convergent expansion. Once these properties are established, the stability of the phase follows from standard results~\cite{lattice_textbook}. 

An important aspect of our formulation is that it does not rely on finite-dimensional spatial locality. Indeed, the conditions we establish, formulated in terms of properties of stabilizer codes, can be directly applied to so-called low-density parity check (LDPC) codes, including those that cannot be realized locally in any finite-dimensional Euclidean lattice. The stability of ground states of such LDPC codes was recently shown under appropriate conditions~\cite{ldpc_gap,ldpc_gap1}. Our result provides a way of generalizing this stability result to finite temperature states associated to LDPC codes, also recently explored in Refs. \cite{hong2025quantum,placke2024topological,bottleneck24}. In particular, Ref. \cite{bottleneck24} proved a stability result at low temperatures, but only for models that exhibit extensive energy barriers between their different ground states. The conditions we establish here provide an alternative route to stability which does not rely on such extensive barriers. Indeed, we show that the conditions are satisfied for a large family of codes based on the so-called hypergraph product construction~\cite{tillich2013quantum}, which includes not only the aforementioned 4D toric code, but also generalizations that go beyond the finite-dimensional Euclidean setting (e.g. those on hyperbolic or other expanding geometries).

The assumption we make on the nature of excitations are not satisfied by certain cases of interest, where we still expect non-trivial finite temperature phases to exist. In the context of LDPC codes, this includes most constructions of good classical LDPC codes, as well as their recent quantum generalizations~\cite{breuckmann2021balanced,panteleev2022asymptotically,leverrier2022quantum} which are nevertheless stable due to their extensive energy barriers~\cite{bottleneck24}, but also hypergraph products~\cite{tillich2013quantum} of good classical codes, where stability at finite temperature remains unproven. There are also questions left open in finite dimensional Euclidean models. For example, the three-dimensional toric code, and its ``fermionic'' variant~\cite{zhou2025finite}, exhibit low temperature topological phases\footnote{In the case of the usual ``bosonic'' toric code, this is a classical topological phase (classical loop gas), while for the fermionic toric code, it is a quantum topological order exhibiting long-range entanglement at finite temperature, as was shown in Ref. \cite{zhou2025finite}.} that are distinct from both their ground state phase and the trivial high-temperature regime. This is due to the presence of both point-like and extended excitations, only the former of which proliferate immediately as we go above zero temperature. Our present theorem does not treat these cases; indeed, our result does not hold for these, since there is a phase transition separating the low-temperature phase from the ground state order at strictly zero temperature. Nevertheless, we expect that our proof technique could be extended to show the existence of a robust finite temperature phase also in these cases, albeit one that does not include the zero temperature axis. This would require a separate treatment of the point-like and extended excitations, which we leave for future work.

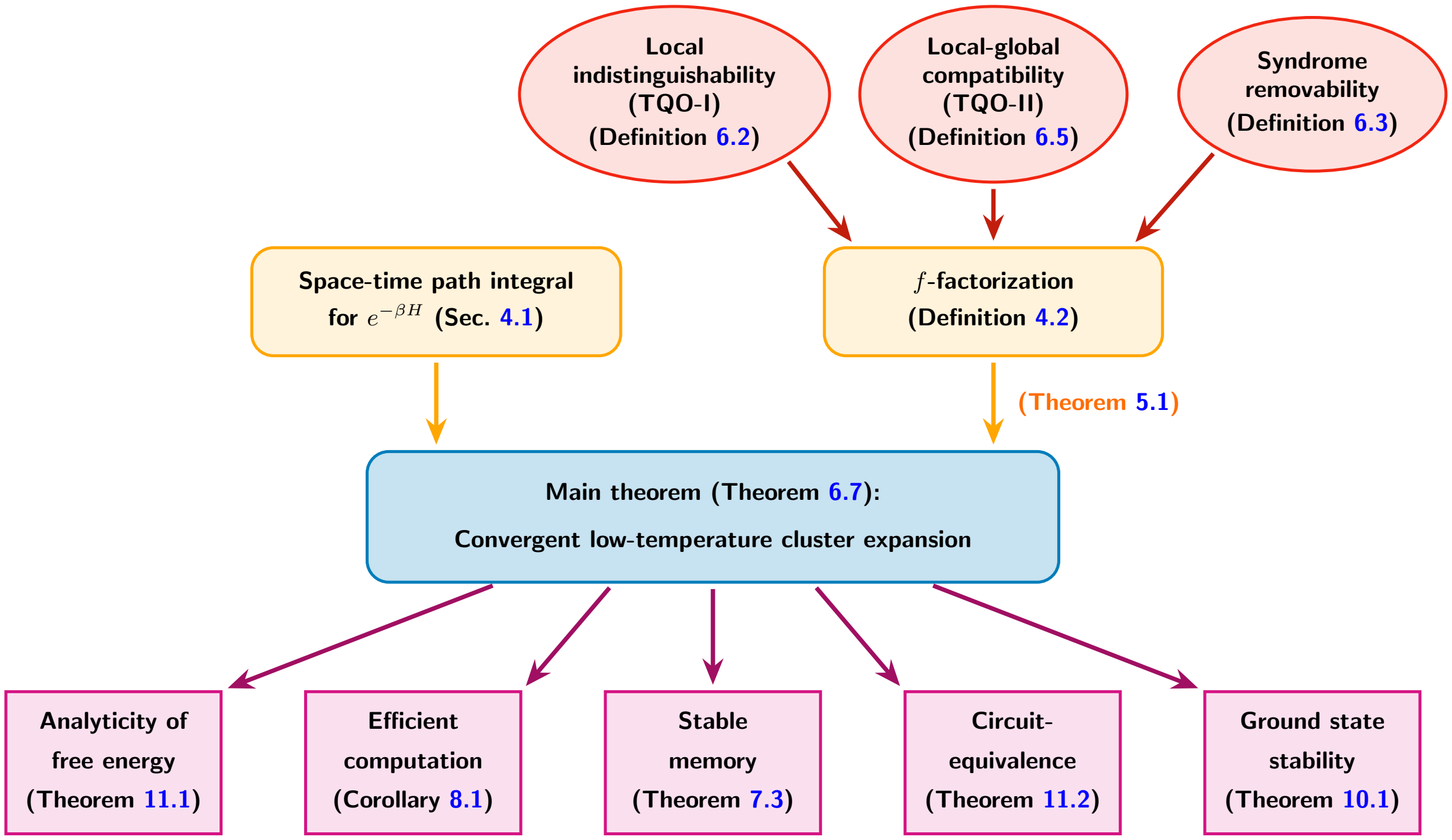
\begin{figure}[htbp]
    \centering
    \resizebox{0.9\linewidth}{!}{%
    \begin{tikzpicture}[
        font=\sffamily\bfseries\small,
        align=center,
        line width=1.1pt,
        assumption/.style={
            ellipse, draw=flowred, fill=flowred!14,
            minimum width=3.1cm, minimum height=2cm,
            inner xsep=3pt, inner ysep=2pt
        },
        ingredient/.style={
            rectangle, rounded corners=8pt,
            draw=floworange, fill=floworange!14,
            inner xsep=9pt, inner ysep=9pt
        },
        result/.style={
            rectangle, draw=flowpink, fill=flowpink!13,
            minimum width=2.8cm, minimum height=1.85cm,
            inner xsep=5pt, inner ysep=7pt
        },
        arrow/.style={
            -{Stealth[length=3.4mm,width=2.7mm]},
            line width=1.6pt,
            shorten <=2pt, shorten >=2pt
        }
    ]
    \definecolor{flowred}{RGB}{242,38,18}
    \definecolor{floworange}{RGB}{255,166,0}
    \definecolor{flowblue}{RGB}{0,125,187}
    \definecolor{flowpink}{RGB}{213,20,131}

    \node[assumption,minimum width=3.8cm] (tqo1) at (-0.5,7.5)
        {Local\\
         indistinguishability\\
         (TQO-I)\\[2pt]
         (Definition~\ref{def:relevant_code_distance})};

    \node[assumption] (tqo2) at (3.65,7.5)
        {Local-global\\
         compatibility\\
         (TQO-II)\\[2pt]
         (Definition~\ref{def:expandable})};

    \node[assumption] (syndrome) at (7.8,7.5)
        {Syndrome\\
         removability\\[2pt]
         (Definition~\ref{def:syn_remove})};

    \node[ingredient,
          minimum width=4.8cm,minimum height=1.25cm]
        (path) at (-3.6,4.8)
        {Space-time path integral\\[3pt]
         for $e^{-\beta H}$ (Sec.~\ref{sec:spacetime})};

    \node[ingredient,
          minimum width=4.4cm,minimum height=0.95cm]
        (factorization) at (3.65,4.8)
        {$f$-factorization\\[3pt]
         (Definition~\ref{def:factor})};

    \node[rectangle,rounded corners=8pt,
          draw=flowblue,fill=flowblue!22,
          minimum width=9cm,minimum height=1.7cm,
          inner xsep=10pt,inner ysep=10pt]
        (main) at (0,2)
        {Main theorem (Theorem~\ref{thm:stab}):\\[7pt]
         Convergent low-temperature cluster expansion};

    \node[result] (analyticity) at (-7.8,-1.2)
        {Analyticity of\\[4pt]
         free energy\\[4pt]
         (Theorem~\ref{cor:analytic})};

    \node[result] (computation) at (-3.9,-1.2)
        {Efficient\\[4pt]
         computation\\[4pt]
         (Corollary~\ref{cor:free_energy})};

    \node[result] (memory) at (0,-1.2)
        {Stable\\[4pt]
         memory\\[4pt]
         (Theorem~\ref{thm:bottle_stab})};

    \node[result] (circuit) at (3.9,-1.2)
        {Circuit-\\[4pt]
         equivalence\\[4pt]
         (Theorem~\ref{cor:circuit})};

    \node[result] (ground) at (7.8,-1.2)
        {Ground state\\[4pt]
         stability\\[4pt]
         (Theorem~\ref{thm:ground_state_stab})};

    \draw[arrow,flowred!80!black]
        (tqo1.south east)
        -- ([xshift=-1.8cm]factorization.north);

    \draw[arrow,flowred!80!black]
        (tqo2.south)
        -- (factorization.north);

    \draw[arrow,flowred!80!black]
        (syndrome.south west)
        -- ([xshift=1.8cm]factorization.north);

    \draw[arrow,floworange]
        (path.south)
        -- (path.south |- main.north);

    \draw[arrow,floworange]
        (factorization.south)
        -- node[right=5pt,text=orange!85!red]
           {(Theorem~\ref{thm:main})}
           (factorization.south |- main.north);

    \draw[arrow,flowpink!75!black]
        ([xshift=-2.8cm]main.south)
        -- (analyticity.north east);

    \draw[arrow,flowpink!75!black]
        ([xshift=-1.3cm]main.south)
        -- (computation.north east);

    \draw[arrow,flowpink!75!black]
        (main.south)
        -- (memory.north);

    \draw[arrow,flowpink!75!black]
        ([xshift=1.3cm]main.south)
        -- (circuit.north west);

    \draw[arrow,flowpink!75!black]
        ([xshift=2.8cm]main.south)
        -- (ground.north west);

    \end{tikzpicture}%
    }
    \caption{Flowchart illustrating the proof and its relationship
    to different parts of the paper.}
    \label{fig:flowchart}
\end{figure}

In the remainder of the introduction, we will make the above more concrete and conclude with an informal statement of our main theorem which includes the finite temperature stability of the 4D toric code as a special case. We refer to Fig.~\ref{fig:flowchart} for a flowchart on our results. 

\subsection{Notion of stability at finite $T$}\label{sec:stability_notion}

To begin, we need to discuss what we mean by the stability of a finite temperature phase. In this work we will discuss the following three interconnected properties:
\begin{enumerate}
	\item Analyticity of the free energy.
	\item Two-way local channel connectedness.
	\item Stability of bottlenecks.
\end{enumerate}

Condition 1 is arguably the most natural from the perspective of conventional statistical mechanics, where one might define a phase of matter as a region in parameter space where the free energy remains analytic, separated by phase transitions where analyticity fails. 

Condition 2 has been discussed extensively in recent years as a definition of phases of mixed (quantum) states~\cite{coser2019classification,sang2024mixed,rakovszky2024defining}, including those that go beyond thermal equilibrium, where free energy is no longer well defined. It is a natural generalization of the notion of phase equivalence used in the context of pure (e.g. zero temperature) states~\cite{chen2011classification} where two states are considered equivalent if they are related by a low-depth local unitary circuit; the corresponding notion for mixed states replaces local unitaries with local quantum channels and requires the existence of such channel circuits in both directions, which is no longer automatic since channels might be non-invertible. For pure states, a famous result~\cite{quasiadiab05} has established that whenever two Hamiltonians are connected by a path of Hamiltonians where the spectral gap remains bounded away from zero implies that their ground states are in the same phase in this sense. For finite temperature equilibrium phases, the spectral gap is no longer the relevant condition. Recent work~\cite{thermal_circuit26} has established an appropriate sufficient condition in terms of the exponential decay of correlations. This condition, however, is significantly stronger than the zero temperature one, as it requires one to consider not only a particular path in parameter space but all possible small deformations of it as well.

Finally, condition 3 arises from the close connection between non-trivial phases of matter and passive (classical or quantum) memories which provided a dynamical perspective on such phases. Many known phases of matter that exist at finite temperatures correspond to systems that can be used to passively store information, in the sense that one can initialize the system in distinct initial conditions that remain distinguishable from each other for times that diverge, faster than polynomially, in the thermodynamic limit.
Such a characterization seemingly goes beyond the realm of thermal equilibrium physics, as it requires one to consider a particular dynamics, e.g. arising from coupling the system to a thermal bath at the appropriate temperature. However, the so-called bottleneck lemma~\cite{levin_markovchains} and its recent extensions to quantum systems~\cite{gamarnik2024slow,bottleneck24} show that the existence of a long memory time can be established purely based on properties of the finite temperature Gibbs state in question, which has implications for the time scales for any sufficiently local dynamics that prepares that state. In particular, long-lived memory follows from the fact that the Gibbs state fragments into multiple components in Hilbert space, which are separated by ``bottlenecks'', i.e. regions of Hilbert space whose weight in the Gibbs state vanishes in the thermodynamic limit (see Refs. \cite{gamarnik2024slow,bottleneck24} and Sec.~\ref{sec:bottleneck} below for details). One can show that many examples of non-trivial phases of matter in solvable models (including both the Ising and toric code~\cite{alicki2010thermal} models in appropriate dimensions) exhibit just such a structure. A natural question is then whether this structure of bottles and bottlenecks survives small perturbations to the underlying system Hamiltonian.

In this work, we show that all three notions of stability follow naturally from the same underlying structure, which is the existence of a convergent cluster expansion for the quantum partition function. This expansion provides a form of the free energy that guarantees analyticity. As we discuss, it also naturally leads to establishing the properties needed for two-way local channel connectedness in finite spatial dimensions, as established in Ref. \cite{thermal_circuit26}. Moreover, in the cases of interest, we can bound the probability associated to the bottleneck regions of Hilbert space to the weight of large clusters in the space-time cluster expansion, thereby establishing the stability of bottlenecks.

As mentioned above, in this paper we will be interested not only in finite-dimensional lattice systems (e.g. the 4D toric code), but also in more general ones, such as classical and quantum LDPC codes on expanding (e.g. hyperbolic) geometries. Special care needs to be taken in defining phases of matter in this more general context. For example, transitions between qualitatively different phases can occur without any non-analiticities appearing in the free energy~\cite{hong2025quantum,placke2024topological,placke2025expansion}. Channel-connectedness also becomes problematic: while finite-depth circuits are still meaningful, due to the finite connectivity of LDPC codes, the circuits with polylogarithmic depth usually allowed~\cite{coser2019classification,sang2024mixed} in defining mixed state phases, lose their significance as the can potentially connect any pair of degrees of freedom. However, the notion of bottlenecks is still perfectly well defined in this case, as are their consequences for memory times, which only require $k$-locality of the dynamics, rather than any spatial locality~\cite{bottleneck24,placke2024topological,gamarnik2024slow,mezard2009information}. This highlights the appeal of the definition based on bottleneck structure, which allows us to prove meaningful statements also in the context of LDPC codes.

\subsection{Sufficient conditions for stability}\label{sec:suff_conditions}

We now turn to an informal discussion of the conditions that we use to establish stability. Throughout this work we will mostly\footnote{More precisely, we will first work with a general commuting projector Hamiltonian $H_0$ and introduce a sufficient condition for the analyticity notion of stability, formulated in the space-time cluster expansion. We then reduce this condition to properties of the stabilizer code itself for the subclass of stabilizer Hamiltonians, which also enables us to establish the other notions of stability.} focus on cases where the original unperturbed Hamiltonian $H_0$ is a stabilizer model, i.e. it is a sum of local terms where each term is a product of Pauli operators and the different terms all commute with each other and have frustration-free ground states. We will want to consider arbitrary local perturbations $V$ to this Hamiltonian and consider the thermal equilibrium states of the form $e^{-\beta(H_0 + J V)} / Z$ where $J$ captures the strength of the perturbation; our goal will be to prove that there is a finite region around $T = 1/\beta=0$ and $J=0$ where the resulting states are all in the same phase of matter by any of the three definitions discussed in the previous subsection. 

The stability of the thermal phase will rely on properties of the stabilizer Hamiltonian $H_0$. In particular, let us write $H_0 = \sum_{u} \frac{1\!\!1 - S_u}{2}$ where $S_u$ are a set of commuting Pauli stabilizers. We will borrow some nomenclature from quantum error correction and refer to these $S_u$ as ``checks''. They define a stabilizer code, which coincides with the ground state subspace of $H_0$. Excitations correspond to stabilizers $S_u$ that take eigenvalue $-1$. The \emph{Peierls condition} requires that each excitation costs at least constant energy, which is automatically satisfied for this $H_0$. Given a configuration of such excitations, we can decompose it into connected components, where two excited stabilizers belong to the same component if the distance of their supports is smaller than some $O(1)$ constant. For our proof we will require the following three conditions on the stabilizer group $\mathcal{S} = \langle S_u \rangle$ generated by these stabilizers (here we focus on finite spatial dimension; see Sec.~\ref{sec:stabilizer} for the precise definitions for general LDPC codes):

\begin{enumerate}
	\item \textbf{Large code distance / local indistinguishability.} The code distance associated with $\mathcal{S}$ grows faster than logarithmically with the number of qubits $N$, meaning that different ground states are indistinguishable on local subsystems. More generally, the relevant quantity is the code distance with respect to operators that get generated by the local terms in the perturbation $V$; e.g. while the Ising model has a small code distance when considered as a quantum code, the relevant code distance for $\mathbb{Z}_2$ symmetric perturbations is equal to $N$, which is sufficient for stability when combined with the following conditions.
    
	\item \textbf{Compatibility of local and global ground states.} Let $P \in \mathcal{S}$ be a Pauli in the stabilizer group supported on some connected region $A$. Then $P$ can be expressed as a product of checks that are all supported in a region $\bar A \supset A$ that has size $| \bar A| \leq C |A|^d$ where $C$ is a constant and $d$ is the spatial dimension\footnote{Strictly speaking we only require this to hold for $A$ regions that are small enough; the next condition is similar where we only care about small enough connected components. }. In other words, if a local operator can be written as a product of stabilizers, it can also be written using only those stabilizers that are ``nearby'', one never needs to include stabilizers that are very far away. As discussed in Ref. \cite{TQO10}, this implies a consistency between the global ground states and the ground states of the model restricted to local regions.
    
	\item \textbf{No fractionalized excitations.} For a given configuration of excitations, any connected component of excitations can be created or destroyed locally by an operator acting only on some vicinity of the component of excitations in question. In particular, if the component contains $K$ excitations (violated stabilizers), it can be created by a Pauli operator supported on $C' K^d$ qubits. In practice, for our finite-dimensional examples, this amounts to the requirement that excitations form extended objects (loops, surfaces etc.) that can be created by an operator acting on their `inside', as oppose to isolated point-like ones. 
\end{enumerate}

Conditions 1 and 2 are very closely related to the conditions TQO-1 and TQO-2, formulated in Ref. \cite{TQO10} as sufficient conditions for the stability of ground states. As such, they are satisfied for example by the standard two-dimensional toric code, which, however, is known to be unstable to non-zero temperatures~\cite{cleaning09}. We therefore need an additional assumption that rules out these cases; this is exactly what is achieved by Condition 3. The 2D toric code, and indeed, two-dimensional topologically ordered phases in general, exhibit fractionalized point-like anyon excitation created at the endpoints of string-like operators. These violate Condition 3, since the local excitation at one end of a string cannot be locally annihilated without touching the other endpoint that can be arbitrarily far away. This should be contrasted with e.g. the 4D loop-loop toric code~\cite{q_memory02}. In that case, excitations all form closed, contractible loops on either the direct or the dual lattice. Each closed loop is created by a Pauli operator acting on a two-dimensional surface that is bounded by the loop in question, satisfying Condition 3.

\textbf{Example:} Consider the four-dimensional loop-loop toric code discussed in Ref. \cite{q_memory02}. This model satisfies all three Conditions 1-3.

Interestingly, we find that our proof technique can also be used to prove stability at \emph{zero temperature}, by taking an appropriate limit, and building on ideas developed in Ref.~\cite{yarotsky2006ground}. This provides a very different proof technique from the known ones~\cite{TQO10,stab_bravyihastings11,michalakis2013stability} that might be of interest on its own right. Since we know that ground state stability can be established using only the first two of our assumptions, it is natural to expect that the last one, that of no fractionalized excitations, could be dropped in this case in our version as well. Indeed, it seems quite clear that this is the case, as we discuss below when we come to the proof technique, however, we do not carry this out here. 

\subsection{Overview of proof techniques and main results}

The key technical tool for our theorem can be understood as an appropriate version of a low-temperature expansion for general quantum stabilizer models, which follows \cite{borgs1996low}, where a similar construction was developed for classical models.  Here we sketch the proof idea via an example of perturbed 2D toric codes, which is arguably simpler than e.g. 4D toric code. While the 2D version does not satisfy our last assumption and is indeed not stable at finite $T$~\cite{cleaning09}, it nevertheless serves to illustrate the basic setup. 
Indeed, we will see the precise obstacle to stability in the proof sketch, which we will use to motivate the third condition above that rescues the proof in the case of the 4D toric code.

Let us define the model more precisely. Consider qubits living on edges $\{e\}$ of a 2D square lattice with periodic boundary conditions, and Pauli-$X$ and $Z$s labeled by $X_e,Z_e$. The ideal 2D toric code Hamiltonian is $H_0=-\sum_v (A_v-I) - \sum_p (B_p-I)$ where each $A_v$ is a product of four $X_e$ around vertex $v$, and each $B_p$ is a product of four $Z_e$ around plaquette $p$. The ground states of $H_0$ have zero energy. We choose an eigenbasis of $H_0$ of the form $\{\ket{z,\lambda}\}$, where $z$ is the syndrome bitstring labeling $\pm 1$ values for each check $A_v, B_p$ (i.e. anyon configurations), and $\lambda\in\{1,2,3,4\}$ labels the logical information corresponding to the two encoded logical qubits. 
Consider an on-site field $V=\sum_e V_e=\sum_e (X_e + Z_e)$ as a perturbation in the Hamiltonian $H=H_0+JV$. We are interested in the partition function $\Xi = \frac{1}{4}\text{Tr}(\ee^{-\beta H})$ at 
sufficiently small constant $J$, where the prefactor $\frac{1}{4}$ makes $\Xi\rightarrow 1$ as $\beta\rightarrow\infty$ at $J=0$. 

The proof starts by writing $\Xi=\frac{1}{4}\tr{\ee^{-b H}\times \ee^{-b H}\times \cdots \times \ee^{-b H}}$ as a ``discretized path integral'', by inserting $M$ resolutions of the identity $\sum_{z,\lambda}\ket{z,\lambda}\bra{z,\lambda}$, where $b=\beta/M$ is a constant independent of system size chosen shortly. Thus, $\Xi=\sum_{\bz,\bl}\Xi_{\bz,\bl}$ where each term \begin{equation}\label{eq:Xi=intro}
    \Xi_{\bz,\bl}=\frac{1}{4}\bra{z_1,\lambda_1}\ee^{-b H}\ket{z_M,\lambda_M}\times \cdots \times \bra{z_2,\lambda_2}\ee^{-b H}\ket{z_1,\lambda_1}
\end{equation}
in this path integral can be characterized in terms of the space-time syndrome history $\bz=(z_1,\cdots,z_M)$ (i.e. configuration of anyon worldlines) and logical-information history $\bl=(\lambda_1,\cdots,\lambda_M)$ at different `time slices' and the time direction has periodic boundary condition $z_{M+1}\equiv z_1$. 

Next, we expand each matrix exponential in \eqref{eq:Xi=intro} 
into a power series of $J$ via applying the Duhamel identity repeatedly: \begin{equation}\label{eq:duhamel_intro}
    \ee^{-bH} = \ee^{-bH_0} + \int^b_0 \dd t_1\, \ee^{-(b-t_1)H_0}(-JV) \ee^{-t_1 H_0} +  J^2\int^b_0 \dd t_1\, \ee^{-(b-t_1)H_0}(-V) \int^{t_1}_0 \dd t_2\, \ee^{-(t_1-t_2)H_0}(-V)\ee^{-t_2 H_0}+\cdots.
\end{equation}
Each term in the integral is of the form $\ee^{-bH_0}\times V(t_1)\times V(t_2)\times \cdots$ where $V(t)=\sum_e V_e(t)=\sum_e\ee^{tH_0}V_e\ee^{-tH_0}$ is still a sum over local terms due to the commuting nature of $H_0$ and each local term $V_e(t)$ creates a superposition of a pair of neighboring vertex and a pair of plaquette excitations.
Plugging \eqref{eq:duhamel_intro} into the matrix element $\bra{z_{m+1},\lambda_{m+1}}\ee^{-b H}\ket{z_m,\lambda_m}$, we see three crucial properties: (\emph{1}) The factor $\ee^{-bH_0}$ in front becomes a scalar $\ee^{-2b|z_{m+1}|}$ that penalizes histories where the number of excitations $|z_{m+1}|$ at time $m+1$ is large. (\emph{2}) A term $\ee^{-bH_0}V_{e_1}(t_1)\cdots V_{e_k}(t_k)$ in \eqref{eq:duhamel_intro}
vanishes in the matrix element unless the ``perturbation insertion'' $\{e_1,\cdots,e_k\}$ is consistent with the change in the excitations $z_m,z_{m+1}$ in the preceding and succeeding time slice; for example, if the check value of $A_v$ is flipped from $z_m$ to $z_{m+1}$, then at least one of the neighboring edges of $v$ should appear at least once in $\{e_1,\cdots,e_k\}$, which is responsible for the anyon creation/annihilation. (\emph{3}) Each appearance of $V_e(t)$ comes with a prefactor of $J$, which at small $J$ penalizes large perturbation insertions. Due to (\emph{2}), this $J$ prefactor penalizes histories with large and frequent syndrome fluctuations along the time axis. It also penalizes cases when the perturbation insertion involves a set of edges that wrap around a 2D torus and could thus  contains a nontrivial logical Pauli operator. This means that the partition function~\eqref{eq:Xi=intro} will be dominated by histories where the logical label $\lambda_m$ stays constant. 

\begin{figure}[htbp]
    \centering
    \includegraphics[width=0.8\linewidth]{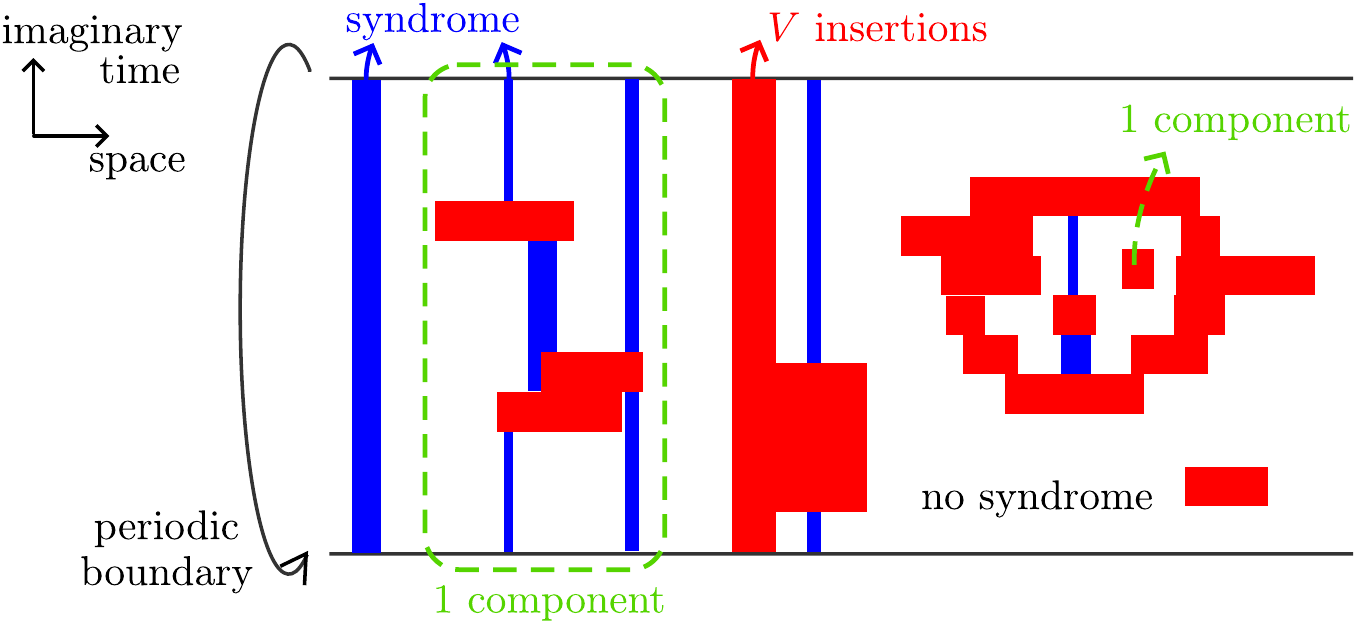}
    \caption{Illustration of a given history $R$ (in red) and $S$ (in blue) contribution to the partition function. }
    \label{fig:spacetime}
\end{figure}

The above observations can be formulated as an \emph{exact} decomposition of the partition function \begin{equation}\label{eq:Xi=RS_intro}
    \Xi=\sum_{R,S} \Xi_{R,S}
\end{equation}
into \emph{histories} $R,S$,
where $S$ denotes the total excitation set in space-time (i.e. anyon worldlines) with $S_m$ corresponding to $z_m$, and $R=(R_1,\cdots,R_M)$ denotes the total perturbation insertions (that move/create/annihilate anyons or apply logical operations) where $R_m$ is the perturbation insertion between time slices $m$ and $m+1$. See Fig.~\ref{fig:spacetime} for a cartoon of a given history, which represent regions for excitations and insertions in total space-time $\Lambda_{\rm st}$. Furthermore, $\abs{\Xi_{R,S}} \le \ee^{-2b|S|}(c_b J)^{|R|}$
for a constant $c_b$ determined by $b$, where $|R|,|S|$ are the spacetime volumes. For any small constant $\epsilon>0$, we can then choose a sufficiently large constant $b$ and a sufficiently small $J$ accordingly so that \begin{equation}\label{eq:Xi<intro}
    \abs{\Xi_{T}}\le \epsilon^{|T|}
\end{equation}
decays exponentially with that small base, where we have combined $R,S$ into one symbol $T$, representing the entire worldline history of excitations, with size $|T|=|R|+|S|$.

The quantum partition function expressed in \eqref{eq:Xi=RS_intro} looks similar to partition functions of so-called polymer models~\cite{lattice_textbook}. Polymer models are well studied in classical statistical mechanics and allow for a number of exact results, particularly in cases when the contribution of a polymer to the partition function decays exponentially fast with the size of the polymer. As an example of a polymer model, the partition function of the classical 2D Ising model (with no Hamiltonian perturbations) $\Xi_{\text{Ising}}=\sum_w\Xi_w$ can be expressed as a sum over domain wall configurations $w$ rather than the local spins, where $w$ decomposes to domain-wall loops $\gamma$ each contributing a Boltzmann weight $\ee^{-\beta |\gamma|}$ scaling exponentially with the loop length $|\gamma|$. Here each domain-wall loop is a \emph{polymer}, and the polymer model representation enables one to express the free energy of the 2D Ising model as a convergent series expansion (i.e. cluster expansion) at low temperature \cite{lattice_textbook}, based on the fact that large polymers appear with exponentially small probability. 

\begin{figure}
    \centering
    \includegraphics[width=0.8\linewidth]{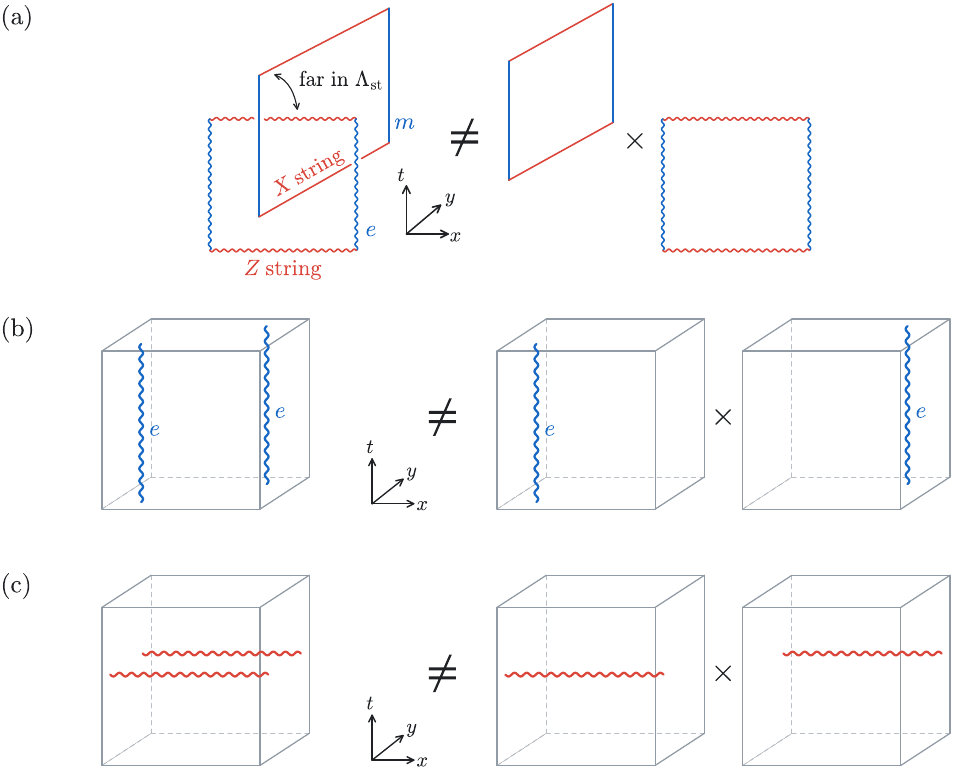}
    \caption{In the perturbed 2D toric code example, disconnected histories faraway in spacetime may not factorize in terms of their contribution to the partition function \eqref{eq:Xi=RS_intro}. There are three situations: (a) Two anyon worldlines link with each other, where the following events happen in imaginary-time sequence: ({\emph{1}}) two $e$ anyons are created and moved far apart, ({\emph{2}}) two $m$ anyons are created and moved far apart, ({\emph{3}}) the two $e$ anyons are annihilated, ({\emph{4}}) the two $m$ anyons are annihilated. The inequality means $\Xi_T$ with history $T$ shown on the left does not equal to the product of the two $\Xi_{T^{(1)}},\Xi_{T^{(2)}}$s shown on the right. A similar situation holds for the 4D toric code, which motivates us to combine the linked disconnected components of the spacetime history into a single polymer in the polymer model. (b) Anyon worldlines wrapping around the time axis are constrained to appear in pairs. (c) Perturbation insertions containing logical operators should be considered as a whole, even if they are far apart in spacetime.}
    \label{fig:toric}
\end{figure}

We would like to achieve the same goal for \eqref{eq:Xi=RS_intro}, where the exponential-decaying property \eqref{eq:Xi<intro} naively suggests to define each ``connected component'' of the spacetime history $T$ as a polymer.
However, in order to apply the formalism of polymer models, we also need the requirement that for any history $T$, its contribution to the partition function $\Xi_T$ \emph{factorizes} into a product of weights associated to each polymer separately whenever the polymers are all sufficiently far from one another. In other words, each polymer contributes a fixed Boltzmann weight 
independent of polymers that are sufficiently far away.s
In the 2D Ising example above, $\Xi_w$ indeed factorizes to a product of its domain-wall loops, where the loops can get arbitrarily close as long as they do not touch each other. However, for the perturbed 2D toric code, $\Xi_T$ does \emph{not} factorize into its connected components due to three issues: 
\begin{enumerate}
    \item In issue comes from large perturbation insertions $R$ that form logical operators. In particular, as shown in Fig.~\ref{fig:toric}(c), if $R_1$ in a time slice contains two loops on the square lattice that wrap around the torus in the same direction, then it can contain two $Z$-logical Paulis that multiply to an identity logical Pauli, and its contribution to the partition function does not factorize to the two loops separately. 

    \item A similar issue comes from world-line stretching through the time direction, as shown in Fig.~\ref{fig:toric}(b). In particular, consider a pair of $e$-anyon loops that wrap around this direction. The two loops can be arbitrarily far from each other, but $\Xi_T$ for this history does not factorize between them, for the simple reason that configurations with only one such loop do not exist in the partition function. This is because the total number of $e$-anyons is constrained to be even and each individual worldline cannot appear independently. 

    \item Finally, there is an issue with factorization for certain anyon histories, even when none of them wrap around the system in either direction. In particular, whenever two a closed $e$-anyon worldline loop links with a closed $m$-anyon worldline loop, as in Fig.~\ref{fig:toric}(a), the partition function picks up an extra minus sign: $\Xi_T=-\Xi_{T^{(1)}}\Xi_{T^{(2)}}$. This happens even if the two connected components $T^{(1)},T^{(2)}$ stay far from each other in spacetime. Loosely speaking, an anyon loop has a nontrivial ``statistical interaction'' with other faraway anyon loops.
\end{enumerate}  

The first of these three issues is straightforward to deal with:
As already mentioned, the contributions of histories that involve the insertion of a logical operator are suppressed exponentially in the code distance, with in the present case scales as $\Omega(\sqrt{N})$ with the number of qubits $N$. Indeed, thanks to Eq.~\eqref{eq:Xi<intro}, we can replace the partition function~\eqref{eq:Xi=RS_intro} with one where all large connected components of $T$ that have volume $\gg \log N$ are simply ignored; the error compared to the original partition function can be controlled systematically. This argument uses \textbf{Condition 1} in Section \ref{sec:suff_conditions}, i.e. the largeness of the code distance.

Let us now turn to the last of three issues discussed above. This is more subtle because it involves connected components at all scales. We are rescued by the following observation: while the two linking worldlines (see e.g. Fig.~\ref{fig:toric}(a)) can be far separated in spacetime, this separation cannot be \emph{arbitrarily} large. In particular, it cannot be large compared to the size of the loops themselves. Indeed, if the distance of two loops were much bigger than the size of the smallest of the two, there would be no way for them to form a link. This suggests a solution: rather than treating these as two different polymers in our putative polymer model, which would then fail to factorize, treat them instead as a \emph{single} polymer, that contains both loops. 

We therefore define a polymer $\gamma$ as a \emph{set} of connected components of $T$ (rather than a single such component), such that they the different components forming the same polymer are ``not too far'' from each other. More precisely, we put two connected components $T^{(1)},T^{(2)}$ into the same polymer as long as their spacetime distance is small compared to the size of the smallest of the two, i.e. if they satisfy\begin{equation}\label{eq:dist<min_intro}
    \mathrm{dist}(T^{(1)},T^{(2)})< f \min(|T^{(1)}|,|T^{(2)}|).
\end{equation}
where $f$ is some constant that we fix appropriately, such that two anyon worldlines cannot link topologically if they do not satisfy \eqref{eq:dist<min_intro}. Importantly, the number of polymers defined this way does not grow to fast. Indeed, we show that the number of different polymers that contain a given spacetime point still only grows exponentially with the sum of the spacetime volumes of the worldline that make up the polymer. As a result, the exponentially small Boltzmann weight in Eq.~\eqref{eq:Xi<intro} is able to beat the polymer counting, allowing us to use standard cluster expansion machinery which will be crucial for our stability proofs.

Let us ignore the components that stretch through the time direction for the time being. It then turns out that our new definition of polymers ensures the desired factorization property. While the demonstration of this is relegated to the full proof below, we should point out that this is far from automatic. Indeed, \textbf{Condition 2}, introduced in Section \ref{sec:suff_conditions} above, turns out to play an important role in ensuring factorization. The key idea is that in evaluating any of the terms $\Xi_T$ in the partition function~\ref{eq:Xi=RS_intro}, one encounters matrix elements of the form $\braket{z',\lambda'|\OO|z,\lambda}$. One then expands $\OO = P \OO' + \ldots$, where $P$ is a Pauli that changes the syndrome from $z$ to $z'$, $\OO'$ is a linear combination of stabilizers that do not change the syndrome and $\ldots$ contains terms that are not consistent with the change from $z$ to $z'$ and therefore drop out from the matrix element. $\OO'$ then simply turns into a scalar factor in the partition function and, crucially, Condition 2 ensures that it is a \emph{local} function that depends only on the checks that are near the support of the polymer $T$ in question. Since we define polymers in such a way that distinct polymers are never too close to each other, this means that the contribution can be calculated for each one independently. Factorization holds simply because the local computations for individual polymers do not meet in spacetime and therefore do not influence each other. It is Condition 2 that makes such a local computation of the polymer weights possible.

After this redefinition, we are still left with the second issue mentioned above, stemming from pairs of far-separated anyons whose worldlines stretch through the imaginary time direction. Indeed, this last issue is fatal in the present case: if it was not, then we would prove the thermal stability of the 2D toric code at constant low temperatures, which we know to be incorrect~\cite{cleaning09}. Note that this issue can be circumvented if we instead consider asymptotically low temperatures, $\beta = \Omega(\log N)$. In this case, the issue is solved in much the same way as the issue raised by logical insertions: these are simply too costly and can be neglected in the partition function. Indeed, taking this low temperature limit, our approach should reproduce the known ground-state stability of the 2D toric code. If, however, we keep $\beta$ large but independent of $N$, then these problematic histories are no longer negligible; indeed, they will proliferate and destroy stability. 

This finally shows how to obtain the desired stability result when generalizing to the 4D loop-loop toric code. The problem was the fractionalization of excitations in 2D, i.e. that a single anyon cannot be created/annihilated locally. \textbf{Condition 3} in Section \ref{sec:suff_conditions} precisely rules out this situation. Indeed, in the 4D case excitations are loops which can be created / destroyed by Pauli operators acting on a surface enclosed by them. As a result, the problematic non-factorizing contributions do not arise. With this extra condition, the contributions of components wrapping around the time axis can be evalulated locally, just like the local computation argument above, yielding a well-defined polymer model. When $\beta$ is sufficiently large (but constant, i.e., independent of system size), and $J$ is sufficiently small, the weight of polymers will decay rapidly with their size, thanks to Eq.~\eqref{eq:Xi<intro}. This allows us to bring to bear the entire machinery of classical polymer models and cluster expansions on our problem, allowing us to establish phase stability.


In summary, for a general stabilizer model with Conditions 1-3, there is a finite region in the phase diagram of $T = 1/\beta$ and $J$ around the zero temperature fixed point where the partition function can be written as a polymer model with exponentially decaying weights for each polymer. This allows one to use some standard results~\cite{lattice_textbook} about such polymer models. In particular the free energy can be expanded in terms of connected clusters of polymers and the probabilities of a large connected clusters are exponentially suppressed. We can combine these into the following

~

\textbf{Theorem (informal)}: Let $H_0$ be a stabilizer model satisfying Conditions 1-3. Then for any local perturbation $V$ there exist a finite region in the phase diagram containing $T=1/\beta = 0$ and $J=0$ where the partition function has a convergent low temperature cluster expansion (Thm.~\ref{thm:stab}). This yields the following corollaries:
\begin{itemize}
	\item The free energy is analytic in $T$ and $J$ in this region. (Thm.~\ref{cor:analytic})
	\item If the system has finite spatial dimensions, all Gibbs states in this region are equivalent in the sense of being two-way local channel connected. (Thm.~\ref{cor:circuit})
	\item The system works as a passive (classical or quantum) memory encoding the same information as the stabilizer code corresponding to $H_0$ for times stretched-exponential in the size cutoffs (e.g. code distance) of the stabilizer conditions. (Thm.~\ref{thm:bottle_stab})
\end{itemize}

The first corollary is a direct consequence of the convergent cluster expansion. The second follows from \cite{thermal_circuit26} together with a stable correlation decay property that we show. The last one follows from the quantum bottleneck lemma~\cite{gamarnik2024slow,bottleneck24}; one formulates a bottleneck in Hilbert space in terms of large connected excitations of $H_0$. The probability associated to this bottleneck subspace can also be written in a path integral representation similar to that of the partition function but with an extra constraint that a particular time slice has to contain a large connected excitation of $H_0$.
This implies the existence of a large connected polymer in space-time, which is exponentially unlikely, thus upper bounding the bottleneck probability.
By the bottleneck lemma, this yields an exponentially large memory time. Since the bottleneck region is formulated entirely in terms of excitations, such a stable subspace exists for any ground state of the model and therefore the system preserves a memory that is equivalent to that of the code itself.

As mentioned above, the 4D loop-loop toric code satisfies all the conditions. As such, we have

~

\textbf{Corollary} The 4D toric code gives rise to an absolutely stable phase of matter at low temperatures. 

~

We note that our results also establish another property in this case: the perturbed thermal states also maintain the \emph{long-range quantum entanglement} of the unperturbed 4D toric code state discussed in Ref. \cite{hastings2011topological}. This follows e.g. from the local channel equivalence result: since the perturbed Gibbs state is local-channel equivalent to the ground state of the unperturbed toric code, which is long-range entangled, by the arguments discussed in Ref. \cite{zhou2025finite}, it also inherits the same long-range entanglement. 

Finally, while our main focus here is the stability of phases, it is worth remarking that the existence of a convergent cluster expansion can be used to derive additional results beyond this. As an example, we will discuss how it leads to an efficient algorithm for computing various properties of the system, such as the free energy and expectation values of certain families of observables. 

\subsection{Structure of paper}

We first define the problem in Section \ref{sec:setup}, which contains a table of notations that we will use. In Section \ref{sec:CE}, we introduce abstract polymer models and overview the classic cluster expansion theorem, which provides a convergent series expansion for the log partition function of the polymer model, given that a Kotecky-Preiss (KP) condition holds for the polymer weights in the partition function. We also discuss its consequences on the probability of large polymers, and efficient computation algorithms. Section \ref{sec:spacetime} expands the partition function $\tr{\ee^{-\beta H}}$ of our problem with general commuting $H_0$ in a spacetime path integral, using a Lemma proven in Appendix \ref{sec:one_time}. We further identify the spacetime path integral as the partition function of a polymer model, assuming a condition called $f$-factorization for the path integral. The polymer weights are shown to be exponentially small in the spacetime volume of the polymer, which we utilize in Section \ref{sec:cluster} to prove that the KP condition holds, yielding a convergent series expansion for the free energy. This proof relies on two lemmas  in Section \ref{sec:cluster} that counts the number of polymers, which is crucial because each polymer may not be a single connected spacetime region, corresponding to the linking issue in Fig.~\ref{fig:toric}(a).

Section \ref{sec:cluster} therefore reduces the stability problem to showing the $f$-factorization condition.
In Section \ref{sec:stabilizer}, we focus on stabilizer Hamiltonians $H_0$ and precisely define the three conditions introduced in Section \ref{sec:suff_conditions}. Our main Theorem \ref{thm:stab} proves that these conditions guarantee $f$-factorization, and therefore a convergent series expansion from Section \ref{sec:cluster}.
The proof of Theorem \ref{thm:stab} is contained in Section \ref{sec:stab_proof}, which involves detailed calculations on how spacetime excitations can be removed; the techniques developed here are also crucial for latter applications. In Section \ref{sec:chain_complex}, we interpret our stability conditions in the chain-complex language for error correction codes, which are related to the notions of soundness and check soundness. We also prove in Section \ref{sec:4d_hgp} that a class of quantum stabilizer codes obtained from a four-dimensional hypergraph-product of classical codes satisfy our stability conditions, giving rise to models beyond finite spatial dimensions where Theorem \ref{thm:stab} applies.

After establishing our main Theorem \ref{thm:stab} on a convergent cluster expansion for the free energy, we then discuss its implications in the remaining sections. Section \ref{sec:compute} shows the cluster expansion directly implies efficient algorithms to computing the free energy and local observables. The three notions of stable phases in Section \ref{sec:stability_notion} are established in Sections \ref{sec:analyticity}, \ref{sec:circuit_connect} and \ref{sec:bottleneck} respectively. In particular, the circuit connectivity notion requires a stable correlation decay property \cite{thermal_circuit26}, which we prove in Section \ref{sec:corr}. Section \ref{sec:ground_state_stab} shows that our proof of thermal stability also implies stability of ground states, which also plays a role in Section \ref{sec:circuit_connect} where the circuits are able to connect to ground states as well. We finally conclude in the outlook Section \ref{sec:outlook}.

\section{Preliminaries}\label{sec:setup}

\subsection{Setup and the unperturbed $H_0$}\label{sec:H0}
Consider $N$ qudits labeled by $i\in \Lambda'$, where the local Hilbert space dimensions can be large (but finite) and different at different $i$. Consider a set of commuting projectors $\{Q_u:u \in \Lambda\}$. The projectors form the vertices of a graph $G=(\Lambda,E)$ where two $u,u'$ are connected by an edge in $E$ if they act on at least one common qudit. We assume each qudit is acted on by at least one projector; we can always guarantee this by adding single-site projectors to $\Lambda$ if needed. In the simplest setting, the projectors are the local terms of the commuting Hamiltonian $H_0=\sum_{u\in\Lambda}Q_u$ that we perturb to $H=H_0+V$ and study its stability. Here we consider a more general case where given the commuting Hamiltonian $H_0$, one has some freedom to choose the projectors $Q_u$ to conveniently label states. For example we allow for $H_0$ terms like $Q_u Q_{u'}$ for nearby $u,u'$, in which case we do not need to assign an extra projector corresponding to that term.

It turns out more convenient for us to interpret things to be supported on the projector vertices $\Lambda$ rather than the qudits. We introduce several notations.
If $S\subset \Lambda$ is a set of vertices, then $|S|$ denotes the volume of $S$, i.e. the number of vertices included. We say $S$ is a ball of diameter $2r$ if for some $u\in \Lambda$, $S=\{v:\mathrm{dist}(u,v)\le r\}$ where $\mathrm{dist}$ is the graph distance of $G$. The set difference is defined as $S\setminus S':=\{u\in S:u\notin S'\}$. 
and the distance between two sets is $\mathrm{dist}(S,S'):=\min_{u\in S,u'\in S'}\mathrm{dist}(u,u')$ with $\mathrm{dist}(u,S):=\mathrm{dist}(\{u\},S)$ as a special case.  A set $S\subset \Lambda$ is \emph{connected} if it cannot be written as $S=S_1\sqcup S_2$ where there are no edges connecting $S_1$ with $S_2$.

\begin{figure}
    \centering
    \includegraphics[width=0.5\linewidth]{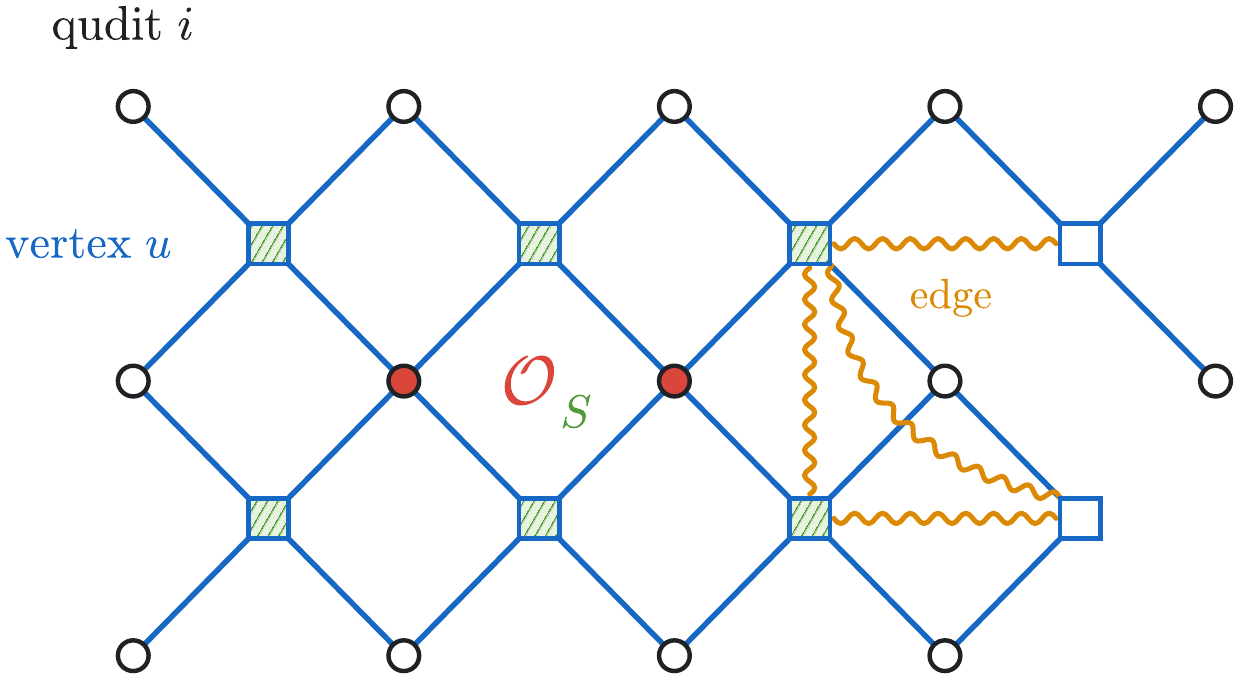}
    \caption{In this work, we define support of an operator in terms of the projectors $Q_u$ they touch.}
    \label{fig:graph}
\end{figure}

We say an operator $\OO$ is supported in $S\subset \Lambda$, if $\OO$ is identity on any qudit touched by some $u \in S^{\rm c}$, the complement of $S$ (see Fig.~\ref{fig:graph}). As a result, $\OO$ then commutes with all the projectors corresponding to vertices in $S^{\rm c}$; in other words, $\OO$ only touches projectors in $S$. Note that we do not require $\OO$ to touch all of them, i.e. the same $\OO$ is also supported in any larger $S'\supset S$. In the following, we will write $\OO_S$ to mean implicitly that $\OO$ is supported in $S$. The above implies that $\OO_S$ commutes with $\OO'_{S'}$ if $S\cap S'=\emptyset$, because they act on disjoint qudits. We can therefore write $\OO_S\otimes \OO'_{S'}$ if $S\cap S'=\emptyset$. We say an operator $\OO$ is supported within distance $r$ to $S\subset \Lambda$, if $\OO$ is supported in $\{u\in \Lambda:\mathrm{dist}(u,S)\le r\}$.

For the unperturbed part $H_0$, we assume each local term in $H_0$ is supported in a ball of diameter $\le \ell$ with integer $\ell\ge 1$. 
For any region $S\subset \Lambda$, we can then define an enlarged region by attaching to it a buffer zone of length $\ell$ to get \begin{equation}\label{eq:Sbar=}
    \overline{S}:=\{u\in \Lambda:\mathrm{dist}(u,S)\le \ell\}.
\end{equation}
Moreover, for each $S\subset \Lambda$, we define its $\ell$-components $\{S^{(p)}\}$ as \begin{equation}\label{eq:connect_component}
    S=\sqcup_p S^{(p)}
\end{equation}
where any two vertices $u,v$ in different components $S^{(p)},S^{(p')}$ have distance at least $\mathrm{dist}(u,v)> 2\ell$, and each $S^{(p)}$ cannot be further decomposed to smaller components satisfying the same condition. This ensures that \begin{equation}
    \overline{S}=\sqcup_p \overline{S^{(p)}},
\end{equation}
with $\overline{S^{(p)}}$ being the connected components of $\overline{S}$ in the graph $G$.

The projectors define an orthonormal basis $\{\ket{z,\lambda}\}$ of the Hilbert space, where $z$ is a ``syndrome'' bitstring 
with $z_u=0$ ($1$) indicating $Q_u=0$ ($1$) acting on that state, and $\lambda\in\{1,\cdots,\lambda_{\rm max}(z)\}$ labels the ``logical'' degree of freedom undetermined by the projectors. $\lambda_{\rm max}(z)$ can depend on $z$ and can scale with the system size. We assume each $H_0$ term supported in $S$ is a function of the projectors $\{Q_u|u\in S\}$, so syndrome $z$ has energy $H_0(z)$ independent of the logical label. Slightly abusing notation, we use $\cP_z$ to denote both the subspace specified by the syndrome $z$ and the projector onto it. We use $z_R$ to denote the bits of $z$ in region $R\subset \Lambda$. We present several remarks: \begin{enumerate}
    \item Some $\lambda_{\rm max}(z)$ may be zero as $\{Q_u\}$ may have dependences. For example, taking $I-2Q_u$ to be the checks of an error correction code, there may be redundancies in them, in which case certain assignments of $z$ are inconsistent and hance to not correspond to any physical state.

    \item We assume the ground states of $H_0$ are those $\ket{\bm{0},\lambda}$ with all-zero syndrome $z=\bm{0}$. The ground state degeneracy is denoted by $\lambda_{\rm max}:=\lambda_{\rm max}(\bm{0})\ge 1$.

    \item There is some freedom for defining the label $\lambda$ in the subspace with a definite projector value $z$. 
\end{enumerate}

\subsection{Parameters}\label{sec:Parameter}
We have introduced range $\ell$ of $H_0$. We assume there exists a constant $d\ge 2$ such that $G$ has a bounded degree $\le d$, and each projector acts on at most $d+1$ qudits\footnote{Note that for $d = 1$ the system would be disconnected.}. Because each qudit has at least one projector acting on it, this implies each qudit is acted on by $\le d+1$ projectors as well, i.e. the bipartite connectivity graph between projectors and qudits has degree bounded by $d+1$. As a result, \begin{equation}\label{eq:Sbar<S}
    \abs{\overline{S}}\le (1+d+\cdots+d^{\ell})|S| \le d^{\ell+1} |S|
\end{equation}
and the total space volume \begin{equation}\label{eq:Lambda<dN}
    |\Lambda|\le \sum_{i\in \Lambda'}\sum_{\substack{{u}\\ {Q_u\text{ acts on }i}}}1\le \sum_{v\in \Lambda}\sum_{u:\mathrm{dist}(u,v)\le 1}1\le (d+1)N.
\end{equation}
We do not restrict the interaction graph of $H_0$ to be in finite spatial dimensions for most of our results. 

We normalize the Hamiltonian so that $\forall R\subset \Lambda$, \begin{equation}\label{eq:H0R<R}
    \norm{H_{0,R}}\le |R|,
\end{equation}
where $H_{0,R}$ is terms in $H_0$ whose support overlaps with $R$. We write $H_0(z)$ for the eigenvalue that $H_0$ takes for states with syndrome $z$ and we set the ground state energy to $H_0(\bm{0})=0$. We further impose a Peierls condition \footnote{We borrow this terminology from Pirogov-Sinai theory; see e.g. \cite{lattice_textbook,borgs1996low}.} 
for $H_0$: \begin{equation}\label{eq:Peierls}
    H_0(z) \ge \Delta |z|,
\end{equation}
for all allowed syndrome $z$, where $\Delta$ is a constant and $|z|$ is the Hamming weight. That is, adding each new excitation increases the energy by a constant amount; in particular, there is an energy gap $\geq \Delta$ between the ground states and any excited state. 

We also assume that the dimension of the ``logical subspace'' grows at most exponentially with the syndrome weight: \begin{equation}\label{eq:lambdamax<}
    \lambda_{\rm max}(z) \le \lambda_{\rm max}\mathsf{d}_0^{|z|}
\end{equation}
for a constant $\mathsf{d}_0\ge 1$. Note that $\lambda_{\rm max}$ itself can depend on the system size $N$, but $\mathsf{d}_0$ is assumed to be independent of it. Moreover, we assume the number of different logical states that can be reached by operator $\OO_S$ is bounded by its support $|S|$: \begin{equation}\label{eq:<dS}
    \abs{\{\lambda': \bra{z',\lambda'}\OO_S\ket{z,\lambda}\neq 0\}} \le \mathsf{d}^{|S|},
\end{equation}
for any $z,z',\lambda$ with constant $\mathsf{d}\ge 1$ that is again independent of $N$. 
\eqref{eq:lambdamax<} and \eqref{eq:<dS} hold for all stabilizer codes, because $\lambda_{\rm max}(z)=\lambda_{\rm max}$, and $\OO_S$ is a superposition of at most $\ee^{\mathrm{O}(|S|)}$ logical Paulis (where $\ket{z,\lambda}$ is chosen as eigenstates of a basis of commuting logical Paulis).

We assume that the perturbation takes the form $V=\sum_{F\subset \Lambda} V_F$ where $V_F$ is supported on a \emph{connected} set\footnote{Although certain ground states could be stable to disconnected perturbations \cite{ldpc_gap}, some are not: The Ising model is not stable under long-range (therefore disconnected) symmetric perturbations of the form $Z_iZ_j$. We focus on connected perturbations in this work for simplicity.} $F \subset\Lambda$, where again, support is defined in terms of the projector-vertices $\Lambda$ and not the physical qubits. Furthermore, $V$ is quasi-local with a local strength 
\begin{equation}\label{eq:V=eps}
    v_\kappa= \norm{V}_{\kappa}:= \max_u \sum_{F\ni u} \norm{V_F}\ee^{\kappa|F|}.
\end{equation}
Our results will hold when $\kappa$ is larger than some constant determined by $d,\mathsf{d},\mathsf{d}_0,\ell,\Delta$. For example, this is satisfied for any finite-range $V$ as long as $\max_u \sum_{F\ni u} \norm{V_F}$ is sufficiently small. Since the connectivity graph between projectors and qudits has bounded degree, $\sum_{F\ni u} \norm{V_F}$ is roughly the physical local strength of $V$ that a single qudit feels.

The parameters above set the overall setup for our theorems. There will be various other parameters and quantities introduced in the proof below. We summarize all the notations used in the paper, along with where they first appear, in Table~\ref{table:notations} below.



\begin{table}[htbp]
    \centering
    \caption{Summary of notation.}
    \label{table:notations}
    \small
    \renewcommand{\arraystretch}{1.3}
    \setlength{\tabcolsep}{5pt}
    \begin{tabularx}{\linewidth}{
        @{}
        >{\raggedright\arraybackslash}p{0.36\linewidth}
        >{\raggedright\arraybackslash}X
        >{\raggedright\arraybackslash}p{0.20\linewidth}
        @{}
    }
        \hline\hline
        \textbf{Notation}
        & \textbf{Meaning}
        & \textbf{Reference} \\
        \hline

        $d$, $\mathsf{d}$, $\mathsf{d}_0$, $\ell$, $\Delta$,
        $\kappa$, $v_\kappa$, $b$, $f$, $c_{\cD}$
        & Constant parameters of the setup
        & Sections~\ref{sec:Parameter} and~\ref{sec:factorize} \\

        $N$, $M$, $\beta$, $\cD$
        & Parameters that can grow with system size
        & Sections~\ref{sec:H0} and~\ref{sec:factorize} \\

        $\Lambda'$, $\Lambda$, $G$, $\Lambda_{\rm st}$, $G_{\rm st}$
        & Spatial and spacetime vertex sets and graphs
        & Sections~\ref{sec:H0} and~\ref{sec:spacetime} \\

        $\mathrm{dist}$, $S\setminus S'$, $S^{\rm c}$,
        $\OO_S$, $\overline{S}$, $T=S\sqcup R$
        & Subsets and operator supports
        & Sections~\ref{sec:H0} and~\ref{sec:spacetime} \\

        $Q_u$, $\ket{z,\lambda}=\ket{S,\lambda}$,
        $\lambda_{\rm max}$, $z_R$, $\cP_z$, $H_0(\cdot)$
        & Data of the unperturbed $H_0$
        & Section~\ref{sec:H0} and~\eqref{eq:Xi=expand} \\

        $\gamma$, $\Gamma$, $w(\gamma)$, $\CC$,
        $\Psi(\CC)$, $a$, $|\gamma|$, $\mathsf{P}$
        & Cluster expansion framework
        & Section~\ref{sec:CE} \\

        $\lr{\ee^{bH_0}\ee^{-bH}}_R$
        & Terms with support $R$ in the expansion
          of $\ee^{bH_0}\ee^{-bH}$ in $V$
        & \eqref{eq:ebH=} and~\eqref{eq:ebH=sumS} \\

        $R^{(p)}$, $T^{(p)}$
        & $\ell$-components
        & \eqref{eq:connect_component} \\

        $\Xi_T=\Xi_{R,S}$
        & Contribution with support $T$ to the partition function $\Xi$
        & \eqref{eq:Xi=expand} \\

        $T_{\rm L}$, $T_\eta$
        & Polymers of excitations that can only ``link'' internally
        & \eqref{eq:T=Teta} \\

        $\cD_0$, $\cD_{\rm s}$, $f_{\rm s}$,
        $\cD_{\rm c}$, $f_{\rm c}$
        & Parameters for stabilizer codes
        & Section~\ref{sec:stabilizer1} \\

        $P_{R;S',S}$
        & A Pauli string
        & Around~\eqref{eq:PRSS} \\

        $\mathsf{S}_{\overline{R};T_\eta}$
        & Superposition of stabilizers/logical Paulis
        & Around~\eqref{eq:PRSS} \\

        $B$, $A_\alpha$, $\mathsf{d}_B$, $\delta_B$
        & Bottleneck
        & Definition~\ref{def:bottleneck} \\

        \hline\hline
    \end{tabularx}
\end{table}

\section{Overview of cluster expansions}\label{sec:CE}

\subsection{Polymer model}
Our proof will crucially leverage the abstract notion of a \emph{polymer model} used in the literature of mathematical statistical physics. We now introduce the concept following the textbook \cite{lattice_textbook}.

Consider a finite set $\Gamma$ containing elements $\gamma \in \Gamma$. We say each $\gamma$ is a \textbf{polymer}, and associate it with a \textbf{weight} $w(\gamma)\in \mathbb{C}$. We assign a number $\delta(\gamma,\gamma')=\delta(\gamma',\gamma)\in\{0,1\}$ for each pair $(\gamma,\gamma')$. We say $\gamma,\gamma'$ are \textbf{(in)compatible} if $\delta(\gamma,\gamma')=1$ ($0$). We use notation $\gamma \not\sim \gamma'$ for the pair being incompatible. A polymer is incompatible with itself $\gamma\not\sim\gamma$. Given the weights and the compatibility relation, the partition function of the polymer model is defined by \begin{equation}\label{eq:Xi_polymer}
    \Xi = \sum_{\text{compatible }\Gamma'\subset \Gamma}\prod_{\gamma\in\Gamma'}w(\gamma),
\end{equation}
where a subset $\Gamma'$ of polymers is compatible if and only if its elements are mutually compatible. The term in \eqref{eq:Xi_polymer} with $\Gamma'=\emptyset$ is defined to be $1$.

A classic example of a polymeder model is given by the two-dimensional Ising model, which can be written in the form~\eqref{eq:Xi_polymer} using either a low- or a high-temperature expansion. In particular, for the low-temperature expansion (which is more similar to the case we will consider here), the polymers in question are the domain walls of the Ising variables (also known as Peierls contours). Compatible countours are those that do not touch each other.

A set $\CC$ of polymers is a \textbf{cluster}\footnote{In \cite{lattice_textbook}, a cluster is defined as a multiset of polymers instead. We use sets because it is conceptually cleaner; the different definitions just correspond to different arrangements of terms in the same $\log\Xi$ expansion \eqref{eq:logXi=sumC}.}, if it cannot be separated into two sets of polymers $\CC=\Gamma_1\sqcup\Gamma_2$ that are compatible for all pairs $\gamma_1\in \Gamma_1$, $\gamma_2\in \Gamma_2$. In other words, consider the graph with vertices $\Gamma$ and two vertices joined by an edge if they are incompatible, then a cluster is a connected subset in the graph. $\emptyset$ is not a cluster. We say $\gamma_1,\cdots,\gamma_n$ \textbf{compose} $\CC$ if $\CC=\{\gamma_1\}\cup \cdots \cup \{\gamma_n\}$. Here $\gamma_1,\cdots,\gamma_n$ may coincide with each other. 

We define the Ursell function \begin{equation}\label{eq:ursel}
    \varphi(\gamma_1,\cdots,\gamma_n):=\frac{1}{n!}\sum_{\substack{\text{connected graph } \mathcal{G}\\ \text{ with } n \text{ vertices } \{1,\cdots,n\}} }\prod_{\text{edge }\{i,j\} \text{ in } \mathcal{G}}\lr{\delta(\gamma_i,\gamma_j)-1},\quad n>1
\end{equation}
and $\varphi(\gamma_1)=1$. We will not use this expression explicitly; it is sufficient for our purpose to know $\varphi$ is a function determined by the compatibility relation that is invariant under permuting the variables, and that \begin{equation}
    \varphi(\gamma_1,\cdots,\gamma_n)=0
\end{equation}
if $\gamma_1,\cdots,\gamma_n$ do not compose a cluster. The latter statement comes from the fact that for every graph $\mathcal{G}$ in \eqref{eq:ursel}, there exists one edge $\{i,j\}$ connecting compatible polymers making the term vanish $\delta(\gamma_i,\gamma_j)-1=0$.

Intuitively, two polymers are compatible if they do not touch in space, so that a cluster is a ``connected'' set of polymers.
We have the following cluster expansion result (Theorem 5.4 and Eq.(5.20) in \cite{lattice_textbook}) expressing log of the partition function as a sum over clusters (i.e. only ``connected'' sets contribute):

\begin{thm}[Cluster expansion]\label{thm:CE}
    If there exists a function $|\cdot|:\Gamma \rightarrow [0,+\infty)$ such that \begin{equation}\label{eq:CE_condition}
        \sum_{\gamma:\gamma\not\sim\gamma_*}|w(\gamma)|\ee^{a|\gamma|} \le a|\gamma_*|,\quad \forall \gamma_*
    \end{equation} 
    for some $a>0$, then \begin{equation}\label{eq:logXi=sumC}
        \log \Xi = \sum_{\text{cluster }\CC} \Psi(\CC)
    \end{equation}  
    where \begin{equation}\label{eq:Psi=}
        \Psi(\CC) = \sum_{n=1}^\infty \sum_{\gamma_1,\cdots,\gamma_n \text{ compose }\CC} \varphi(\gamma_1,\cdots,\gamma_n) \prod_{k=1}^n w(\gamma_k).
    \end{equation}
    \eqref{eq:logXi=sumC} is absolutely convergent from the fact that \begin{equation}
        \sum_{n\ge 1} \sum_{\gamma_1,\cdots,\gamma_n}\abs{\varphi(\gamma_1,\cdots,\gamma_n)} \prod_{k=1}^n \abs{w(\gamma_k)} < \infty.
    \end{equation}
    Furthermore, $\forall \gamma_1$ \begin{equation}\label{eq:<egamma1}
        1+\sum_{n\ge 2}n \sum_{\gamma_2,\cdots,\gamma_n}\abs{\varphi(\gamma_1,\cdots,\gamma_n)} \prod_{k=2}^n \abs{w(\gamma_k)} \le \ee^{a|\gamma_1|}.
    \end{equation}
\end{thm}

We will refer to \eqref{eq:CE_condition} as the Kotecky-Preiss (KP) condition \cite{KP_condition86}. In the remainder of this section, we discuss some general consequences of Thm.~\ref{thm:CE}. The subsequent sections Sec.~\ref{sec:polymer}-\ref{sec:stabilizer} will be devoted to showing that the low-temperature partition function of weakly perturbed stabilizer models satisfying appropriate assumptions, which we identify in Definitions \ref{def:relevant_code_distance},\ref{def:syn_remove},\ref{def:expandable}, can be written in the form~\eqref{eq:Xi_polymer} with the weights $w(\gamma)$ satisfying the KP condition. This will serve as the basis of all our stability results elaborated in Sec.~\ref{sec:memory}-\ref{sec:circuit}.

\subsection{Bounding probabilities}

With a bit of extra structure, \eqref{eq:<egamma1} implies ``large'' clusters $\CC$ have exponentially small contribution $\Psi(\CC)$. This will be useful for e.g. proving a stable bottleneck structure in Section \ref{sec:bottleneck} where a bottleneck state contains at least one large excitation component. To this end, suppose that we have some ``event'' $E$, such that each polymer satisfies either $\gamma\ni E$ or $\gamma\not\ni E$, i.e. we can classify polymers according to whether they contain  the event $E$ or not. An example is whether $\gamma$ contains a space point. We then say cluster $\CC$ contains $E$ iff $\gamma\ni E$ for some $\gamma\in \CC$. Furthermore, calling the function $\abs{\gamma}$ appearing in Thm.~\ref{thm:CE} the \textbf{size} of $\gamma$, we say a cluster $\CC$ has size \begin{equation}\label{eq:C<sumgamma}
    \abs{\CC}= \sum_{\gamma\in \CC} \abs{\gamma}.
\end{equation}
With this, we can define a truncated version of \eqref{eq:Psi=}, where we only keep clusters below a certain size: 
\begin{equation}
    \Psi_{< m}(\CC)= \sum_{n=1}^\infty \sum_{\substack{\gamma_1,\cdots,\gamma_n \text{ compose }\CC:\\ \sum_{k=1}^n|\gamma_k|< m}} \varphi(\gamma_1,\cdots,\gamma_n) \prod_{k=1}^n w(\gamma_k),
\end{equation}
which satisfies $\Psi_{< m}(\CC)=0$ for $m\le |\CC|$. Let $\Psi_{\ge m}(\CC)= \Psi(\CC)-\Psi_{< m}(\CC)$.
With these definitions, one can bound $\Psi(\CC)$, and furthermore the ``probability'' of large polymers to appear:

\begin{cor}[Small probability of large polymers from cluster expansion]\label{cor:CE}
    In the setting of Theorem \ref{thm:CE}, suppose \eqref{eq:CE_condition} is tightened to \begin{equation}\label{eq:CE_condition2}
        \sum_{\gamma:\gamma\not\sim\gamma_*}|w(\gamma)|\ee^{a|\gamma|} \le \frac{a}{2}|\gamma_*|,\quad \forall \gamma_*
    \end{equation} 
    then
    \begin{equation}\label{eq:P<sumC<}
        \abs{\log\lr{1-\mathsf{P}_{E,\ge m}}} \le \sum_{\CC\text{ contains }E}|\Psi_{\ge m}(\CC)|\le \ee^{-\frac{a}{2}m}\sum_{\gamma_1\ni E}|w(\gamma_1)|\ee^{a|\gamma_1|}
    \end{equation} 
    for one branch of the logarithm, where $\mathsf{P}_{E,\ge m}$ is the ``probability'' to have a polymer with support $\ge m$ that contains $E$: \begin{equation}
        \mathsf{P}_{E,\ge m} = \frac{1}{\Xi}\sum_{\text{compatible }\Gamma'\subset \Gamma: \exists \gamma \in \Gamma'\text{ with }\gamma\ni E,|\gamma|\ge m}\prod_{\gamma\in\Gamma'}w(\gamma).
    \end{equation}
    Furthermore, the probability of having a given set of polymers $\Gamma_0\subset \Gamma$ is also bounded: \begin{equation}\label{eq:Gamma0<}
        \abs{\frac{1}{\Xi}\sum_{\text{compatible }\Gamma'\subset \Gamma: \Gamma_0\subset \Gamma'}\prod_{\gamma\in\Gamma'}w(\gamma)} \le \prod_{\gamma\in \Gamma_0}\abs{w(\gamma)}\ee^{\frac{a}{2}|\gamma|}.
    \end{equation}
\end{cor}

As a result, as long as $\sum_{\gamma_1\ni E}|w(\gamma_1)|\ee^{a|\gamma_1|}$ is a constant, $\abs{\mathsf{P}_{E,\ge m}}$ is exponentially small in $m$. In the following, we will not distinguish~\eqref{eq:CE_condition2} from~\eqref{eq:CE_condition} and refer to both as the KP condition. This is because in practice if one can prove \eqref{eq:CE_condition} for a sufficiently small parameter $\epsilon$ controlling the weights, \eqref{eq:CE_condition2} usually also holds by slightly shrinking the range of $\epsilon$. The two bounds \eqref{eq:P<sumC<} and \eqref{eq:Gamma0<} are complementary to each other: \eqref{eq:Gamma0<} gives better bounds if the total polymer size in $\Gamma_0$ is large but each individual polymer $\gamma\in \Gamma_0$ is small, while  \eqref{eq:P<sumC<} focuses on occurrence of one large polymer that may belong to a family labeled by $E$.

\begin{proof}
We first prove the second inequality in \eqref{eq:P<sumC<}. To this end, we observe that the modified weight function \begin{equation}
    w'(\gamma):=w(\gamma)\ee^{\frac{a}{2}|\gamma|}
\end{equation}
satisfies \eqref{eq:CE_condition} with $a\rightarrow \frac{a}{2}$, i.e. \begin{equation}
    \sum_{\gamma:\gamma\not\sim\gamma_*}|w'(\gamma)|\ee^{\frac{a}{2}|\gamma|}= \sum_{\gamma:\gamma\not\sim\gamma_*}|w(\gamma)|\ee^{a|\gamma|} \le \frac{a}{2}|\gamma_*|
\end{equation}  
using \eqref{eq:CE_condition2}.
Therefore, we can apply Theorem \ref{thm:CE} to get a modified \eqref{eq:<egamma1}, where $w$ is replaced by $w'$ and $a\rightarrow \frac{a}{2}$.

Then for $\Psi_{\ge m}(\CC)$ in the \emph{original} polymer model \eqref{eq:logXi=sumC}, 
\begin{align}
    \sum_{\CC\text{ contains }E}|\Psi_{\ge m}(\CC)|\ee^{\frac{a}{2}m} &\le \sum_{n=1}^\infty \sum_{\gamma_1,\cdots,\gamma_n: \exists \gamma_k\ni E} \abs{\varphi(\gamma_1,\cdots,\gamma_n)} \prod_{k=1}^n \abs{w(\gamma_k)}\ee^{\frac{a}{2}|\gamma_k|} \hspace{17em} \mytag{\text{Using \eqref{eq:Psi=} and }\sum_{k=1}^n|\gamma_k|\ge m }\\ &\le \sum_{n= 1}^\infty n \sum_{\gamma_1\ni E}\sum_{\gamma_2,\cdots,\gamma_n}\abs{\varphi(\gamma_1,\cdots,\gamma_n)} \prod_{k=1}^n \abs{w(\gamma_k)}\ee^{\frac{a}{2}|\gamma_k|} \nonumber \\
    &= \sum_{\gamma_1\ni E}|w'(\gamma_1)| \mlr{1+\sum_{n\ge 2}n \sum_{\gamma_2,\cdots,\gamma_n}\abs{\varphi(\gamma_1,\cdots,\gamma_n)} \prod_{k=2}^n \abs{w'(\gamma_k)}} \mytag{\varphi(\gamma_1)=1} \\
    &\le \sum_{\gamma_1\ni E}|w'(\gamma_1)|\ee^{\frac{a}{2}|\gamma_1|} \mytag{\text{Using modified \eqref{eq:<egamma1}}}\\ 
    &= \sum_{\gamma_1\ni E}|w(\gamma_1)|\ee^{a|\gamma_1|}. \label{eq:Psi<}
\end{align}
The $n$ factor in the second line comes from fixing $\gamma_1$ to contain $E$ over the $n$ possible choices, where we used the permutation invariance of the $\varphi$ function. The second inequality of \eqref{eq:P<sumC<} then follows by moving the factor $\ee^{\frac{a}{2}m}$ in \eqref{eq:Psi<}. 

We then turn  to the first inequality in \eqref{eq:P<sumC<}. We consider another weight function \begin{equation}
    \widetilde{w}(\gamma) = \left\{\begin{array}{cc}
        0, & \gamma\ni E \text{ and } |\gamma|\ge m \\
        w(\gamma) & \text{otherwise}
    \end{array}\right.
\end{equation}
that defines a partition function $\widetilde{\Xi}$ containing every term in \eqref{eq:Xi_polymer} except for those including a $\gamma\ni E$ with $|\gamma|\ge m$. The probability is then \begin{equation}\label{eq:P=Xi}
    \mathsf{P}_{E,\ge m}=1-\frac{\widetilde{\Xi}}{\Xi} \qquad \Leftrightarrow \qquad \log \frac{\widetilde{\Xi}}{\Xi}=\log\lr{1-\mathsf{P}_{E,\ge m}}
\end{equation}
The convergence condition \eqref{eq:CE_condition} is still satisfied for $\widetilde{w}(\cdot)$, so  \begin{equation}
    \log \widetilde{\Xi} = \sum_{\text{cluster }\CC} \widetilde{\Psi}(\CC)
\end{equation}  
where $\widetilde{\Psi}(\CC)=\Psi(\CC)$ if $\CC$ does not include a $\gamma\ni E,|\gamma|\ge m$, and $\widetilde{\Psi}(\CC)=0$ otherwise. Comparing to \eqref{eq:logXi=sumC}, \begin{align}
    \abs{\log \frac{\widetilde{\Xi}}{\Xi}} &= \abs{\sum_{\text{cluster }\CC:\exists \gamma\in \CC, \gamma\ni E, |\gamma|\ge m} \Psi(\CC)} \nonumber\\
    &\le \sum_{\CC\text{ contains }E}|\Psi_{\ge m}(\CC)|
\end{align}
using \eqref{eq:C<sumgamma}, which leads to \eqref{eq:P<sumC<} from \eqref{eq:P=Xi}.

Finally, we prove \eqref{eq:Gamma0<}. Let $\Gamma_0=\{\gamma_1,\gamma_2,\cdots,\gamma_{|\Gamma_0|}\}$ and $\widetilde{\Gamma}_k\subset \Gamma$ be polymers that are compatible with all $\gamma_1,\cdots,\gamma_k$. Define \begin{equation}\label{eq:Xik=}
    \Xi_k = \sum_{\text{compatible }\Gamma'\subset \Gamma: \{\gamma_1,\cdots,\gamma_k\}\subset \Gamma'}\prod_{\gamma\in \Gamma'}w(\gamma)
\end{equation}
that interpolates between $\Xi$ and the numerator $\Xi_{|\Gamma_0|}$ in \eqref{eq:Gamma0<}. Since all polymers involved in \eqref{eq:Xik=} are either $\gamma_1,\cdots,\gamma_k$ or compatible with them, it can be equivalently written as \begin{equation}\label{eq:Xik=tXi}
    \Xi_k = \lr{\prod_{k'=1}^k w(\gamma_{k'})} \cdot \sum_{\text{compatible } \Gamma'\subset \widetilde{\Gamma}_k}\prod_{\gamma\in \Gamma'}w(\gamma) =: \lr{\prod_{k'=1}^k w(\gamma_{k'})} \cdot \widetilde{\Xi}_k.
\end{equation} 
We then apply the inequality \eqref{eq:P<sumC<} we just proved for $m=0$ and $E$ being incompatible with $\gamma_1$:
\begin{align}
    \abs{\log \widetilde{\Xi}_1 -\log \Xi} \le \sum_{\CC:\exists \gamma\in \CC: \gamma\not\sim \gamma_1}\abs{\Psi(\CC)} \le \sum_{\gamma:\gamma\not\sim \gamma_1} |w(\gamma)|\ee^{a|\gamma|} \le \frac{a}{2}|\gamma_1|
\end{align}
using \eqref{eq:CE_condition2}. Similarly for polymer model $\widetilde{\Gamma}_k$ with $1\le k\le |\Gamma_0|$, we obtain \begin{equation}
    \abs{\log \widetilde{\Xi}_k -\log \widetilde{\Xi}_{k-1}}\le \frac{a}{2}|\gamma_k|
\end{equation}
where $\widetilde{\Xi}_0:=\Xi$.
Multiplying all $k$ using \eqref{eq:Xik=tXi} yields \begin{equation}
    \abs{\frac{\Xi_{|\Gamma_0|}}{\Xi}} \le \prod_{k=1}^{|\Gamma_0|}\abs{w(\gamma_k)} \ee^{\abs{\log \widetilde{\Xi}_k -\log \widetilde{\Xi}_{k-1}}} \le \prod_{k=1}^{|\Gamma_0|}\abs{w(\gamma_k)}\ee^{\frac{a}{2}|\gamma_k|}
\end{equation}
which establishes \eqref{eq:Gamma0<}.
\end{proof}

\subsection{Efficient computation}

As a generalization of Theorem 3 in \cite{CE_algorithmic24} (see also \cite{PS_algorithmic19}), we have the following result.

\begin{cor}[Efficient algorithms from cluster expansion]\label{cor:CE_compute}
In the setting of Corollary \ref{cor:CE}, assume the following: \begin{enumerate}
    \item Each polymer size $|\gamma|$ is a positive integer. The number of polymers at a given size $s\in \mathbb{Z}_{>0}$ is bounded by
    \begin{equation}\label{eq:number_of_gamma}
        \abs{\{\gamma\in \Gamma: |\gamma|=s\}} \le N\cdot \ee^{c_{\rm comp} s}
    \end{equation}
    and can be enumerated by a classically algorithm in time $\poly{N}\cdot\ee^{\order(s)}$. Here \begin{equation}\label{eq:comp<a}
        c_{\rm comp} < \frac{a}{4}
    \end{equation} 
    and $a$ are constants independent of system size $N$.
    \item The number of polymers at a given size that is incompatible with a given polymer $\gamma_*$ is \begin{equation}\label{eq:number_of_gamma'}
        \abs{\{\gamma\in \Gamma: |\gamma|=s,\gamma\not\sim \gamma_*\}} \le |\gamma_*| \ee^{c_{\rm comp} s}
    \end{equation}
    and can be enumerated classically in time $\poly{N}\cdot\ee^{\order(s)}$.
    \item For each given $\gamma$ with size $s$, its weight $w(\gamma)$ can be computed within additive error $\epsilon_{\rm w}$ in time $\ee^{\order(s)}\cdot \poly{N,\frac{1}{\epsilon_{\rm w}}}$.
\end{enumerate}
For any target error $\epsilon_{\rm comp}\in(0,1)$, the free energy $\log\Xi$ can be computed within additive error $\epsilon_{\rm comp}$ in time $\poly{N,1/\epsilon_{\rm comp}}$.
\end{cor}

\begin{proof}

We first truncate the cluster expansion \eqref{eq:logXi=sumC}. Similar to the proof of Corollary \ref{cor:CE}, the modified weight
\begin{equation}\label{eq:w'=w}
    w'(\gamma):=w(\gamma)\ee^{\frac{a}{4}|\gamma|}
\end{equation}
satisfies the KP condition \eqref{eq:CE_condition} with $a$ replaced by $\frac{1}{2}a$, so \eqref{eq:Psi<} becomes 
\begin{align}
    \ee^{\frac{a}{4} m}\sum_{\text{cluster }\CC}|\Psi_{\ge m}(\CC)|
    &\le \sum_{\gamma\in \Gamma}|w'(\gamma)|\ee^{\frac{a}{2}|\gamma|} \mytag{E \text{ contained by every } \gamma}\\
    &=\sum_{\gamma\in \Gamma}|w(\gamma)|\ee^{a|\gamma|}\cdot \ee^{-\frac{a}{4}|\gamma|} \mytag{\text{Using \eqref{eq:w'=w}}}\\
    &\le\sum_{\gamma\in \Gamma}\frac{a}{2}|\gamma|\cdot \ee^{-\frac{a}{4}|\gamma|} \mytag{\text{Using \eqref{eq:CE_condition2} and $\gamma\not\sim \gamma$}}\\
    &\le \frac{a}{2} \sum_{s=1}^\infty s \ee^{-\frac{a}{4}s}\cdot  N\cdot \ee^{c_{\rm comp} s} \mytag{\text{Using \eqref{eq:number_of_gamma}}} \\
    &= \order(N)
\end{align}
where the sum converges due to \eqref{eq:comp<a}. Therefore, the contributions to the partition function decay exponentially with $m$, allowing us to get a good approximation to the free energy by truncating the series. In particular, choosing an $m$ satisfying
\begin{equation}\label{eq:m=logN}
    m = \order\lr{\log \frac{N}{\epsilon_{\rm comp}}}
\end{equation} 
is then sufficient to ensure
\begin{equation}\label{eq:logXi-<m}
    \abs{\log\Xi-\mathcal{F}_0}
    \le \frac{1}{2}\epsilon_{\rm comp}
\end{equation}
due to \eqref{eq:logXi=sumC}, where \begin{equation}\label{eq:logXi=sumX}
    \mathcal{F}_0:=\sum_{\text{cluster }\CC}\Psi_{<m}(\CC) = \sum_{\mathcal{X}:|\mathcal{X}|<m} \frac{n!}{\prod_{\gamma\in \Gamma} n_{\mathcal{X}}(\gamma)!} \varphi(\gamma_1,\cdots,\gamma_n) \prod_{k=1}^n w(\gamma_k)
\end{equation}
using \eqref{eq:Psi=}.
Here each $\mathcal{X}=\{\gamma_1,\cdots,\gamma_n\}$ is a \textbf{multiset} where two $\gamma_k$s could coincide. Equivalently, $\mathcal{X}$ is defined by the multiplicity function $n_{\mathcal{X}}:\Gamma \rightarrow \mathbb{Z}_{\ge 0}$ with $n=\sum_{\gamma\in \Gamma}n_{\mathcal{X}}(\gamma)$. Its size is defined by $|\mathcal{X}|=\sum_{k=1}^n|\gamma_k|$. Note that clusters are often defined to be just the multisets $\mathcal{X}$ \cite{lattice_textbook}; here we use a slightly different definition but the results are equivalent.

Although we cannot compute each $w(\gamma)$ perfectly, by assumption we can compute an approximation $\widetilde{w}(\gamma)$ such that \begin{equation}\label{eq:tw-w<}
    \abs{\widetilde{w}(\gamma)-w(\gamma)} \le \epsilon_{\rm w}
\end{equation}
in time $\poly{N,\frac{1}{\epsilon_{\rm comp}},\frac{1}{\epsilon_{\rm w}}}$ for each $|\gamma|<m$. Since there are at most $N \ee^{\order(m)}$ different $\gamma$s that appear in \eqref{eq:logXi=sumX}, in the same $\poly{N,\frac{1}{\epsilon_{\rm comp}},\frac{1}{\epsilon_{\rm w}}}$ resources we can compute all values of $\widetilde{w}(\gamma)$ and store them. The final free energy we actually compute is then \begin{equation}\label{eq:logXi=sumX'}
    \mathcal{F}_1:=\sum_{\mathcal{X}:|\mathcal{X}|<m} \frac{n!}{\prod_{\gamma\in \Gamma} n_{\mathcal{X}}(\gamma)!} \varphi(\gamma_1,\cdots,\gamma_n) \prod_{k=1}^n \widetilde{w}(\gamma_k)
\end{equation}
that replaces $w \rightarrow \widetilde{w}$ in \eqref{eq:logXi=sumX}. To bound the error between \eqref{eq:logXi=sumX} and \eqref{eq:logXi=sumX'}, consider an interpolation $w_t(\gamma):=(1-t)w(\gamma)+t \widetilde{w}(\gamma)$ ($t\in [0,1]$) and its corresponding $\mathcal{F}_t$ defined in a similar way as \eqref{eq:logXi=sumX'}. Taking derivative over $t$, we have \begin{align}
    \abs{\mathcal{F}_1-\mathcal{F}_0} &\le \int^1_0\dd t \abs{\frac{\dd \mathcal{F}_t}{\dd t}} \le \max_{t\in[0,1]}\abs{\frac{\dd \mathcal{F}_t}{\dd t}} \nonumber\\
    &\le \max_{t\in[0,1]} \sum_{n=1}^\infty n\sum_{\gamma_1,\cdots,\gamma_n: \sum_{k=1}^n|\gamma_k|<m} \abs{\varphi(\gamma_1,\cdots,\gamma_n)} \abs{\widetilde{w}(\gamma_1)-w(\gamma_1)}\prod_{k=2}^n \abs{w_t(\gamma_k)} \mytag{\text{Using \eqref{eq:Psi=}}}\\
    &\le \epsilon_{\rm w} \sum_{\gamma_1:|\gamma_1|<m} \ee^{a|\gamma_1|} \mytag{\text{Using \eqref{eq:<egamma1} and \eqref{eq:tw-w<}}}\\
    &\le \epsilon_{\rm w}N\sum_{s=1}^m\ee^{(c_{\rm comp}+a)s} \mytag{\text{Using \eqref{eq:number_of_gamma}}} \\
    &\le \frac{1}{2} \epsilon_{\rm comp} \label{eq:F1-F0<}
\end{align}
where the last inequality holds when $\epsilon_{\rm w}$ is sufficiently small. In particular, we need \begin{equation}\label{eq:epsw=}
    \frac{1}{\epsilon_{\rm w}} = \poly{\frac{N}{\epsilon_{\rm comp}}}
\end{equation}
using \eqref{eq:m=logN}. To use \eqref{eq:<egamma1} in the third line of \eqref{eq:F1-F0<}, we have used the fact that weight $w_t$ constrained on polymers of size $<m$ satisfies \eqref{eq:CE_condition}: \begin{align}
    \sum_{\gamma:\gamma\not\sim\gamma_*, |\gamma|<m}|w_t(\gamma)|\ee^{a|\gamma|}
    &\le \sum_{\gamma:\gamma\not\sim\gamma_*,|\gamma|<m}\lr{|w(\gamma)|+\epsilon_{\rm w}}\ee^{a|\gamma|} \mytag{\text{Using \eqref{eq:tw-w<}}}\\
    &\le \frac{a}{2}|\gamma_*|+ \epsilon_w\sum_{s<m}|\gamma_*|\ee^{\lr{a+c_{\rm comp}}s}\mytag{\text{Using \eqref{eq:CE_condition2} and \eqref{eq:number_of_gamma'}}}\\
    &\le \frac{a}{2}|\gamma_*| + \frac{a}{2}|\gamma_*| \hspace{15em}\mytag{\text{Using sufficiently small $\epsilon_{\rm w}$ \eqref{eq:epsw=}}}\\
    &\le a|\gamma_*|.
\end{align}

Inverting the relation~\eqref{eq:epsw=}, we have shown that all $\widetilde{w}(\gamma)$ in \eqref{eq:logXi=sumX'} can be computed in time \begin{equation}\label{eq:polyNeps}
    \poly{N,\frac{1}{\epsilon_{\rm comp}}},
\end{equation}
and $\mathcal{F}_1$ is $\epsilon_{\rm comp}$-close to the target $\log \Xi$ from \eqref{eq:logXi-<m} and \eqref{eq:F1-F0<}. Therefore, it remains to show that given access to the, $\widetilde{w}(\gamma)$, $\mathcal{F}_1$ can be computed in similar amount of time \eqref{eq:polyNeps}.

First, we show that all $\mathcal{X}$ in \eqref{eq:logXi=sumX'} can be enumerated efficiently. For each $\mathcal{X}$, there exists a tree graph where the $n$ vertices are $\gamma_1,\cdots,\gamma_n$, and two vertices are incompatible if connected by an edge. Equivalently, this is a spanning tree in the incompatibility graph of polymers including multiplicities. We can then overcount $\mathcal{X}$ by first enumerating all ordered trees\footnote{An ordered tree is a tree graph with a specified root vertex, and a given ordering of the children vertices for each parent vertex.} of $n<m$ vertices, whose number is $\ee^{\order(m)}$ from standard graph theory, and then count the number of ways to fill in the polymers $\gamma_k$ into the vertices for each tree. For filling in the polymers, first put a polymer $\gamma_1$ on the root vertex that has $N\cdot \ee^{\order(m)}$ choices from \eqref{eq:number_of_gamma}, and then put in the remaining polymers one by one according to the ordering of the vertices where parents are filled before their children. When putting $\gamma_k$ at a given size, according to \eqref{eq:number_of_gamma'} there are at most $|\gamma_{\mathrm{parent}(k)}|\ee^{c_{\rm comp}|\gamma_k|}$ choices where $\gamma_{\mathrm{parent}(k)}$ is the parent vertex. Combining the factors above, we can bound \begin{equation}\label{eq:Xcount}
    \abs{\{\mathcal{X}: |\mathcal{X}|<m\}} \le \ee^{\order(m)} \cdot N\cdot \ee^{\order(m)} \cdot 2^m \cdot \max_{\gamma_1,\cdots,\gamma_n \text{ in a tree }: \sum_k|\gamma_k|<m} \prod_{k=2}^n |\gamma_{\mathrm{parent}(k)}|\ee^{c_{\rm comp}|\gamma_k|}
\end{equation}
where $2^m$ upper bounds the number of ways to split the total size budget $m-1$ into the ordered sizes $|\gamma_1|,\cdots,|\gamma_n|\ge 1$\footnote{To see this, consider an equivalent problem of putting bars in the $m-2$ gaps among $m-1$ stars in a line}.

However, the $\prod_{k=2}^n |\gamma_{\mathrm{parent}(k)}|$ factor in \eqref{eq:Xcount} is loose when many children $k$ share the same parent. To improve this factor, consider separating all polymers incompatible with a given $\gamma_*$ to $|\gamma_*|$ groups labeled by $\eta=1,\cdots,|\gamma_*|$ where there are at most $\ee^{c_{\rm comp}s}$ size-$s$ polymers in each group $\eta$. Given a parent $\gamma_*$ in the tree, suppose its ordered children are in group $\eta_1,\eta_2,\cdots,\eta_r$, we only need to count the cases with ``correct'' order $\eta_1\le \eta_2\le \cdots\le \eta_r$ because otherwise the resulting $\mathcal{X}$ will be counted by a different ordered tree with correct order. As a result, there are $\ee^{\order(|\gamma_*|+r)}$ ways to assign the group indices $\eta_1,\eta_2,\cdots$ with correct order\footnote{One can see this by considering putting $\le |\gamma_*|$ bars among $|\gamma_*|$ stars where the bars can neighbor each other.}. Once the group indices are fixed, there are only $\ee^{c_{\rm comp}s}$ choices for each child at given size $s$, so \eqref{eq:Xcount} is tightened to \begin{align}\label{eq:Xcount'}
    \abs{\{\mathcal{X}: |\mathcal{X}|<m\}} &\le N\cdot \ee^{\order(m)} \cdot \max_{\gamma_1,\cdots,\gamma_n \text{ in a tree }: \sum_k|\gamma_k|<m} \prod_{k=1}^{n-1} \ee^{\order(|\gamma_k| )}\cdot \ee^{\order(n)}\cdot\prod_{k=2}^n \ee^{c_{\rm comp}|\gamma_k|} \nonumber\\
    & \le N\cdot \ee^{\order(m)} = \poly{N,\frac{1}{\epsilon_{\rm comp}}}
\end{align}
where $\ee^{\order(n)}$ in the first line comes from multiplying $\ee^{\order(r_k)}$ for all parents $k$ where $r_k$ is the number of children of each parent.
Furthermore, since the total number of $\mathcal{X}$ is just polynomial, we can enumerate in polynomial time all $\mathcal{X}$ without overcounting by comparing each newly generated $\mathcal{X}$ with the stored ones. 

We can then compute \eqref{eq:logXi=sumX'} in \eqref{eq:polyNeps} time by enumerating the $\mathcal{X}$s, computing the Ursell function $\varphi(\gamma_1,\cdots,\gamma_n)$ in time $\ee^{\order(n)}$ time (as shown in Lemma 7 in \cite{CE_algorithmic24}), and multiplying with the factorials and $\widetilde{w}(\gamma_k)$s that are efficiently computable. This proves the corollary because $\mathcal{F}_1$ is $\epsilon_{\rm comp}$-close to the free energy.

\end{proof}


\section{Polymer model for the spacetime partition function}\label{sec:polymer}

\subsection{Partition function in spacetime}\label{sec:spacetime}

Given a sufficiently large inverse temperature $\beta$, we choose an integer $M$ so that $\beta=Mb$ with $b$ a sufficiently large constant (in order for large energy penalties per time-step from Peierls condition \ref{eq:Peierls}). The partition function can be written as a path integral \begin{equation}\label{eq:beta=bM}
    \trace\lr{ \ee^{-\beta H}} = \trace\mlr{ \lr{\ee^{-b H}}^M} = \sum_{\bz,\bl} \prod_{m=1}^M \bra{z_{m+1},\lambda_{m+1}} \ee^{-b H}\ket{z_m,\lambda_m},
\end{equation}
where $\bz=(z_1,z_2,\cdots,z_M),\bl=(\lambda_1,\cdots,\lambda_M)$ with  $z_{M+1}\equiv z_1, \lambda_{M+1}\equiv \lambda_1$.

Eq.~\eqref{eq:beta=bM} turns the partition function into a ``path integral'', where the paths are labeled by the space-time history of the excitations $\{z_m\}_{m=1}^{M}$ along with the history of the logical labels $\{\lambda_m\}_{m=1}^{M}$. As we will see, in the cases of interest, the latter is much more constrained (due to the local indistinguishability of different logical states) and the main role will be played by the $\{z_m\}$ labels. We will want to think of these as being composed of worldlines (worldsheets) etc. of excitations. In the absence of the perturbation $V$, excitations are immobile and so their mobility should be suppressed when the perturbation is weak, so that the partition function is dominated by histories where $z_m$ and $z_{m+1}$ look similar. To make this intuition rigorous, we use Duhamel's identity to expand 
\begin{align}\label{eq:ebH=}
    \ee^{-bH} &= \ee^{-bH_0} + \int^b_0 \dd t_1\, \ee^{-(b-t_1)H_0}(-V) \ee^{-t_1 H} \nonumber\\
    &=\ee^{-bH_0} + \int^b_0 \dd t_1\, \ee^{-(b-t_1)H_0}(-V) \lr{ \ee^{-t_1 H_0}+ \int^{t_1}_0 \dd t_2\, \ee^{-(t_1-t_2)H_0}(-V)\ee^{-t_2 H}} =\cdots \nonumber\\
    &= \ee^{-bH_0} \sum_{n=0}^\infty (-1)^n\int_{0<t_n<\cdots<t_1<b} \dd t_1\cdots\dd t_n\, \ee^{t_1H_0}\lr{\sum_{F_1}V_{F_1}}\ee^{-(t_1-t_2)H_0} \cdots \lr{\sum_{F_n}V_{F_n}} \ee^{-t_nH_0},
\end{align}
so that \begin{equation}
    \ee^{bH_0}\ee^{-bH}= \sum_{R\subset\Lambda} \lr{\ee^{bH_0}\ee^{-bH}}_R, \label{eq:ebH=sumS}
\end{equation}
where $\lr{\ee^{bH_0}\ee^{-bH}}_R$ includes $\ee^{bH_0}$ times all terms in \eqref{eq:ebH=} that satisfy $F_1\cup F_2\cup\cdots \cup F_n = R$. The region can be uniquely decomposed into $\ell$-components $R=\sqcup_p R^{(p)}$ as defined in \eqref{eq:connect_component}.  Crucially, the different components factorize: 

\begin{lem}[Organizing the perturbation insertions]\label{lem:factorize}
    \begin{equation}\label{eq:eR_factorize}
    \lr{\ee^{bH_0}\ee^{-bH}}_R = \bigotimes_p \lr{\ee^{bH_0}\ee^{-bH}}_{R^{(p)}},
\end{equation}
where $\lr{\ee^{bH_0}\ee^{-bH}}_{R^{(p)}}=\lr{\ee^{bH_{0,R^{(p)}}}\ee^{-b(H_{0,R^{(p)}}+V_{R^{(p)}})}}_{R^{(p)}}$ is supported in $\overline{R^{(p)}}$ and commutes with all projectors $Q_u$ outside $R^{(p)}$\footnote{We remind readers that we are using conventions where the support $F$ of the local terms $V_F$ is defined as the set of projectors adjacent to them. See Sec.~\ref{sec:setup}.}.
Moreover, if \begin{equation}\label{eq:bv<1}
    bv_\kappa \le 1,
\end{equation}
then \begin{equation}\label{eq:eR<}
    \norm{\lr{\ee^{bH_0}\ee^{-bH}}_R} \le \ee^{(2+2b-\kappa)|R|}.
\end{equation}
\end{lem}

The bound~\eqref{eq:eR<} will serve as an important input for the cluster expansion later. The proof of the Lemma is deferred to Appendix \ref{sec:one_time}.

Note that acting $\lr{\ee^{bH_0}\ee^{-bH}}_R$ on $\ket{z,\lambda}$ to get syndrome $z'$, we observe that in order for the amplitude to not vanish, we need $z'_u=z_u$ for all $u\notin R$, because the operator commutes with projectors $Q_u$ outside $R$. Motivated by this we expand \eqref{eq:beta=bM} using \eqref{eq:ebH=sumS}, to get \begin{align}
    \Xi &:=\frac{1}{\lambda_{\rm max}}\trace\lr{ \ee^{-\beta H}} = \frac{1}{\lambda_{\rm max}}\sum_{\bz,\bl} \prod_{m=1}^M \ee^{-b H_0(z_{m+1})} \bra{z_{m+1},\lambda_{m+1}} \ee^{b H_0}\ee^{-b H}\ket{z_m,\lambda_m} \nonumber\\
    &= \frac{1}{\lambda_{\rm max}}\sum_{\bz,\bl} \ee^{-\beta H_0(\bz)} \prod_{m=1}^M  \sum_{R_m\subset \Lambda} \bra{z_{m+1},\lambda_{m+1}} \lr{\ee^{b H_0}\ee^{-b H}}_{R_m}\ket{z_m,\lambda_m} \hspace{20em} \mytag{\ee^{-\beta H_0(\bz)}:=\prod_{m=1}^M \ee^{-b H_0(z_{m})}}\\
    &= \sum_{R\subset \Lambda_{\rm o}, S\subset \Lambda_{\rm e}}\Xi_{R,S}. \label{eq:Xi=expand}
\end{align}
The last equality of Eq.~\eqref{eq:Xi=expand} is a regrouping and relabeling of the terms in the expansion with a notation we now explain. First, we introduce a set of spacetime vertices $\Lambda_{\rm st}:=\Lambda\times \mathbb{Z}_{2M}=\Lambda_{\rm e}\sqcup \Lambda_{\rm o}$ where $\mathbb{Z}_{2M}$ has elements $t=0,1,\cdots,2M-1$ and periodic boundaries ($2M\equiv 0$) are understood. The two subsets, $\Lambda_{\rm e}$ ($\Lambda_{\rm o}$) corresponds to the cases where the time label $t$ is even (odd). The even time slices are used to describe the evolving configuration of syndromes in the path integral~\eqref{eq:beta=bM}. In particular, we define the subset $S_m \subset \Lambda$ as those projectors that take eigenvalue $1$ in $z_m$ and we assign this $S_m$ to the vertices on the time slices at $t=2m-2$ in $\Lambda_{\rm e}$. The odd time slices, on the other hand, are used to label the insertions of the perturbing operators, characterized by their support $R_m$, which we assign as a subset of vertices at $t=2m-1$, corresponding to a slice in $\Lambda_{\rm o}$. Thus the full sequence $(R_1,\cdots, R_M)$ and the syndrome history $(z_1,\ldots,z_M)$ are represented by subsets $R\subset \Lambda_{\rm o}$ and $S\subset\Lambda_{\rm e}$ respectively, which together label a term in Eq.~\eqref{eq:ebH=sumS}\footnote{One can think of notation $S$ representing ``syndrome'' that are classical excitations, and $R$ representing the ``red'' quantum excitations in Fig.~\ref{fig:spacetime}}. In particular, we have \begin{equation}\label{eq:XiRS=}
    \Xi_{R,S} = \frac{1}{\lambda_{\rm max}} \ee^{-\beta H_0(S)} \sum_{\bl} \prod_{m=1}^M  \bra{S_{m+1},\lambda_{m+1}} \lr{\ee^{b H_0}\ee^{-b H}}_{R_m}\ket{S_m,\lambda_m}
\end{equation}
which sums over all logical states corresponding to the fixed syndromes at each time step. Note that by dividing by ${\lambda_{\rm max}}$, we normalized the terms such that $\Xi_{\emptyset,\emptyset} = 1$.

An important consequence of Eq.~\eqref{eq:XiRS=} is that  $\Xi_{R,S}\neq 0$ only when $R,S$ obey the consistency rule that $S_m$ and $S_{m+1}$ can differ only on space vertices contained in $R_m$.

With a slight abuse of nomenclature, we will refer to the two labels, $R$ and $S$ as the locations of \textbf{quantum} and \textbf{classical} excitations, respectively ; In Fig.~\ref{fig:spacetime} we represent these by the two different colors, blue and red. An important consequence of Eq.~\eqref{eq:XiRS=} is that  $\Xi_{R,S}\neq 0$ only when $R,S$ obey the consistency rule that $S_m$ and $S_{m+1}$ can differ only on space vertices contained in $R_m$. This means that the two types of excitations are glued together to form larger connected objects in spacetime that describe how the ``classical'' excitations are moved around by the perturbation, which we can picture as their aforementioned world-lines (sheets, etc.). These objects will play a central role in developing the polymer model representation for $\Xi$.

It will be useful to introduce the following spacetime lattice graph $G_{\rm st}=(\Lambda_{\rm st},E_{\rm st})$ ( a coarse-grained version of which is shown in Fig.~\ref{fig:spacetime}) that is the Cartesian product of two graphs $G=(\Lambda,E)$ and the graph $G_{\rm t}$ of $2M$ vertices on a ring where nearest-neighbor and next-nearest-neighbor vertices share an edge. Two vertices $(u,t),(u',t')\in \Lambda_{\rm st}$ are connected if and only if $(u,u')\in E$ and $t=t'$, or, $u=u'$ and $|t-t'|\le 2$ (in the $\mathrm{mod}\; 2M$ sense). We connect $t$ with $t+2$ because the neighboring even $t$-layers are constrained to have the same syndrome if there is no quantum excitations in the odd layer in between. $G_{\rm st}$ has bounded degree $\le d+4$.
Slightly abusing notation, we use $\mathrm{dist}(\cdot,\cdot)$ to also denote the graph distance of $G_{\rm st}$.  A vertex $x=(u,t)$ is colored red (blue) in Fig.~\ref{fig:spacetime} iff $x\in R$ ($S$). If a site is neither red nor blue, it is white (uncolored). 

For any region $T=\sqcup_t T_t\subset \Lambda_{\rm st}$ composed of $T_t$ from different timeslices, we define $\overline{T}=\sqcup_t \overline{T_t}$ where each $\overline{T_t}$ is the buffered region \eqref{eq:Sbar=} in that timeslice. In other words we do not add buffers in the time direction. Similarly, following \eqref{eq:connect_component} we also define $\ell$-components $T^{(p)}$ of $T$ such that two buffered components $\overline{T^{(p)}},\overline{T^{(p')}}$ are disconnected in $G_{\rm st}$, and any two vertices in the same timeslice from two components have distance $>2\ell$. This ensures $\overline{T}=\sqcup_p \overline{T^{(p)}}$ where $\overline{T^{(p)}}$ are connected components in $G_{\rm st}$.

\subsection{Factorization of the partition function from faraway spacetime excitations}\label{sec:factorize}

Our goal is now to rewrite the partition function~\eqref{eq:Xi=expand} in the form of a polymer model. We do so by grouping excitations close to each other in spacetime into polymers such that their contributions factorize. 

Let us denote $T=R\sqcup S$ and write $\Xi_T:=\Xi_{R,S}$ for the terms defined by Eq.~\eqref{eq:XiRS=}. With the definitions just given, $T$ is uniquely decomposed into $\ell$-components $T^{(p)}$. We further arrange the $\ell$-components into groups: Two components are in the same group if they potentially ``link'' in spacetime, whcih we quantify as follows. Fixing a constant $f\ge 2\ell$, we say two components $T^{(p)},T^{(p')}$ are \textbf{neighbors}, if\footnote{We note that using $\min$ on the right hand side (instead of e.g. $\max$ or a sum of the two terms) is crucial: Otherwise the cluster expansion convergence condition \eqref{eq:CE_condition} would not be satisfied. }\begin{equation}\label{eq:dist<minT}
    \mathrm{dist}\lr{T^{(p)},T^{(p')}} \le f \min\lr{\abs{T^{(p)}},\abs{T^{(p')}}}.
\end{equation}
As an example, one can consider $T^{(p)},T^{(p')}$ as two anyon world-lines in the 2D toric code that link with each other, which enforces \eqref{eq:dist<minT}. As such, excitations that link are necessarily neighbors by our definition; the converse is not true, which is why we opted to call them merely neighbors. Viewing the neighboring condition \eqref{eq:dist<minT} as drawing an edge in the graph with vertices $\{T^{(p)}\}$, it uniquely decomposes $T$ into connected components of that neighbor graph, 
\begin{equation}\label{eq:T=T1T2}
    T= T_1\sqcup T_2\sqcup \cdots =:\sqcup_{\widetilde{\eta}} T_{\widetilde{\eta}}
\end{equation}
where for example $T_1=T^{(p_1)}\sqcup T^{(p_2)}\sqcup \cdots$ with $\lr{T^{(p_1)},T^{(p_2)}}, \lr{T^{(p_2)},T^{(p_3)}},\cdots$ being neighbors, and $T^{(p)}$ contained in different $T_{\widetilde{\eta}}$ cannot be neighbors. 

\begin{figure}
    \centering
    \includegraphics[width=0.7\linewidth]{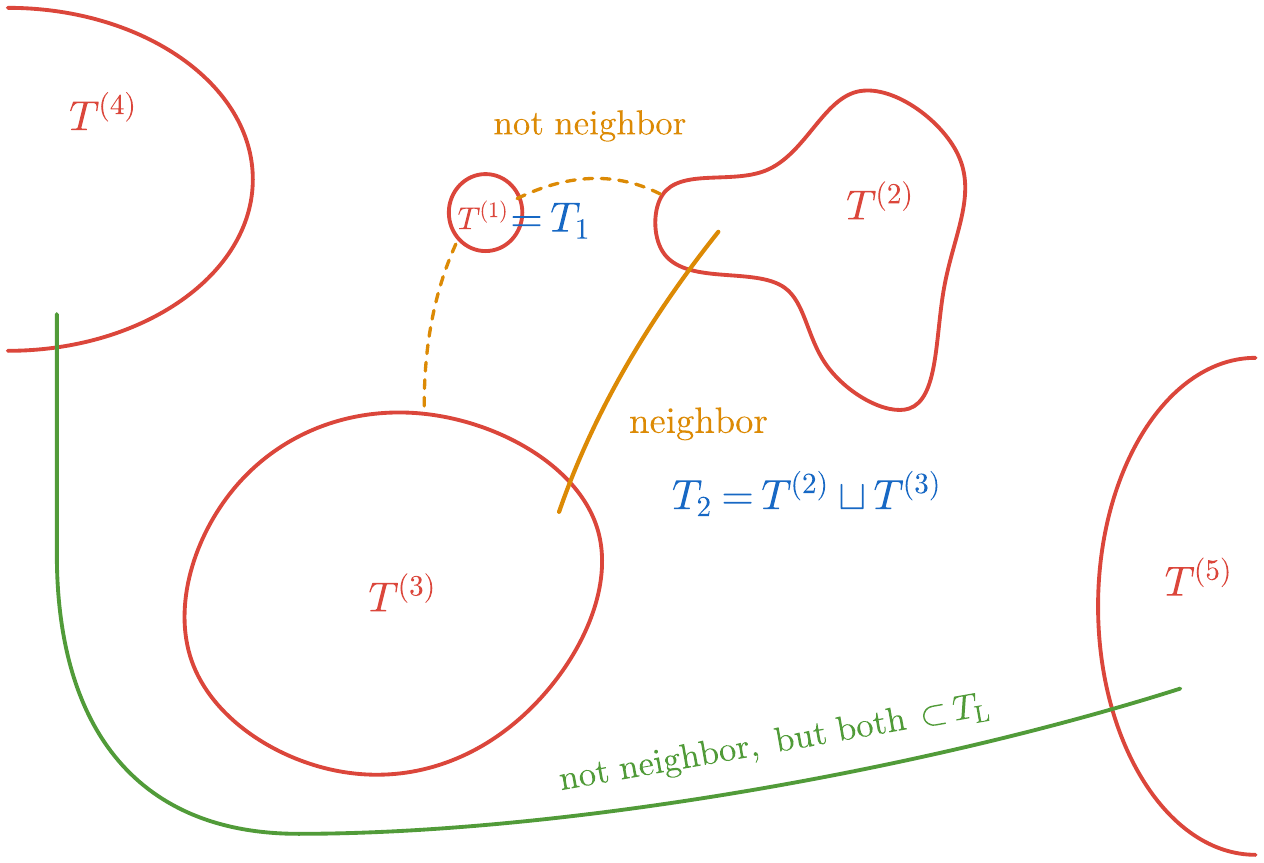}
    \caption{An illustration on how to assign connected components $T^{(p)}$ to polymers $T_\eta$.}
    \label{fig:polymer}
\end{figure}

Since large connected components could act nontrivially on the logical information, we find all $T_{\widetilde{\eta}}$ that contains a $T^{(p)}$ with \begin{equation}\label{eq:Tp>D}
    \abs{T^{(p)}} \ge \cD,
\end{equation}
and let $T_{\rm L}$ be the union of all these $T_{\widetilde{\eta}}$. We then have modified decompisition:
\begin{equation}\label{eq:T=Teta}
    T =\sqcup_\eta T_\eta = T_{\rm L} \sqcup \lr{\sqcup_{\eta\neq \mathrm{L}} T_\eta}.
\end{equation}
We call each $T_\eta$ a \textbf{polymer} and $T_{\rm L}$ in particular a \textbf{logical polymer}. We write \begin{equation}\label{eq:Reta}
    T_\eta=R_\eta \sqcup S_\eta
\end{equation}
for the decomposition of a polymer into the classical and quantum excitations it contains, eee Fig.~\ref{fig:polymer}. The constant $\cD$ appearing in Eq.~\eqref{eq:Tp>D}, is so far arbitrary. We will refer to it as the \emph{logical distance}. When discussing stabilizer models below, it will be closely related to the code distance for stabilizer code itself. In particular, for our results, we will require it to be large; namely, we assume \begin{equation}\label{eq:D>logN}
    \cD\ge c_{\cD}\log N
\end{equation}
for some constant $c_{\cD}$.

So far, we wrote wrote $\Xi$ in a low-temperature expansion as a sum over spacetime histories of excitations and decomposed these excitations into distinct components. To turn it into a polymer model of the type discussed in Sec.~\ref{sec:CE}, it remains to show that the contributions from these distinct components are independent and factorize. We encompass this into a definition.

\begin{defn}[$f$-factorization]\label{def:factor}
    Consider the partition function $\Xi = \sum_T \Xi_T$ in \eqref{eq:Xi=expand} where $T = R \sqcup S = \sqcup_\eta T_\eta$ with the components $T_\eta$ defined in Eq.~\eqref{eq:T=Teta}. We say that $\Xi$ satisfies \emph{$f$-factorization}, if for every $T$ 
    \begin{equation}\label{eq:factor}
        \Xi_T = \prod_{\eta} \Xi_{T_\eta}.
    \end{equation}
\end{defn}

We will prove $f$-factorization using more explicit conditions in Sec.~\ref{sec:stabilizer}. For now, we first discuss its consequences.

\subsection{Polymer model from factorization}

Using Eq.~\eqref{eq:factor}, we can now write $\Xi$ as the partition function of a polymer model of the form introduced in Eq.~\eqref{eq:Xi_polymer} as follows. Each polymer $\gamma\in \Gamma$ is some $T_\eta$ that could appear in the decomposition \eqref{eq:T=Teta}. The polymer size $|\gamma|$ is just its spacetime volume. A polymer $\gamma$ is a logical polymer iff there exists a $\ell$-component $\gamma^{(p)}$ of $\gamma$ that has volume $|\gamma^{(p)}|\ge \cD$. We denote the set of all logical polymers by $\Gamma_{\rm L}\subset \Gamma$. Two polymers $\gamma_1,\gamma_2$ are \textbf{incompatible}, iff either of the following holds: either there exist two
$\ell$-components $\gamma_1^{(p)},\gamma_2^{(p')}$ of the two polymers that are neighbors, or $\gamma_1,\gamma_2$ are both logical polymers. Note that the neighbor condition \eqref{eq:dist<minT} includes the case $\mathrm{dist}\lr{\gamma_1^{(p)},\gamma_2^{(p')}}\le 2\ell$ due to $f\ge 2\ell$, i.e. two polymers are incompatible if they overlap in support.

\begin{prop}[Polymer model from $f$-factorization]\label{prop:polymermodel}
    If $\Xi$ in \eqref{eq:Xi=expand} satisfies $f$-factorization (Definition \ref{def:factor}), then \eqref{eq:Xi_polymer} holds with \begin{equation}
        w(\gamma) = \Xi_\gamma.
    \end{equation}
\end{prop}

\begin{proof}
From \eqref{eq:Xi=expand} and \eqref{eq:factor}, \begin{equation}\label{eq:Xi=sumT}
    \Xi = \sum_{T\subset \Lambda_{\rm st}} \prod_{\eta} \Xi_{T_\eta}.
\end{equation}
We compare this with \eqref{eq:Xi_polymer}: According to our procedure to decompose $T$ in \eqref{eq:T=Teta}, every term in \eqref{eq:Xi=sumT} is a product of $w(\gamma)$ with a set of mutually compatible polymers $\gamma$: There is at most one logical polymer and $\ell$-components of different $T_\eta$s are not neighbors. So every term $T$ in \eqref{eq:Xi=sumT} is included as one term $\Gamma'$ in \eqref{eq:Xi_polymer}. Furthermore, it is included exactly once because the decomposition \eqref{eq:T=Teta} into polymers is unique.

On the other hand, for every term $\Gamma'$ in \eqref{eq:Xi_polymer}, due to mutual compatibility there can be at most one logical polymer, and every pair $\gamma_1,\gamma_2$ have no $\ell$-components that are neighbors. This term therefore appears in \eqref{eq:Xi=sumT} with each $T_\eta$ being one $\gamma\in \Gamma'$.

This establishes a a one-to-one correspondence between the terms \eqref{eq:Xi_polymer} and those in \eqref{eq:Xi=expand}.
\end{proof}

\subsection{Each polymer weight is exponentially small}

\begin{lem}[Exponentially small polymer weights]\label{lem:weight<}
    For any $\epsilon\in (0,1)$, let \begin{equation}\label{eq:b=eps}
    b=\frac{1}{\Delta}\log \frac{\mathsf{d}_0}{\epsilon}
\end{equation}
and \begin{equation}\label{eq:kap>}
    \kappa \ge 2+2b+\log\frac{\mathsf{d}}{\epsilon}.
\end{equation}
If $v_\kappa$ is sufficiently small to satisfy \eqref{eq:bv<1}, then $\forall T\subset \Lambda_{\rm st}$, \begin{equation}
    \abs{\Xi_T} \le \epsilon^{|T|}.
\end{equation}
\end{lem}

Using $f$-factorization, this lemma implies the polymer weight of the polymer model above satisfies \begin{equation}\label{eq:weight<epsilon}
    \abs{w(\gamma)}\le \epsilon^{|\gamma|}.
\end{equation}
This in turn can be used to show that it obeys the KP condition~\eqref{eq:CE_condition2} which we use to write the free energy as a convergent cluster expansion and bound the probability of large excitations in the Gibbs state $\rho$ in Sec.~\ref{sec:cluster} below.

\begin{proof}
Using \eqref{eq:Peierls}, \eqref{eq:lambdamax<}, \eqref{eq:<dS} and \eqref{eq:eR<} (because \eqref{eq:bv<1} holds), we bound \eqref{eq:XiRS=}: \begin{align}
    |\Xi_T| &\le \frac{1}{\lambda_{\rm max}} \ee^{-\beta H_0(S)} \sum_{\lambda_1} \prod_{m=1}^M \norm{\lr{\ee^{bH_0}\ee^{-bH}}_{R_m}} \mathsf{d}^{|R_m|}  \nonumber\\
    &\le \frac{1}{\lambda_{\rm max}} \ee^{-b\Delta |S|} \lr{\lambda_{\rm max}\mathsf{d}_0^{|S_1|}} \prod_{m=1}^M (\ee^{2+2b-\kappa}\mathsf{d})^{|R_m|} \nonumber\\
    &\le \lr{\mathsf{d}_0\ee^{-b\Delta}}^{|S|} (\ee^{2+2b-\kappa}\mathsf{d})^{|R|} \nonumber\\
    &\le \epsilon^{|T|},
\end{align}
Where we have used \eqref{eq:b=eps} and \eqref{eq:kap>} in the last step.
\end{proof}

\section{Applying the cluster expansion}\label{sec:cluster}

\begin{thm}[Convergent cluster expansion from $f$-factorization]\label{thm:main}
    Suppose $\Xi$ in \eqref{eq:Xi=expand} satisfies $f$-factorization Definition \ref{def:factor}, and \eqref{eq:D>logN} holds.
    As long as $\beta_{\rm c}\le \beta \le N^{c_\beta},\kappa\ge \kappa_{\rm c}$ and $v_\kappa \le v_{\rm c}$ where $\beta_{\rm c},\kappa_{\rm c},v_{\rm c}$ are constants determined by $d,\mathsf{d},\mathsf{d}_0,\ell,\Delta,f,c_{\cD},c_\beta$, the KP condition \eqref{eq:CE_condition2} holds for the polymer model in Proposition \ref{prop:polymermodel} with \begin{equation}\label{eq:a=eps}
    a=\frac{1}{2}\log \frac{1}{\epsilon}.
\end{equation}
As a consequence, for any $S\subset \Lambda$ the probability that all checks in $S$ are excited is exponentially small in volume: \begin{equation}\label{eq:PzS<}
        \trace\lr{\rho \prod_{u\in S}Q_u} \le \epsilon^{\frac{1}{4}|S|},\where 0<\epsilon\le \ee^{-2}, \quad \rho=\frac{\ee^{-\beta H}}{\trace\lr{\ee^{-\beta H}}}.
    \end{equation}

    Furthermore, if the Hamiltonian $V=\sum_{F}V_F$ is of finite range $|F|\le r$ and $v_0:=\max_u\sum_{F\ni u}\norm{V_F}$, then $\epsilon$ satisfies
    \begin{equation}\label{eq:epsilon_scaling_statement}
        \epsilon= c'_\epsilon\max\lr{\ee^{-\Delta\beta},v_0^{c_\epsilon}}
    \end{equation}
    for constant $c'_\epsilon,c_\epsilon>0$ determined by $d,\mathsf{d},\mathsf{d}_0,\ell,\Delta,f,c_{\cD},c_\beta$ and $r$.
\end{thm}

\begin{proof}
    
According to Lemma \ref{lem:weight<}, we have \eqref{eq:weight<epsilon} with any sufficiently small constant $\epsilon\in (0,\frac{1}{2})$, by choosing sufficiently large constants $\beta_{\rm c},\kappa_{\rm c},v_{\rm c}^{-1}$ in the theorem statements. 

First, the contribution to \eqref{eq:CE_condition2} from logical polymers is small: 

\begin{lem}[Counting logical polymers]\label{lem:logical_polymer}
If \eqref{eq:weight<epsilon} holds with a sufficiently small $\epsilon>0$, then with \eqref{eq:a=eps},  \begin{equation}\label{eq:sum_logical_polymer}
        \sum_{\gamma\in \Gamma_{\rm L}} |w(\gamma)| \ee^{a|\gamma|} \le \frac{1}{4}.
    \end{equation}
\end{lem}
We relegate the proof of this lemma and the counting lemmas below to Section \ref{sec:counting}.

If $\gamma\notin \Gamma_{\rm L}$ is incompatible with some $\gamma_*$, then there exists an $\ell$-component $\gamma^{(p)}$ of $\gamma$ that is a neighbor of one $\ell$-component of $\gamma_*$ (for which we say is a neighbor of $\gamma_*$ for brevity), so that \begin{equation}\label{eq:dist<fgamma}
    \mathrm{dist}(\gamma,\gamma_*)\le \mathrm{dist}(\gamma^{(p)},\gamma_*) \le f|\gamma^{(p)}|\le f|\gamma|
\end{equation}
from \eqref{eq:dist<minT}. The contribution from non-logical-polymers to \eqref{eq:CE_condition2} can then be bounded by first summing the closest vertex $x$ in $\gamma$ to $\gamma_*$: \begin{align}\label{eq:KP<sumx}
    \sum_{\gamma\notin \Gamma_{\rm L}:\gamma\not\sim \gamma_*} |w(\gamma)|\ee^{a|\gamma|} &\le \sum_{x}\; \sum_{\gamma\notin \Gamma_{\rm L}: x\in \gamma, \mathrm{dist}(\gamma,\gamma_*) = \mathrm{dist}(x,\gamma_*), \gamma\not\sim \gamma_*} \epsilon^{\frac{1}{2}|\gamma|} \nonumber\\
    &\le \sum_{m'=0}^\infty \sum_{x:\mathrm{dist}(x,\gamma_*)=m'} \sum_{\gamma\notin \Gamma_{\rm L}: x\in \gamma, |\gamma|\ge m'/f} \epsilon^{\frac{1}{2}|\gamma|}
\end{align}
where we have used
\begin{equation}\label{eq:weight<eps}
    |w(\gamma)|\ee^{a|\gamma|}\le \epsilon^{\frac{1}{2}|\gamma|}
\end{equation} 
from \eqref{eq:weight<epsilon} and \eqref{eq:a=eps} in the first line, and \eqref{eq:dist<fgamma} in the second line.

In Eq.~\eqref{eq:KP<sumx}, the size of each individual contribution is bounded by the smallness of $\epsilon$ and decays exponentially with $|\gamma|$. What remains to be shown is that the number of polymers with a given size $|\gamma|$ does not grow too fast to make the overall sum too large. To do so, we invoke the following counting lemma for abstract graphs:

\begin{lem}[Counting polymers locally]\label{lem:graph_counting}
    Consider any graph with bounded degree $d'$ and graph distance $\mathrm{dist}(\cdot,\cdot)$. We define two connected sets of vertices, $U,U'$, to be neighbors if \begin{equation}\label{eq:dist<f'}
        \mathrm{dist}(U,U')\le f' \min(|U|,|U'|).
    \end{equation}
    For any vertex $x$, consider all sets $U$ of vertices such that \begin{enumerate}
        \item $x\in U$.
        \item $|U|=m$.
        \item The connected components $\{U_p\}$ of $U=\sqcup_p U_p$ cannot be separated into two sets, where any pair $U_\mu, U_\nu$ drawn respectively from the two sets are not neighbors. 
    \end{enumerate}
    The number $\mathcal{N}_m$ of all such sets $U$ is at most \begin{equation}\label{eq:Nm<}
        \mathcal{N}_m \le (c_{d',f'})^m
    \end{equation}
    where constant $c_{d',f'}$ is determined by $d',f'$. Furthermore, these $U$ can be classically enumerated in $\order((c_{d',f'})^m)$ time.
\end{lem}

We apply Lemma \ref{lem:graph_counting} to graph $G'_{\rm st}$, which is the graph we obtain by taking $G_{\rm st}$ and adding extra edges connecting any two vertices in the same timeslice if their distance $\le 2\ell$. Then each component $\gamma^{(p)}$ of a polymer $\gamma$ is connected in $G'_{\rm st}$, and is a connected component. The degree $d'$ is then determined by $d,\ell$. With a constant $f'$ determined by $f,d,\ell$, two sets are neighbors in the sense of \eqref{eq:dist<minT} also imply they are neighbors in the sense of \eqref{eq:dist<f'}. As a result, any polymer $U=\gamma\notin \Gamma_{\rm L}$ in graph $G'_{\rm st}$ satisfies condition 3 in Lemma \ref{lem:graph_counting}: Otherwise it can be separated in the sense that the two sets are not mutual neighbors in \eqref{eq:dist<minT}.  

The number of polymers of size $|\gamma|=m$ that contains a given spacetime vertex $x$ is then at most \eqref{eq:Nm<}, where $c_{d',f'}$ is a constant determined by $d,\ell,f$. Plugging this into \eqref{eq:KP<sumx}, \begin{align}
    \sum_{\gamma\notin \Gamma_{\rm L}:\gamma\not\sim \gamma_*} |w(\gamma)|\ee^{a|\gamma|} &\le \sum_{m'=0}^\infty \;\sum_{x:\mathrm{dist}(x,\gamma_*)=m'}\; \sum_{m\ge m'/f,m\ge1}c_{d',f'}^m\epsilon^{\frac{1}{2}m} \nonumber\\
    &\le \sum_{m'=0}^\infty \sum_{x:\mathrm{dist}(x,\gamma_*)=m'}  \lr{\widetilde{\epsilon}}^{m'+1} \nonumber\\
    &\le \sum_{m'=0}^\infty |\gamma_*|(d+4)^{m'} \lr{\widetilde{\epsilon}}^{m'+1} \mytag{\text{bounded degree of }G_{\rm st}}\\
    &\le \frac{1}{4}|\gamma_*| \label{eq:KP<sumx1}
\end{align}
In the second line, we have introduced $\widetilde{\epsilon}$ that can be a sufficiently small constant by choosing $\epsilon$ sufficiently small, which makes the last line holds because the sum converges exponentially.

Combining \eqref{eq:sum_logical_polymer} and \eqref{eq:KP<sumx1}, 
\begin{align}\label{eq:verify_KP}
    \sum_{\gamma:\gamma\not\sim \gamma_*} |w(\gamma)|\ee^{a|\gamma|} &\le \sum_{\gamma\in \Gamma_{\rm L}} |w(\gamma)| \ee^{a|\gamma|} + \sum_{\gamma\notin \Gamma_{\rm L}:\gamma\not\sim \gamma_*} |w(\gamma)|\ee^{a|\gamma|} \nonumber\\
    &\le \frac{1}{4} + \frac{1}{4}|\gamma_*| \nonumber\\
    &\le \frac{a}{2}|\gamma_*|
\end{align}
using $|\gamma_*|\ge 1$ and $a\ge 1$ from \eqref{eq:a=eps}, which establishes the KP condition \eqref{eq:CE_condition2}. 

Theorem \ref{thm:CE} and Corollary \ref{cor:CE} then hold. To obtain \eqref{eq:PzS<}, observe that \begin{align}
    \trace\lr{\rho\prod_{u\in S}Q_u} &= \frac{\lambda_{\rm max}^{-1}\trace\lr{\ee^{-\beta H}\prod_{u\in S}Q_u}}{\lambda_{\rm max}^{-1}\trace\lr{\ee^{-\beta H}}}= \frac{1}{\Xi} \sum_{T\subset \Lambda_{\rm st}: S\subset T}\Xi_T \nonumber\\
    &\le \sum_{\text{compatible }\Gamma_0\subset \Gamma: \Gamma_0 \text{ covers }S}\prod_{\gamma\in \Gamma_0}\abs{w(\gamma)} \ee^{\frac{a}{2}|\gamma|} \mytag{\text{Using \eqref{eq:Gamma0<}}}\\
    &\le \sum_{\text{compatible }\Gamma_0\subset \Gamma: \Gamma_0 \text{ covers }S}\prod_{\gamma\in \Gamma_0} \epsilon^{\frac{3}{4}|\gamma|} \label{eq:PzS=}
\end{align}
where $S$ is interpreted as a subset of $\Lambda_{\rm st}$ in expression $S\subset T$. The second line of \eqref{eq:PzS=} comes from first summing over the polymers $\Gamma_0$ that ``cover'' $S$ i.e. $S\subset \cup_{\gamma\in \Gamma_0}\gamma$ and $S\cap \gamma\neq \emptyset (\forall \gamma\in \Gamma_0)$, and then summing over the rest using \eqref{eq:Gamma0<}; the last line uses \eqref{eq:weight<epsilon} and \eqref{eq:a=eps}. We then bound \eqref{eq:PzS=} recursively. \begin{equation}\label{eq:sumGamma0<}
    \sum_{\text{compatible }\Gamma_0\subset \Gamma: \Gamma_0 \text{ covers }S}\prod_{\gamma\in \Gamma_0} \epsilon^{\frac{3}{4}|\gamma|}\le \epsilon^{\frac{1}{4}|S|}
\end{equation} 
holds trivially at $|S|=0$, because there the only contribution is $\Gamma_0=\emptyset$. Suppose \eqref{eq:sumGamma0<} holds for all $|S|\le m$, then consider a new $S$ with $|S|=m+1$. Choosing an arbitrary $x\in S$, each $\Gamma_0$ in \eqref{eq:PzS=} contains a unique polymer $\gamma_1\ni x$, so \begin{align}
    \sum_{\text{compatible }\Gamma_0\subset \Gamma: \Gamma_0 \text{ covers }S}\prod_{\gamma\in \Gamma_0} \epsilon^{\frac{3}{4}|\gamma|} &\le \sum_{\gamma_1\in \Gamma:x\in \gamma_1}\epsilon^{\frac{3}{4}|\gamma_1|} \sum_{\text{compatible }\Gamma_0\subset \Gamma: \Gamma_0 \text{ covers }S\setminus \gamma_1}\prod_{\gamma\in \Gamma_0} \epsilon^{\frac{3}{4}|\gamma|} \nonumber\\
    &\le \sum_{\gamma_1\in \Gamma:x\in \gamma_1}\epsilon^{\frac{3}{4}|\gamma_1|} \epsilon^{\frac{1}{4}|S\setminus \gamma_1|} \mytag{\text{Using inductive hypothesis \eqref{eq:sumGamma0<}}} \\
    &\le \sum_{\gamma_1\in \Gamma:x\in \gamma_1}\epsilon^{\frac{3}{4}|\gamma_1|} \epsilon^{\frac{1}{4}(|S|-|\gamma_1|)} \mytag{\epsilon<1}\\
    &\le \epsilon^{\frac{1}{4}|S|}
\end{align}
Here the first inequality comes from ignoring the compatibility condition between $\gamma_1$ and the rest in $\Gamma_0$, and the last line uses \begin{equation}\label{eq:sum_gammax}
    \sum_{\gamma_1\in \Gamma:\gamma_1\ni x}|w(\gamma_1)|\ee^{a|\gamma_1|}\le \sum_{\gamma_1\in \Gamma:\gamma_1\ni x}\epsilon^{\frac{1}{2}|\gamma_1|}\le 1
\end{equation}
from a similar counting argument as \eqref{eq:KP<sumx1} and \eqref{eq:verify_KP}. This proves 
\eqref{eq:PzS<} from \eqref{eq:PzS=}.

We finally verify that \eqref{eq:epsilon_scaling_statement} is admissible, in the finite-range case with $|F|\le r$ and $v_0:=\max_u\sum_{F\ni u}\norm{V_F}$. Then
\begin{equation}\label{eq:vkap<v0}
    v_\kappa\le \ee^{r\kappa}v_0.
\end{equation}
Lemma \ref{lem:weight<} requires
\begin{equation}
    b=\frac{1}{\Delta}\log \frac{\mathsf{d}_0}{\epsilon},\qquad \kappa\ge c_1+c_2\log\frac{1}{\epsilon},\qquad
    b v_\kappa\le 1,
\end{equation}
with constants $c_1,c_2$ determined by $d,\mathsf{d},\mathsf{d}_0,\ell,\Delta,f,c_{\cD},r$ (same below). \eqref{eq:vkap<v0} implies that if \begin{equation}\label{eq:eps<v0}
    \epsilon \ge c_3 v_0^{c_4}
\end{equation}
for some constants $c_3,c_4>0$ then $b v_\kappa\le 1$ holds. We then choose the smallest $\epsilon$ in \eqref{eq:eps<v0} (or the largest $b$) such that $b=\beta/M$ with a positive integer $M$. If $b$ corresponding to the limit in \eqref{eq:eps<v0} is already $\le \beta$, then we can choose a slightly larger $\epsilon=c_3 v_0^{c_4'}$ such that $b=\beta/M$. Otherwise, we just choose $\epsilon$ in range \eqref{eq:eps<v0} such that $b=\beta$.

Combining the two cases, we can always set $\epsilon$ to be \eqref{eq:epsilon_scaling_statement} for the above conditions to hold, where $c'_\epsilon,c_\epsilon$ are constants.
\end{proof}

\subsection{Proof of counting lemmas}\label{sec:counting}

\begin{figure}
    \centering
    \includegraphics[width=0.5\linewidth]{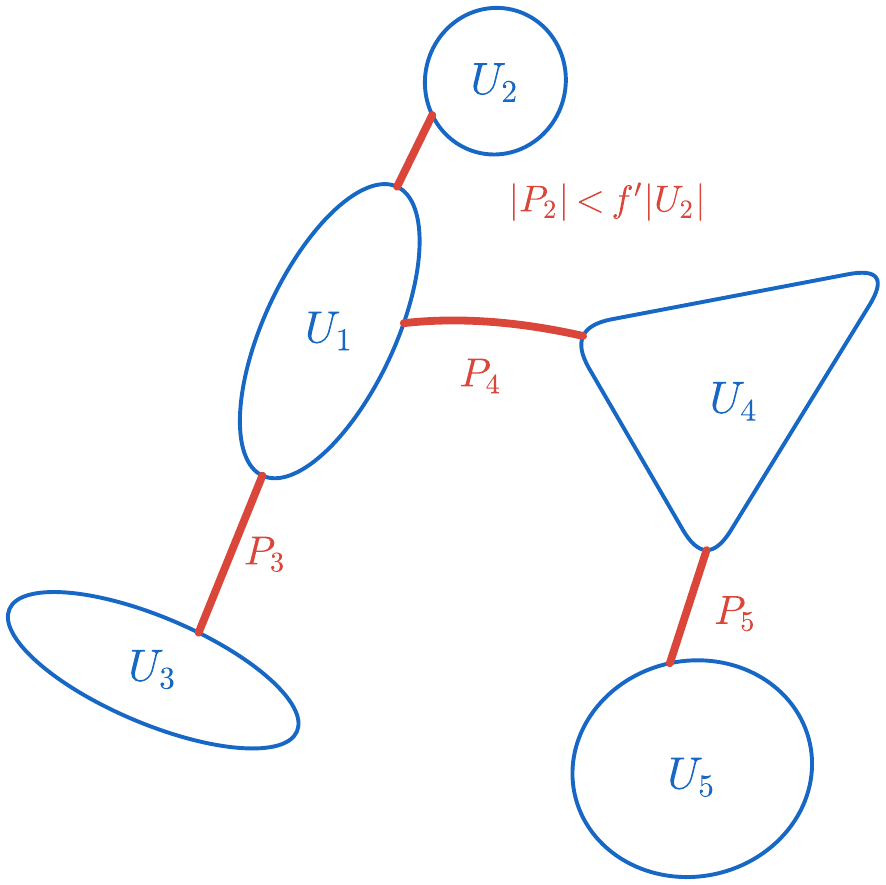}
    \caption{Neighboring components are connected in a spanning tree to form a connected set.}
    \label{fig:counting}
\end{figure}

\begin{proof}[Proof of Lemma \ref{lem:graph_counting}]

The idea is illustrated in Fig.~\ref{fig:counting}.

For any $U$ that satisfies the three conditions in the statement of Lemma \ref{lem:graph_counting}, we construct a connected set $\widetilde{U}\supset U$ with $|\widetilde{U}|\le (1+f')m$ as follows. Consider the neighbor graph of $U$ with vertices $\{U_p\}$ and edges connecting $U_p,U_{p'}$ when they are neighbors. This neighbor graph is connected, so there exists a spanning tree of that graph. For any edge $e=(U_{e_1}, U_{e_2})$ in the spanning tree with $U_{e_2}$ being the child, find a shortest path of vertices $P_e$ in the original graph connecting $U_{e_1}, U_{e_2}$ (i.e. $U_{e_1}\sqcup U_{e_2}\sqcup P_e$ becomes connected). Since they are neighbors, \begin{equation}\label{eq:Pe<Ue}
    |P_e| \le f'|U_{e_2}|
\end{equation}
from \eqref{eq:dist<f'}. Let $\widetilde{U}=U\cup \lr{\cup_e P_e}$ include those paths for all edges in the spanning tree, then $\widetilde{U}$ is connected in the original graph. Furthermore, \begin{equation}\label{eq:tU<m}
    |\widetilde{U}| \le |U| + \sum_e |P_{e}| \le |U| + \sum_e f'|U_{e_2}| \le (1+f')m
\end{equation}
using \eqref{eq:Pe<Ue}, $|U|=m$ and the fact that each $U_p$ is the child of at most one edge $e$ in the spanning tree.

To count the number of $U$, we can first count the number of possible $\widetilde{U}$, which is connected, contains vertex $x$, and has bounded size \eqref{eq:tU<m}. A standard argument shows there are at most $(d'\ee)^{(1+f')m}$ number of them that can be enumerated classically in $\order(d'(1+f')m(d'\ee)^{(1+f')m})$ time, see e.g. Proposition 4.6 and Section 4.3 in \cite{highT_Haah}. Given $\widetilde{U}$, the number of choices of $U\subset \widetilde{U}$ is at most ${(1+f')m\choose m}\le 2^{(1+f')m}$. Combining these $\exp[\order(m)]$ bounds yields \eqref{eq:Nm<} with constant $c_{d',f'}$, which can be classically enumerated in $\order(c_{d',f'}^m)$ time.
\end{proof}

We use Lemma \ref{lem:graph_counting} as an ingredient for proving Lemma \ref{lem:logical_polymer}.

\begin{proof}[Proof of Lemma \ref{lem:logical_polymer}]
By \eqref{eq:weight<eps}, it is enough to prove that
\begin{equation}\label{eq:sum_logical_eps}
    \sum_{\gamma\in \Gamma_{\rm L}}\epsilon^{\frac12|\gamma|}\le \frac{1}{4}.
\end{equation}

We work in the auxiliary graph $G'_{\rm st}$, introduced in the proof of Thm.~\ref{thm:main} above, in which each $\ell$-component is connected. Unlike non-logical polymers, a logical polymer $\gamma$ may contain several mutually non-neighboring groups
\begin{equation}
    \gamma=T_1\sqcup T_2\sqcup\cdots\sqcup T_r, \label{eq:logical_groups_decomp}
\end{equation}
where each $T_j$ is some $U$ that satisfies the conditions in Lemma \ref{lem:graph_counting} for some $x$. Crucially, every $T_j$ contains at least one $\ell$-component of size at least $\cD$ from \eqref{eq:Tp>D}, so
\begin{equation}
    |T_j|\ge \cD. \label{eq:Tj>D}
\end{equation}

We separate the sum in \eqref{eq:sum_logical_eps} based on the number $r$ of groups that $\gamma$ contains: \begin{align}
    \sum_{\gamma\in \Gamma_{\rm L}}\epsilon^{\frac12|\gamma|} &\le \sum_{r=1}^\infty \prod_{j=1}^r \sum_{T_j}\epsilon^{\frac12|T_j|} \nonumber\\
    &\le \sum_{r=1}^\infty \lr{\sum_{x\in \Lambda_{\rm st}}\sum_{U\ni x:|U|\ge \cD}\epsilon^{\frac12|U|}}^r \nonumber\\
    &\le \sum_{r=1}^\infty \lr{\frac{2(d+1)}{b}N^{1+c_\beta}\sum_{m\ge \cD}c_{d',f'}^m \epsilon^{\frac12m}}^r \hspace{15em}\mytag{\text{Using \eqref{eq:Nm<} and }|\Lambda|\le (d+1)N,\beta\le N^{c_\beta}}\\
    &\le \sum_{r=1}^\infty \lr{\frac{2(d+1)}{b}N^{1+c_\beta} \widetilde{\epsilon}^{\cD} }^r \mytag{\text{Following \eqref{eq:KP<sumx1}}}\\
    &\le \sum_{r=1}^\infty \lr{\frac{1}{8}}^r \le \frac{1}{4} \label{eq:logical_poly<}
\end{align}
The first line uses $|\gamma|=\sum_j|T_j|$ and ignores the mutual relations $\{T_j\}$ have to obey to compose to a polymer. Each $T_j$ has to satisfy \eqref{eq:Tj>D} and the condition 3 in Lemma \ref{lem:graph_counting}; the same holds for the second line for summing over $U$. The last line of \eqref{eq:logical_poly<} holds due to \eqref{eq:D>logN} so that $\widetilde{\epsilon}^{\cD}$ beats the fixed power $N^{1+c_\beta}$ for a sufficiently small $\widetilde{\epsilon}$, which comes from a sufficiently small $\epsilon$ we choose.

\end{proof}

\section{Stabilizer codes}\label{sec:stabilizer}

We have shown that stability of the partition function follows from $f$-factorization, a condition for the path integral \eqref{eq:Xi=expand}. In this section, we focus on stabilizer code $H_0$ and establish simple code properties that imply $f$-factorization, and thereby stability. We focus on qubit systems throughout; our results naturally generalize to qudits with $>2$ local Hilbert space dimension.

\subsection{Stabilizer codes and conditions for stability}\label{sec:stabilizer1}

\begin{defn}[Stabilizer code] We say $H_0$ is a qubit stabilizer code, if each site $i$ is a qubit , and all $I-2Q_u$ are commuting Pauli strings. Furthermore, each local term in $H_0$ commutes with all $Q_u$. We call each $I-2Q_u$ a check. $\cP_S$ denotes the projector onto the Hilbert subspace where checks in $S\subset \Lambda$ are excited.
    
    The checks generate (by multiplication) a stabilizer group $\mathcal{S}$ that is a subgroup of the Pauli group. Each element of $\mathcal{S}$ is called a stabilizer. If a Pauli anti-commutes with some stabilizer, we say it is an error Pauli. A logical Pauli is a Pauli string commuting with all stabilizers but is not proportional to a stabilizer\footnote{Note that we do not include the identity among the logical Paulis.}. The Pauli algebra contains a basis $\{X_\mu, Z_\mu: \mu=1,\cdots,N-\log_2\lambda_{\rm max}\}\sqcup \{L_\mu: \mu=1,\cdots,2\log_2\lambda_{\rm max}\}$ where $\log_2\lambda_{\rm max}\in \mathbb{Z}_{\ge 0}$ is the number of encoded qubits, $Z_\mu$s are a generating set of $\mathcal{S}$, $L_\mu$s are logical Paulis, and each $X_\mu$ is an error Pauli that only anti-commutes with $Z_\mu$ in the basis. 
    
    The logical space dimension $\lambda_{\rm max}(z)=\lambda_{\rm max}$ is independent of the syndrome, and $\lambda\in\{1,\cdots,\lambda_{\rm max}\}$ can be chosen to label the eigenvalues of a maximally commuting set of logical operators. Each local term of $H_0$ is a (superposition of) element of the stabilizer group $\mathcal{S}$. 
\end{defn}

We will use $P$ to denote a Pauli string operator with possible prefactors $\pm1,\pm \ii$, so products of two $P\cdot P'$ can be still denoted by the same symbol $P''=P\cdot P'$. We write $P=P_S$ if $P$ is identity outside $S$. Recall that the support $S$ is defined on checks rather than qubits, so the code distances and other similar quantities that we introduce below are slightly different from their usual definitions; we only consider codes that satisfy the ``low-density'' property~\cite{breuckmann2021quantum}, in which case the difference is just a constant prefactor.

\begin{defn}[Perturbation algebra and relevant code distance]\label{def:relevant_code_distance}
    Given perturbation $V=\sum_{P} \alpha_P P$ that is expanded uniquely into Pauli strings, we define the perturbation algebra $\mathcal{V}$ to be the Pauli algebra generated by the Paulis $P$ that appear in $V$. In other words, $\mathcal{V}$ contains any operator of form $\OO=\sum_{P'}\alpha'_{P'}P'$ where each Pauli $P'$ is a product of Paulis contained in $V$.
    
    Given the stabilizer group $\mathcal{S}$ for $H_0$ and the perturbation algebra $\mathcal{V}$, we say a logical Pauli is relevant if it can be expressed as $P\cdot P'$ where  $P\in \mathcal{S}, P'\in \mathcal{V}$. The relevant code distance $\cD_0$ is the smallest support $|S|$ of relevant logical Paulis $P_S$.

    We say the system satisfies local indistinguishability (TQO-1) if $\cD_0=\Omega(\log N)$ at large $N$.
\end{defn}

Here the relevant code distance $\cD_0$ depends on the form of the perturbation, so that our formalism also includes classical codes under symmetric perturbations\footnote{This makes our definition of TQO-1 slightly different from the original work \cite{TQO10}.}: For example, consider the Ising model where the smallest logical Pauli is a single $Z_i$ so that the true code distance of the stabilizer code is constant. However, for symmetric perturbations satisfying $\mathbf{X}V\mathbf{X}=V$ with $\mathbf{X}=\prod_{i\in \Lambda'}X_i$, all Pauli strings generatable by the perturbations and checks are symmetric; the smallest symmetric logical Pauli is $\mathbf{X}$, so the relevant code distance $\mathcal{D}_0=|\Lambda|$ is large. When the perturbation algebra includes all Paulis, we say $\cD_0$ is the code distance.

A large code distance is not sufficient for thermal stability; indeed, one can consider the case for the 2D toric code which has a large code distance ($\cD_0 = O(N^{1/2})$) but is nevertheless trivial at any finite $T$~\cite{cleaning09}. Physically, the reason for this is that excitations are point-like and therefore proliferate at any finite temperature. For example, one can create a pair of deconfined point-like excitations that cost a fixed amount of energy, independent of their separation. Such excitations can then diffuse through the system, connecting different ground states and destroying the topological order present at zero temperature. To rule out such cases, we now introduce a property that low-energy states can be expressed as small local errors acting on a codeword. As we shall see, this condition, along with the ones needed for the stability of ground states, is sufficient to prove the desired stability result. 

\begin{defn}[Syndrome removability]\label{def:syn_remove}
    We say a stabilizer code $H_0$ is $(\cD_{\rm s}, f_{\rm s})$-syndrome-removable, if for any allowed syndrome $S\subset \Lambda$ and any of its $\ell$-component $S^{(p)}$ with $|S^{(p)}|<\cD_{\rm s}$, $S^{(p)}$ itself is also an allowed syndrome with \begin{equation}\label{eq:PS=PPP}
        \cP_{S^{(p)}} = P\; \cP_\emptyset P
    \end{equation} 
    for some Pauli $P$ supported within distance $f_{\rm s}|S^{(p)}|-\ell$ to $S^{(p)}$.
\end{defn}

Here we included $-\ell$ in the distance for latter convenience; one can always increase $f_{\rm s}$ by a constant to tolerate this. We call it syndrome-removable because if $S$ and $S^{(p)}$ are both allowed syndromes, then so is $S\setminus S^{(p)}$ by linearity, and \eqref{eq:PS=PPP} implies \begin{equation}\label{eq:PS=PSP}
    \cP_S = P\; \cP_{S\setminus S^{(p)}} P,
\end{equation}
i.e. the component $S^{(p)}$ can be removed by applying Pauli $P$.
As an example satisfying Definition \ref{def:syn_remove}, consider the 2D Ising model with periodic boundary conditions where syndrome $S$ is the collection of domain walls: A component $S^{(p)}$ smaller than the linear system size then corresponds to a closed domain-wall loop that does not wrap around the system and can be removed by a Pauli $P$ that is simply the product of $X$s inside the loop. This $P$ is within distance $\order(|S^{(p)}|)$ because a length-$L$ loop encloses an area of $\order(L)$ diameter.   As we discuss below, similar considerations show that the loop-loop version of the 4D toric code~\cite{q_memory02} also satisfies Def.~\ref{def:syn_remove}.

Large relevant code distance together with syndrome removability Definition \ref{def:syn_remove} are still not sufficient for ground state stability, as illustrated by the following example:
\begin{eg}
    Consider $N$ qubits on the verticies of a 2D square lattice. Let $H_0=-Z_1-\sum_{\text{edge }i,j}Z_iZ_j$ i.e. 2D Ising model with a local field explicitly breaking the symmetry. The code distance can be taken to be $+\infty$ because there is only one ground state $\ket{0\cdots 0}$. If the checks are defined to be the terms in $H_0$, then Definition \ref{def:syn_remove} is not satisfied by the all-one state $\ket{1\cdots 1}$ because it only triggers the $Z_1$ check yet cannot be removed locally. Instead, if the checks are defined to be the single-qubit $Z_i$s, Definition \ref{def:syn_remove} holds where the Pauli $P$ is just the product of $X$s in $S$. However, the ground state is not stable under perturbation $V=\epsilon\sum_i Z_i$ which switches to the all-one state at $\epsilon> 1/N$.
\end{eg}

Known proofs of ground-state stability in finite spatial dimension rely on a local topological order condition \cite{michalakis2013stability}, which is generalized to check soundness for stabilizer codes in expander graphs \cite{ldpc_gap} (see also \cite{ldpc_gap1}). We introduce a related notion:

\begin{defn}[Stabilizer-expandability]\label{def:expandable}
    We say a stabilizer code $H_0$ is $(\cD_{\rm c}, f_{\rm c})$-stabilizer-expandable with respect to perturbation algebra $\mathcal{V}$, if each stabilizer $\OO\in \mathcal{V}$ supported in a connected $S\subset \Lambda$ with $|S|<\cD_{\rm c}$ can be expanded to a set of checks nearby: $\OO=\prod_{u}(I-2Q_u)$ where each $u$ is within distance $f_{\rm c}|S|-\ell$ of $S$.
\end{defn}

We say a stabilizer code $H_0$ is $(\cD_{\rm c}, f_{\rm c})$-stabilizer-expandable if it satisfies the definition for any $\mathcal{V}$.
Here we only care about connected $S$; a stabilizer in a disconnected $S$ may not be expandable to checks nearby. For example, in the Ising model, $Z_iZ_j$ for faraway $i,j$ has to be expanded into a path of checks connecting $i$ and $j$ but it still satisfies Def.~\ref{def:expandable}. Connecting to known results of ground state stability, we note that the condition of Def. \ref{def:expandable} holds in finite dimensions if the TQO-2 condition in \cite{TQO10} (see its Lemma 1 there for an equivalent definition for stabilizer codes) holds:

\begin{prop}[Stabilizer-expandability from TQO-2]\label{prop:TQO2}
     Consider a finite-dimensional system graph $G$ where the qubits live on vertices of a $D$-dimensional square lattice, and all checks $Q_u$ act on a local group of $\le d$ qubits. If for all $L< L_*$ each stabilizer in a $L\times L\times \cdots \times L$ box can be expanded to a product of checks in that box and its nearest neighbors (TQO-2), then the stabilizer code $H_0$ is $(c_{\rm TQO}L_*, f_{\rm c})$-stabilizer-expandable with constants $c_{\rm TQO},f_{\rm c}>0$ determined by $d,D,\ell$.
\end{prop}

\begin{proof}
    We can choose a constant $c_{\rm TQO}>0$ determined by $d,D$ such that each connected $S$ is contained in a box with side length $L< c_{\rm TQO}^{-1}|S|$. So $|S|<c_{\rm TQO}L_*$ ensures $L<L_*$. A stabilizer in such a $S$ is then expandable to the box and its neighbors, which is of distance at most $f_{\rm c}'L$ to $S$ with constant $f_{\rm c}'$ determined by $d,D$. This proves the stabilizer-expandability statement with a modified constant $f_{\rm c}$. 
    
\end{proof}

\subsection{Main results of the paper}\label{sec:main_result}

We are now ready to state our main result on stability of stabilizer codes:

\begin{thm}[Convergent cluster expansion for perturbed stabilizer codes]\label{thm:stab}
    Consider a stabilizer code $H_0$ under perturbation $V$, where $H_0$ is $(\cD_{\rm s}, f_{\rm s})$-syndrome-removable and $(\cD_{\rm c}, f_{\rm c})$-stabilizer-expandable with respect to perturbation algebra $\mathcal{V}$. Let $v_\kappa$ be the local strength \eqref{eq:V=eps} of $V$, and \begin{equation}\label{eq:D=D0Dc}
        \cD:=\min\lr{\cD_0,\cD_{\rm s}, d^{-\ell-1} \cD_{\rm c}}
    \end{equation}
    where $\cD_0$ is the relevant code distance of $H_0$. Suppose $\cD$ is large enough that it satisfies Eq.~\eqref{eq:D>logN}, and \begin{equation}\label{eq:beta_kappa_v}
        \beta_{\rm c}\le \beta \le N^{c_\beta},\qquad \kappa\ge \kappa_{\rm c},\qquad v_\kappa \le v_{\rm c},
    \end{equation} 
    where $\beta_{\rm c},\kappa_{\rm c},v_{\rm c}$ are constants determined by $d,\mathsf{d},\ell,\Delta,f_{\rm s},f_{\rm c},c_{\cD},c_\beta$. Then the following statements hold:
    
    The partition function $\tr{\ee^{-\beta H}}$ expressed as the polymer model in Proposition \ref{prop:polymermodel} satisfies the KP condition \eqref{eq:CE_condition2} with \eqref{eq:a=eps}. As a result, the free energy $\log\tr{\ee^{-\beta H}}$ admits a  convergent cluster expansion in Theorem \ref{thm:CE}.
\end{thm}

We will utilize this Theorem and its proof techniques to show the three notions of stability overviewed in Section \ref{sec:stability_notion}. Although the precise definitions of these notions of stability are given in latter sections, here we collect the results into an informal Corollary of Theorem \ref{thm:stab}:

\begin{cor}[Stability of stabilizer codes  (informal)]\label{cor:stab}
    In the setting of Theorem \ref{thm:stab}, the following statements hold: \begin{enumerate}
        \item (Theorem \ref{cor:analytic}) Suppose the Hamiltonian is $H_0+JV$ with an extra complex parameter $J$, then the free energy as a function of $J$ is analytic in a strip around the real axis interval $[-1,1]$, where the width of the strip is independent of system size. Similarly, the free energy as a function of $\beta$ is also analytic in a system-size-independent neighborhood around any real constant $\beta>\beta_{\rm c}$.

        \item (Theorem \ref{cor:circuit}) Suppose the stabilizer code is local in constant spatial dimension $D$ and $\cD\ge (\log N)^{2D+0.01}$ (strengthening the logarithmic condition in Eq.~\eqref{eq:D>logN}). Then for any two normalized thermal states $\rho_\mu\propto \ee^{-\beta_\mu(H_0+V_\mu)}$ ($\mu=0,1$) in the regime \eqref{eq:beta_kappa_v}, there exist $\mathrm{polylog}(N)$-depth local channel circuits $\mathsf{C}_\mu$ that approximately connect the two states in both directions: \begin{equation}
            \max\lr{\norm{\rho_1-\mathsf{C}_1[\rho_0]}_1,\; \norm{\rho_0-\mathsf{C}_0[\rho_1]}_1}=\order\lr{\frac{1}{\poly{N}}}
        \end{equation}

    \item (Theorem \ref{thm:bottle_stab}) Suppose $H_0$ has degenerate ground states $\lambda_{\rm max}\ge 2$, and the set of logical Paulis with support size $<\cD$ all commute with each other. Then there are three orthogonal Hilbert subspaces $A_1,B,A_2$ spanning the whole Hilbert space such that no local operators can map states in $A_1$ to $A_2$, and the thermal state $\rho$ has exponentially small support in the ``bottleneck'' subspace $B$: \begin{equation}\label{eq:bottleneck_informal}
        \frac{\tr{\rho B}}{\min(\tr{\rho A_1},\tr{\rho A_2})}= N\cdot \ee^{-\Omega(\cD_B)}
    \end{equation}
    where $\cD_B$ is determined by $\cD$ and the constants of the system and grows with increasing $\cD$. As a consequence, any local quantum Gibbs sampler with $\rho$ as a stationary state has memory time lower bounded by the inverse of \eqref{eq:bottleneck_informal}, where we can assign a distinct long-lived metastable state~\cite{bergamaschi2025structural} for each ground state of $H_0$.
    \end{enumerate}
\end{cor}


As an example, the 4D toric code satisfies the conditions of Theorem \ref{thm:stab}:

\begin{prop}[Stability of 4D toric code]
    The 4D toric code $H_0$ on a lattice with side length $L$ and periodic boundary conditions is $(c_{\rm TC}L, f_{\rm TC})$-syndrome-removable and $(c_{\rm TC}L, f_{\rm TC})$-stabilizer-expandable. Furthermore, $H_0$ has code distance $c_{\rm TC}L^2$. Here $c_{\rm TC}, f_{\rm TC}$ are numerical constants.
\end{prop}

\begin{proof}
The code distance follows from \cite{q_memory02}. 

The syndrome removability holds because the small syndromes form closed loops that can be annihilated by Paulis on the disks filling the loops.

The stabilizer expandability follows from Proposition \ref{prop:TQO2}
because $H_0$ satisfies the TQO-2 condition.
\end{proof}

\subsection{Chain complex interpretations}\label{sec:chain_complex}

In this section we discuss the interpretation and consequences of the above definitions in the language of chain complexes, which provide a more unified understanding of them. This subsection is not required for the latter proofs of stability.

We first define the parity-check map $\mathcal{H}$ that sends a Pauli $P$, modulo its phase, to the subset of checks with which it anti-commutes:
\begin{equation}\label{eq:parity_check_map}
    \mathcal{H}(P):=\{u\in \Lambda:P(I-2Q_u)=-(I-2Q_u)P\}.
\end{equation}
Equivalently, $\mathcal{H}(P)$ is the syndrome of the state $P\ket{\emptyset,\lambda}$, obtained by applying the ``error'' $P$ to an arbitrary codeword $\ket{\emptyset,\lambda}$.
$\mathcal{H}$ is a $\mathbb{F}_2$ linear map from $2N$ bits $b_1,\cdots,b_{2N}$ specifying the Pauli $P=X_1^{b_1}\cdots X_N^{b_N}Z_1^{b_{N+1}}\cdots Z_N^{b_{2N}}$ to $|\Lambda|$ bits specifying its syndrome $\mathcal{H}(P)$. 
Its transpose map $\mathcal{H}^{\rm T}(S)$ specifies the stabilizer Pauli obtained by multiplying the checks in $S\subset \Lambda$. More precisely, $\mathcal{H}^{\rm T}(S)$ is the bit representation of the stabilizer Pauli after swapping the $X\leftrightarrow Z$ parts, so we define $\mathcal{H}^{\rm T,S}$ to be $\mathcal{H}^{\rm T}$ followed by the $X\leftrightarrow Z$ swap, so that \begin{equation}
    \mathcal{H}^{\rm T,S}(S) = \prod_{u\in S}(I-2Q_u)
\end{equation}
is the corresponding stabilizer Pauli up to a phase. We summarize these properties in the following length-$1$ chain complex connecting qubits to checks: \begin{equation}\label{eq:chain_complex}
    \begin{array}{ccc}
        \text{error} & \qquad\overset{\mathcal{H}}{\longrightarrow} & \qquad\text{syndrome} \\
        \text{stabilizer} & \qquad\overset{\mathcal{H}^{\rm T,S}}{\longleftarrow} & \qquad\text{set of checks} 
    \end{array}
\end{equation}
In particular, the logical Paulis correspond to the space $\mathrm{ker}(\mathcal{H})/ \mathrm{Im}(\mathcal{H}^{\rm T,S})$, i.e. the kernel of $\mathcal{H}$ with the image of $\mathcal{H}^{\rm T,S}$ quotiented out. Both maps $\mathcal{H},\mathcal{H}^{\rm T,S}$ are local with respect to the graph $G$. Note that for Calderbank–Shor–Steane (CSS) codes the above chain complex can be ``unfolded'' to length-$2$, with a separate level corresponding to $X$ and $Z$-type checks~\cite{bombin2007homological}.

From the chain complex representation \eqref{eq:chain_complex}, one can see that given large code distance, Definitions \ref{def:syn_remove} and \ref{def:expandable} are ``transposes'' of each other:

\begin{prop}[A relation between stabilizer-expandability and syndrome-removability]\label{prop:transpose}
    Consider a stabilizer code $H_0$ with code distance $\cD_0$. 
    If $H_0$ is $(\cD_{\rm c}, f_{\rm c})$-stabilizer-expandable, then for any stabilizer $P\in \mathrm{Im}(\mathcal{H}^{\rm T,S})$ supported in $R\subset \Lambda$ and any of its $\ell$-component $R^{(p)}$ with $|R^{(p)}|<c_{\rm T}\min(\cD_0,\cD_{\rm c})$, the part of $P$ supported in $R^{(p)}$ (denoted by $P^{(p)}$) is also a stabilizer with \begin{equation}\label{eq:Pp=}
        P^{(p)} = \mathcal{H}^{\rm T,S}(S)
    \end{equation}
    for some $S$ supported within distance $f'_{\rm c}|R^{(p)}|-\ell$ to $R^{(p)}$. Here $c_{\rm T}\in (0,1)$ is a constant determined by $d,\ell$ and $f'_{\rm c}$ is a constant determined by $d,\ell,f_{\rm c}$.
\end{prop}

\begin{proof}
    $P^{(p)}$ commutes with all checks because otherwise $P$ will anti-commute with some check supported in $R^{(p)}$, which contradicts with the fact that $P$ is a stabilizer. Since $|R^{(p)}|<\cD_0$, $P^{(p)}$ cannot be a logical Pauli, so it has to be a stabilizer. We then apply stabilizer-expandability to $P^{(p)}$: Although $R^{(p)}$ may be disconnected, it is contained in a connected set $\widetilde{R}$ of volume $|\widetilde{R}|\le c_{\rm T}^{-1}|R^{(p)}|$ for a constant $c_{\rm T}\in (0,1)$ determined by $d,\ell$. Since $|\widetilde{R}|<\cD_{\rm c}$, $P^{(p)}$ can be expanded as checks within distance $f_{\rm c}|\widetilde{R}|-\ell$ to $\widetilde{R}$, which is then within distance $f'_{\rm c}|R^{(p)}|-\ell$ to $R^{(p)}$ for a difference constant $f'_{\rm c}$.
\end{proof}

The conclusion of Proposition \ref{prop:transpose} is the same as Definition \ref{def:syn_remove} but with $\mathcal{H}^{\rm T,S}$ in the place of $\mathcal{H}$ (along with notation changes $\cD_{\rm s}\rightarrow c_{\rm T}\min(\cD_0,\cD_{\rm c}),\; f_{\rm s}\rightarrow f_{\rm c}'$). The other direction is also trivially true: Suppose the $\mathcal{H}\rightarrow\mathcal{H}^{\rm T,S}$ version of Definition \ref{def:syn_remove} holds, then $H_0$ is $(c_{\rm T}'\cD_{\rm s},f_{\rm c})$-stabilizer expandable with suitable constants $c_{\rm T}',f_{\rm c}$, because each stabilizer considered in Definition \ref{def:expandable} has only one component $P=P^{(p)}$ so one can just apply \eqref{eq:Pp=}.  

We then compare the geometric formulations in Definitions \ref{def:syn_remove} and \ref{def:expandable} with their algebraic counterparts, namely soundness and check soundness. 

\begin{defn}[Soundness and check soundness]\label{def:soundness_check_soundness}
    Let $\mathsf{f}_{\rm s},\mathsf{f}_{\rm c}:\mathbb{Z}_{\ge 0}\to\mathbb{R}_{\ge 0}$ be increasing functions with $\mathsf{f}_{\rm s}(0)=\mathsf{f}_{\rm c}(0)=0$.
    We say a stabilizer code has $(\cD_{\rm s}, \mathsf{f}_{\rm s})$-soundness if, for every allowed syndrome $S\subset \Lambda$ with $|S|<\cD_{\rm s}$, there is a Pauli $P=P_R$ such that
    \begin{equation}\label{eq:soundness_def}
        \mathcal{H}(P)=S,\qquad |R|\le \mathsf{f}_{\rm s}(|S|).
    \end{equation}
    On the other hand, we say a stabilizer code has $(\cD_{\rm c}, \mathsf{f}_{\rm c})$-check-soundness if for every stabilizer $P=P_R$ with $|R|<\cD_{\rm c}$, there exists a $S\subset \Lambda$ such that \begin{equation}\label{eq:check_sound}
        \mathcal{H}^{\rm T,S}(S)=P,\qquad |S|\le \mathsf{f}_{\rm c}(|R|).
    \end{equation}
\end{defn}

Mathematically, the soundness and check soundness conditions are exactly the same ``expanding'' condition for a linear map: The only difference is that soundness is for the map $\mathcal{H}$ and check soundness is for its transpose. 
With the locality properties of $\mathcal{H}$ and $\mathcal{H}^{\rm T,S}$, those algebraic conditions with better-than-quadratic soundness functions $\mathsf{f}_{\rm s},\mathsf{f}_{\rm c}$ are almost sufficient to imply the previous geometric conditions for stability:

\begin{prop}[Relating stabilizer-expandability, syndrome-removability with (check) soundness]\label{prop:soundness_implies_geometric}
    Suppose a stabilizer code $H_0$ has $(\cD_{\rm c}, \mathsf{f}_{\rm c})$-check-soundness and \begin{equation}\label{eq:quadratic_check_soundness}
        \mathsf{f}_{\rm c}(n)\le c_{\rm c-sound}n^2,
        \qquad 1\le n<\cD_{\rm c}.
    \end{equation}
    Then it is $(\cD_{\rm c}, f_{\rm c})$-stabilizer-expandable with $f_{\rm c}$ determined by $d,\ell,c_{\rm c-sound}$.

    Suppose instead that the code has $(\cD_{\rm s}, \mathsf{f}_{\rm s})$-soundness and
    \begin{equation}\label{eq:quadratic_soundness}
        \mathsf{f}_{\rm s}(n)\le c_{\rm sound}n^2,
        \qquad 1\le n<\cD_{\rm s}.
    \end{equation}
    Then for any valid syndrome $S$ with $|S|<\cD_{\rm s}$, \begin{equation}
        \cP_{S} = P\; \cP_\emptyset P
    \end{equation} 
    for some Pauli $P$ supported within distance $f_{\rm s}|S|-\ell$ to $S$, where $f_{\rm s}$ is determined by $d,\ell,c_{\rm sound}$. 
\end{prop}

\begin{proof}
    The check soundness part is proven in Lemma~B1 of \cite{ldpc_gap}. More precisely, function $\mathsf{f}_{\rm c}$ defines another increasing function $\widetilde{\mathsf{f}}_{\rm c}(r)$ in Eq. (B24) of \cite{ldpc_gap} and plugging in the quadratic form \eqref{eq:quadratic_check_soundness} yields a linear $\widetilde{\mathsf{f}}_{\rm c}(r)\ge c'_{\rm c-sound}r$ with constant $c'_{\rm c-sound}$ determined by $d,c_{\rm c-sound}$, such that any stabilizer of support $|S|<\min\lr{\cD_{\rm c},\widetilde{\mathsf{f}}_{\rm c}(r)}$ can be expanded into checks within distance $r$ to $S$. This proves the stabilizer expandability using the linearity of $\widetilde{\mathsf{f}}_{\rm c}(r)$.

    We then consider the soundness part. Since the proof of Lemma~B1 in \cite{ldpc_gap} only utilizes the bounded degree condition on the linear map $\mathcal{H}^{\rm T,S}$, it also generalizes to its transpose $\mathcal{H}$. More precisely, if \eqref{eq:quadratic_soundness} holds, then for every allowed syndrome $S\subset \Lambda$ with $|S|<\cD_{\rm s}$, there is a Pauli $P=P_R$ such that $\mathcal{H}(P)=S$ and $R$ is within distance $\order(|S|)$ to $S$, where the proportionality constant is determined by $d,c_{\rm sound}$. This proves the claim.

\end{proof}

Note that although check soundness is sufficient for stabilizer expandability, the conclusion in the second part of Proposition \ref{prop:soundness_implies_geometric} is weaker than syndrome removability in Definition \ref{def:syn_remove}, because here it is allowed to have a large syndrome $|S|\ge \cD_{\rm s}$ whose components are small $\ll \cD_{\rm s}$ and yet cannot be removed individually. To our knowledge, it is unknown whether large code distance together with the soundness condition above are sufficient for thermal stability at low temperature, even without Hamiltonian perturbations. In this paper, we work with the stronger condition Definition \ref{def:syn_remove} where all small components of an allowed syndrome can be removed locally, so that the $f$-factorization property of the partition function can be established.

Finally, we note that check soundness is sufficient but not necessary for stabilizer-expandability \cite{ldpc_gap}, specifically due to its algebraic nature: As we mentioned above, for the Ising model, the obstruction to check soundness is a stabilizer with far-separated, and hence disconnected, support whose minimal check expansion is a long string. Definition \ref{def:expandable}, on the other hand, only requires expandability for connected $S$, and the Ising model is still stabilizer-expandable.

\subsection{Four-dimensional hypergraph-product codes}\label{sec:4d_hgp}

We now utilize the chain-complex language to describe a family of quantum LDPC codes that satisfy all the conditions of our stability result Theorem \ref{thm:stab} applies. The family in question are so-called four-dimensional hypergraph-product codes \cite{hypergraph_Zeng19,singleshot_campbell19}, which includes the 4D loop-loop toric code. Note that the terminology ``four-dimensional hypergraph-product'' refers to properties of the underlying chain complex and does not correspond to four spatial dimensions; indeed, the family we consider includes examples that cannot be realized locally in any constant spatial dimensions. 

We first explain the construction of this family. Choose four classical LDPC codes described by four binary
parity-check matrices
$h_i:\mathbb{F}_2^{n_i}\to\mathbb{F}_2^{m_i}$, $i=1,\cdots,4$. Regarding each matrix as a $2$-term chain
complex, the \emph{tensor product} of those chain complexes forms a $5$-term chain complex 
\begin{equation}\label{eq:5term}
    C_4\xrightarrow{\partial_4}C_3
        \xrightarrow{\partial_3}C_2
        \xrightarrow{\partial_2}C_1
        \xrightarrow{\partial_1}C_0,
\end{equation}
with $\mathbb{F}_2$-linear spaces with dimensions \begin{equation}\dim C_j=
        \sum_{\substack{I\subseteq\{1,2,3,4\}\\|I|=j}}
        \prod_{i\in I}n_i\prod_{i'\notin I}m_{i'},
        \qquad j=0,\cdots,4.
\end{equation}
More precisely, the tensor product works as follows: Starting from space $C_4:=\mathbb{F}_2^{n_1}\otimes \mathbb{F}_2^{n_2}\otimes \mathbb{F}_2^{n_3}\otimes \mathbb{F}_2^{n_4} $, which is a tensor product of four factors, one defined the boundary map $\partial_4 := h_1\otimes I_{234}+I_1\otimes h_2\otimes I_{34}+I_{12}\otimes h_3\otimes I_{4}+I_{123}\otimes h_4$ where $I_{12}$ for example is the identity map on the first two factors of $C_4$.
Each term in $\partial_4$ maps into a different direct summand of $C_3:=\mathbb{F}_2^{m_1}\otimes \mathbb{F}_2^{n_2}\otimes \mathbb{F}_2^{n_3}\otimes \mathbb{F}_2^{n_4} +\mathbb{F}_2^{n_1}\otimes \mathbb{F}_2^{m_2}\otimes \mathbb{F}_2^{n_3}\otimes \mathbb{F}_2^{n_4} +\mathbb{F}_2^{n_1}\otimes \mathbb{F}_2^{n_2}\otimes \mathbb{F}_2^{m_3}\otimes \mathbb{F}_2^{n_4} +\mathbb{F}_2^{n_1}\otimes \mathbb{F}_2^{n_2}\otimes \mathbb{F}_2^{n_3}\otimes \mathbb{F}_2^{m_4} $. Furthermore, on the summand
$\mathbb{F}_2^{m_1}\otimes\mathbb{F}_2^{n_2}\otimes
\mathbb{F}_2^{n_3}\otimes\mathbb{F}_2^{n_4}\subset C_3$, the boundary map
$\partial_3$ acts as
\begin{align}\label{eq:partial3=}
    \partial_3(b_1\otimes a_2\otimes a_3\otimes a_4)
    =b_1\otimes h_2a_2\otimes a_3\otimes a_4
    +b_1\otimes a_2\otimes h_3a_3\otimes a_4
    +b_1\otimes a_2\otimes a_3\otimes h_4a_4,
\end{align}
where $b_1\in\mathbb{F}_2^{m_1}$ and
$a_i\in\mathbb{F}_2^{n_i}$ for $i=2,3,4$. These three terms in \eqref{eq:partial3=} lie in
the three summands of $C_2$ (which consists six summands in total) respectively. The action on the
other summands of $C_3$ is obtained by permuting the indices.
The maps $\partial_2,\partial_1$ are defined similarly, by applying
one $h_i$ to each remaining $\mathbb{F}_2^{n_i}$ factor and summing
the results. In $\partial_{k-1}\partial_k$, every pair of distinct
maps $h_i,h_{i'}$ acts once in both orders (either $h_i$ first or $h_{i'}$ first), so the two equal terms
cancel over $\mathbb{F}_2$. This leads to $\partial_{k-1}\partial_k=0$, making \eqref{eq:5term} into a chain complex.

\eqref{eq:5term} defines a quantum Calderbank-Shor-Steane (CSS) code\footnote{Although various other quantum codes can be defined by putting qubits on $C_3$ or $C_1$, we are only interested in the $C_2$ case and refer to it as \emph{the} quantum code of \eqref{eq:5term}.} by putting \begin{equation}
    N=\sum_{\substack{I\subseteq\{1,2,3,4\}\\|I|=2}}
        \prod_{i\in I}n_i\prod_{i'\notin I}m_{i'}
\end{equation} qubits on the basis of
$C_2$, and using the rows of $\partial_2$ and $\partial_3^{\rm T}$ to define $X$-
and $Z$-checks, respectively. The identity $\partial_2\partial_3=0$
ensures that these checks commute. We retain all checks indexed by the
bases of $C_1$ and $C_3$, including redundant ones, and write them as
$I-2Q_u$.
The degree $d$ of the quantum LDPC code is determined by the individual degrees of the input classical codes. Take $\ell\ge2$ and
$H_0=(d+1)^{-1}\sum_{u\in\Lambda}Q_u$. Each term is supported in a
radius-one ball of graph $G$, and at most $(d+1)|R|$ terms touch a check set
$R$, so $\norm{H_{0,R}}\le|R|$. The Peierls condition
\eqref{eq:Peierls} also holds with $\Delta=(d+1)^{-1}$. The logical-space dimension is \cite{hypergraph_Zeng19}
    \begin{align}\label{eq:hgp_parameters}
        \log_2\lambda_{\rm max}=\sum_{\substack{I\subseteq\{1,2,3,4\}\\|I|=2}}
        \prod_{i\in I}\dim\mathrm{ker}(h_i)
        \prod_{i'\notin I}\dim\mathrm{ker}(h_{i'}^{\rm T}).
    \end{align} Let \begin{equation}\label{eq:Din}
    \cD_{\rm in} :=
    \min_{i=1,\cdots,4}\left\{
        \min_{0\ne x\in\mathrm{ker}(h_i)}|x|,
        \min_{0\ne x\in\mathrm{ker}(h_i^{\rm T})}|x|
    \right\}
\end{equation} 
be the minimal code distance of the input codes and their transpose.
We take the minimum of an empty set to be $+\infty$, and
assume $\cD_{\rm in}>1$.

\begin{prop}[Stability of four-dimensional hypergraph-product codes]\label{prop:4d_hgp}
    The quantum LDPC code defined by \eqref{eq:5term}  
    has code distance $\cD_0$ and is $(\cD_{\rm s},f_{\rm s})$-syndrome-removable and
    $(\cD_{\rm c},f_{\rm c})$-stabilizer-expandable, with
    \begin{equation}\label{eq:D_4product}
        \cD_{\rm s}=\cD_{\rm in},\qquad
        \cD_{\rm c}=\frac{\cD_{\rm in}}{d+3},\qquad
        \cD_0\ge\frac{\cD_{\rm in}^2}{d+1},
    \end{equation}
    where $f_{\rm s},f_{\rm c}$ are constants determined only by
    $d,\ell$. 
    Consequently, a family with $\cD_{\rm in}=\Omega(\log \lr{\max_{i\in\{1,2,3,4\} }n_i})$ satisfies the
    hypotheses of Theorem~\ref{thm:stab}, and hence its conclusions on low-temperature stability.
\end{prop}
    
\begin{proof}

In this proof, denote the chain complex \eqref{eq:5term} by
$C=\otimes_{i=1}^4 B^{(i)}$, where each
$B^{(i)}:=(B^{(i)}_1\xrightarrow{h_i}B^{(i)}_0)$ is the $i$-th
input $2$-term chain complex with
$B^{(i)}_1:=\mathbb{F}_2^{n_i},B^{(i)}_0:=\mathbb{F}_2^{m_i}$.
The subscript $k$ in $C_k,B_k$ is known as the degree in the chain
complex (which should be distinguished from the graph degree $d$).
The $k$-th homology group of chain complex $X$ with boundary maps
$X_k\xrightarrow{\partial_k}X_{k-1}$ is defined by
$H_k(X):=\ker(\partial_k)/\mathrm{im}(\partial_{k+1})$ where $/$
takes the quotient of the two linear spaces. For example,
\begin{equation}\label{eq:H1B=}
    H_1(B^{(i)}) = \ker(h_i),\qquad
    H_0(B^{(i)}) = B^{(i)}_0/\mathrm{im}(h_i).
\end{equation}

\emph{Bounding code distance.}---
The smallest weight (i.e. number of non-identity Paulis) of nontrivial $Z$-logical Pauli of quantum
code \eqref{eq:5term} is $\mathrm{dist}\,H_2(C)$ where
$\mathrm{dist}(X)$ takes the smallest Hamming weight of a
representative of any nonzero element in $X$ and $\mathrm{dist}(\cdot)=+\infty$ for a zero space.
From Theorem~1 and Eq.~(13) of \cite{hypergraph_Zeng19},
when $B=(B_1\rightarrow B_0)$ is a $2$-term chain complex, its
tensor product with another chain complex $X$ satisfies
\begin{equation}\label{eq:hgp_product_distance}
    \mathrm{dist}\,H_j(X\otimes B)
        =\min\glr{
            \mathrm{dist}\,H_j(X)\,
            \mathrm{dist}\,H_0(B),
            \mathrm{dist}\,H_{j-1}(X)\,
            \mathrm{dist}\,H_1(B)}.
\end{equation}
In our case \eqref{eq:H1B=},
\begin{equation}
    \mathrm{dist}\,H_1(B^{(i)})
    \ge\cD_{\rm in},\qquad
    \mathrm{dist}\,H_0(B^{(i)})\ge 1.
\end{equation}
Iterating \eqref{eq:hgp_product_distance} for
$C=\otimes_{i=1}^4 B^{(i)}$ then gives
\begin{equation}
    \mathrm{dist}\,H_2(C)
    =\min_{\substack{I\subseteq\{1,2,3,4\}\\|I|=2}}
    \left\{
        \prod_{i\in I}\mathrm{dist}\,H_1(B^{(i)})
        \prod_{i'\notin I}\mathrm{dist}\,H_0(B^{(i')})
    \right\}
    \ge\cD_{\rm in}^2.
\end{equation}
The same lower bound holds for the minimal weight of nontrivial
$X$-logical Paulis by taking the transpose of \eqref{eq:5term}
and using \eqref{eq:Din}.
Since a check set of size $m$ touches at most $(d+1)m$ physical
qubits, this proves the bound on our definition of code distance
$\cD_0$ in \eqref{eq:D_4product}.

\emph{Syndrome removability.}---
Next, we prove syndrome removability; a related  result on
soundness has been proven in \cite{singleshot_campbell19}.
Consider any component $S^{(p)}$ of a valid syndrome $S$ that
satisfies
\begin{equation}\label{eq:Sp<Ds}
    |S^{(p)}|<\cD_{\rm in}.
\end{equation}
Write $S_X^{(p)}\in C_1$ and $S_Z^{(p)}\in C_3$ for the $X$-
and $Z$-parts of $S^{(p)}$. We focus on just removing $S_X^{(p)}$ by a
$Z$-Pauli; the $Z$-syndrome case will follow by taking the transpose
of \eqref{eq:5term}, and the two correction Paulis are then
multiplied to remove all of $S^{(p)}$. The idea is to find a \emph{subcomplex}
$\widetilde{C}$ of $C$ that contains
\begin{equation}\label{eq:Sp_C1}
    S_X^{(p)}\in \widetilde{C}_1
\end{equation}
as a valid syndrome, so that we know $S_X^{(p)}$ can be removed
by a Pauli in that subcomplex alone (more precisely, in
$\widetilde{C}_2$), which we show to be localized around
$S^{(p)}$. Here a $5$-term chain complex $\widetilde{C}$ being
a subcomplex of $C$ means that each $\widetilde{C}_k\subset C_k$
is a subspace, and
$\partial_k(\widetilde{C}_k)\subset \widetilde{C}_{k-1}$ for the
boundary maps in \eqref{eq:5term}. In other words,
$\widetilde{C}$ represents a quantum code with certain qubits
and checks in $C$ deleted. To show that $S_X^{(p)}$ can be removed by a Pauli in this subcomplex, it is sufficient to show that $H_1(\widetilde{C}) = 0$, which ensures that \emph{any} element of $\widetilde{C}_1$ with zero boundary it itself a boundary of some element in $\widetilde{C}_2$. We will now construct $\widetilde{C}$ in a way that ensures this property. 

We construct \begin{equation}\label{eq:tildeC=tildeB}
    \widetilde{C}=\otimes_{i=1}^4 \widetilde{B}^{(i)}
\end{equation}
by a tensor product like $C$, where each
$\widetilde{B}^{(i)}$ is a subcomplex of $B^{(i)}$.
This automatically guarantees that $\widetilde{C}$ is a
subcomplex of $C$; see e.g. 
\cite{Kunneth_textbook94}.
We construct each $\widetilde{B}^{(i)}$ from ``projections''
of the whole component $S^{(p)}$, including both types of
checks.  More precisely, there are four types of $X$-checks
in $C_1$, and for example the first type is labeled by
$(b_1,b_2,b_3,b_4)$ where $b_i\;(i=1,2,3)$ has degree $0$
(i.e. is a check in code $B^{(i)}$) and $b_4$ has degree $1$
(i.e. is a bit in $B^{(4)}$). Define the projection
\begin{equation}\label{eq:R=binS}
    R^{(i)}_k :=
    \{b_i: (b_1,b_2,b_3,b_4) \in S^{(p)},
    b_i \text{ has degree } k\},\qquad (k=0,1)
\end{equation}
as a subset of checks ($k=0$) or a subset of
bits ($k=1$) in $B^{(i)}$. At this point, $\mathbb{F}_2^{R^{(i)}_1}\xrightarrow{h_i}
\mathbb{F}_2^{R^{(i)}_0}$
does not form a chain complex because $h_i$ may map out of
$R^{(i)}_0$, so we further define an enlarged set of checks
\begin{equation}\label{eq:tildeR=Rcup}
    \widetilde{R}^{(i)}_0 :=
    R^{(i)}_0 \cup
    \{b_i: (h_i)_{b_ia_i}=1
    \text{ for some }a_i\in R^{(i)}_1\}
\end{equation}
which makes
\begin{equation}\label{eq:tildeBi=}
    \widetilde{B}^{(i)}:=
    \mathbb{F}_2^{R^{(i)}_1}\xrightarrow{h_i}
    \mathbb{F}_2^{\widetilde{R}^{(i)}_0}
\end{equation}
a subcomplex of $B^{(i)}$. The boundary map
$h_i$ in \eqref{eq:tildeBi=} should be understood as the
original $h_i$ restricted to the input space $R^{(i)}_1$. Note that this means that when applying the transpose map to an check in $\widetilde{B}^{(i)}_0$, the result is truncated to those bits that lie within $\widetilde{B}^{(i)}_1$. Using these $\widetilde{B}^{(i)}$ to construct the  subcomplex $\widetilde{C}$
of $C$ in Eq.~\eqref{eq:tildeC=tildeB}, it will automatically satisfy Eq.~\eqref{eq:Sp_C1}.

We now want to show that 
\begin{equation}\label{eq:Sp=d2P}
    S_X^{(p)} = \partial_2 P
    \qquad \text{for some }P\in \widetilde{C}_2,
\end{equation}
I.e. that the syndrome component $S_X^{(p)}$ can be removed by a Pauli within $\widetilde{C}$. First, note that, since the boundary map $\partial_1$ of $C$ is local, it must return $0$ for each component of the syndrome separately:
\begin{equation}\label{eq:d1Sp=0}
    \partial_1 S_X^{(p)}=0.
\end{equation}
Moreover, by construction, the same applies within the subcomplex $\widetilde{C}$. Therefore, $S_X^{(p)}$ is in the kernel of the boundary map in $\widetilde{C}$. As such, Eq.~\eqref{eq:Sp=d2P} would follow from $H_1(\widetilde{C})= 0$, which would mean that anything in this kernel is also in the image of $\partial_2$ of the same $\widetilde{C}$. 

The homology groups of $\widetilde{C}$ can be built from those of the $\widetilde{B}^{(i)}$ by a repeated application of the
K\"unneth formula (see e.g. Theorem~3.6.3 of
\cite{Kunneth_textbook94}):
\begin{equation}\label{eq:Kunneth}
    H_k(X\otimes B)
    \cong
    \bigoplus_{k_1+k_2=k} H_{k_1}(X)\otimes H_{k_2}(B).
\end{equation}
One can easily verify that every summand for $H_1(\widetilde{C})$ contains at least one factor
$H_1(\widetilde{B}^{(i)})$, It is therefore sufficient to show
\begin{equation}\label{eq:H1B=0}
    H_1(\widetilde{B}^{(i)}) = 0.
\end{equation}
However, Eq.~\eqref{eq:H1B=0} follows straightforwardly from our construction, because for any
$0\ne x\in \widetilde{B}^{(i)}_1\subset B^{(i)}_1$,
\begin{equation}
    |x|\le |R^{(i)}_1|
    \le |S^{(p)}|<\cD_{\rm in}
\end{equation}
from Eq.~\eqref{eq:Sp<Ds}; in other words, the classical code associated to the complex $\widetilde{B}^{(i)}$ has no logical operators, because $|\widetilde{B}^{(i)}_1|$ is smaller than the code distance of the original classical code $B^{(i)}$ (note that for this conclusion, it was important to include all the neighboring checks, as in Eq.~\eqref{eq:tildeR=Rcup}); this ensures that any putative logical of $\widetilde{B}^{(i)}$ would also be a logical of $B^{(i)}$). This in turn proves Eq.~\eqref{eq:Sp=d2P}.

It remains to show that the locality conditions involved in Definition~\ref{def:syn_remove} are also satisfied, i.e. that for any check $u$ touching a qubit in
$\widetilde{C}_2$,
\begin{equation}\label{eq:distjS<}
    \mathrm{dist}(u,S^{(p)})
    \le f_{\rm s}|S^{(p)}|-\ell
\end{equation}
for a constant $f_{\rm s}$ determined by $d,\ell$. To show this, we investigate the Tanner graphs of the chain
complexes\footnote{The Tanner graph in this case is a bipartite graph
where a bit vertex and a check vertex is connected if and
only if the check acts on the bit. For the $5$-term chain
complex $C$, the vertices are basis elements in all degrees, and the Tanner graph is the Cartesian product of the four
input Tanner graphs.}: The Tanner graph for each classical code
$\widetilde{B}^{(i)}$
is a subgraph of the Tanner graph $B^{(i)}$, where the
diameter of its vertex set, measured in the original Tanner
graph, is upper bounded by $c_{\rm Tanner}|S^{(p)}|$ with
constant $c_{\rm Tanner}$ determined by $d,\ell$.
The reason is that $R^{(i)}_k$ is a projection of the
$\ell$-component $S^{(p)}$ in the product graph, with some further neighbors included due to Eq.~\eqref{eq:tildeR=Rcup} .
As a result, the Tanner graph of the tensor product
$\widetilde{C}$ is a subgraph in the Tanner graph $C$, with
diameter measured in the latter graph upper bounded by
$4\cdot c_{\rm Tanner}|S^{(p)}|$.
This proves Eq.~\eqref{eq:distjS<} because the distance in the graph $G$ is upper bounded by the distance in the Tanner graph of $C$ up to a constant prefactor.
The $Z$-syndrome can be removed similarly, which proves $(\cD_{\rm in},f_{\rm s})$-syndrome removability.

\emph{Stabilizer expandability.}---
Let $\OO\ne I$ be a stabilizer supported in a connected set
$S$ with $|S|<\cD_{\rm c}$ given in \eqref{eq:D_4product}. We can focus on the case that $\OO$ is a $Z$-Pauli, represented by $O\in C_2$.
Repeat the subcomplex constructions
\eqref{eq:tildeC=tildeB}--\eqref{eq:tildeBi=}
with $S^{(p)}$ replaced by the physical-qubit support of
$\OO$ as an element in $C_2$. Since $S$ touches at most $(d+1)|S|$ qubits, we have
\begin{equation}
    |R^{(i)}_1|\le (d+1)|S|<\cD_{\rm in}.
\end{equation}
Thus \eqref{eq:H1B=0} still holds, which implies $H_2(\widetilde{C})=0$ from repeatedly applying \eqref{eq:Kunneth}.
Since $\OO$ commutes with the $X$-checks, $\partial_2 O=0$.
Together with $O\in\widetilde{C}_2$ and
$H_2(\widetilde{C})=0$, this gives
\begin{equation}
    O=\partial_3 O',\qquad O'\in\widetilde{C}_3
\end{equation}
where $O'$ represents some $Z$-checks.
This proves stabilizer expandability with a constant $f_{\rm c}$ because the subcomplex $\widetilde{C}$ is still localized around $S$ following the previous arguments.

\end{proof}

The hypergraph-product of four 1D Ising models reproduces the 4D toric code example.
Taking $(h_1,h_2,h_3,h_4)=(h,h,h^{\rm T},h^{\rm T})$, where $h$ is
a full-row-rank parity-check matrix of an asymptotically good classical
LDPC code, gives constant-rate quantum LDPC families
\cite{singleshot_campbell19,hypergraph_Zeng19} with
$\cD_{\rm s},\cD_{\rm c}=\Omega(N^{1/4})$ and
$\cD_0=\Omega(N^{1/2})$ by Proposition~\ref{prop:4d_hgp}. This provides a stable low-temperature phase example that goes beyond finite spatial dimensions and does not have extensively large energy barriers (as do the cases covered by the stability result in Ref. \cite{bottleneck24}).
Moreover, we believe that the conditions of Theorem \ref{thm:stab} also hold for four-dimensional hyperbolic
codes \cite{hyperbolic_code14,hyperbolic_code19} and the
quantum locally testable code families in
Refs.~\cite{qLTC_almost_DLV24,qLTC_Gay26,qLTC_Tang26}; we leave detailed verification of the assumptions for these codes for future work.

\subsection{Factorization of partition function: Proof of Theorem \ref{thm:stab}}\label{sec:stab_proof}

\begin{proof}[Proof of Theorem \ref{thm:stab}]
We prove that the partition function \eqref{eq:Xi=expand} satisfies $f$-factorization in Definition \ref{def:factor} with constant \begin{equation}\label{eq:f=fd}
        f= \max(1+f_{\rm s},1+f_{\rm c},1+f_{\rm c} d^{\ell+1},2\ell).
    \end{equation}
The conclusions of Theorem \ref{thm:stab} then follow directly from Theorem \ref{thm:main} with $\mathsf{d}_0=1$, which also gives
the syndrome probability bound \eqref{eq:PzS<}.
The proof is organized into subsubsections below.

\subsubsection{Organizing by error Paulis and sum of stabilizers}

From Lemma \ref{lem:factorize}, and using Eq.~\eqref{eq:ebH=},  we have \begin{align}
    \lr{\ee^{b H_0}\ee^{-b H}}_{R_m} &= \bigotimes_p \lr{\ee^{b H_{0,R_m^{(p)}}}\ee^{-b (H_{0,R_m^{(p)}}+V_{R_m^{(p)}})}}_{R_m^{(p)}} \nonumber\\
    &=\bigotimes_p \sum_{P_{R_m^{(p)}}} P_{R_m^{(p)}}\cdot \OO_{P_{R_m^{(p)}}} \label{eq:ee=Pauli}
\end{align}
where $P_{R_m^{(p)}}\in \mathcal{V}$ is a Pauli in the perturbation algebra supported inside $R_m^{(p)}$, and $\OO_{P_{R_m^{(p)}}}$ is an operator in the algebra generated by local terms in $H_0$ that touch $R_m^{(p)}$, which is supported in $\overline{R_m^{(p)}}$. \eqref{eq:ee=Pauli} comes from the fact that this algebra of local $H_0$ and $V$ terms generate the first line, which can be seen from Eq.~\eqref{eq:ebH=}, which expresses the terms in question using the local terms in the perturbation $V$ evolved in imaginary time via $H_0$. The decomposition \eqref{eq:ee=Pauli} may not be unique because there may be a Pauli $P_{R_m^{(p)}}$ contained in the local $H_0$   algebra; we will switch to a unique decomposition shortly. 

When taking a matrix element of \eqref{eq:ee=Pauli} between eigenstates of $H_0$, as in \eqref{eq:XiRS=}, only Paulis $P_{R_m^{(p)}}$ that are consistent with the local syndrome change $S_{m+1}\cap R_m^{(p)} \leftarrow S_m\cap R_m^{(p)}$ contribute (i.e. the Pauli should map syndrome $S_m\cap R_m^{(p)}$ to $S_{m+1}\cap R_m^{(p)}$). 
We find one such Pauli as a representative\footnote{The notation $P_{R;S',S}$ means that $P$ is supported in $R$ and determined by the symmetric difference of $S'\cap R$ and $S\cap R$, which is the set of checks that the Pauli anti-commutes with. $\mathsf{S}_{\overline{R};S',S}$ below means supported in $\overline{R}$ and determined by the symmetric difference of $S'\cap R$ and $S\cap R$.} and denote it $P_{R_m^{(p)};S_{m+1},S_m}\in \mathcal{V}$, we will call it an error Pauli throughout this proof (even though in some cases it might turn out to be just the identity operator). Since this Pauli is in the perturbation algebra, if $|R_m^{(p)}|<\mathcal{D}$ then it is not a logical Pauli due to \eqref{eq:D=D0Dc}. Then all other consistent $P_{R_m^{(p)}}$ are all of the form $P_{R_m^{(p)};S_{m+1},S_m}\cdot P'_{R_m^{(p)}}$ where $P'_{R_m^{(p)}}\in \mathcal{V}$ commutes with all stabilizers. We can therefore write \begin{align}\label{eq:PRSS}
    \lr{\ee^{b H_0}\ee^{-b H}}_{R_m} =\bigotimes_p \lr{P_{R_m^{(p)};S_{m+1},S_m}\cdot \mathsf{S}_{\overline{R_m^{(p)}};S_{m+1},S_m}  +\ldots} 
\end{align}
where now $\mathsf{S}_{\overline{R_m^{(p)}};S_{m+1},S_m}$ commutes with all stabilizers and is in the algebra generated by perturbations and checks supported in $\overline{R_m^{(p)}}$. We use symbol $\mathsf{S}$ because it is a sum over stabilizers for small enough $|R^{(p)}_m|<\cD$, although in general it can contain logical operators.  The terms denoted by $\ldots$ in \eqref{eq:PRSS} contain contributions from any other Pauli $P_{R^{(p)}_m}$ that is not consistent with the local syndrome. $\mathsf{S}_{\overline{R_m^{(p)}};S_{m+1},S_m}$ in \eqref{eq:PRSS} is uniquely defined after we have chosen a canonical representative $P_{R_m^{(p)};S_{m+1},S_m}$.

\comment{
\begin{equation}
    P_{R_m^{(p)};S_{m+1},S_m}\cdot\mathsf{S}_{\overline{R_m^{(p)}};S_{m+1},S_m} = \sum_{P:S_{m+1}\leftarrow S_m} 2^{-N}\trace\mlr{\lr{\ee^{b H_0}\ee^{-b H}}_{R_m^{(p)}}P } P =: \mathcal{E}\mlr{\lr{\ee^{b H_0}\ee^{-b H}}_{R_m^{(p)}}}
\end{equation}
where $P:S_{m+1}\leftarrow S_m$ sums over all Pauli strings consistent with the syndrome change. \eqref{eq:OP<eps} comes from $\norm{P_{R_m^{(p)};S_{m+1},S_m}\cdot\mathsf{S}_{\overline{R_m^{(p)}};S_{m+1},S_m}}=\norm{\mathsf{S}_{\overline{R_m^{(p)}};S_{m+1},S_m}}$ from unitary of $P$ and that $\mathcal{E}\mlr{\cdot}$ is the dual channel of a quantum channel
}

Using Eq.~\eqref{eq:PRSS}, the matrix elements for a single timestep then becomes
\begin{align}\label{eq:eH=pauli}
    \bra{S_{m+1},\lambda_{m+1}} \lr{\ee^{b H_0}\ee^{-b H}}_{R_m}\ket{S_m,\lambda_m} &= \bra{S_{m+1},\lambda_{m+1}} \bigotimes_p \lr{P_{R_m^{(p)};S_{m+1},S_m}\cdot \mathsf{S}_{\overline{R_m^{(p)}};S_{m+1},S_m}}\ket{S_m,\lambda_m}  \nonumber\\
    &= \bra{S_{m+1},\lambda_{m+1}} \bigotimes_{\eta} \bigotimes_{p \text{ in }T_\eta} \lr{P_{R_m^{(p)};S_{m+1},S_m}\cdot \mathsf{S}_{\overline{R_m^{(p)}};T_\eta}}\ket{S_m,\lambda_m} 
\end{align}    
where we have organized each component $p$ at this time slice based on the polymer decomposition \eqref{eq:T=Teta} on the whole spacetime. Since $\mathsf{S}_{\overline{R_m^{(p)}};S_{m+1},S_m}$ only depends on $S_{m+1}\cap R_m^{(p)}$ and $S_m\cap R_m^{(p)}$ which is the data in one polymer $T_\eta$, we have also rewritten it by $\mathsf{S}_{\overline{R_m^{(p)}};T_\eta}$, indicating that it is supported in $\overline{R_m^{(p)}}$ and determined by $T_\eta$ alone.  

\comment{
In the last line of \eqref{eq:eH=pauli}, we have used $R_m^{(\mathrm{L})}:=\sqcup_{p \text{ in }T_{\mathrm{L}}}R_m^{(p)}, P_{R_m^{(\mathrm{L})};S_{m+1},S_m}:=\bigotimes_{p \text{ in }T_{\rm L}} P_{R_m^{(p)};S_{m+1},S_m}$ and \begin{equation}\label{eq:logical_pauli+}
    \bigotimes_{p \text{ in }T_{\rm L}} \mathsf{S}_{\overline{R_m^{(p)}};S_{m+1},S_m} = \mathsf{S}_{\overline{R_m^{(\mathrm{L})}};S_{m+1},\lambda_{m+1},S_m,\lambda_m} + \cdots
\end{equation}
where $\mathsf{S}_{\overline{R_m^{(\mathrm{L})}};S_{m+1},\lambda_{m+1},S_m,\lambda_m}$ contains logical Paulis from different $p$ that multiply together to connect $\lambda_{m+1}$ with $\lambda_m$. $\mathsf{S}_{\overline{R_m^{(\mathrm{L})}};S_{m+1},\lambda_{m+1},S_m,\lambda_m}$ is then a representative logical Pauli multiplied with stabilizers in $\overline{R_m^{(\mathrm{L})}}$. $\cdots$ in \eqref{eq:logical_pauli+} are logical Paulis that cannot map between $\lambda_{m+1}$ and $\lambda_m$, which are annihilated in the matrix element \eqref{eq:eH=pauli}. 
}

Let $\bra{S_{m+1},\lambda_{m+1}} \OO_m \ket{S_m,\lambda_m}$ denote the last line of \eqref{eq:eH=pauli}. Since $\OO_m$ (which depends on $T$ implicitly but not $\bl$) only contains error/logical Paulis that map from syndrome $S_m$ to $S_{m+1}$, we have \begin{equation}\label{eq:absorb_ketbra}
    \sum_{\lambda_{m+1}}\ket{S_{m+1},\lambda_{m+1}}\bra{S_{m+1},\lambda_{m+1}} \OO_m \ket{S_m,\lambda_m} = \OO_m \ket{S_m,\lambda_m}.
\end{equation}
We then multiply \eqref{eq:eH=pauli} at different time steps and use Eq.~\eqref{eq:absorb_ketbra} to rewrite \eqref{eq:XiRS=}:
\begin{align}
    \Xi_{T} &= \frac{1}{\lambda_{\rm max}} \ee^{-\beta H_0(S)} \sum_{\bl} \bra{S_1,\lambda_1}\OO_{M}\ket{S_{M},\lambda_{M}}\cdots\bra{S_{3},\lambda_{3}} \OO_2\ket{S_2,\lambda_2}\bra{S_2,\lambda_2} \OO_1 \ket{S_1,\lambda_1} \nonumber\\
    &= \frac{1}{\lambda_{\rm max}} \ee^{-\beta H_0(S)} \sum_{\lambda_1} \bra{S_1,\lambda_1}\OO_{M}\cdots \OO_2 \OO_1 \ket{S_1,\lambda_1} \mytag{\text{Using \eqref{eq:absorb_ketbra}}} \\
    &=\frac{1}{\lambda_{\rm max}} \ee^{-\beta H_0(S)} \trace\Bigg[\lr{\bigotimes_{\eta} \bigotimes_{p \text{ in }T_\eta} P_{R_M^{(p)};S_1,S_M}\cdot \mathsf{S}_{\overline{R_M^{(p)}};T_\eta}}\cdots \nonumber\\
    & \hspace{12.6em}\lr{\bigotimes_{\eta} \bigotimes_{p \text{ in }T_\eta} P_{R_2^{(p)};S_3,S_2}\cdot \mathsf{S}_{\overline{R_2^{(p)}};T_\eta}}\cdot  \lr{\bigotimes_{\eta} \bigotimes_{p \text{ in }T_\eta} P_{R_1^{(p)};S_2,S_1}\cdot \mathsf{S}_{\overline{R_1^{(p)}};T_\eta}} \cP_{S_1}\Bigg]. \label{eq:Xi=pauli}
\end{align}
Thus, using the properties of Pauli stabilizer models, we could replace the product of matrix elements with a single product of operators. In the next step, we will discuss how to organize this product according to the polymer decomposition in Eq.~\eqref{eq:T=Teta} and than show that the contributions factorize over different polymers whenever the conditions established in Sec.~\ref{sec:stabilizer1} are satisfied. 

\subsubsection{Focusing on the smallest component}

To make Eq.~\eqref{eq:Xi=pauli} into a term in an abstract polymer model, we want to turn the operators appearing in it into scalars. The intuition is that for a world line of excitations that does not link with other world lines, the operator insertions of the world line evaluate to a scalar that does not depend on the presence of other world lines. 

Recall that $T$ has $\ell$-components $T^{(p)}$ ($p=1,2\cdots$). We sort them so that $|T^{(1)}|\le |T^{(2)}|\le \cdots$. We first look at
the smallest $T^{(1)}$, which belongs to some polymer $T_{\eta_1}$. If $\abs{T^{(1)}}\ge \cD$ then the whole $T$ is one logical polymer $T_{\rm L}$ and the goal \eqref{eq:factor} holds trivially. Therefore we only need to consider the case \begin{equation}\label{eq:T1<D}
    \abs{T^{(1)}}< \cD.
\end{equation}
For any $T^{(p)}$ belonging to a different polymer, it by definition cannot be a neighbor of $T^{(1)}$ so \begin{equation}\label{eq:dist>fT1}
    \mathrm{dist}\lr{T^{(p)},T^{(1)}} > f \min\lr{\abs{T^{(p)}},\abs{T^{(1)}}} =f\abs{T^{(1)}}.
\end{equation}

\subsubsection{Computing stabilizers $\mathsf{S}$ by expandability}

Each $\mathsf{S}_{\overline{R_m^{(p)}};T_{\eta_1}}$ in \eqref{eq:Xi=pauli}, (where now $R_m^{(p)}\subset T^{(1)}$) is a superposition of stabilizers in a connected set with volume \begin{equation}
    \abs{\overline{R_m^{(p)}}}\le d^{\ell+1}\abs{R_m^{(p)}}\le d^{\ell+1}\abs{T^{(1)}}<d^{\ell+1}\cD\le \cD_{\rm c}.
\end{equation} 
Moreover, it is generated by local terms in $H_0$ and $V$.
By stabilizer-expandability (Definition \ref{def:expandable}), $\mathsf{S}_{\overline{R_m^{(p)}};T_{\eta_1}}$ is determined by checks within distance \begin{equation}
    f_{\rm c}\abs{\overline{R_m^{(p)}}}-\ell\le f_{\rm c}d^{\ell+1}\abs{R_m^{(p)}}-\ell \le f\abs{T^{(1)}}-\ell
\end{equation}  
from $\overline{R_m^{(p)}}$, i.e. within distance $f\abs{T^{(1)}}$ to $R_m^{(p)}$ (hence the extra $-\ell$ in the definition of expandability). Comparing to \eqref{eq:dist>fT1}, we see that these checks that compose $\mathsf{S}_{\overline{R_m^{(p)}};T_{\eta_1}}$ cannot touch the syndromes of any other polymers $T_{\eta'\neq \eta_1}$. As a result, by freely inserting projectors $\sum_{\lambda_m}\ket{S_m,\lambda_m}\bra{S_m,\lambda_m}$ in \eqref{eq:Xi=pauli} each $\mathsf{S}_{\overline{R_m^{(p)}};T_{\eta_1}}$ becomes a scalar $A_{R_m^{(p)}, T_{\eta_1}}$ that is only determined by the presence of polymer $\eta_1$ alone. After computing those to scalars, the inserted projectors can be deleted because the $P$s in \eqref{eq:Xi=pauli} determining the syndrome changes are still there.  

After this replacement of the $\mathsf{S}_{\overline{R_m^{(p)}};T_{\eta_1}}$ with scalars, \eqref{eq:Xi=pauli} turns into the same expression, up to an overall prefactor, but with all$\mathsf{S}_{\overline{R^{(p)}_m};T_\eta}$ belonging to $T^{(1)}$ removed. This will be the starting point of an iterative calculation below. 

\begin{figure}
    \centering
    \includegraphics[width=0.7\linewidth]{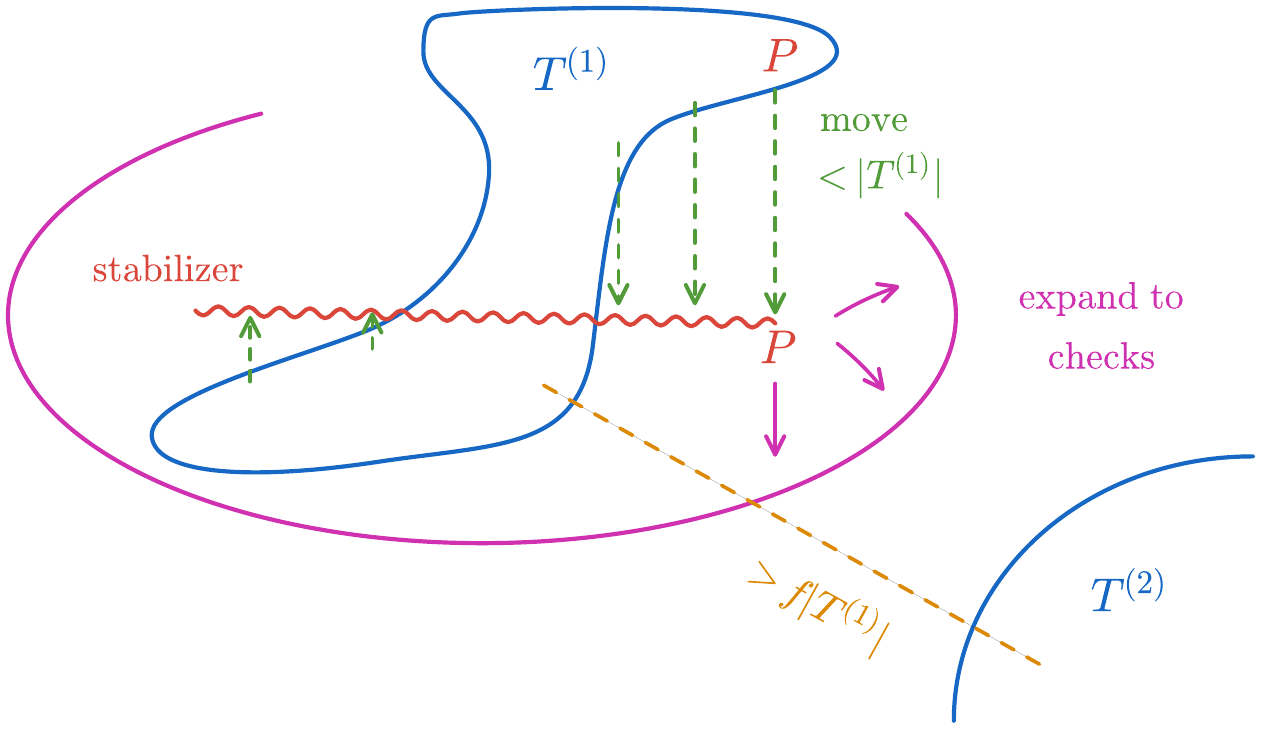}
    \caption{In stabilizer codes, moving Pauli quantum excitations and expanding to checks for the smallest $\ell$-component $T^{(1)}\subset T_{\eta_1}$ does not touch components belonging to a different polymer $\eta\neq \eta_1$, assuming Definition \ref{def:expandable}.}
    \label{fig:stabilizer}
\end{figure}

\subsubsection{Moving error Paulis}\label{sec:move_pauli}

Having dealt with the stabilizers $\mathsf{S}_{\overline{R_m^{(p)}};T_{\eta_1}}$ of the smallest polymer, we now shift our attention to the error Paulis. In particular, we move the locations of error Paulis $P_{R_m^{(p)};S_{m+1},S_m}$ in \eqref{eq:Xi=pauli} for $R_m^{(p)}\subset T^{(1)}$. Schematically, we use equations \begin{equation}\label{eq:PO=OP}
    \OO P = P\OO' 
\end{equation}
and $\trace\lr{P\OO}=\trace\lr{\OO P}$ (to pass through the periodic time boundary) to move $P$ in \eqref{eq:Xi=pauli}; the detailed forms will be given later. We aim to move them to one time slice $m_{T^{(1)}}$ where $T^{(1)}$ has support, so that all other timeslices have no error Paulis from $T^{(1)}$. Because the time direction is periodic, we separate to two cases as illustrated in Fig.~\ref{fig:move}.
\begin{enumerate}
    \item $T^{(1)}$ does not wrap around the time axis in the sense that $S_m^{(1)}:=S_m\cap T^{(1)}=\emptyset$ for some $m$, i.e. there is a time slice that $T^{(1)}$ has no support on; we denote this time by $m'_{T^{(1)}}$. In this case we push Paulis to later times $m\rightarrow m+1 \rightarrow m+2 \cdots$ (including $M\rightarrow 1$) starting from $m'_{T^{(1)}}$, until $m_{T^{(1)}}$ where all error Paulis come to one timeslice. In other words, we first clean up time $m'_{T^{(1)}}$ by moving some Pauli $P_1$ to $m'_{T^{(1)}}+1$. We then combine $P_1$ with the Pauli $P_2'$ that was already in $m'_{T^{(1)}}+1$ to $P_2=P_1P_2'$, and move $P_2$ one step later to clean up time $m'_{T^{(1)}}+1$, and so on.
    \item $T^{(1)}$ wraps around the time axis. In this case we use syndrome removability to replace $\cP_{S_1}$ in \eqref{eq:Xi=pauli} by \begin{equation}\label{eq:PS1=}
        \cP_{S_1}=P_{T^{(1)}}\cP_{S_1\setminus S_1^{(1)}}P_{T^{(1)}}
    \end{equation} 
    for some Pauli $P_{T^{(1)}}$ supported within distance $f_{\rm s}|S_1^{(1)}|-\ell$ to $S_1^{(1)}$. Here we have used syndrome removability for component $|S_1^{(1)}|\le |T^{(1)}|<\cD\le \cD_{\rm s}$, where \eqref{eq:PS1=} follows from \eqref{eq:PS=PSP}. We introduce this extra error Pauli $P_{T^{(1)}}$ so that the classical excitations of $T^{(1)}$ also get removed when moving the error Paulis, as we will see. Here we move all error Paulis to the last time $m_{T^{(1)}}=M$ without crossing the periodic boundary between $m=1$ and $m=M$, and clean layers one-by-one like the first case above, starting at $m'_{T^{(1)}}=1$. 
\end{enumerate}

\begin{figure}
    \centering
    \includegraphics[width=0.8\linewidth]{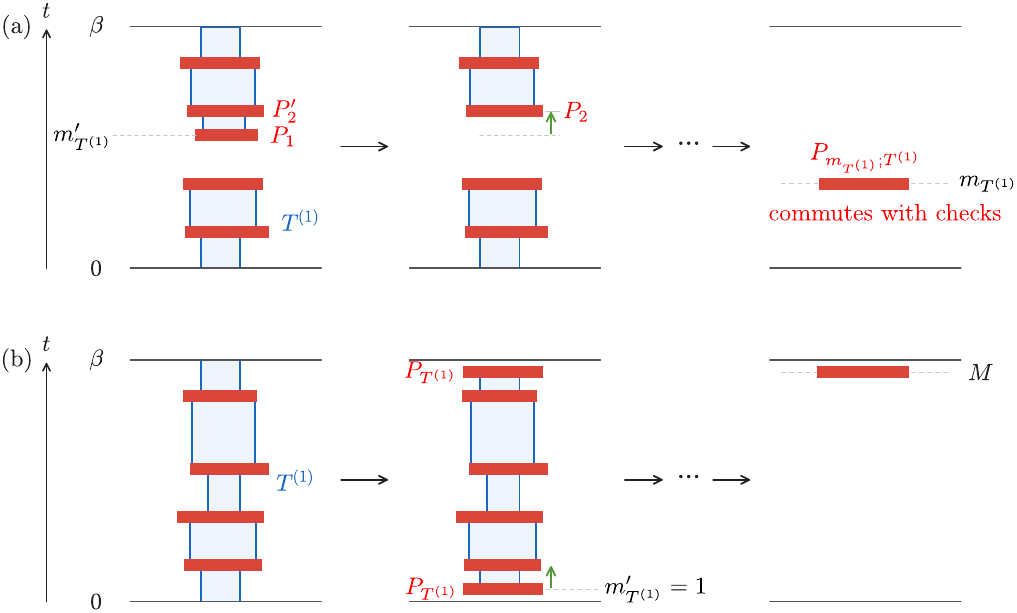}
    \caption{To remove the smallest component $T^{(1)}$ including the quantum (red) and classical (blue) excitations, we face two cases of moving the error Paulis depending on whether the component wraps around the time axis. For the non-wrapping case (a), we start at the ``earliest'' time slice $m'_{T^{(1)}}$ and move Paulis upward, until the ending time slice $m_{T^{(1)}}$. For the wrapping case (b), we first cut the component at the fixed time $m'_{T^{(1)}}=1$ using syndrome removability, and then move Paulis upward. }
    \label{fig:move}
\end{figure}

The only difference between the two cases is the added $P_{T^{(1)}}$ in case 2. We then discuss the two cases on an equal footing by denoting $P_{m;T^{(1)}}$ the combined Pauli to be cleaned up at time $m$. $P_{m'_{T^{(1)}};T^{(1)}}$ is a product of $P_{R_m^{(p)};S_{m+1},S_m}$ belonging to $T^{(1)}$ for $m=m'_{T^{(1)}}$ for the first case, and includes an extra $P_{T^{(1)}}$ for the second. Note that we can similarly define $m_{T^{(p)}}$, $P_{m;T^{(p)}}$ etc for other components. We keep track of the set of checks that those Paulis anti-commute with:

\begin{lem}[Keeping track of commutation relations]\label{lem:commute_which}
    $P_{m;T^{(p)}}$ at $m\neq m_{T^{(p)}}$ anti-commutes with and only with checks in $S_{m+1}^{(p)}:=S_{m+1}\cap T^{(p)}$. $P_{m_{T^{(p)}};T^{(p)}}$ commutes with all checks.
\end{lem}

We relegate the proof to Section \ref{sec:commute_which} below. 

Now we explain the detailed form of \eqref{eq:PO=OP}. Since the operators in \eqref{eq:Xi=pauli} are all of the form $P\cdot \mathsf{S}$, we consider passing through one of them: If the operator belongs to the same polymer $T_{\eta_1}$, it is in a different component than $T^{(1)}$, and
\begin{align}\label{eq:S_S'}
    &\quad  \lr{P_{R_{m}^{(p)};S_{m+1},S_{m}}\cdot \mathsf{S}_{\overline{R_{m}^{(p)}};T_{\eta_1}}} P_{m;T^{(1)}} \nonumber\\
    &= P_{R_{m}^{(p)};S_{m+1},S_{m}}\cdot P_{m;T^{(1)}}\cdot \mathsf{S}''_{\overline{R_{m}^{(p)}};T_{\eta_1}} \nonumber\\
    &= (\pm 1)P_{m;T^{(1)}}\lr{P_{R_{m}^{(p)};S_{m+1},S_{m}}\cdot \mathsf{S}''_{\overline{R_{m}^{(p)}};T_{\eta_1}}} \nonumber\\
    &= P_{m;T^{(1)}}\lr{P_{R_{m}^{(p)};S_{m+1},S_{m}}\cdot \mathsf{S}'_{\overline{R_{m}^{(p)}};T_{\eta_1}}}
\end{align}
where $\mathsf{S}''_{\overline{R_{m}^{(p)}};T_{\eta_1}}=P^\dagger_{m;T^{(1)}}\mathsf{S}_{\overline{R_{m}^{(p)}};T_{\eta_1}}P_{m;T^{(1)}}$ is still a superposition of stabilizers (generated by local terms in $H_0+V$) supported in $\overline{R_{m}^{(p)}}$ multiplied by relevant logical Paulis in $R_{m}^{(p)}$ (because conjugating by a Pauli does not enlarge support, and does not change its commutation relations with other Paulis), and the $\pm1$ comes from commuting the two $P$s. This sign is absorbed into the definition of $\mathsf{S}'_{\overline{R_{m}^{(p)}};T_{\eta_1}}$, which satisfies the same conditions as $\mathsf{S}_{\overline{R_{m}^{(p)}};T_{\eta_1}}$, i.e. it commutes with all checks, is generated by local terms in $H_0+V$, and is determined by $T_{\eta_1}$ alone.

On the other hand, \begin{equation}\label{eq:commute_thru}
    \lr{P_{R_{m}^{(p)};S_{m+1},S_{m}}\cdot \mathsf{S}_{\overline{R_{m}^{(p)}};T_{\eta}}} P_{m;T^{(1)}} = P_{m;T^{(1)}} \lr{P_{R_{m}^{(p)};S_{m+1},S_{m}}\cdot \mathsf{S}_{\overline{R_{m}^{(p)}};T_{\eta}}} 
\end{equation}
just commutes through if $\eta\neq \eta_1$. The reason is that the two operators in \eqref{eq:commute_thru} do not overlap in support: $P_{m;T^{(1)}}$ is composed of error Paulis supported in $T^{(1)}$ before moving, and possibly an extra $P_{T^{(1)}}$ supported within distance $f_{\rm s}|T^{(1)}|-\ell$ to $T^{(1)}$ before moving. The Paulis move in the time direction by at most $|T^{(1)}|$ timesteps (see Fig.~\ref{fig:stabilizer}), so $P_{m;T^{(1)}}$ is within distance $(f_{\rm s}+1)|T^{(1)}|-\ell$ to $T^{(1)}$ in spacetime. Since all other buffered polymers $\overline{T}_{\eta}$ ($\eta\neq \eta_1$) are farther due to \eqref{eq:dist<minT} and \eqref{eq:f=fd}, \eqref{eq:commute_thru} holds.

After moving the error Paulis of $T^{(1)}$ to one time step $m_{T^{(1)}}$, the combined Pauli is
\begin{equation}\label{eq:P_combine}
    P_{m_{T^{(1)}};T^{(1)}} = (\pm 1)\prod_{m,p:R_m^{(p)}\subset T^{(1)}}P_{R_m^{(p)};S_{m+1},S_m}.
\end{equation}
It is supported in $R^{(1)}$ that is the projection of $T^{(1)}$ into one timeslice (because $R^{(1)}$ includes all $R_m^{(p)}$ belong to $T^{(1)}$):\begin{equation}\label{eq:R1=T1}
    R^{(1)}:=\cup_{t} T^{(1)}_t\subset\Lambda,
\end{equation} 
The $\pm 1$ in Eq.~\eqref{eq:P_combine} comes from conjugating by $P_{T^{(1)}}$. 

Now, the important observation is that this combined Pauli~\eqref{eq:P_combine} must in fact be in the stabilizer group (up to a phase $\{\pm1,\pm\ii\}$). This is because (\emph{1}) it cannot be a logical Pauli due to $\abs{R^{(1)}}\le \abs{T^{(1)}}<\cD\le \cD_0$ from \eqref{eq:T1<D} and \eqref{eq:D=D0Dc}; and (\emph{2}) it commutes with all checks due to Lemma \ref{lem:commute_which} . Intuitively, the latter condition follows from the fact that the combination of all the Paulis in Eq.~\eqref{eq:Xi=pauli} must overall return the state to the same syndrome configuration $S_1$. 

Since $P_{m_{T^{(1)}};T^{(1)}}$ up to a phase is a stabilizer on $\overline{R^{(1)}}$, which is connected and satisfies $|\overline{R^{(1)}}|\le d^{\ell+1}|T^{(1)}|<\cD_{\rm c}$, we again apply expandability (Definition \ref{def:expandable}) to its stabilizer part and write that part as a product of checks within distance \begin{equation}\label{eq:<fT}
    |T^{(1)}|-1+f_{\rm c}d^{\ell+1}|T^{(1)}| < f|T^{(1)}|
\end{equation}
to $T^{(1)}$. Within the partiton function~\eqref{eq:Xi=pauli}, this stabilizer becomes a scalar $\pm1$\footnote{The minus sign could appear in e.g. linking of two anyon worldlines in the 2D toric code, which is why we needed \eqref{eq:dist<minT} for factorization.} determined by polymer $T_{\eta_1}$ alone because all other polymers are farther than \eqref{eq:<fT} due to \eqref{eq:f=fd}. 

\subsubsection{Computing components $T^{(p)}$ iteratively}

To summarize, we have evaluated the contribution of the smallest component $T^{(1)}$ and turned it into a scalar $A_{T^{(1)}}=\ee^{\ii\theta}\cdot \prod_{m,p:R_m^{(p)}\subset T^{(1)}}A_{R_m^{(p)}, T_{\eta_1}}$ determined by $T_{\eta_1}$ alone with $\ee^{\ii\theta}\in\{\pm 1,\pm \ii\}$, such that \eqref{eq:Xi=pauli} becomes \begin{align}
    \Xi_{T} &=A_{T^{(1)}}\frac{1}{\lambda_{\rm max}} \ee^{-\beta H_0(S)} \trace\Bigg[\lr{\bigotimes_{\eta} \bigotimes_{\substack{p \text{ in }T_\eta\\ p \text{ not in } T^{(1)} }} P_{R_M^{(p)};S^{[1]}_1,S^{[1]}_M}\cdot \mathsf{S}^{[1]}_{\overline{R_M^{(p)}};T_\eta}}\cdots \nonumber\\
    & \hspace{6.6em}\lr{\bigotimes_{\eta} \bigotimes_{\substack{p \text{ in }T_\eta\\ p \text{ not in } T^{(1)} }} P_{R_2^{(p)};S^{[1]}_3,S^{[1]}_2}\cdot \mathsf{S}^{[1]}_{\overline{R_2^{(p)}};T_\eta}}\cdot  \lr{\bigotimes_{\eta} \bigotimes_{\substack{p \text{ in }T_\eta\\ p \text{ not in } T^{(1)} }} P_{R_1^{(p)};S^{[1]}_2,S^{[1]}_1}\cdot \mathsf{S}^{[1]}_{\overline{R_1^{(p)}};T_\eta}} \cP_{S^{[1]}_1}\Bigg] \label{eq:Xi=pauli'}
\end{align}
where the original operators of $T^{(1)}$ are deleted in the product over $p$, and notation $[1]$ means the updated version after deleting $T^{(1)}$. More precisely, the syndrome projections $\cP_{S^{[1]}_m}$ that can be freely inserted in \eqref{eq:Xi=pauli'}  are 
\begin{equation}
    S^{[1]}_m:=S_m\setminus T^{(1)},
\end{equation}
because the previous moving procedure moves $P_{m;T^{(1)}}$ from time $m$ to $m+1$, which changes the syndrome by deleting excitations in $S^{(1)}_m$, corresponding to the checks that are anti-commuting with $P_{m;T^{(1)}}$. We have relabeled all $P_{R_m^{(p)};S_{m+1},S_m}$ to $P_{R_m^{(p)};S^{[1]}_{m+1},S^{[1]}_m}$ because the Pauli is still consistent with the syndrome change $S^{[1]}_{m+1}\leftarrow S^{[1]}_m$. $\mathsf{S}^{[1]}_{\overline{R_m^{(p)}};T_\eta}=\mathsf{S}_{\overline{R_m^{(p)}};T_\eta}$ if $\eta\neq \eta_1$ from \eqref{eq:commute_thru}, and $\mathsf{S}^{[1]}_{\overline{R_m^{(p)}};T_{\eta_1}}=\mathsf{S}'_{\overline{R_m^{(p)}};T_{\eta_1}}$ in \eqref{eq:S_S'}. 

We now make another crucial observation: The trace in \eqref{eq:Xi=pauli'} retains the same form as \eqref{eq:Xi=pauli} where the operators and syndromes belonging to $T^{(1)}$ are deleted. We can therefore iteratively delete the next smallest $T^{(2)}$ using the same procedure, and so on all the way up to the logical polymer. Each deletion updates e.g. $\mathsf{S}^{[q]}\rightarrow \mathsf{S}^{[q+1]}$, and only operators in the same polymer as the one being deleted actually get modified.  The iteration stops when the next smallest $|T^{(q+1)}|\ge \cD$ so that only the logical polymer is left, and 
\begin{align}
    \Xi_{T} &=\lr{A_{T^{(1)}}\cdots A_{T^{(q)}}} \frac{1}{\lambda_{\rm max}} \ee^{-\beta H_0(S)}\cdot \nonumber\\
    &\qquad \trace\mlr{\lr{ \bigotimes_{\substack{p \text{ in }T_{\rm L}\\ p \text{ not in } T^{(q')} (q'\le q) }} P_{R_M^{(p)};S^{[q]}_1,S^{[q]}_M}\cdot \mathsf{S}^{[q]}_{\overline{R_M^{(p)}};T_{\rm L}}}\cdots\lr{ \bigotimes_{\substack{p \text{ in }T_{\rm L}\\ p \text{ not in } T^{(q')} (q'\le q) }} P_{R_1^{(p)};S^{[q]}_2,S^{[q]}_1}\cdot \mathsf{S}^{[q]}_{\overline{R_1^{(p)}};T_{\rm L}}}\cP_{S^{[q]}_1} }\label{eq:Xi=AA}
\end{align}

Since different polymers do not influence each other in the whole process, we can run the whole procedure for $T=T_{\eta}$ to get the same $A_{T^{(q)}}$ factors for $T^{(q)}\subset T_\eta$, so that for $\eta\neq \mathrm{L}$, \begin{align}
    \Xi_{T_\eta}&= \lr{\prod_{q':T^{(q')}\subset T_\eta}A_{T^{(q')}}}\frac{1}{\lambda_{\rm max}} \ee^{-\beta H_0(S_\eta)} \trace\mlr{\cP_\emptyset} \mytag{S_\eta:=S\cap T_\eta}\\
    &=\lr{\prod_{q':T^{(q')}\subset T_\eta}A_{T^{(q')}} }\ee^{-\beta H_0(S_\eta)}. \label{eq:XiTeta}
\end{align}
For $T=T_{\rm L}$, $\Xi_{T_{\mathrm{L}}}$ is just \eqref{eq:Xi=AA} with the $A_{T^{(q')}}$ belonging to other polymers deleted, and $H_0(S)$ is replaced by $H_0(S_{\rm L})$. 
Since $\ee^{-\beta H_0(S)}$ also factorizes into different polymers because each $H_0$ term is a local function of the checks, the above equations lead to te desired factorization result in Eq.~\eqref{eq:factor}.

\end{proof}

\subsubsection{Proof of Lemma \ref{lem:commute_which}}\label{sec:commute_which}
\begin{proof}
    In this proof we repeatedly use the fact that if $P_1$ anti-commutes with (and only with) the set of checks in $S_1$ and $P_2$ anti-commutes with $S_2$, then $P_1\cdot P_2$ anti-commutes with $S_1+S_2$ (here, and below, $+$ is addition modulo 2). 
    
    Observe that each $P_{R_m^{(p)};S_{m+1},S_m}$ anti-commutes with checks in $(S_m+S_{m+1}) \cap R_m^{(p)}$. The reason is that to anti-commute, the check must be in $R_m^{(p)}$ to have overlapping support, and the check value has to be flipped from $S_m$ to $S_{m+1}$. 

    As a result, the product \begin{equation}\label{eq:prod_pauli}
    \prod_{p:R_m^{(p)}\subset T^{(1)}}P_{R_m^{(p)};S_{m+1},S_m}
\end{equation} anti-commutes with checks in \begin{align}\label{eq:where_anticommute}
        \sum_{p:R_m^{(p)}\subset T^{(1)}}  (S_m+S_{m+1}) \cap R_m^{(p)} = \sum_{p:R_m^{(p)}\subset T^{(1)}}  (S^{(1)}_m+S^{(1)}_{m+1}) \cap R_m^{(p)} = {S^{(1)}_m+S^{(1)}_{m+1}}. 
    \end{align}
    Here we have used that $S^{(1)}_m+S^{(1)}_{m+1}$ is supported in $\sqcup_{p:R^{(p)}_m\subset T^{(1)}} R^{(p)}_m$, so summing over $p$ yields the set itself. 
    
    In the first case above that $T^{(1)}$ does not wrap around, $S^{(1)}_{m'_{T^{(1)}}}=\emptyset$ and \eqref{eq:prod_pauli} at $m=m'_{T^{(1)}}$ is just $P_{m'_{T^{(1)}};T^{(1)}}$, which anti-commutes with checks in $S^{(1)}_{m'_{T^{(1)}}+1}$. The same holds for $P_{m'_{T^{(1)}};T^{(1)}}$ in the second wrapping-around case because although $S^{(1)}_{m'_{T^{(1)}}}\neq\emptyset$, $P_{m'_{T^{(1)}};T^{(1)}}$ includes the extra Pauli $P_{T^{(1)}}$ that precisely anti-commutes with $S^{(1)}_{m'_{T^{(1)}}}$ from \eqref{eq:PS1=}.

    The next combined Pauli $P_{m'_{T^{(1)}}+1;T^{(1)}}$ is a product of $P_{m'_{T^{(1)}};T^{(1)}}$ and \eqref{eq:prod_pauli} at $m=m'_{T^{(1)}}+1$, which then anti-commutes with $S^{(1)}_{m'_{T^{(1)}}+1}+\lr{S^{(1)}_{m'_{T^{(1)}}+1}+S^{(1)}_{m'_{T^{(1)}}+2}}=S^{(1)}_{m'_{T^{(1)}}+2}$. 
    Iterating this argument, $P_{m;T^{(1)}}$ at $m\neq m_{T^{(1)}}$ anti-commutes with and only with checks in $S_{m+1}^{(1)}$. For the first case, this continues to hold at $m= m_{T^{(1)}}$ so $P_{m_{T^{(1)}};T^{(1)}}$ commutes with all checks because $S_{m_{T^{(1)}}+1}^{(1)}=\emptyset$. The same conclusion holds for the second case because the extra $P_{T^{(1)}}$ in this layer from \eqref{eq:PS1=} anti-commutes with $S_{m_{T^{(1)}}+1}^{(1)}=S_1^{(1)}$.  
    
    The above arguments apply for any component $T^{(p)}$ verbatim.
\end{proof}

\section{Stable bottleneck and memory}\label{sec:memory}

In the remaining sections, we present some applications of the main results above, showing various aspects of thermal state stability. We begin here by showing the existence of bottlenecks, which lead to slow mixing and long-lived memory for any sufficiently local quantum channel that prepares $\rho$ as its steady state. 

\subsection{Bottleneck and slow mixing}\label{sec:bottleneck}

First, we show the robust existence of a bottleneck structure in the quantum Gibbs state. Such notion of bottleneck is generalized from classical Markov chain theory (see, e.g. Ref. \cite{levin_markovchains}) in Refs. \cite{bottleneck24} and \cite{gamarnik2024slow}). Here we use a definition and a theorem adapted from Ref. \cite{bottleneck24} to our purposes. 

\begin{defn}[Global bottleneck]\label{def:bottleneck}
    Given state $\rho$, we say a set of orthogonal Hilbert subspaces $\{B_\alpha\}_{\alpha=0}^{\alpha_{\rm max}}$\footnote{We use notation where each $B_\alpha$ represents both the subspace and the projector onto it; same for $B,B_0,A_\alpha$ below.} with $\alpha_{\rm max}\ge 2$ is a $(\mathsf{d}_B,\delta_B)$-global-bottleneck, if the following conditions hold. First, the orthogonal complement of $B=\oplus_{\alpha=0}^{\alpha_{\rm max}} B_\alpha$ can be decomposed to orthogonal subspaces $\{A_\alpha\}$: \begin{equation}\label{eq:I-B=A}
        I-B = \sum_{\alpha=1}^{\alpha_{\rm max}} A_\alpha
    \end{equation} 
    such that \begin{equation}\label{eq:I-AOA=0}
        (I-A_\alpha-B_\alpha)\OO A_\alpha = 0
    \end{equation}
    for all $\alpha=1,\cdots,\alpha_{\rm max}$ and any $\OO=\OO_R$ supported on a region $R$ with size $|R|\le\mathsf{d}_B$.  Second, the support of $\rho$ on $B$ is small: \begin{equation}\label{eq:<deltaB}
        \max\lr{2\,\tr{\rho B}, \frac{\tr{\rho B_\alpha}}{\tr{\rho A_\alpha}}}\le \delta_B \qquad (\forall \alpha=1,\cdots,\alpha_{\rm max}).
    \end{equation}
\end{defn}

\begin{figure}
    \centering
    \includegraphics[width=0.7\linewidth]{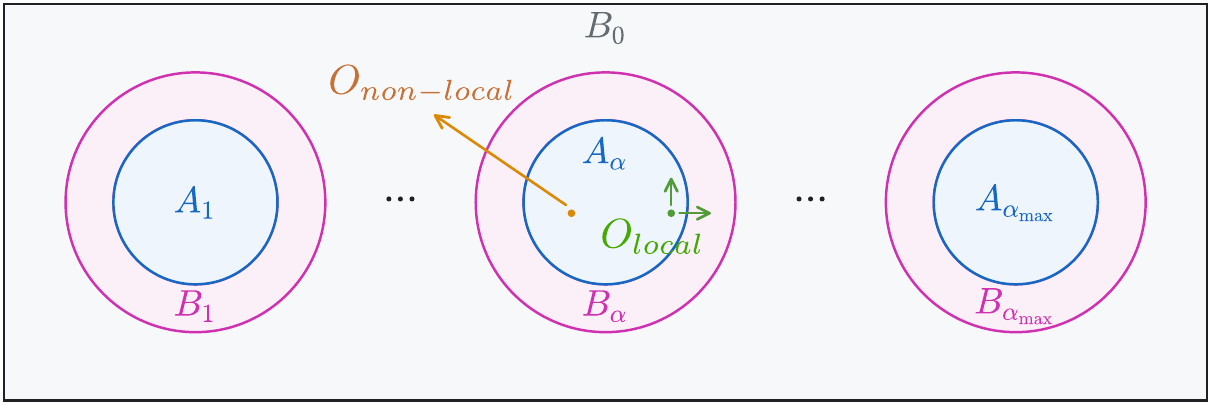}
    \caption{Illustration of a global bottleneck.}
    \label{fig:bottleneck}
\end{figure}

See Fig.~\ref{fig:bottleneck} for an illustration.
Note that we allow for a trivial $B_0=0$, while $B_\alpha$ ($\alpha\ge 1$) has to be nontrivial from \eqref{eq:I-AOA=0}.
Comparing to the bottleneck notion in \cite{bottleneck24}, the bottleneck structure here is global in the sense that one has a complete set of ``bottles'' $A_\alpha$ supporting almost the whole state: \begin{equation}\label{eq:>1-deltaB}
    \sum_{\alpha=1}^{\alpha_{\rm max}} \tr{\rho A_\alpha} = 1-\tr{\rho B}\ge 1-\frac{1}{2}\delta_B.
\end{equation}
Adapting Theorem 2 from \cite{bottleneck24}, we now show that such a bottleneck structure implies slow relaxation of local dynamics towards the state:

\begin{thm}[Slow mixing from bottleneck]\label{thm:bottleneck}
    If quantum state $\rho$ has a $(\mathsf{d}_B,\delta_B)$-global-bottleneck, then for any quantum channel $\cM$ satisfying $\cM[\rho]=\rho$ whose Kraus operators $\{\mathcal{K}\}$ satisfy \begin{equation}\label{eq:suppK<}
        \abs{\mathrm{Supp}(\mathcal{K})} < \frac{1}{2}\mathsf{d}_B,
    \end{equation}
    the mixing time \begin{equation}
        t^{\mathcal{E}}_{\rm mix}:= \min\glr{t\in \mathbb{Z}_{\ge 0}: \norm{\cM^t[\rho_0]-\rho}_1\le 2\mathcal{E}, \forall \text{ quantum state } \rho_0}
    \end{equation}
    is large: \begin{equation}\label{eq:tmix>}
        t^{\mathcal{E}}_{\rm mix} \ge \frac{\frac{1}{2}-\mathcal{E}}{2\sqrt{\delta_B}+\delta_B}
    \end{equation}
\end{thm}

\begin{proof}
    The results in \cite{bottleneck24} rely on a small $\frac{\norm{\rho B_\alpha}_1}{\tr{\rho A_\alpha}}$. Here we show that the probability ratio \eqref{eq:<deltaB} is sufficient.

We focus on one $\alpha$ and redefine subspace notations $A_\alpha \rightarrow A, B_\alpha \rightarrow B$ and $C=I-A-B$ in the rest of this proof. We aim to show that $\frac{\tr{\rho B}}{\tr{\rho A}}\le \delta_B$ implies \begin{equation}\label{eq:MrhoA-rhoA<}
    \norm{\cM[\rho_A]-\rho_A}_1\le 4\sqrt{\delta_B} + 2\delta_B
\end{equation}
for normalized state \begin{equation}
\rho_A=\frac{A\rho A}{\tr{A\rho}}.
\end{equation}
This directly implies the mixing time bound \eqref{eq:tmix>} from triangle inequality and the fact that there is at least one $A_\alpha$ that occupies no more than half of the state $\tr{\rho A_\alpha}\le 1/2$ (see Corollary 1 in \cite{bottleneck24}).

Since $A,C$ cannot be by connected by $\mathsf{d}_B$-local operators \eqref{eq:I-AOA=0} while the Kraus operators of $\cM$ are sufficiently local \eqref{eq:suppK<}, we can separate space $B=B_1+B_2$ into two orthogonal subspaces so that for every Kraus operator $\mathcal{K}$, 
\begin{equation}\label{eq:B1B2}
(B_2+C)\mathcal{K}A=0,
\qquad
(A+B_1)\mathcal{K}C=0.
\end{equation}
Consequently, the first term in \eqref{eq:MrhoA-rhoA<} obeys
\begin{equation}
\mathcal{M}[A\rho A]
=
(A+B_1)\mathcal{M}[A\rho A](A+B_1).
\label{eq:MA-rho-A-supported}
\end{equation}
Furthermore, defining
\begin{equation}\label{eq:Y=}
Y=(A+B)\rho(A+B)-A\rho A =A\rho B+B\rho A+B\rho B
\end{equation}
we have
\begin{align}
(A+B_1)\rho(A+B_1)
&=
(A+B_1)\mathcal{M}[\rho](A+B_1)
\mytag{\cM[\rho]=\rho}\\
&=
(A+B_1)
\mathcal{M}[(A+B)\rho(A+B)]
(A+B_1)
\mytag{\text{Using \eqref{eq:B1B2}}}\\
&=
(A+B_1)\mathcal{M}[A\rho A+Y](A+B_1)
\nonumber\\
&=
\mathcal{M}[A\rho A]
+
(A+B_1)\mathcal{M}[Y](A+B_1),
\label{eq:projected-stationarity}
\end{align}
where the last equality follows from
\eqref{eq:MA-rho-A-supported}.

On the other hand,
\begin{equation}
(A+B_1)Y(A+B_1)
=(A+B_1)(A+B)\rho(A+B)(A+B_1)-A\rho A
=
(A+B_1)\rho(A+B_1)-A\rho A.
\label{eq:projected-Y}
\end{equation}
Subtracting \(A\rho A\) from
\eqref{eq:projected-stationarity} and using
\eqref{eq:projected-Y}, we obtain
\begin{align}
\norm{\mathcal{M}[A\rho A]-A\rho A}_1
&=
\norm{(A+B_1)\lr{Y-\mathcal{M}[Y]}(A+B_1)}_1\nonumber\\
&\le
\|A+B_1\|_\infty^2\|Y-\mathcal{M}[Y]\|_1 \mytag{\text{H\"older's inequality}}\\
&\le 1\cdot\lr{\norm{Y}_1+\norm{\cM[Y]}_1} \mytag{\text{triangle inequality}}\\
&\le 2\norm{Y}_1 
\label{eq:Y-bound}
\end{align}
where the last line holds because the quantum channel $\cM$ contracts trace norm of Hermitian operators.
Furthermore, \eqref{eq:Y=} is bounded by
\begin{align}
\|Y\|_1
&\leq
\|A\rho B\|_1
+
\|B\rho A\|_1
+
\|B\rho B\|_1
\nonumber\\
&=
2\|A\rho B\|_1+\tr{B\rho} \nonumber\\
&\le
2\left\|A\rho^{1/2}\right\|_2
\left\|\rho^{1/2}B\right\|_2+\tr{B\rho}
\mytag{\text{H\"older's inequality}}\\
&=
2\sqrt{
\tr{A\rho}\tr{B\rho}}+\tr{B\rho}.
\label{eq:Y<}
\end{align}
Dividing \eqref{eq:Y<} by $\tr{\rho A}$ and combining with \eqref{eq:Y-bound} and $\frac{\tr{\rho B}}{\tr{\rho A}}\le \delta_B$ then yields \eqref{eq:MrhoA-rhoA<}, which proves Theorem \ref{thm:bottleneck}.
\end{proof}

\subsection{Stable bottleneck}

In the setting of Theorem \ref{thm:main}, if the bottleneck subspace $B$ is defined in such a way that it only contains states with a large connected syndrome $S\subset \Lambda$, then we can upper bound $\delta_B$ from \eqref{eq:PzS<} and a controlled sum over $S$. 
For stabilizer codes, the syndrome-removable condition (Definition \ref{def:syn_remove}) automatically guarantees such a bottleneck:

\begin{thm}[Stability of bottleneck]\label{thm:bottle_stab}
    In the setting of Theorem \ref{thm:stab}, assume extra conditions \begin{enumerate}
        \item $\lambda_{\rm max}\ge 2$.
        \item The set of logical Paulis with support size $<\cD$ are commuting.
        \item The Pauli $P$ in \eqref{eq:PS=PPP} removing a small syndrome component $|S^{(p)}|<\cD_s$ is not only close in distance $\le f_{\rm s}|S^{(p)}|-\ell$ to $S^{(p)}$, but also small in support volume:\footnote{Here $\abs{\mathrm{Supp}(P)}:=\min_{R\subset \Lambda:P\text{ is supported in }R} |R|$.} \begin{equation}\label{eq:suppP<}
        \abs{\mathrm{Supp}(P)} \le g(|S^{(p)}|)
    \end{equation}
    bounded by an increasing function $g:\mathbb{R}_{\ge 0}\rightarrow \mathbb{R}_{\ge 0}$ with $g(0)=0$. 
    \end{enumerate} 
    Then for any $\mathsf{d}_B\in [1,\frac{1}{2}\cD]$ for which the quantities below satisfy $\cD_B\ge 1$ and $\delta_B\le \frac{1}{2}$, the quantum Gibbs state $\rho$ has a $(\mathsf{d}_B,\delta_B)$-global-bottleneck with \begin{equation}\label{eq:deltaB=}
        \delta_B= 4N\lr{c'_{d,\ell}\epsilon}^{\frac{1}{4}\cD_B}
    \end{equation}
    where \begin{equation}\label{eq:DB=}
    \cD_B:=\frac{1}{\mathsf{d}_B}g^{-1}\lr{\frac{\cD-2\mathsf{d}_B}{c_{d,\ell}\mathsf{d}_B}}< \cD
    \end{equation}
    and $c_{d,\ell}\ge 4,c'_{d,\ell}>0$ are constants determined by $d,\ell$.
    The mixing-time conclusion \eqref{eq:tmix>} then follows from Theorem \ref{thm:bottleneck}.
\end{thm}

Several remarks are in order. The commuting condition for $<\cD$ logical Paulis holds trivially for quantum codes with code distance $\ge \cD$, and for classical codes with classical code distance $\ge \cD$ (because all logical Paulis of size $<\cD$ are $Z$-type).
We also add the soundness condition \eqref{eq:suppP<}; the aim is to tighten the bounds. Without that condition, $\abs{\mathrm{Supp}(P)} =\order\lr{|S|^{D}}$ holds automatically from the distance condition in $D$ spatial dimension, which could lead to a polynomially weaker $\log \frac{1}{\delta_B}=\Theta(\cD^{1/D})$ compared to \eqref{eq:deltaB=}. For example, the 4D toric code has $g(|S|)=\order(|S|^2)\ll |S|^4$ because we only need to fill a 2D disk to remove a small loop of syndrome. In expander graphs, the volume versus distance conditions are exponentially separated, so the extra assumption \eqref{eq:suppP<} is more important. 

\begin{proof}

To define the bottleneck, we first define the ``bottles'' $A_\lambda$ in \eqref{eq:I-B=A}, where the index $\alpha$ is changed to the logical index $\lambda$ with $\alpha_{\rm max}=\lambda_{\rm max}\ge 2$. The bottleneck can then be defined by \eqref{eq:I-AOA=0}, i.e. each $B_\lambda$ ($\lambda\ge 1$) is the subspace such that $A_\lambda\oplus B_\lambda$ is the whole space of states $\OO_R\kpsi$ for $|R|\le \mathsf{d}_B$ and $\kpsi \in A_\lambda$. Of course we will need to verify that these $B_\lambda$ do not overlap. We further define $B_0$ as the remaining part of the Hilbert space, not covered by any of the $A_\lambda$ and $B_\lambda$ and define the global bottleneck subspace as $\bigoplus_{\lambda=1}^{\lambda_{\rm max}} B_\lambda \oplus B_0$. We present the proof in several steps. 

\subsubsection{Constructing the bottleneck}

We define each $A_\lambda$ for each $\lambda=1,\ldots,\lambda_{\rm max}$ as \begin{equation}\label{eq:Alambda=}
    A_\lambda= \mathrm{Span}\lr{\ket{S,\lambda}:|S^{(p)}|< \cD_B ,\forall p}
\end{equation} 
where each $S^{(p)}$ is an $\ell$-component of $S$, $\cD_B$ is given by \eqref{eq:DB=}, and the choise of the constant $c_{d,\ell}$ and the labeling in $\lambda$ in $\ket{S,\lambda}$ will be explained below. Intuitively, these $A_\lambda$ correspond to states small islands of excitations on top of a given ground state.

We first pick $\log_2 \lambda_{\rm max}$ commuting independent logical Paulis $L_\mu$, and label the ground states $\ket{\emptyset,\lambda}$ where $\lambda$ labels the eigenvalues of those logical Paulis. In particular, we choose those logical Paulis $L_\mu$ such that any logical Pauli with support size $<\cD$ is proportional to a product of some of the $L_\mu$s with some stabilizer, because the $<\cD$ logical Paulis are commuting. We then invoke syndrome removability (Definition \ref{def:syn_remove}), which we can do due to $\cD_B\le \cD_{\rm s}$. This implies that each syndrome $S^{(p)}$ in \eqref{eq:Alambda=} can be removed by a Pauli $P^{(p)}$ supported within distance $f_{\rm s}|S^{(p)}|-\ell$ to $S^{(p)}$. Conversely, the whole syndrome $S$ can be created by the product of those Paulis, and we write the resulting state as 
\begin{equation}\label{eq:S=P0}
    \ket{S,\lambda} = (\pm 1) \lr{\prod_p P^{(p)} } \ket{\emptyset, \lambda},
\end{equation}
where the $P^{(p)}$ are defined by $S$ by the procedure just outlined. 
The multiplication order of $P^{(p)}$s can be arbitrary, since it can at most change the $\pm 1$ sign in front. 
Furthermore, although a given $S^{(p)}$ may be removable by different $P^{(p)}$s, any two choices $P^{(p)},\widetilde{P}^{(p)}$ can only differ by \begin{equation}
    \widetilde{P}^{(p)} = P^{(p)} \cdot \mathsf{S}
\end{equation}
where Pauli $\mathsf{S}$ commutes with all checks and has small support \begin{equation}
    \abs{\mathrm{Supp}(\mathsf{S})}\le \abs{\mathrm{Supp}(P)}+\abs{\mathrm{Supp}(\widetilde{P})} \le 2 g(|S^{(p)}|)<\cD
\end{equation}
using \eqref{eq:suppP<}, \eqref{eq:DB=}, \eqref{eq:Alambda=} and $c_{d,\ell}\ge 2$. $\mathsf{S}$ can then only be a logical Pauli (or a stabilizer) commuting with the logical Paulis $L_\mu$ we have chosen before. Therefore, even if some $P^{(p)}$s in \eqref{eq:S=P0} are replaced by $\widetilde{P}^{(p)}$, the extra $\mathsf{S}$ can be commuted through the Paulis and become a $\pm 1,\pm \ii$ phase when hitting $\ket{\emptyset,\lambda}$. Thus the definition of basis states $\ket{S,\lambda}$ is essentially unique and in the following we assume that we have fixed a convention for the sign, the choice of $P^{(p)}$ and their multiplication order. The resulting bottle $A_\lambda$ is independent of the choices. Alternatively, the labeling if eigenstates in this way can be viewed as a decoding procedure: Given an eigenstate state $\kpsi$ with syndrome $S=\bigsqcup_p S^{(p)}$, we apply $\prod_p P^{(p)}$ to the state to bring it in the ground state subspace, and determine the logical label $\lambda$ based on the ``decoded'' state.

We can now verify that bottleneck subspaces $B_\lambda$ defined at the beginning of this proof indeed do not overlap. It suffices to show \begin{equation}\label{eq:AOA=0}
    A_\lambda \OO A_{\lambda'}=0
\end{equation}
for any $\lambda\neq \lambda'$ and Pauli $\OO=\OO_R$ with $|R|\le2\mathsf{d}_B$ (since any operator can be expanded into Paulis). We will now argue that Eq.~\eqref{eq:AOA=0} as follows. Consider a state $\OO \ket{S,\lambda}$. It suffices to show that it cannot have any component in the subspace $A_{\lambda '}$ is $\lambda' \neq \lambda$. Suppose on the contrary that it did have such a component: then running the ``decoding'' procedure described above, removing syndromes component-by-component, would yield a state that differs from $\ket{\emptyset,\lambda}$. We will now argue that this is impossible. 

For any $S$ in \eqref{eq:Alambda=} and Pauli $\OO$ in \eqref{eq:AOA=0}, $\OO \ket{S,\lambda}$ would have unique syndrome $\widetilde{S}$ determined by $S$ and $\OO$. Assuming $\OO \ket{S,\lambda}$ is contained in some $A_{\widetilde{\lambda}}$, we aim to show that $\widetilde{\lambda}=\lambda$ which would imply \eqref{eq:AOA=0}. In the $\ell$-components $S^{(p)}$ of $S$, there may be some that are within distance $2\ell$ to $R$, for which we say those $p$ are close. From the definition of $\ket{S,\lambda}$ above, we have \begin{equation}\label{eq:Sl=S'l}
    \ket{S,\lambda} = (\pm 1) \lr{\prod_{p: \text{ close}} P^{(p)} }\ket{S',\lambda}
\end{equation}
where \begin{equation}
    S' = S \setminus \sqcup_{p: \text{ close}} S^{(p)}
\end{equation}
is $S$ with the close components removed.

There are also some close components $\widetilde{S}^{(\widetilde{p})}$ of $\widetilde{S}$ that are within distance $2\ell$ to $R$. We first remove those components in the decoding procedure to get the state \begin{equation}\label{eq:=O'S'}
    \lr{\prod_{\widetilde{p}: \text{ close}} P^{(\widetilde{p})} }\OO\ket{S,\lambda} = (\pm 1) \lr{\prod_{\widetilde{p}: \text{ close}} P^{(\widetilde{p})} }\OO\lr{\prod_{p: \text{ close}} P^{(p)} }\ket{S',\lambda}=: \OO' \ket{S',\lambda}
\end{equation}  
using \eqref{eq:Sl=S'l}. On the one hand, the far (i.e. not close) component $S^{(p)}$ remains to be a component of $\widetilde{S}$. On the other hand, the $P^{(\tilde p)}$ remove all syndromes that overlap with $\OO$. Thus, the resulting state~\eqref{eq:=O'S'} must have exactly syndrome $S'$ and therefore Pauli $\OO'$ must commute with all checks. Furthermore, \eqref{eq:=O'S'} implies \begin{align}
    \abs{\mathrm{Supp}(\OO')}&\le |R| + \sum_{p: \text{ close}}g\lr{|S^{(p)}|}+ \sum_{\widetilde{p}: \text{ close}}g\lr{|\widetilde{S}^{(\widetilde{p})}|} \mytag{\text{Using \eqref{eq:suppP<}}}\\
    &< |R| + \frac{1}{2} c_{d,\ell}|R| g(\cD_B) \nonumber\\
    &\le \cD. \label{eq:suppO'}
\end{align}
Here the second line comes from the fact that at most $\frac{1}{4}c_{d,\ell}|R|$ components $S^{(p)}$ can be within distance $2\ell$ to $R$ for some constant $c_{d,\ell}\ge 4$ determined by $d,\ell$, and each component $|S^{(p)}|<\cD_B$. The last line of \eqref{eq:suppO'} uses $|R|\le 2\mathsf{d}_B$ and \eqref{eq:DB=}. 

$\OO'$ is therefore a logical Pauli (or a stabilizer) commuting with the chosen $L_\mu$s, so we can commute it through the the Paulis $P^{(p)}$ that generate $\ket{S',\lambda}=(\pm 1)\prod_{p:\text{ far}} P^{(p)} \ket{\emptyset,\lambda}$ in \eqref{eq:=O'S'}, and $\OO'$ acting on $\ket{\emptyset,\lambda}$ gives a $\pm 1,\pm \ii$ phase. \eqref{eq:=O'S'} then means that after removing the close components $\widetilde{S}^{(\widetilde{p})}$ of the target state $\OO\ket{S,\lambda}$, the state becomes $(\pm1\text{ or }\pm \ii) \ket{S',\lambda}$, so decoding the remaining syndrome gives $\widetilde{\lambda}=\lambda$. This proves \eqref{eq:AOA=0} so \eqref{eq:I-AOA=0} holds.

\subsubsection{Bounding $\tr{\rho B}$}

To prove the inequality \eqref{eq:<deltaB} with the constant \eqref{eq:deltaB=}, we start with the easier step of bounding $\tr{\rho B}$. Any state in the bottleneck space $B$ contains at least one syndrome component \begin{equation}
    |S^{(p)}|\ge \cD_B.
\end{equation}
From the union bound, \begin{align}
    \tr{\rho B} &\le \sum_{S: S=S^{(1)},|S|\ge \cD_B} \tr{\rho \prod_{u\in S}Q_u} \hspace{10em}\mytag{S=S^{(1)}\text{ means $S$ has only one component}} \\
    &\le \sum_{i\in \Lambda} \sum_{m=\cD_B}^\infty \sum_{S\ni i: S=S^{(1)},|S|=m} \epsilon^{\frac{1}{4}m} \mytag{\text{Using \eqref{eq:PzS<}}} \\
    &\le N \sum_{m=\cD_B}^\infty \lr{c'_{d,\ell}}^{\frac{1}{4}m} \epsilon^{\frac{1}{4}m} \nonumber\\
    &\le 2N\lr{c'_{d,\ell}\epsilon}^{\frac{1}{4}\cD_B}.
\end{align}
Here the third line bounds the number of connected subsets containing a given vertex (see the proof of Lemma \ref{lem:graph_counting}), where $c'_{d,\ell}$ is a constant, determined by $d,\ell$, corresponding to the degree of the graph $G'$ where two vertices $u,v\in \Lambda$ are connected if $\mathrm{dist}(u,v)\le 2\ell$ in graph $G$. The last line assumes a sufficiently small $\epsilon$ so that the sum over $m$ is dominated by the smallest $m=\cD_B$ case. This proves the $\tr{\rho B}$ part of \eqref{eq:<deltaB}. In particular, it establishes that $\bigoplus_{\lambda} A_\lambda$ carry almost all of the probability weight of $\rho$, as required by Eq.~\eqref{eq:>1-deltaB}.

\subsubsection{Bounding $\tr{\rho A_\lambda}$}

To prove the other part of \eqref{eq:<deltaB}, we aim to show in the rest of this proof that the probability for the state in each $\lambda$ is almost the same: \begin{equation}\label{eq:Al-Al'}
    \abs{\log \frac{\tr{\rho A_{\lambda'}}}{\tr{\rho A_\lambda}} } \le \frac{1}{2}\epsilon^{\frac{1}{4}\cD}, \qquad \abs{\log \frac{\tr{\rho (A_{\lambda'}+B_{\lambda'})}}{\tr{\rho (A_\lambda+B_\lambda)}} } \le \frac{1}{2}\epsilon^{\frac{1}{4}\cD}
\end{equation}
for any $\lambda,\lambda'$. \eqref{eq:Al-Al'} implies \begin{equation}
    \tr{\rho A_\lambda}\ge \ee^{-\frac{1}{2}\epsilon^{\frac{1}{4}\cD}}\cdot \frac{1}{\lambda_{\rm max}}\sum_{\lambda'=1}^{\lambda_{\rm max}} \tr{\rho A_{\lambda'}} \ge \ee^{-\frac{1}{2}\epsilon^{\frac{1}{4}\cD}}\frac{1-\frac{1}{2}\delta_B}{\lambda_{\rm max}}
\end{equation}
using \eqref{eq:>1-deltaB}. Moreover, \eqref{eq:Al-Al'} gives
\begin{align}
    \frac{\tr{\rho B_\lambda}}{\tr{\rho A_\lambda}}
    &= \frac{\tr{\rho(A_\lambda+B_\lambda)}}
             {\tr{\rho A_\lambda}}-1
    \nonumber\\
    &\le \ee^{\epsilon^{\frac14\cD}}
    \frac{\sum_{\lambda'}\tr{\rho(A_{\lambda'}+B_{\lambda'})}}
         {\sum_{\lambda'}\tr{\rho A_{\lambda'}}}-1
    \mytag{\text{Using \eqref{eq:Al-Al'}}}\\
    &\le \frac{\ee^{\epsilon^{\frac14\cD}}}
               {1-\frac12\delta_B}-1
    \mytag{\text{Using \eqref{eq:>1-deltaB} and }\sum_{\lambda'}(A_{\lambda'}+B_{\lambda'})\le I
           }\\
    &\le \frac{1+\frac14\delta_B}{1-\frac12\delta_B}-1\le \delta_B.
\end{align}
for a sufficiently large constant $c'_{d,\ell}$ chosen in \eqref{eq:deltaB=}.
This proves the remaining part of \eqref{eq:<deltaB}.

\comment{
and similarly \begin{equation}
    \tr{\rho B_\lambda}\le \ee^{\frac{1}{2}\epsilon^{\frac{1}{4}\cD}}\cdot \frac{1}{\lambda_{\rm max}}\sum_{\lambda'=1}^{\lambda_{\rm max}} \tr{\rho B_\lambda'}\le \ee^{\frac{1}{2}\epsilon^{\frac{1}{4}\cD}}\frac{\frac{1}{2}\delta_B}{\lambda_{\rm max}}
\end{equation}
which yields \eqref{eq:<deltaB} for \eqref{eq:deltaB=} using $1-\frac{1}{2}\delta_B\ge \frac{3}{4}$ and $\ee^{\epsilon^{\frac{1}{4}\cD}}\le \frac{3}{2}$ for sufficiently small $\epsilon$.
}

We first focus on the first part of \eqref{eq:Al-Al'}. A path integral expansion analogous to \eqref{eq:Xi=expand} gives \begin{align}
    \tr{\ee^{-\beta H} A_\lambda} &= \lambda_{\rm max} \sum_{T\subset \Lambda_{\rm st}: \abs{S_1^{(p)}}<\cD_B }  \bra{S_1,\lambda}\hat{\Xi}_T\ket{S_1,\lambda} \nonumber\\
    &= \lambda_{\rm max}\sum_{T\subset \Lambda_{\rm st}: \abs{S_1^{(p)}}<\cD_B }  \tr{P_{S_1}\hat{\Xi}_TP_{S_1}\ket{\emptyset,\lambda}\bra{\emptyset,\lambda}} \label{eq:eA=}
\end{align}
where the extra $A_\lambda$ insertion forces $S_1\subset T$ to satisfy \eqref{eq:Alambda=} and $\lambda_1=\lambda$, and $\hat{\Xi}_T:=\frac{1}{\lambda_{\rm max}} \ee^{-\beta H_0(S)} \sum_{\bl:\lambda_1=\lambda} \lr{\ee^{b H_0}\ee^{-b H}}_{R_M}\allowbreak\ket{S_M,\lambda_M}\bra{S_M,\lambda_M}\cdots \lr{\ee^{b H_0}\ee^{-b H}}_{R_1}$ is the corresponding operator in \eqref{eq:XiRS=}. In the second line of \eqref{eq:eA=}, we have used \eqref{eq:S=P0} to replace $\ket{S_1,\lambda}$ where $P_{S_1}$ is a Hermitian Pauli that is $\prod_p P^{(p)}$ in \eqref{eq:S=P0} with a possible $\pm1,\pm \ii$ prefactor. 

\begin{figure}
    \centering
    \includegraphics[width=0.7\linewidth]{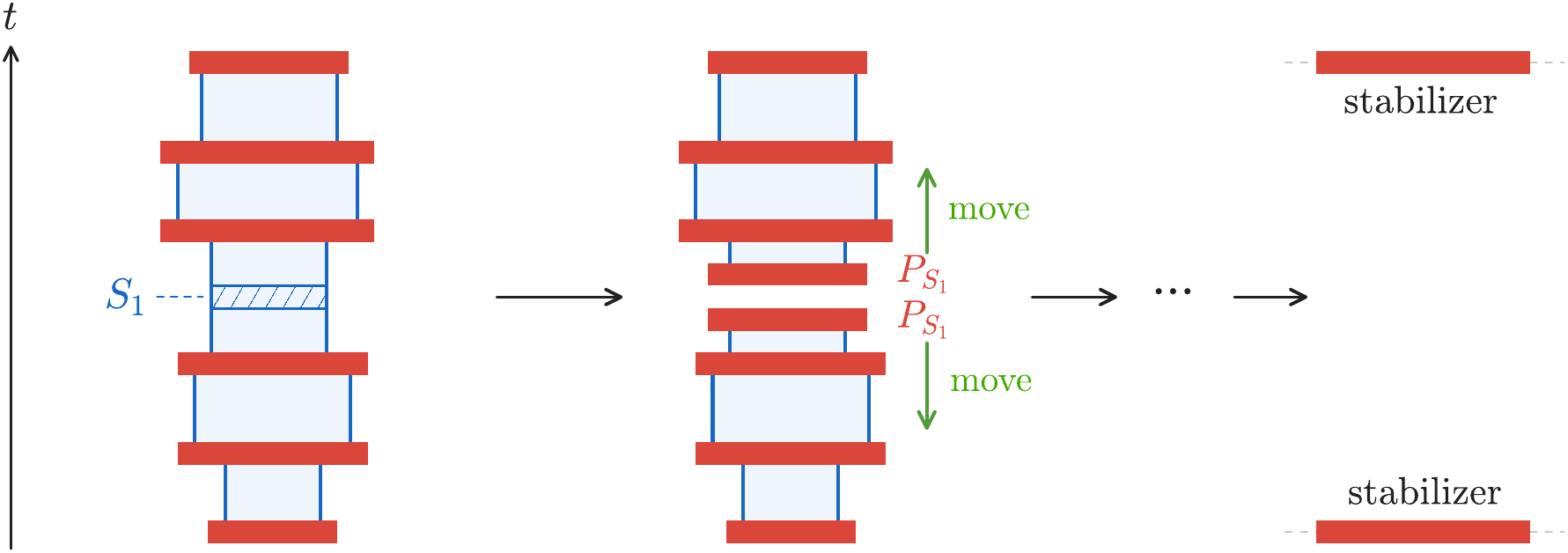}
    \caption{For polymers inside a bottle, we can remove/compute them by cutting at $S_1$ even if the whole polymer does not wrap around the time axis. Here we show an example where $S_1$ is contained in a single polymer with a single component.}
    \label{fig:S1}
\end{figure}

We then follow the steps established in the proof of Theorem \ref{thm:stab} to compute the expectation value in \eqref{eq:eA=}, where $T$ is separated into the same polymers $T_\eta \subset T$. As in that proof, we start from the smallest component $T^{(1)}$, evaluate stabilizers into scalars and move error Paulis to evaluate the non-logical polymers into scalars. The only difference here is that we do not move Paulis across the time boundary $t=1$, and only move Paulis including $P_{S_1}$ away from the boundary. In other words, we treat all components as if they wrap around the time axis, where the Pauli $P_{T^{(1)}}$ in \eqref{eq:PS1=} is included in $P_{S_1}$ here. This modified movement still computes non-wrapping non-logical components to scalars because the error Paulis on each side of the boundary multiply to a stabilizer; see Fig.~\ref{fig:S1} for illustration. Since this movement does not touch the $\ket{\emptyset, \lambda}\bra{\emptyset, \lambda}$ state in \eqref{eq:eA=}, the obtained scalar does not depend on $\lambda$. Furthermore, the movement still only touches other components in the same polymer, so each non-logical polymer $T_\eta$ is still computed to a scalar determined by $T_\eta$ alone and independent of $\lambda$. In fact, this scalar is exactly the same $\Xi_{T_\eta}$ \eqref{eq:XiTeta} as before, because averaging the scalar over $\lambda$ (which is just the scalar itself) should yield $\Xi_{T_\eta}$. This is because the insertion at the first layer becomes $\frac{1}{\lambda_{\rm max}}\sum_{\lambda=1}^{\lambda_{\rm max}}\ket{S_1, \lambda}\bra{S_1, \lambda}$ which reduces to $\frac{1}{\lambda_{\rm max}}\cP_{S_1}$ in \eqref{eq:Xi=pauli}. 

After computing all non-logical polymers to scalars, \eqref{eq:eA=} becomes \begin{equation}\label{eq:eAl=}
    \tr{\ee^{-\beta H} A_\lambda} = \sum_{T\subset \Lambda_{\rm st}: \abs{S_1^{(p)}}<\cD_B } \lr{\prod_{\eta: T_\eta \notin \Gamma_{\rm L}}\Xi_{T_\eta}} \cdot\Xi_{T_{\rm L};\lambda},
\end{equation}
where\footnote{$\Xi_{T_{\rm L};\lambda}=1$ if there is no logical polymer in $T$.}  \begin{equation}
    \Xi_{T_{\rm L};\lambda} := \lambda_{\rm max} \bra{S_1(T_{\rm L}),\lambda}\hat{\Xi}_{T_{\rm L}}\ket{S_1(T_{\rm L}),\lambda},
\end{equation}
with $S_1(T_{\rm L})$ being $T_{\rm L}$ constrained in the first time slice. \eqref{eq:eAl=} is then the partition function of a modified polymer model where the only two differences compared to that in Theorem \ref{thm:stab} are that (\emph{1}) polymers with a large $>\cD_B$ component in $S_1$ are deleted; (\emph{2}) the logical-polymer weight $w(T_{\rm L})=\Xi_{T_{\rm L};\lambda} $ is changed and depends on which logical state $\lambda$ we picked. The non-logical polymer weights are unchanged and do not depend on $\lambda$, while the logical-polymer weight has the same bound \begin{equation}
    \abs{\Xi_{T_{\rm L};\lambda}} \le \epsilon^{|T_{\rm L}|}
\end{equation}
as \eqref{eq:weight<epsilon}. As a result, the polymer model for \eqref{eq:eAl=} satisfies the same KP condition as before, and Corollary \ref{cor:CE} where $\gamma\ni E$ iff it is a logical polymer implies 
\begin{equation}\label{eq:logC/}
    \abs{\log \frac{C}{\tr{\ee^{-\beta H} A_\lambda}} } \le \frac{1}{4}\epsilon^{\frac{1}{4}\cD}
\end{equation}
using \eqref{eq:a=eps}, Lemma \ref{lem:logical_polymer} and $|T_{\rm L}|\ge \cD$. Here $C$ contains the terms in \eqref{eq:eAl=} without logical polymers and is independent of $\lambda$. \eqref{eq:logC/} then implies the first part of \eqref{eq:Al-Al'} from the triangle inequality.

By choosing a sufficiently large constant $c_{d,\ell}$ in \eqref{eq:DB=}, $A_\lambda+B_\lambda$ is still spanned by states of the form $\ket{S,\lambda}$ with $|S^{(p)}|<\cD$, because a Pauli with weight $\le \mathsf{d}_B$ can only join $\order(\mathsf{d}_B)$ existing syndrome components in $A_\lambda$ together. We can therefore repeat the above process to show that $\tr{\ee^{-\beta H} (A_\lambda+B_\lambda)}$ is a similar polymer-model partition function as \eqref{eq:eAl=}, where each non-logical polymer of $T$ can be computed to the same scalar $\Xi_{T_\eta}$ as before independent of $\lambda$. This analysis leads to the second inequality in \eqref{eq:Al-Al'}, which finishes the proof.

\end{proof}

\section{Efficient computation of free energy and observables}\label{sec:compute}

We now turn to another consequence of the convergent cluster expansion: the existence of efficient (i.e., polynomial time) algorithms for calculating physical quantities, particularly the free energy and the local observables. 

\subsection{Free energy}
\begin{cor}[Efficient computation of free energy]\label{cor:free_energy}
    In the setting of Theorem \ref{thm:main}, suppose for any operator $\OO$ supported in $R\subset \Lambda$, any matrix element \begin{equation}\label{eq:zOz}
        \alr{z',\lambda'|\OO|z,\lambda}
    \end{equation} 
    can be classically computed within any error $\epsilon_{\rm ele}$ in time $\poly{N,\ee^{|R|},\frac{1}{\epsilon_{\rm ele}}}$, and that for a given $\lambda$ the set of $\lambda'$ for which \eqref{eq:zOz} is nonzero can be classically enumerated in time $\poly{N,\ee^{|R|}}$. Furthermore, suppose that for any $z$, in $\poly{N}$ time $\lambda_{\rm max}(z)$ can be computed exactly and a uniformly random $\lambda\in\{1,\ldots,\lambda_{\rm max}(z)\}$ can be sampled. Then the free energy $\log\tr{\ee^{-\beta H}}$ can be classically computed within any error $\epsilon_{\rm comp}$ in time $\poly{N,\frac{1}{\epsilon_{\rm comp}}}\log \frac{1}{\delta}$, with high probability $1-\delta$.
\end{cor}

The conditions are satisfied for stabilizer codes $H_0$: First,
the matrix element \eqref{eq:zOz} where $\ket{z,\lambda}$ is a stabilizer state is efficiently computable, because one can first expand $\OO$ into $\ee^{\order(|R|)}$ Pauli strings in $\ee^{\order(|R|)}$ time, and then perform polynomial time computation for each Pauli string to decide whether it connects the two stabilizer states. The same Pauli expansion enumerates the set of $\lambda'$s that makes \eqref{eq:zOz} nonzero; $\lambda_{\rm max}(z)$ and uniform logical labels can likewise be obtained from the stabilizer tableau in polynomial time.

\begin{proof}
Theorem \ref{thm:main} already establishes a convergent cluster expansion for $\log \Xi=\log\tr{\ee^{-\beta H}}-\log \lambda_{\rm max}$.  Corollary \ref{cor:CE_compute} also showed how this leads to an efficient computation of the free energy. The only remaining task is to check that the conditions of the corollary are satisfied.

The first condition in Corollary \ref{cor:CE_compute} is satisfied with a slight modification $N\rightarrow \poly{N}$ in \eqref{eq:number_of_gamma}, because there are $\poly{N}$ spacetime vertices using \eqref{eq:Lambda<dN} and $\beta\le N^{c_\beta}$, and, from the counting Lemma \ref{lem:graph_counting}, there are $\ee^{\order(s)}$ size-$s$ polymers that include a given vertex, which can be efficiently enumerated. This counting also holds for logical polymers, because restricting the sum in \eqref{eq:logical_poly<} to $|\gamma|=s$ and setting $\epsilon=1$ yields 
\begin{align}
    \sum_{\gamma\in \Gamma_{\rm L}: |\gamma|=s}1 &\le \sum_{r=1}^\infty \sum_{m_1,\cdots,m_r\ge \cD:\sum_k m_k = s}\prod_{k=1}^r \frac{2(d+1)}{b}N^{1+c_\beta}(c_{d',f'})^{m_k} \\
    &\le \sum_{r=1}^{s/\cD} 2^s N^{\order(s/\cD)} \ee^{\order(s)} \mytag{2^s\text{ is similar to $2^m$ in \eqref{eq:Xcount}}}\\
    &\le \ee^{\order(s)} \label{eq:number_logical_poly}
\end{align}
 
using \eqref{eq:D>logN}.
The modification $N\rightarrow \poly{N}$ in \eqref{eq:number_of_gamma} will not affect the final results that only care about polynomial complexity. The condition \eqref{eq:comp<a} is also satisfied due to \eqref{eq:a=eps} and $\epsilon$ being sufficiently small in Theorem \ref{thm:main}.

The second condition in Corollary \ref{cor:CE_compute} also holds based on similar arguments. More precisely, the logical polymer contribution to \eqref{eq:number_of_gamma'} is already bounded by \eqref{eq:number_logical_poly}. For each non-logical polymer $\gamma$ in \eqref{eq:number_of_gamma'}, it has to be within distance $\order(|\gamma|)$ to $\gamma_*$ in order to neighbor with the components in $\gamma_*$ due to \eqref{eq:dist<minT}. Therefore, for a given size $s$ of $\gamma$, there are $|\gamma_*|\ee^{\order(s)}$ vertices to choose that $\gamma$ has to include, and given each vertex there are $\ee^{\order(s)}$ different polymers from the counting Lemma \ref{lem:graph_counting}. Therefore, \eqref{eq:number_of_gamma'} holds.

It remains to verify the third condition in Corollary \ref{cor:CE_compute}, the efficient computation of polymer weights. Fix a polymer $\gamma=R\sqcup S$ with $|\gamma|=s$, The polymer weight \eqref{eq:XiRS=} is:
\begin{equation}\label{eq:wgamma=pathsum}
    w(\gamma)=\frac{1}{\lambda_{\rm max}} \ee^{-\beta H_0(S)} \sum_{\bl} \prod_{m=1}^M  \bra{S_{m+1},\lambda_{m+1}} \lr{\ee^{b H_0}\ee^{-b H}}_{R_m}\ket{S_m,\lambda_m} =: \frac{1}{\lambda_{\rm max}(S_1)} \sum_{\lambda_1=1}^{\lambda_{\rm max}(S_1)}\mathcal{Y}_{\lambda_1}.
\end{equation}

The operator $\lr{\ee^{b H_0}\ee^{-b H}}_{R_m}$ supported in $\overline{R_m}$ can be computed in time $\ee^{\order(|R_m|)}$ because it admits an explicit inclusion--exclusion representation
\begin{equation}\label{eq:include_exclude}
    \lr{\ee^{b H_0}\ee^{-b H}}_{R_m} = \sum_{A\subset R_m} (-1)^{|R_m|-|A|}\;\ee^{bH_0}\ee^{-b(H_0+V_A)}
\end{equation}
with $2^{|R_m|}$ terms, and each term with $V_A=\sum_{F\subseteq A}V_F$ reduces to a matrix multiplication/exponentiation computation in $\order(|A|)$ volume because $H_0$ terms not touching $A$ commute and cancel.
\eqref{eq:include_exclude} comes from inverting the relation
\begin{equation}
    \ee^{bH_0}\ee^{-b(H_0+V_A)}=\sum_{B\subset A}\lr{\ee^{b H_0}\ee^{-b H}}_B
\end{equation}
which generalizes \eqref{eq:ebH=sumS}. As a result, each factor $\bra{S_{m+1},\lambda_{m+1}} \lr{\ee^{b H_0}\ee^{-b H}}_{R_m}\ket{S_m,\lambda_m}$ in \eqref{eq:wgamma=pathsum} can be computed within $\epsilon_{\rm ele}$ error in time \begin{equation}\label{eq:element_time}
    \ee^{\order(|R_m|)}\poly{N,\frac{1}{\epsilon_{\rm ele}}}
\end{equation}
because the operator can be approximated within error $\norm{\lr{\ee^{b H_0}\ee^{-b H}}_{R_m}-\OO}\le \frac{1}{2}\epsilon_{\rm ele}$, and from the assumptions \eqref{eq:zOz} can be approximated within error $\frac{1}{2}\epsilon_{\rm ele}$ in the same amount of time.

Furthermore, each $\mathcal{Y}_{\lambda_1}$ in \eqref{eq:wgamma=pathsum} can be computed in time \begin{equation}\label{eq:Y_time}
    \ee^{\order(|R|)}\poly{N,\frac{1}{\epsilon_{\rm ele}}}
\end{equation}

because, after fixing the initial logical label $\lambda_1$, only $\ee^{\order(|R|)}$ nonzero logical paths have to be considered from \eqref{eq:<dS}, and each path can be computed by multiplying the matrix elements above together with scalars $\ee^{-\beta H_0(S)}$ and $\frac{\lambda_{\rm max}(S_1)}{\lambda_{\rm max}}$. The scalar $\lambda_{\rm max}(S_1)$ can be computed exactly by assumption, and $H_0(S)$ can be computed within error $\epsilon_{\rm ele}$, using \eqref{eq:zOz} with $\OO$ being each local term in $H_0$ and $\lambda=1$. Based on the above, one can verify that $\mathcal{Y}_{\lambda_1}$ can indeed be computed in time \eqref{eq:Y_time} with error 
\begin{equation}\label{eq:Y_error}    \ee^{\order(s)}\cdot\poly{N}\epsilon_{\rm ele}
\end{equation}
using $\ee^{-\beta H_0(S)}\frac{\lambda_{\rm max}(S_1)}{\lambda_{\rm max}}=\ee^{\order(|S_1|)}$ from \eqref{eq:lambdamax<} and each matrix element with $R_m\neq \emptyset$ in \eqref{eq:wgamma=pathsum} $\le 1/2$. The analysis also leads to \begin{equation}\label{eq:Y<es}
    \abs{\mathcal{Y}_{\lambda_1}}=\ee^{\order(s)}.
\end{equation}

It remains only to average $\mathcal{Y}_{\lambda_1}$ over the initial logical label $\lambda_1$ in \eqref{eq:wgamma=pathsum}. Hoeffding's inequality guarantees that the average \begin{equation}
    \mathcal{X}_n := \frac{1}{n}\lr{\mathcal{Y}_{\lambda_1(1)}+\cdots+\mathcal{Y}_{\lambda_1(n)}}
\end{equation} 
over $n$ independently random $\lambda_1$ satisfies probability \begin{equation}
    \mathrm{Pr}\mlr{\abs{\mathcal{X}_n- w(\gamma)}\ge \frac{1}{2}\epsilon_{\rm w}} \le 4\exp\lr{-\frac{n\epsilon_{\rm w}^2}{16\max_{\lambda_1} \abs{\mathcal{Y}_{\lambda_1}}^2}} = 4\exp\lr{-\frac{n\epsilon_{\rm w}^2}{\ee^{\order(s)}}}
\end{equation}
using \eqref{eq:Y<es}. Therefore, drawing $n=\epsilon_{\rm w}^{-2}\cdot \ee^{\Theta(s)}\log \frac{1}{\delta'}$ samples is sufficient to get an estimate $\abs{\mathcal{X}_n- w(\gamma)}\le \frac{1}{2}\epsilon_{\rm w}$ with probability $1-\delta'$. We then set the error for each $\mathcal{Y}_{\lambda_1}$ \eqref{eq:Y_error} to be $\frac{1}{2}\epsilon_{\rm w}$, so that \eqref{eq:Y_time} together with the assumption that $\lambda_1$ can be efficiently sampled, imply $w(\gamma)$ can be computed within error $\epsilon_{\rm w}$ in total time \begin{equation}\label{eq:w_time}
    \ee^{\order(s)}\cdot \poly{N,\frac{1}{\epsilon_{\rm w}}} \log \frac{1}{\delta'}
\end{equation}
and success probability $1-\delta'$. 

From a union bound over the $\poly{N,\frac{1}{\epsilon_{\rm comp}}}$ polymers that one needs in the algorithm of Corollary \ref{cor:CE_compute}, setting $\delta'=\delta/\poly{N,\frac{1}{\epsilon_{\rm comp}}}$ is sufficient to make sure all those polymer weights are successfully computed with probability $1-\delta$. This extra $\poly{N,\frac{1}{\epsilon_{\rm comp}}}$ factor does not change the scaling \eqref{eq:w_time}. To conclude, we have verified that with high probability $1-\delta$, the conditions in Corollary \ref{cor:CE_compute} are satisfied with an extra $\log \frac{1}{\delta}$ overhead in computing each polymer weight. The free energy can then be classically computed in time $\poly{N,\frac{1}{\epsilon_{\rm comp}}}\log \frac{1}{\delta}$ using Corollary \ref{cor:CE_compute}, because each polymer weight is just computed once so the $\log \frac{1}{\delta}$ overhead just multiplies.

\end{proof}

\subsection{Observables}

In fact, it is not only the free energy, $\log \Xi$, that can be computed efficiently, but also expectation values of certain types of observables.

\begin{cor}[Efficient computation of local observables and correlation functions]\label{cor:observable}
    In the setting of Theorem \ref{thm:stab} the expectation value \begin{equation}\label{eq:<O>=}
        \alr{\OO}:=\trace\lr{\rho \OO}=\frac{\trace\lr{\ee^{-\beta H} \OO}}{\trace\lr{\ee^{-\beta H} }}
    \end{equation} 
    for any Hermitian operator $\OO$ belonging to one of the two cases \begin{enumerate}
        \item $\OO$ is a product of checks.
        \item $\OO=\otimes_{p}\OO_{F_p}$ has support size \begin{equation}\label{eq:F<logN}
            |F|:=\sum_p |F_p|\le c_{\rm op}\log N
        \end{equation}
        where each $F_p$ is connected and $\norm{\OO}=1$ and each $\OO_{F_p}\in \mathcal{V}$ belongs to the perturbation algebra.
    \end{enumerate} 
    can be computed classically within $N^{-c_{\rm err}}$ additive error in $\poly{N}\log \frac{1}{\delta}$ time with success probability $1-\delta$, for any constants $c_{\rm err},c_{\rm op}>0$.
\end{cor}

Note that the second case also captures correlation functions. The proof below for the second case is similar to the one used in \cite{thermal_complexity22}.

\begin{proof}
The strategy here is to reduce the expectation problem to computing $\log\Xi'$ for a modified polymer model. For simplicity we consider the case of constant $\delta$; otherwise there is an extra $\log \frac{1}{\delta}$ factor simply from a union bound.

We first deal with the simpler case where $\OO$ is a product of checks, which we allow to have large support. Inserting $\OO=\prod_{u\in U}(I-2Q_u)$ in the path integral \eqref{eq:Xi=pauli} just yields a phase factor $(-1)^{|S_1\cap U|}$ that factorizes over the different polymers, so $\alr{\OO}=\frac{\Xi'}{\Xi}$ where $\Xi'$ is the partition function of the same polymer model as $\Xi$ except for an extra phase factor $\Xi'_{T_\eta}=(-1)^{|T_\eta\cap U|}\Xi_{T_\eta}$ in the weights of polymers (here $U$ is understood as a subset in the first time slice). The KP condition does not care about this phase, so both $\log \Xi$ and $\log \Xi'$ can be computed in $\poly{N}$ time up to $\frac{1}{2}N^{-c_{\rm err}}$ error, which leads to $N^{-c_{\rm err}}$ error for $\log \alr{\OO}$. Since $\delta(\ee^x)\lesssim \ee^x \delta(x)$ for $x=\log\alr{\OO}$, this becomes $\le N^{-c_{\rm err}}$ additive error for $\alr{\OO}$ due to $|\alr{\OO}|\le 1$.

We then deal with the second case where $\OO$ has bounded support $|F|\le c_{\rm op}\log N$. We assume each $\norm{\OO_{F_p}}=1$ without loss of generality. 
We invoke the following Lemma
\begin{lem}
    For any $\delta\in (0,\frac{1}{2})$, any Hermitian operator $\OO$ with $\norm{\OO}=1$ can be expressed as \begin{equation}\label{eq:O=e-e}
    \OO = \frac{1}{2\delta}\lr{ \ee^{\OO^+} - \ee^{\OO^-}}
\end{equation}
with Hermitian operators $\OO^\pm$ satisfying \begin{equation}\label{eq:Opm<}
    \norm{\OO^\pm} \le 2\delta.
\end{equation}
\end{lem}

\begin{proof}
    We work in the eigenbasis $\{\psi\}$ of $\OO$ with $\OO\ket{\psi}=\lambda_\psi \ket{\psi}$, $|\lambda_\psi|\le 1$. Observe that \begin{equation}
        \lambda_\psi = \frac{1+\delta \lambda_\psi}{2\delta} - \frac{1-\delta \lambda_\psi}{2\delta}=: \frac{1}{2\delta} \lr{\ee^{\lambda_\psi^+} - \ee^{\lambda^-_\psi} }
    \end{equation}
    with $|\lambda^\pm_\psi|\le \log \frac{1}{1-\delta|\lambda_\psi|}\le \log \frac{1}{1-\delta}\le 2\delta$ from explicit computation. \eqref{eq:O=e-e} then holds with Hermitian \begin{equation}\label{eq:Opm=}
        \OO^\pm := \log(1\pm \delta \OO)=\sum_\psi \lambda^\pm_\psi \ket{\psi}\bra{\psi} 
    \end{equation}
    that satisfies \eqref{eq:Opm<}.
\end{proof}

Applying this Lemma to each $\OO_{F_p}$, \begin{equation}\label{eq:OFp=}
    \OO_{F_p} = A_p\lr{\ee^{-b\widetilde{V}^+_{F_p}} - \ee^{-b\widetilde{V}^-_{F_p}}}
\end{equation} 
where $b$ is the duration-per-timestep used in the proof of Theorem \ref{thm:stab}, $\widetilde{V}^\pm_{F_p}$ is a Hermitian operator in $F_p$ with \begin{equation}\label{eq:tVF<}
    \norm{\widetilde{V}^\pm_{F_p}}\le v_{\rm c} \ee^{-\kappa|{F_p}|},
\end{equation}
and \begin{equation}\label{eq:A=polyN}
    A:=\prod_p A_p = \prod_p\frac{1}{bv_{\rm c}} \ee^{\kappa|{F_p}|} =\order(\poly{N})
\end{equation}
using \eqref{eq:F<logN}. Using \eqref{eq:OFp=}, the expectation then becomes \begin{align}\label{eq:O=sum_alpha}
    \alr{\OO}&=A \alr{\prod_p\lr{\ee^{-b\widetilde{V}^+_{F_p}} - \ee^{-b\widetilde{V}^-_{F_p}}}} \nonumber\\
    &= A \sum_\alpha (-1)^{|\alpha|} \frac{\Xi^\alpha}{\Xi}.
\end{align}
Here each $\alpha$ in the sum is a string of $\pm$ with $|\alpha|$ being the number of $-$, and \begin{equation}\label{eq:Xialpha=}
    \Xi^\alpha = \frac{1}{\lambda_{\rm max}} \trace\lr{\ee^{-\beta H}\ee^{-b\widetilde{V}^\alpha}}.
\end{equation}
with $\widetilde{V}^\alpha=\sum_p \widetilde{V}^{\alpha_p}_{F_p}$ where $\alpha_p\in\{+,-\}$. Since $\OO_{F_p}$ is contained in the perturbation algebra, so is $\widetilde{V}^{\alpha_p}_{F_p}$ because it can be expanded as a convergent power series of $\OO_{F_p}$ by expanding the logarithm in \eqref{eq:Opm=}.

Comparing \eqref{eq:Xialpha=} to \eqref{eq:beta=bM}, the only difference is $\ee^{-bH}$ replaced by $\ee^{-bH}\ee^{-b\widetilde{V}^\alpha}$ in the first timestep, which can be expanded similar to \eqref{eq:ebH=} (as a case of time-dependent evolution):
\begin{align}\label{eq:ebH='}
    \ee^{-bH}\ee^{-b\widetilde{V}^\alpha} &= \mathcal{T}\ee^{-\int^{2b}_0 \dd t (H_0(t)+\widetilde{V}(t))}
    \mytag{\mathcal{T}\text{ is time-ordering}}\\
    &= \ee^{-bH_0} + \mathcal{T}\int^{2b}_0 \dd t_1\,\ee^{-\int^{2b}_{t_1} \dd t H_0(t)}(-\widetilde{V}(t_1)) \ee^{-\int^{t_1}_0 \dd t H(t)}\mytag{H(t):=H_0(t)+\widetilde{V}(t)}\\
    &=\ee^{-bH_0} + \mathcal{T}\int^{2b}_0 \dd t_1\, \ee^{-\int^{2b}_{t_1} \dd t H_0(t)}(-\widetilde{V}(t_1)) \lr{\ee^{-\int^{t_1}_0 \dd t H_0(t)}+\int^{t_1}_0 \dd t_2\,\ee^{-\int^{t_1}_{t_2} \dd t H_0(t)}(-\widetilde{V}(t_2)) \ee^{-\int^{t_2}_0 \dd t H(t)}} \nonumber\\
    &=\cdots \nonumber\\
    &= \sum_{n=0}^\infty (-1)^n\int_{0<t_n<\cdots<t_1<2b} \dd t_1\cdots\dd t_n\, \ee^{-\int^{2b}_{t_1} \dd t H_0(t)}\widetilde{V}(t_1)\ee^{-\int^{t_1}_{t_2} \dd t H_0(t)} \cdots \widetilde{V}(t_n) \ee^{-\int^{t_n}_0 \dd t H_0(t)},
\end{align}
Here in the first line, $H_0(t)=0,\widetilde{V}(t)=\widetilde{V}^\alpha$ for $t\le b$, and $H_0(t)=H_0,\widetilde{V}(t)=V$ for $t>b$. The extra time dependence here is irrelevant for the factorization property of Lemma \ref{lem:factorize} (except for a constant change $b\rightarrow 2b$). At each time $t$, the local strength $\norm{\widetilde{V}(t)}_\kappa\le v_{\rm c}$ due to $v_\kappa\le v_{\rm c}$ and \eqref{eq:tVF<}. Moreover, $\widetilde{V}$ has the same perturbation algebra $\mathcal{V}$ as $V$. 

With these conditions being the same as the one for the original parition function $\Xi$, one can verify that the rest of the proof of Theorem \ref{thm:stab} generalizes. As a result, there is a $\poly{N}$-time algorithm that computes each $\log \Xi^\alpha$ within $N^{-c'_{\rm err}}$ error for some large enough constant $c'_{\rm err}$. Since \begin{equation}
    \abs{\frac{\Xi^\alpha}{\Xi}}\le \prod_p \norm{\ee^{-b\widetilde{V}^{\alpha_p}_{F_p}}} \le \prod_p \ee^{b\norm{\widetilde{V}^{\alpha_p}_{F_p}}} \le \prod_p \ee^{b v_{\rm c} } \le N^{c_{\rm op}b v_{\rm c} }
\end{equation}
using \eqref{eq:tVF<} and \eqref{eq:F<logN}, the resulting error of $\frac{\Xi^\alpha}{\Xi}$ is $N^{-c''_{\rm err}}$ for some sufficiently large constant $c''_{\rm err}$ (by choosing $c'_{\rm err}$ sufficiently large). Summing over polynomially many $\alpha$ in \eqref{eq:O=sum_alpha} and multiplying with $A$ satisfying \eqref{eq:A=polyN} leads to the desired $N^{-c_{\rm err}}$ additive error for $\alr{\OO}$, by choosing a sufficiently large $c'_{\rm err}$ above. The algorithm runs in $\poly{N}$ time because each $\log\Xi^\alpha$ is computable in $\poly{N}$ time.

\end{proof}

\section{Decay of correlation functions}\label{sec:corr}

We prove a correlation decay property of the perturbed thermal state $\rho$, which will be useful for the channel-circuit connectivity in Section \ref{sec:circuit}.

\begin{thm}[Stable decay of correlations]\label{thm:cor}
    In the setting of Theorem \ref{thm:stab}, consider a connected set $A\subset \Lambda$ with \begin{equation}\label{eq:A<D}
        |A|<\frac{1}{8}\cD.
    \end{equation}
    Let $C=\{u\in \Lambda: \mathrm{dist}(u,A)>r\}$ for some $r$ satisfying \begin{equation}\label{eq:r>A}
        4|A|<\frac{r}{2(f+1)^2} < \cD.
    \end{equation} 
    Then $\rho$ satisfies correlation decay: \begin{equation}\label{eq:cor_decay}
        \abs{\alr{\OO_A\OO_C} - \alr{\OO_A}\alr{\OO_C} } \le 4(c_{\rm cor}\epsilon)^{\frac{r}{16(f+1)^2}}
    \end{equation}
    for any operators $\OO_A,\OO_C$ in the perturbation algebra $\mathcal{V}$ with $\norm{\OO_A}=\norm{\OO_C}=1$.
\end{thm}

Here it is important that the two operators belong to the perturbation algebra, because for example $Z$ operators have long-range correlation in the Ising phase.
A weaker version of \eqref{eq:cor_decay} with an exponential factor $\exp[\Omega(|C|)]$ can be derived following the proof of Corollary \ref{cor:observable} where one inspects a slightly different partition function \eqref{eq:Xialpha=}. However, to get \eqref{eq:cor_decay} without that exponential factor we need to inspect the correlation function more directly, following the ideas of e.g. \cite{locality_T14}.

\subsection{Proof of correlation decay}

\begin{proof}[Proof of Theorem \ref{thm:cor}]
Consider two copies of the state $\rho^{\otimes 2}$ and denote $\alr{\cdot}_2:=\tr{\cdot\; \rho^{\otimes 2}}$ to be the expectation in this state. A direct calculation gives \begin{equation}\label{eq:cor=two_copy}
    2\lr{\alr{\OO_A\OO_C} - \alr{\OO_A}\alr{\OO_C}} = \alr{\bm{\OO}_A\bm{\OO}_C}_2
\end{equation}
where $\bm{\OO}_A:=\OO_A-\widetilde{\OO}_A$ ($\bm{\OO}_C$ similar) is the difference of the operators $\OO_A$ in the two copies (throughout this proof we use $\widetilde{X}$ to represents thesecond-copy object corresponding to first-copy object $X$). The problem therefore reduces to a single expectation value \eqref{eq:cor=two_copy}.

Since the two copies are independent, we can expand \eqref{eq:cor=two_copy} by the path integrals in Section \ref{sec:spacetime}: \begin{equation}\label{eq:OO=sumT}
    \alr{\bm{\OO}_A\bm{\OO}_C}_2 =\frac{1}{\Xi^2} \sum_{T,\widetilde{T}\subset \Lambda_{\rm st}} \tr{\bm{\OO}_A\bm{\OO}_C \rho_T \otimes \rho_{\widetilde{T}}}
\end{equation}
where for example $T=R\sqcup S$ is the quantum/classical excitations in the first copy and \begin{equation}\label{eq:rhoT=}
    \rho_T = \frac{1}{\lambda_{\rm max}} \ee^{-\beta H_0(S)}\cP_{S_1} \lr{\ee^{bH_0}\ee^{-bH}}_{R_M}\cP_{S_M}\cdots \cP_{S_2}\lr{\ee^{bH_0}\ee^{-bH}}_{R_1}
\end{equation}
is not necessarily Hermitian. $T,\widetilde{T}$ contain $\ell$-components $T^{(p)},\widetilde{T}^{(p)}$ respectively. 

We also consider $\mathsf{T}:=T\cup A$ ($\widetilde{\mathsf{T}}$ similar; $A$ here is a subset of $\Lambda_{\rm st}$ in the last timeslice $t=2M-1$) that includes the observable $\OO_A$ in \eqref{eq:OO=sumT} as part of its quantum excitations. $\mathsf{T}$ has $\ell$-components $\mathsf{T}^{(p)}$ that are neighbors if \eqref{eq:dist<minT} holds. We do not include $C$ in $\mathsf{T}$ because otherwise there will be one giant component. In the doubled system, we also say two components $\mathsf{T}^{(p)},\widetilde{\mathsf{T}}^{(\widetilde{p})}$ from the two copies are neighbors if they are neighbors when put into one copy, i.e. if \eqref{eq:dist<minT} holds for the two supports viewed as subsets of the same $\Lambda_{\rm st}$. 

Let $\bm{T}=\mathsf{T}\sqcup \widetilde{\mathsf{T}}$ that is a subset of two copies of $\Lambda_{\rm st}$. We define its components $\{\bm{T}^{(p)}\}$ where each $\bm{T}^{(p)}$ is either one $\mathsf{T}^{(p)}$ or $\widetilde{\mathsf{T}}^{(\widetilde{p})}$. Based on the neighboring relations between pairs of $\{\bm{T}^{(p)}\}$,
we follow Section \ref{sec:factorize} to group them based on the connected components of the neighboring graph with vertices $\{\bm{T}^{(p)}\}$; we do not further group the ``logical components'' into one. Since $A$ is a connected set, there is a unique ``polymer'' $\bm{T}_\eta=\bm{T}_{A}$ containing it.

We invoke the following cancellation Lemma:

\begin{lem}[A cancellation property from swapping the two copies]\label{lem:swap2copy}
    If the two-copy volume \begin{equation}\label{eq:TA<D}
        |\bm{T}_A|<\frac{r}{2(f+1)^2},
    \end{equation}
    then \begin{equation}\label{eq:2Tcancel}
        \tr{\bm{\OO}_A\bm{\OO}_C \rho_T \otimes \rho_{\widetilde{T}}} + \tr{\bm{\OO}_A\bm{\OO}_C \rho_{T'} \otimes \rho_{\widetilde{T}'}} = 0.
    \end{equation}
    Here $T',\widetilde{T}'$ are obtained from $T,\widetilde{T}$ where the components $\bm{T}^{(p)}\subset \bm{T}_{A}$ are switched between the two copies. In other words, \begin{equation}\label{eq:T'=T}
        T'=\widetilde{T}_A\sqcup T_{\rm far},\quad \widetilde{T}'=T_A\sqcup \widetilde{T}_{\rm far}
    \end{equation}
    where $T_A=T\cap \bm{T}_{A}$ and $T_{\rm far}$ is defined by $T=T_A\sqcup T_{\rm far}$ (similarly for $\widetilde{T}$).
\end{lem}

The proof is given later in Section \ref{sec:cancel}. 

Since switching the ``near'' components once more turns $T',\widetilde{T'}$ back into $T,\widetilde{T}$, we can separate the sum \eqref{eq:OO=sumT} into two parts, one with $|\bm{T}_A|<\frac{r}{2(f+1)^2}$ and one with $|\bm{T}_A|\geq \frac{r}{2(f+1)^2}$. By Lemma \ref{lem:swap2copy}, the first part then yields zero, since $T,\widetilde{T}$ and $T',\widetilde{T}'$ both appear and cancel. In effect, this shows that the only contributions to the connected correlator~\eqref{eq:cor=two_copy} come from spacetime-configurations that have a connected polymer that touches both $A$ and $C$. Thus we are left with 
\begin{align}
    \abs{\alr{\bm{\OO}_A\bm{\OO}_C}_2 }&=\abs{\frac{1}{\Xi^2} \sum_{T,\widetilde{T}\subset \Lambda_{\rm st}: |\bm{T}_A|\ge \frac{r}{2(f+1)^2}} \tr{\bm{\OO}_A\bm{\OO}_C \rho_T \otimes \rho_{\widetilde{T}}} }\nonumber\\
    &=\abs{\frac{1}{\Xi^2} \sum_{\bm{T}_{A}: |\bm{T}_A|\ge \frac{r}{2(f+1)^2}}\;\sum_{T,\widetilde{T}\subset \Lambda_{\rm st}: \text{ admit }\bm{T}_{A}} \tr{\bm{\OO}_A\bm{\OO}_C \rho_T \otimes \rho_{\widetilde{T}}} }\nonumber\\
    &=\abs{\frac{1}{\Xi^2} \sum_{\bm{T}_{A}: |\bm{T}_A|\ge \frac{r}{2(f+1)^2}} \tr{\bm{\OO}_A\bm{\OO}_C \,\rho_{\widetilde{T}_A;T_A}\otimes\rho_{T_A;\widetilde{T}_A}} }\nonumber\\
    &\le \frac{1}{\Xi^2} \sum_{\bm{T}_{A}: |\bm{T}_A|\ge \frac{r}{2(f+1)^2}} \norm{\bm{\OO}_A}\norm{\bm{\OO}_C} \norm{\rho_{\widetilde{T}_A;T_A}\otimes\rho_{T_A;\widetilde{T}_A}}_1 \mytag{\text{H\"{o}lder's inequality}}\\
    &\le \frac{4}{\Xi^2} \sum_{\bm{T}_{A}: |\bm{T}_A|\ge \frac{r}{2(f+1)^2}}\norm{\rho_{\widetilde{T}_A;T_A}}_1\norm{\rho_{T_A;\widetilde{T}_A}}_1. \label{eq:OAOC<}
\end{align}
Here we defined
\begin{equation}\label{eq:rhoTA=}
    \rho_{\widetilde{T}_A;T_A}:=\sum_{T\subset \Lambda_{\rm st}: \text{ admit }\bm{T}_{A}} \rho_T,
\end{equation}
where subscripts $T_A,\widetilde{T}_A$ together with $A$ determine $\bm{T}_A$, and the last line of \eqref{eq:OAOC<} uses $\norm{\bm{\OO}_A},\norm{\bm{\OO}_C}\le 2$ and factorization of $1$-norm, where the $1$-norms on the right hand side is for the single-copy system.
In \eqref{eq:OAOC<} and \eqref{eq:rhoTA=}, we introduced two terminologies which we explain here: ``$T,\widetilde{T}\subset \Lambda_{\rm st}:$ admit $\bm{T}_{A}$'' means $\bm{T}_A$ is the $\bm{T}_\eta$ containing $A$ for $\bm{T}$ determined by $T,\widetilde{T}$ above. This condition boils down to independent conditions for $T$ and $\widetilde{T}$ separately: Taking $T$ as an example, $T\subset \Lambda_{\rm st}: \text{ admit }\bm{T}_{A}$ in \eqref{eq:rhoTA=} means $T$ should satisfy \begin{equation}\label{eq:T_condition}
    T_A\subset T \text{ and each component of $T\setminus T_A$ does not neighbor with the components in $\bm{T}_A$}.
\end{equation} 
Roughly speaking, $T_A$ is the set of components that are prescribed to appear, while $\widetilde{T}_A$ is the ones to keep away from deliberately. To see that this definition of \eqref{eq:rhoTA=} fulfills the third line of \eqref{eq:OAOC<}, we need to check that for any $T$ in \eqref{eq:T_condition} and any $\widetilde{T}$ satisfying the permutated version of the condition, $T,\widetilde{T}$ admit $\bm{T}_A$\footnote{Note that the other direction is straightforward: For any $T,\widetilde{T}$ admit $\bm{T}_A$, $T$ should satisfy \eqref{eq:T_condition}}, i.e. if $\bm{T}_\eta$ is the ``polymer'' of $\bm{T}$ that contains $A$, then $\bm{T}_\eta=\bm{T}_A$. To see this, observe that $\bm{T}$ contains two parts $\bm{T}=\bm{T}_A\sqcup \bm{T}_{A^{\rm c}}$ where $\bm{T}_{A^{\rm c}}:=(T\setminus T_A) \sqcup (\widetilde{T}\setminus \widetilde{T}_A)$ is a subset of the two copies of $\Lambda_{\rm st}$, and any component of the first part $\bm{T}_A$ does not neighbor with any component of the second $\bm{T}_{A^{\rm c}}$ due to \eqref{eq:T_condition}. Since $\bm{T}_A$ contains $A$, the ``polymer'' $\bm{T}_\eta$ is contained in $\bm{T}_A$ because it cannot reach the second part. The only possibility is then $\bm{T}_\eta=\bm{T}_A$ because $\bm{T}_A$ is a ``polymer'' of some $\bm{T}$ and cannot be further separated.  

To bound the $1$-norm of $\rho_{\widetilde{T}_A;T_A}$ that may not be Hermitian, we need to relate it to the full density matrix $\rho$. For illustration purpose, we first consider an easier case \begin{equation}\label{eq:rho'U}
    \rho'_U:=\sum_{T\subset \Lambda_{\rm st}: T \cap U=\emptyset} \rho_T
\end{equation}
i.e. just requiring the $T$ to not touch a given spacetime set $U=U_{\rm e}\sqcup U_{\rm o}\subset \Lambda_{\rm st}$. From \eqref{eq:rhoT=}, requiring $T$ to not contain certain classical excitations $U_{\rm e}$ is equivalent to inserting projectors $I-Q_u$ in those spacetime locations. On the other hand, requiring no quantum excitations in a timeslice of $U_{\rm o}$ is equivalent to setting perturbation $V_F=0$ for all $F$ intersecting with $U_{\rm o}$ in that timeslice. Since $\frac{1}{\lambda_{\rm max}}\ee^{-\beta H}=\sum_{T}\rho_T$, the restricted sum \eqref{eq:rho'U} becomes \begin{equation}\label{eq:rho'U=}
    \rho'_U = \frac{1}{\lambda_{\rm max}} \Pi_1^U \ee^{-b H^U_M} \Pi_M^U \cdots \Pi_2^U\ee^{-b H^U_1} 
\end{equation} 
where $H^U_m$ is the Hamiltonian obtained from $H$ by deleting those $V_F$s described above, and $\Pi_m^U$ is a projector. Applying H\"{o}lder's inequality for products of $2M$ operators, \eqref{eq:rho'U=} becomes \begin{align}
    \norm{\rho'_U}_1 &\le \frac{1}{\lambda_{\rm max}} \prod_{m=1}^M \norm{\ee^{-b H^U_m}}_M\norm{\Pi_m^U} \nonumber\\
    &=\frac{1}{\lambda_{\rm max}} \prod_{m=1}^M \mlr{\tr{\ee^{-\beta H^U_m}}}^{\frac{1}{M}} \mytag{\norm{\Pi_m^U}=1,\beta=Mb}\\
    &\le \frac{1}{\lambda_{\rm max}} \prod_{m=1}^M \mlr{\tr{\ee^{-\beta H}}\ee^{\beta \norm{H-H^U_m}}}^{\frac{1}{M}} \nonumber\\
    &= \Xi\cdot \ee^{b\sum_m \norm{H-H^U_m}} \mytag{\Xi=\frac{1}{\lambda_{\rm max}}\tr{\ee^{-\beta H}}}\\
    &\le \Xi \cdot \ee^{bv_\kappa |U|}\le \Xi \cdot \ee^{|U|} \label{eq:rho'U<}
\end{align}
Here the third line comes from \begin{equation}\label{eq:log-log<}
    \abs{\log \tr{\ee^{-\beta H}} - \log \tr{\ee^{-\beta H'}}} \le \beta \norm{H-H'}
\end{equation}
for Hermitian $H,H'$ as one can verify by apply Duhamel identity to the left hand side. The last line of \eqref{eq:rho'U<} uses \begin{equation}\label{eq:H-HUm<}
    \norm{H-H^U_m} \le \sum_{F:F\cap U_{2m-1}\neq \emptyset}\norm{V_F} \le v_\kappa \abs{U_{2m-1}}
\end{equation}
and $bv_\kappa <1$ from \eqref{eq:bv<1} (which holds because Theorem \ref{thm:stab} chooses a sufficiently small constant $v_\kappa$ such that Lemma \ref{lem:weight<} holds).

\eqref{eq:rho'U<} can also be generalized to bound the $1$-norm of \eqref{eq:rho'U} where $\rho_T$ is replaced by $\rho_{T\sqcup U'}$ for some fixed $U'\subset U$. This mimicks 
$\rho_{\widetilde{T}_A;T_A}$ where $T_A$ is enforced to occur. However, this is still different from $\rho_{\widetilde{T}_A;T_A}$, where $T$-components non-adjacent to $\bm{T}'_A:=A\cup T_A\cup \widetilde{T}_A\subset \Lambda_{\rm st}$ ($\bm{T}'_A$ is the projection of $\bm{T}_A$ into one copy of the system) can also be forbidden in \eqref{eq:rhoTA=}. Denote the set of those extra forbidden components by $\cU_0$, i.e. each $U\in \cU_0$ is an $\ell$-component that does not overlap with $\bm{T}_A'$ yet cannot appear in the sum in \eqref{eq:rhoTA=}. For each $\cU\subset \cU_0$, we define \begin{equation}\label{eq:rhoTU=}
    \rho_{\widetilde{T}_A;T_A,\cU}=\sum_{T\subset \Lambda_{\rm st}: \overline{T} \cap \overline{\bm{T}'_A}=\emptyset, \text{ each }U\in\cU \text{ is an $\ell$-component of }T} \rho_{T\sqcup T_A}
\end{equation}
to be a modification of $\rho_{\widetilde{T}_A;T_A}$ \eqref{eq:rhoTA=} where components in the forbidden $\cU$ are prescribed to occur. Note that $\rho_{\widetilde{T}_A;T_A,\cU}=0$ if $\cU$ contains two $U,U'$ with $\overline{U}\cap \overline{U'}\neq \emptyset$, because in that case there is no $T$ that has both $U,U'$ as $\ell$-components. 

To relate \eqref{eq:rhoTU=} to the original $\rho_{\widetilde{T}_A;T_A}$, observe that $T$ included in the sum \eqref{eq:rhoTU=} for $\rho_{\widetilde{T}_A;T_A,\cU}$ also appears in all $\rho_{\widetilde{T}_A;T_A,\cU'}$ for $\cU'\subset \cU$. This property implies \begin{equation}\label{eq:rhoTA=sum}
    \rho_{\widetilde{T}_A;T_A} = \sum_{\cU\subset \cU_0}(-1)^{|\cU|} \rho_{\widetilde{T}_A;T_A,\cU}
\end{equation}
where $\cU=\emptyset$ is included. To see \eqref{eq:rhoTA=sum}, consider any $T$ with $\overline{T} \cap \overline{\bm{T}'_A}=\emptyset$. Let $\cU_T\subset \cU_0$ be the set of components of $T$ that are forbidden in \eqref{eq:rhoTA=}. Since $T$ appears in all $\cU\subset \cU_T$ terms in \eqref{eq:rhoTA=sum}, the total prefactor of $\rho_{T\sqcup T_A}$ in the right hand side of \eqref{eq:rhoTA=sum} is \begin{equation}\label{eq:sumU=01}
    \sum_{\cU\subset \cU_T} (-1)^{|\cU|} = \left\{\begin{array}{cc}
        1 & \quad(\cU_T=\emptyset)  \\
        0 & \quad (\cU_T\neq\emptyset)
    \end{array}\right.
\end{equation}
I.e. $\rho_T$ contributes with prefactor $1$ if and only if $T$ has no components forbidden in \eqref{eq:rhoTA=}. This proves \eqref{eq:rhoTA=sum}.

Generalizing the method used to obtain \eqref{eq:rho'U<}, we can bound each $\rho_{\widetilde{T}_A;T_A,\cU}$:

\begin{lem}[Bounding contributions from faraway polymers]\label{lem:1norm}
    There is a constant $c_1>1$, determined only by $d,\ell$, such that for each $\cU\subset \cU_0$, 
    \begin{equation}\label{eq:rhoTU<}
        \norm{\rho_{\widetilde{T}_A;T_A,\cU}}_1 \le \Xi\cdot \epsilon^{\frac{1}{4}(|T_A|+\sum_{U\in \cU}|U|)} c_1^{|\bm{T}'_A|+\sum_{U\in \cU}|U|}.
    \end{equation}
\end{lem}

We relegate the proof to Section \ref{sec:1norm}. By \eqref{eq:rhoTA=sum}, the triangle inequality, and Lemma \ref{lem:1norm},
\begin{align}
    \norm{\rho_{\widetilde{T}_A;T_A}}_1
    &\le \Xi\,\epsilon^{\frac{1}{4}|T_A|}c_1^{|\bm{T}'_A|}
    \sum_{\cU\subset \cU_0}
    \lr{c_1\epsilon^{\frac{1}{4}}}^{\sum_{U\in\cU}|U|} \nonumber\\
    &\le \Xi\,\epsilon^{\frac{1}{4}|T_A|}c_1^{|\bm{T}_A|}
    \exp\lr{\sum_{U\in\cU_0}\lr{c_1\epsilon^{\frac{1}{4}}}^{|U|}}
    \label{eq:rhoTA-short}
\end{align}
using $|\bm{T}'_A|\le |\bm{T}_A|$ because $\bm{T}'_A$ is the projection of $\bm{T}_A$ into one copy.
Every $U\in\cU_0$ is an $\ell$-component neighboring an $\ell$-component of $\bm{T}_A$. Hence the counting Lemma \ref{lem:graph_counting} gives
\begin{equation}
    \sum_{U\in\cU_0}\lr{c_1\epsilon^{\frac{1}{4}}}^{|U|}
    \le \log\lr{\frac{c_2}{c_1}}|\bm{T}_A|
\end{equation}
for sufficiently small $c_1\epsilon^{\frac{1}{4}}$, where $c_2$ is a constant determined by $d,\ell,f,c_1$. Therefore, \eqref{eq:rhoTA-short} becomes 
\begin{equation}\label{eq:rhoTA<2}
    \norm{\rho_{\widetilde{T}_A;T_A}}_1
    \le \Xi\,\epsilon^{\frac{1}{4}|T_A|}c_2^{|\bm{T}_A|},\qquad \norm{\rho_{T_A;\widetilde{T}_A}}_1
    \le \Xi\,\epsilon^{\frac{1}{4}|\widetilde{T}_A|}c_2^{|\bm{T}_A|}
\end{equation}
where we have used the two-copy symmetry.
For all $|\bm{T}_A|\ge \frac{r}{2(f+1)^2}$, \begin{equation}
    |\bm{T}_A|\le 2|A|+|T_A|+|\widetilde{T}_A| \le \frac{r}{4(f+1)^2}+|T_A|+|\widetilde{T}_A| \le \frac{1}{2}|\bm{T}_A|+|T_A|+|\widetilde{T}_A| 
\end{equation}
using \eqref{eq:r>A}, which implies
\begin{equation}\label{eq:m-short}
    |T_A|+|\widetilde{T}_A|
    \ge \frac{1}{2}|\bm{T}_A|.
\end{equation}

We now plug \eqref{eq:rhoTA<2} into \eqref{eq:OAOC<} using \eqref{eq:m-short}:
\begin{align}\label{eq:OAOC-short}
    \abs{\alr{\bm{\OO}_A\bm{\OO}_C}_2 }\le 8\sum_{\bm{T}_A:\,|\bm{T}_A|\ge \frac{r}{2(f+1)^2}}
    \epsilon^{\frac{1}{8}|\bm{T}_A|}
    c_2^{2|\bm{T}_A|}\le 8 (c_{\rm cor}\epsilon)^{\frac{r}{16(f+1)^2}}
\end{align}
with constant $c_{\rm cor}$ determined by $d,\ell,f,c_2$, and therefore $d,\ell,f$ only. Here we have again used Lemma \ref{lem:graph_counting} because $\bm{T}_A$ satisfies the conditions there in the doubled graph. This leads to \eqref{eq:cor_decay} due to \eqref{eq:cor=two_copy}. 

\end{proof}

\subsection{Proof of a cancellation lemma}\label{sec:cancel}

\begin{proof}[Proof of Lemma \ref{lem:swap2copy}]

\begin{figure}
    \centering
    \includegraphics[width=0.8\linewidth]{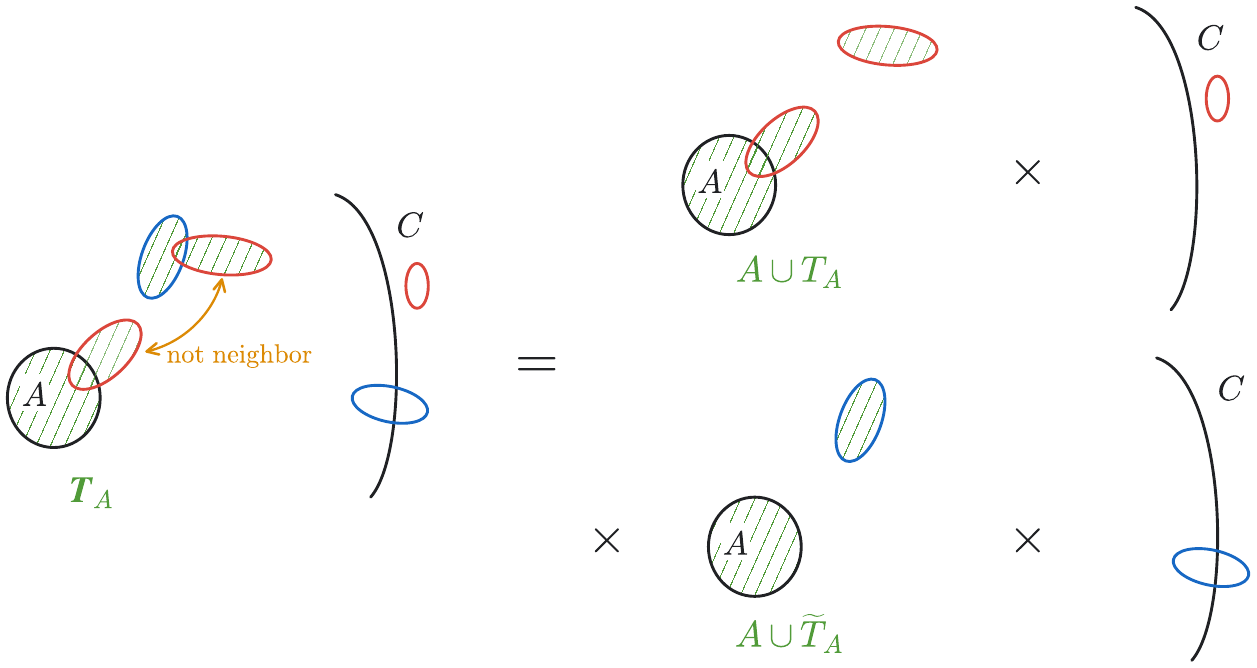}
    \caption{A factorization property for two copies of the system used for Lemma \ref{lem:swap2copy}, where red and blue represent the two copies respectively. Each copy factorizes into contributions that are ``close to'' and ``far from'' $A$, like $\tr{\OO_A\OO_C \rho_T}$ shown on the upper right corner.}
    \label{fig:2copy}
\end{figure}

Assuming \begin{equation}\label{eq:OO=tOO}
    \tr{\OO_A\OO_C \rho_T \otimes \rho_{\widetilde{T}}} = \tr{\widetilde{\OO}_A\OO_C \rho_{T'} \otimes \rho_{\widetilde{T}'}}
\end{equation}
and the 3 versions of \eqref{eq:OO=tOO} with independent substitutions $\OO_A \leftrightarrow \widetilde{\OO}_A,\OO_C\rightarrow \widetilde{\OO}_C$, \eqref{eq:2Tcancel} would then follow by a direct calculation.

To prove \eqref{eq:OO=tOO},  by linearity it suffices to consider $\OO_A,\OO_C$ being two Paulis in the perturbation algebra $\mathcal{V}$. Since both sides of \eqref{eq:OO=tOO} factorize into the two copies, we can follow the proof of Theorem \ref{thm:stab} to compute each copy in terms of factorized contributions from the polymers. 
More precisely, consider $\tr{\OO_A\OO_C \rho_T}$ for example. 
According to the proof of Lemma \ref{lem:graph_counting} (or see Fig.~\ref{fig:counting}), \eqref{eq:TA<D} and \eqref{eq:r>A} imply $\bm{T}_A$ is not a ``logical polymer'', and is supported within distance $\frac{r}{f+1}$ to $A$, so any component of $\bm{T}_A$ cannot neighbor with region $C$ in any timeslice because $\mathrm{dist}(\bm{T}_A,C)>r(1-\frac{1}{f+1}) > f|\bm{T}_A|$. 
The quantum excitation $\mathsf{R}_M\subset \mathsf{T}$ at the last timestep is $\mathsf{R}_M=R_M\cup A$, and the error Pauli $P_{\mathsf{R}_M^{(p)};S_1,S_M}$ for $\mathsf{R}_M^{(p)}\supset A$ is of the form $\OO_A\times$(a Pauli string obtained from $(\ee^{bH_0}\ee^{-bH})_{R_M}$). $\tr{\OO_A \OO_C\rho_T}$ can then be written in the exact same form as \eqref{eq:Xi=pauli} where $T$ is replaced by $\mathsf{T}$, except for an extra Pauli insertion $\OO_C$.

We can then follow the proof of Theorem \ref{thm:stab} to get a factorization property similar to Definition \ref{def:factor}: Since the only difference is the additional $\OO_C$, there will be an extra $\pm 1$ phase when passing Paulis through the time boundary $\tr{\OO_C P\OO}=\pm \tr{P\OO_C \OO}=\pm \tr{\OO_C \OO P}$. Different polymers in $\mathsf{T}$ may become correlated it touching $\OO_C$. The crucial point is that the components in $\bm{T}_A$ are not affected because they are far from region $C$ and components outside $\bm{T}_A$, so they still compute to scalars independent of the data outside of those components. We therefore have \begin{equation}\label{eq:OAOC=}
    \tr{\OO_A\OO_C \rho_T} = \mathsf{A}_{\mathsf{T}_{A};\OO_A}\times \cdots= \mathsf{A}_{T_A;\OO_A}\cdot \mathsf{A}_{T_{\rm far};\OO_C}
\end{equation}
where $\mathsf{A}_{\mathsf{T}_{A};\OO_A}$ is determined solely by $\OO_A$ and $\mathsf{T}_{A}$ (the polymer of $\mathsf{T}$ that contains $A$), while $\cdots$ in \eqref{eq:OAOC=} is determined by $\mathsf{T}\setminus\mathsf{T}_{A}$ and $\OO_C$. To get the second equality in \eqref{eq:OAOC=}, observe that (\emph{1}) $\mathsf{T}_{A}$ is contained in $\bm{T}_A$ and therefore in $T_A\cup A$; (\emph{2}) components of $T_A$ not contained in $\mathsf{T}_{A}$ cannot share polymer with components in $\mathsf{T}\setminus\mathsf{T}_{A}$, so $\cdots$ in \eqref{eq:OAOC=} further factorizes into two contributions from either $T_A$, or $T_{\rm far}$ including the data $\OO_C$. Combining the $T_A$ contribution with $\mathsf{A}_{\mathsf{T}_{A};\OO_A}$ yields $\mathsf{A}_{T_A;\OO_A}$ in \eqref{eq:OAOC=}, determined solely by the data in the subscript; the rest is put into $\mathsf{A}_{T_{\rm far};\OO_C}$. See Fig.~\ref{fig:2copy} for an illustration of \eqref{eq:OAOC=} together with its counterpart for the second copy.

Similar to \eqref{eq:OAOC=}, we have \begin{subequations}\label{eq:3tr=}
    \begin{align}
        \tr{\rho_{\widetilde{T}}} &= \mathsf{A}_{\widetilde{T}_A }\cdot \mathsf{A}_{\widetilde{T}_{\rm far} } \\
        \tr{\OO_C \rho_{T'}} &= \mathsf{A}_{T'_A}\cdot \mathsf{A}_{T'_{\rm far};\OO_C}=\mathsf{A}_{\widetilde{T}_A}\cdot \mathsf{A}_{T_{\rm far};\OO_C} \\
        \tr{\widetilde{\OO}_A\rho_{\widetilde{T}'}} &= \mathsf{A}_{\widetilde{T}'_A; \OO_A}\cdot \mathsf{A}_{\widetilde{T}'_{\rm far} } = \mathsf{A}_{T_A; \OO_A}\cdot \mathsf{A}_{\widetilde{T}_{\rm far} } \label{eq:tOA=}
    \end{align}
\end{subequations}
where $\mathsf{A}_{T_A; \OO_A}$ in \eqref{eq:tOA=} for example is the same one as \eqref{eq:OAOC=} due to the $T\leftrightarrow T'$ switching. Combining \eqref{eq:OAOC=} with \eqref{eq:3tr=} yields \eqref{eq:OO=tOO} because it factorizes into the two copies.

One can verify from the same reasoning that \eqref{eq:OO=tOO} also holds under substitution $\OO_C\rightarrow \widetilde{\OO}_C$. The version with substitution $\OO_A \leftrightarrow \widetilde{\OO}_A$ also holds by $T\leftrightarrow T'$ symmetry. This proves \eqref{eq:2Tcancel} as discussed in the begining of the proof.
\end{proof}

\subsection{Bounding $1$-norm with prescribed components} \label{sec:1norm}

\begin{proof}[Proof of Lemma \ref{lem:1norm}]
Write
\begin{equation}
    \cU=\{U^{(1)},\ldots,U^{(|\cU|)}\},\qquad U:=T_A\sqcup \bigsqcup_{p=1}^{|\cU|}U^{(p)},
\end{equation}
where we assume different $U^{(p)}$ are distinct $\ell$-components, because otherwise $\rho_{\widetilde{T}_A;T_A,\cU}=0$ trivially satisfies \eqref{eq:rhoTU<}. Every term $T$ in
\eqref{eq:rhoTU=} can be written uniquely as
\begin{equation}
    T=(U\setminus T_A)\sqcup T^\circ,
\end{equation}
where $T^\circ$ contains the other $\ell$-components of $T$ beyond the $U^{(p)}$s.  Writing
$U=R^U\sqcup S^U,T^\circ=R^\circ\sqcup S^\circ$ for the quantum/classical parts, the original expression
\eqref{eq:rhoT=} gives
\begin{align}
&\rho_{\widetilde{T}_A;T_A,\cU}
  =\frac{1}{\lambda_{\rm max}}
  \sum_{T^\circ:\overline{T^\circ}\cap \overline{U'}= \emptyset}
  \ee^{-\beta H_0(S^U\sqcup S^\circ)}\cP_{S_1^U\sqcup S_1^\circ}
  \mlr{\lr{\ee^{bH_0}\ee^{-bH}}_{R_M^U}\otimes \lr{\ee^{bH_0}\ee^{-bH}}_{R_M^\circ} }
  \cP_{S_M^U\sqcup S_M^\circ}\nonumber\\
  &\hspace{15em}\cdots
  \mlr{\lr{\ee^{bH_0}\ee^{-bH}}_{R_1^U}\otimes \lr{\ee^{bH_0}\ee^{-bH}}_{R_1^\circ} } \mytag{\text{Using Lemma \ref{lem:factorize}}}\\
  &=\frac{1}{\lambda_{\rm max}}
  \sum_{R^\circ:\overline{R^\circ}\cap \overline{U'}= \emptyset}
  \cP'_{S_1^U}\ee^{-bH_0}\mlr{\lr{\ee^{bH_0}\ee^{-bH}}_{R_M^U}\otimes \lr{\ee^{bH_0}\ee^{-bH}}_{R_M^\circ} }
  \cP'_{S_M^U}\cdots
  \ee^{-bH_0}\mlr{\lr{\ee^{bH_0}\ee^{-bH}}_{R_1^U}\otimes \lr{\ee^{bH_0}\ee^{-bH}}_{R_1^\circ} } \nonumber\\
  &=\frac{1}{\lambda_{\rm max}}
  \cP'_{S_1^U}
  \ee^{-bH_M^{U'}}
  \lr{\ee^{bH_0}\ee^{-bH}}_{R_M^U}\cP'_{S_M^U}\cdots \ee^{-bH_1^{U'}}\lr{\ee^{bH_0}\ee^{-bH}}_{R_1^U}
  \label{eq:rhoT=expand}
\end{align}
where \begin{equation}\label{eq:U'=}
    U'=\bm{T}'_A\cup U
\end{equation}
is the spacetime regions that $T^\circ$ has to avoid. The second-to-last line of \eqref{eq:rhoT=expand} comes from for example \begin{equation}
    \sum_{S_1^\circ: \overline{S_1^\circ}\cap \overline{U'}=\emptyset} \ee^{-b H_0(S_1^U\sqcup S_1^\circ)}\cP_{S_1^U\sqcup S_1^\circ} = \cP'_{S_1^U}\ee^{-bH_0}
\end{equation}
where $\cP'_{S_1^U}$ is the projector onto all syndromes of form $S_1^U\sqcup S_1^\circ$ where $\overline{S_1^U}\cap \overline{S_1^\circ}=\emptyset$. The last line of \eqref{eq:rhoT=expand} uses for example
\begin{equation}
    \sum_{R_M^\circ: \overline{R_M^\circ}\cap \overline{U'}=\emptyset}\lr{\ee^{bH_0}\ee^{-bH}}_{R_M^\circ}=\ee^{bH_0} \ee^{-bH_M^{U'}}
\end{equation}
where $H_M^{U'}$ is $H$ with terms $V_F$ with $\overline{F}\cap \overline{U'}\neq \emptyset$ deleted.

\eqref{eq:rhoT=expand} is of similar form as \eqref{eq:rho'U=}, so we follow \eqref{eq:rho'U<} to get \begin{align}
    \norm{\rho_{\widetilde{T}_A;T_A,\cU}}_1 &\le \frac{1}{\lambda_{\rm max}} \prod_{m=1}^M \norm{\cP'_{S^U_{m+1}}\ee^{-b H^{U'}_m}}_M\norm{\lr{\ee^{bH_0}\ee^{-bH}}_{R_m^U}} \mytag{\text{H\"{o}lder's inequality}}\\
    &\le\frac{1}{\lambda_{\rm max}} \prod_{m=1}^M \mlr{\tr{\cP'_{S^U_{m+1}}\ee^{-\beta H^{U'}_m}}}^{\frac{1}{M}} \lr{\frac{\epsilon}{\mathsf{d}}}^{R^U_m} \label{eq:rhoTTU<}
\end{align}
using \eqref{eq:eR<},\eqref{eq:kap>} and that 
\begin{equation}
    \norm{\cP\rho}_M^M = \tr{\cP^M\rho^M } = \tr{\cP\rho^M }
\end{equation}
for projector $\cP$ that commutes with $\rho$, which is the case here $[\cP'_{S^U_{m+1}},\ee^{-b H^{U'}_m}]=0$ because there are no $V$-terms in $H^{U'}_m$ that touch $S^U_{m+1}$. 

We can apply Theorem \ref{thm:stab} to the Hamiltonian $H^{U'}_m$ because it is just $H$ with some terms deleted, which does not destroy the conditions. Moreover, due to the commutativity above, the projector $\cP'_{S^U_{m+1}}$ fixes classical excitations in $S^U_{m+1}$ at not just the first but all $M$ timeslices, so \eqref{eq:PzS<} yields  \begin{equation}
    \tr{\cP'_{S^U_{m+1}}\ee^{-\beta H^{U'}_m}} \le \epsilon^{\frac{1}{4}M|S^U_{m+1}|}\tr{\ee^{-\beta H^{U'}_m}}.
\end{equation}
Plugging this into \eqref{eq:rhoTTU<}, we have
\begin{align}
    \norm{\rho_{\widetilde{T}_A;T_A,\cU}}_1&\le \frac{1}{\lambda_{\rm max}} \prod_{m=1}^M \mlr{\epsilon^{\frac{1}{4}M|S^{U}_{m+1}|}\tr{\ee^{-\beta H^{U'}_m}}}^{\frac{1}{M}} \lr{\frac{\epsilon}{\mathsf{d}}}^{R^U_m} \\
    &\le \epsilon^{\frac{1}{4}|U|}\prod_{m=1}^M \mlr{\tr{\ee^{-\beta H}}\ee^{\beta\norm{H-H^{U'}_m}}}^{\frac{1}{M}} \mytag{\text{Using \eqref{eq:rhoTTU<}}}\\
    &\le \Xi\cdot \epsilon^{\frac{1}{4}|U|} \ee^{b\sum_{m=1}^M\norm{H-H^{U'}_m}} \nonumber\\
    &\le \Xi\cdot \epsilon^{\frac{1}{4}|U|} c_1^{|U'|}
\end{align}
using a similar inequality like \eqref{eq:H-HUm<}. Here all terms touching a $\ell$-buffer of $U'$ are also deleted in $H^{U'}_m$, so we introduced an extra constant $c_1>0$ determined by $d,\ell$. This proves \eqref{eq:rhoTU<} from the definitions of $U,U'$.

\end{proof}

\section{Stability of ground states}\label{sec:ground_state_stab}

In \cite{ldpc_gap,ldpc_gap1}, the ground states of Hamiltonian $H$ considered in Theorem \ref{thm:stab}, are proven to be stable with a robust constant gap above. Here we show that our method designed for low temperature thermal states is also able to establish stability of ground states. This result is weaker than the one established in Refs.~\cite{ldpc_gap,ldpc_gap1}, because the latter do not rely on the syndrome-removability condition and also applies to slightly more non-local Hamiltonians. Nevertheless, the fact that both types of stability can be treated on the same footing is interesting in itself and in fact, we believe that the syndrome-removability condition could be dropped for this part of the proof, which would make the two approaches almost equally powerful. Our extrapolation method from finite to zero temperature generalizes the idea of \cite{yarotsky2006ground} for stability of trivial non-interacting Hamiltonians.

\begin{thm}[Stability of gapped ground states]\label{thm:ground_state_stab}
    In the setting of Theorem \ref{thm:stab}, suppose $H$ has eigenvalues $E_1\le E_2\le \cdots$ with eigenstates $\ket{E_\lambda}$. Define states
    \begin{equation}\label{eq:rhoGS=}
        \rho^{\rm GS} := \frac{\ee^{-\frac{\beta}{2}H} \cP_{\emptyset} \ee^{-\frac{\beta}{2}H}}{\tr{\ee^{-\beta H}\cP_{\emptyset}}},\qquad \rho^{\rm GS'}:=\frac{1}{\lambda_{\rm max}} \sum_{\lambda=1}^{\lambda_{\rm max}} \ket{E_\lambda}\bra{E_\lambda}
    \end{equation}
    that both have rank $\lambda_{\rm max}$.  There are constants $c_\beta',c_{\rm GS}>0$, determined only by the constant parameters in Theorem \ref{thm:stab}, such that if $N$ is sufficiently large, and \begin{equation}\label{eq:beta>logN}
        c_\beta'\log N \le \beta \le N^{c_\beta}
    \end{equation}
    then
    \begin{equation}\label{eq:rho-rhoGS<}
        \norm{\rho-\rho^{\rm GS}}_1
        \le \ee^{-c_{\rm GS}\min(\cD,\beta)},\qquad \norm{\rho-\rho^{\rm GS'}}_1
        \le \ee^{-c_{\rm GS}\min(\cD,\beta)}.
    \end{equation}
    
    Furthermore, if in addition
    \begin{equation}\label{eq:D>logNlambda}
        \cD\ge \frac{2}{c_{\rm GS}} \log\lr{2\lambda_{\rm max}}
    \end{equation}
    then $H$ has a constant spectral gap \begin{equation}\label{eq:gap>}
        E_{\lambda_{\rm max}+1}-E_{\lambda_{\rm max}}\ge \frac{1}{2}c_{\rm GS}
    \end{equation} 
    above its first $\lambda_{\rm max}$ lowest-energy states.
\end{thm}

Here $\mathcal{P}_\emptyset$ is $\mathcal{P}_S$ at zero syndrome $S=\emptyset$.
The theorem as stated still assumes all the assumption of Theorem~\ref{thm:stab}, including syndrome-removability. However, we expect that this assumption in fact becomes unimportant and could be dropped from Theorem~\ref{thm:ground_state_stab}. Indeed, we remind readers that syndrome-removability entered when treating polymer components that wrap around the imaginary time axis. However, in the $\beta\to\infty$ limit such polymers should become increasingly rare and unimportant, because each such component needs to be $\Omega(\beta)$ large. Therefore we expect that in this limit, all proofs should go through by simply treating excitations wrapping around the time axis as contained in a logical polymer. However for simplicity of presentation, we do not show this explicitly below and simply rely on the theorems we already proved, which utilize syndrome-removability. 

The gap result \eqref{eq:gap>} further implies that the $\lambda_{\rm max}$ ground states are almost degenerate in energy, because the gap implies the ground state subspace is connected to the unperturbed one by a quasi-local unitary $U$: \begin{equation}
    \rho^{GS'}=\frac{1}{\lambda_{\rm max}}U \cP_\emptyset U^\dagger
\end{equation}
from quasi-adiabatic evolution \cite{quasiadiab05,quasiadiab12}. This further implies robust ground-state degeneracy due to the following: Since the unperturbed ground states are locally indistinguishable from each other for operators in the algebra containing the perturbation algebra $\mathcal{V}$ and stabilizers (i.e. large relevant code distance in Definition \ref{def:relevant_code_distance}), and $U$ is contained in that algebra \cite{quasiadiab05,quasiadiab12}, the new ground states are also approximately indistinguishable for local Hamiltonian terms in $H_0+V$ and are therefore almost degenerate in energy.

\begin{proof}

We first prove \eqref{eq:rho-rhoGS<} for $\rho^{\rm GS}$; the case for $\rho^{\rm GS'}$ and the gap statement will follow in the end.


We choose the same $\beta =Mb$ as before, except with the extra assumption that $M$ is even: This is admissible by slightly increasing the constant $\beta_{\rm c}$ compared to Theorem \ref{thm:stab} so that all $\beta>\beta_{\rm c}$ can be written as $Mb$ for even $M$ with a sufficiently large $b$ in \eqref{eq:b=eps}. Comparing to $\frac{1}{\lambda_{\rm max}}\ee^{-\beta H}=\sum_T \rho_T$ with $\rho_T$ defined in \eqref{eq:rhoT=}, the $\cP_\emptyset$ insertion in \eqref{eq:rhoGS=} amounts to forcing the setting trivial syndrome at time $m_*:=\frac{M}{2}+1$:
\begin{equation}
\rho^{\rm GS}
    =\frac{1}{\Xi_{\rm GS}}\sum_{T:S_{m_*}=\emptyset}\rho_T
\end{equation}
where \begin{equation}
    \Xi_{\rm GS}:=\frac{1}{\lambda_{\rm max}}\tr{\ee^{-\beta H}\cP_\emptyset}.
\end{equation}

Let $\OO$ be any Hermitian operator with $\norm{\OO}=1$. \eqref{eq:rho-rhoGS<} is equivalent to bounding \begin{equation}\label{eq:GS-two-copy}
    \tr{\OO\lr{\rho-\rho^{\rm GS}}}
    =\frac{1}{\Xi\cdot\Xi_{\rm GS}}
    \sum_{T,\widetilde{T}\subset\Lambda_{\rm st}:\widetilde S_{m_*}=\emptyset}
    \tr{\bm{\OO}\,\rho_T\otimes\rho_{\widetilde T}}
\end{equation}
where we have used two copies of the system as in Eq.~\eqref{eq:OO=sumT}.
Here $\bm{\OO}:=\OO-\widetilde{\OO}$ where $\widetilde{\OO}$ denotes $\OO$ acting on the second copy. One can verify that \eqref{eq:GS-two-copy} holds by direct computation.

Similar to the proof of Theorem \ref{thm:cor}, we write $\bm{T}=T\sqcup \widetilde{T}$, which has $\ell$-components $\bm{T}^{(p)}$ being either a component of $T$ or of $\widetilde{T}$. Two components $\bm{T}^{(p)},\bm{T}^{(p')}$ neighbor if their projections in one copy of the system satisfy \eqref{eq:dist<minT}. We then group the components into ``polymers'' $\bm{T}_\eta$ based on the neighboring relations as in Section \ref{sec:factorize} (we do not group logical components into one). Since $\OO$ appears in the $t=2$ layer of $\Lambda_{\rm st}$ in \eqref{eq:GS-two-copy}, we define $A\subset \Lambda_{\rm st}$ to be that layer. The symbol $A$ suggests it will play a similar role as region $A$ in the proof of Theorem \ref{thm:cor} on correlation decay. Let \begin{equation}
    \bm{T}_A = \sqcup_{\eta: \bm{T}_\eta \text{ connects with }A} \bm{T}_\eta.
\end{equation}
where ``connects with'' means $\bm{T}_\eta$ is not disconnected from $A$ in the spacetime graph. 

We invoke the following Lemma similar to Lemma \ref{lem:swap2copy} (see the proof in Section \ref{sec:GS-cancel}).

\begin{lem}[Another cancellation property from swapping the two copies]\label{lem:GS-swap}
    If $\bm{T}$ does not contain logical components: \begin{equation}\label{eq:Teta<D}
        \abs{\bm{T}^{(p)}}<\cD
    \end{equation}
    and $\bm{T}_A$ is disconnected from the middle syndrome layer at $m_*$, then
    \begin{equation}\label{eq:GS-swap-cancel}
        \tr{\bm{\OO}\rho_T\otimes\rho_{\widetilde T}}
        +\tr{\bm{\OO}\rho_{T'}\otimes\rho_{\widetilde T'}}=0
    \end{equation}
    where $T',\widetilde{T}'$ is obtained from $T,\widetilde{T}$ by switching the components in $\bm{T}_A$ between the two copies, as in \eqref{eq:T'=T}. 
\end{lem}

For the $\bm{T}$ considered in this Lemma, $\widetilde{T}'$ also satisfies $\widetilde{S}_{m_*}=\emptyset$, so \eqref{eq:GS-swap-cancel} implies the contributions from such $\bm{T}$s in
\eqref{eq:GS-two-copy} cancel in a pairwise fashion. \eqref{eq:GS-two-copy} then becomes \begin{equation}\label{eq:rho-rho=brho}
    \tr{\OO\lr{\rho-\rho^{\rm GS}}}=\tr{\bm{\OO}\bm{\rho}}
\end{equation}
where \begin{align}\label{eq:rho=bad}
    \bm{\rho}
    &:=\frac{1}{\Xi\cdot\Xi_{\rm GS}}\lr{
    \sum_{T,\widetilde T:\widetilde{S}_{m_*}=\emptyset, \cL(\bm{T})\neq \emptyset}
    \rho_T\otimes\rho_{\widetilde T} + \sum_{T,\widetilde T:\widetilde{S}_{m_*}=\emptyset, \cL(\bm{T})= \emptyset,\bm{T}_A\text{ connects }m_*}
    \rho_T\otimes\rho_{\widetilde T}}\nonumber\\
    &=\frac{1}{\Xi\cdot\Xi_{\rm GS}}
    \sum_{T,\widetilde T:\,\widetilde{S}_{m_*}=\emptyset, \exists \text{ bad }\bm{T}_\eta} \rho_T\otimes\rho_{\widetilde T}
\end{align}
comes from two types of $(T,\widetilde{T})$: (\emph{1}) There are $\ge 1$ logical components $\mathcal L(\bm T):=\{\bm{T}^{(p)}: \abs{\bm{T}^{(p)}}\ge \cD\}$ of $\bm{T}$; (\emph{2}) there is no logical component $\mathcal L(\bm T)=\emptyset$, but $\bm T_A$ connects the operator layer $A$ to the middle syndrome layer at $m_*$. The latter corresponds to the expectation value of $\OO$ changing due to the presence of excitations faraway in time direction, while the former corresponds to off-diagonal matrix elements between different ground states. In \eqref{eq:rho=bad}, we combined the two cases into one: there exists a ``\textbf{bad}'' polymer $\bm{T}_\eta$ which is either a logical one or one that touches both layers $A$ and the $m_*$-th syndrome layer. One can verify that the two lines of \eqref{eq:rho=bad} are equivalent. Crucially, any bad polymer $\bm{U}$ satisfies \begin{equation}\label{eq:U>DM}
    \abs{\bm{U}}\ge \min\lr{\cD, \frac{M-2}{2(2f+1)}}.
\end{equation}

Let $\bm{\mathcal{B}}(\bm T)$ be the set of bad polymers of $\bm T$, and let $\bm{\mathcal{B}}$ be the set of all bad polymers. The indicator function that selects $\bm{T}$ in \eqref{eq:rho=bad} is then
\begin{equation}\label{eq:GS-bad-IE}
    \mathbf 1_{\{\exists \text{ bad } \bm{T}_\eta\}}
    =\sum_{\emptyset\ne\bm{\cU}\subset\bm{\mathcal{B}}(\bm T)}
    (-1)^{|\bm{\cU}|+1}
\end{equation}
similar to \eqref{eq:sumU=01}, where we have used $\sum_{k=1}^n(-1)^k{n \choose k}=-1$ ($n\ge 1$). \eqref{eq:rho=bad} then becomes \begin{equation}\label{eq:brho=}
    \bm{\rho}=\frac{1}{\Xi\cdot\Xi_{\rm GS}}\sum_{\bm{\cU}\subset \bm{\mathcal{B}}:\,\bm{\cU}\neq \emptyset}(-1)^{|\bm{\cU}|+1}
    \rho_{\widetilde{U};\,U}\otimes \rho_{U,m_*;\,\widetilde{U}}
\end{equation}
where $U,\widetilde{U}\subset \Lambda_{\rm st}$ are parts of $\bm{\cU}$ in the two copies, and \begin{equation}
    \rho_{\widetilde{U};\,U}=\sum_{T:\text{ admits } \bm{\cU}} \rho_T,\qquad \rho_{U,m_*;\widetilde{U}}=\sum_{\widetilde T: \widetilde{S}_{m_*}=\emptyset, \text{ admits } \bm{\cU}} \rho_{\widetilde T}.
\end{equation}
Here ``$T\text{ admits } \bm{\cU}$'' ha a similar meaning as in \eqref{eq:rhoTA=}: $T$ contains $U$, and the rest components $T\setminus U$ do not neighbor with $\bm{\cU}$. The only two differences comparing to \eqref{eq:rhoTA=} are that (\emph{1}) $\bm{\cU}$ can contain multiple polymers, and (\emph{2}) $\widetilde{T}$ should avoid layer $m_*$ besides bot being neighboring with $U$.

Despite the differences, Lemma \ref{lem:1norm} and its direct implication \eqref{eq:rhoTA<2} generalize here:
\begin{equation}\label{eq:rhoU<2}
    \norm{\rho_{\widetilde{U};\,U}}_1
    \le \Xi\,\epsilon^{\frac{1}{4}|U|}c_2^{|\bm{U}|},\qquad \norm{\rho_{U,m_*;\,\widetilde{U}}}_1
    \le \Xi_{\rm GS}\,\epsilon^{\frac{1}{4}|\widetilde{U}|}c_2^{|\bm{U}|}
\end{equation}
where $\bm{U}\subset \Lambda_{\rm st}^{\otimes 2}$ is the combined spacetime support of $U,\widetilde{U}$ with $|\bm{U}|=|U|+|\widetilde{U}|$. The reason is that in the proof of Lemma \ref{lem:1norm}, it does not matter whether $\bm{U}$ is one polymer or not. Furthermore, the $\cP_\emptyset$ insertion in $\rho_{U,m_*;\widetilde{U}}$ makes the corresponding sum over $T^\circ$ in \eqref{eq:rhoT=expand} separate for layers above and below $m_*$, so \begin{align}
    \norm{\rho_{U,m_*;\widetilde{U}}}_1&=\norm{\rho_{U,m_*;\widetilde{U}}^{\text{above}} \cdot\cP_\emptyset \cdot \rho_{U,m_*;\widetilde{U}}^{\text{below}}}_1 \nonumber\\
    &\le \norm{\rho_{U,m_*;\widetilde{U}}^{\text{above}} \cdot\cP_\emptyset}_2 \norm{\cP_\emptyset\cdot \rho_{U,m_*;\widetilde{U}}^{\text{below}} }_2 \mytag{\text{H\"{o}lder's inequality}}\\
    &= \mlr{\tr{\lr{\rho_{U,m_*;\widetilde{U}}^{\text{above}}}^\dagger\rho_{U,m_*;\widetilde{U}}^{\text{above}} \cdot\cP_\emptyset}\cdot \tr{\rho_{U,m_*;\widetilde{U}}^{\text{below}}\lr{\rho_{U,m_*;\widetilde{U}}^{\text{below}}}^\dagger \cdot\cP_\emptyset} }^{\frac{1}{2}}
\end{align}
can be bounded by investigating the convergent cluster expansion for polymer-model partition function $\Xi_{\rm GS}=\frac{1}{\lambda_{\rm max}}\tr{\ee^{-\beta H}\cP_\emptyset}$, where $\frac{1}{\lambda_{\rm max}}\tr{\lr{\rho_{U,m_*;\widetilde{U}}^{\text{above}}}^\dagger\rho_{U,m_*;\widetilde{U}}^{\text{above}} \cdot\cP_\emptyset}$ for example corresponds to the ``probability'' that certain polymers are prescribed to occur/be avoided. We leave as an exercise for the readers that following the proof of Lemma \ref{lem:1norm} then bounds $\abs{\Xi_{\rm above}/\Xi_{\rm GS}}$ and leads to \eqref{eq:rhoU<2}.

Plugging \eqref{eq:rhoU<2} into \eqref{eq:brho=}, \begin{align}
    \norm{\bm{\rho}}_1 &\le \sum_{\bm{\cU}\subset \bm{\mathcal{B}}:\,\bm{\cU}\neq \emptyset} (c_2^2 \epsilon^{\frac{1}{4}})^{|\bm{U}|} \nonumber\\
    &\le {\prod_{\bm{U}\in \bm{\mathcal{B}}}\lr{1+(c_2^2 \epsilon^{\frac{1}{4}})^{|\bm{U}|}} -1} \hspace{20em}\mytag{\text{overcounting ordered subsets}}\\
    &\le {\exp\lr{\sum_{\bm{U}\in \bm{\mathcal{B}}}(c_2^2 \epsilon^{\frac{1}{4}})^{|\bm{U}|}} -1} \mytag{1+x\le \ee^x}\\
    &\le {\exp\lr{2|\Lambda_{\rm st}|\max_x\sum_{\bm{U}\in \bm{\mathcal{B}}:\bm{U}\ni x}(c_2^2 \epsilon^{\frac{1}{4}})^{|\bm{U}|}} -1} \mytag{\text{pinning a given spacetime vertex }x} \\
    &\le {\exp\lr{2|\Lambda_{\rm st}|(c_4\epsilon)^{\frac{1}{4}\min\lr{\cD, \frac{M-2}{2(2f+1)}}}} -1} \label{eq:brho<}
\end{align}
using the fact that bad polymers are large \eqref{eq:U>DM},
where constant $c_4$ is determined by $c_2,d,\ell,f$. Since both $\epsilon^\cD$ and $\epsilon^M=\ee^{-\Delta \beta}$ can be made smaller than any fixed power of $\abs{\Lambda_{\rm st}}^{-1}=\Omega(N^{-1-c_\beta})$ by choosing a sufficiently large constant $c'_\beta$ in \eqref{eq:beta>logN}, the exponent $2\abs{\Lambda_{\rm st}}\cdots$ in \eqref{eq:brho<} can be made exponentially small in $\min(\cD,\beta)$ to yield \begin{equation}
    \norm{\bm{\rho}}_1 \le \frac{1}{2} \ee^{-c_{\rm GS}\min(\cD,\beta)}
\end{equation}
for a constant $c_{\rm GS}>0$. \eqref{eq:rho-rhoGS<} then follows from \eqref{eq:rho-rho=brho} and $\norm{\bm{\OO}}\le 2$.

We next prove the second part of \eqref{eq:rho-rhoGS<}, involving the state $\rho^{\rm GS'}$. To do so, we use the fact that $\rho^{\rm GS'}$ is the closest maximally mixed rank-$\lambda_{\rm max}$ state to $\rho$ in trace distance, because Mirsky's eigenvalue
inequality \cite{eigenvalue_distance60} (see also Eq.(1) in \cite{eigenvalue_distance86}) implies that \begin{equation}
    \norm{\rho-\rho''}_1\ge \sum_{\lambda\ge 1}|p_\lambda-p''_\lambda|=\sum_{\lambda= 1}^{\lambda_{\rm max}}\abs{p_\lambda-\frac{1}{\lambda_{\rm max}}} + \sum_{\lambda>\lambda_{\rm max}}p_\lambda=\norm{\rho-\rho^{\mathrm{GS}'}}_1
\end{equation}
where $p_\lambda,p''_\lambda$ are the eigenvalues of $\rho,\rho''$ in decreasing order, and we have assumed $p''_\lambda=\frac{1}{\lambda_{\rm max}}$ for $\lambda\le \lambda_{\rm max}$ and $p''_\lambda=0$ for $\lambda>\lambda_{\rm max}$. Thus, finding any other maximally mixed state with the same rank that is sufficiently close to $\rho$ will be sufficient to prove the desired statement. We now show how to do this.

For any normalized $\ket{\phi}\in\cP_\emptyset$, the quantity
\begin{equation}
    \Xi_{\rm GS}(\phi):=\bra{\phi}\ee^{-\beta H}\ket{\phi}
\end{equation}
can be expanded as the polymer model partition function in Section \ref{sec:stabilizer}, where the only differences are that (\emph{1}) polymers with $S_1\neq \emptyset$ are deleted; (\emph{2}) the logical-polymer weight $w(T_{\rm L})$ is changed and depends on which state $\ket{\phi}$ we picked. In fact, this is just a special case of \eqref{eq:eAl=}. There we have obtained that the non-logical polymer weights are unchanged and do not depend on $\ket{\phi}$. Combining Corollary \ref{cor:CE} and Lemma \ref{lem:logical_polymer}, the logical-polymer contribution to $\log \Xi_{\rm GS}(\phi)$ is exponentially small in $\cD$ so that 
\begin{equation}\label{eq:logXiGSphiphi<}
    \abs{\log\bra{\phi}\ee^{-\beta H}\ket{\phi}-\log\bra{\phi'}\ee^{-\beta H}\ket{\phi'}}
    \le \ee^{-c_5\cD}
\end{equation}
for some constant $c_5>0$, where $\phi'$ is any other normalized state in $\cP_\emptyset$.

Consider the positive-definite operator
\begin{equation}
    K:=\cP_\emptyset\ee^{-\beta H}\cP_\emptyset
\end{equation}
on $\cP_\emptyset$, and let $\mu_1,\ldots,\mu_{\lambda_{\rm max}}$ be its eigenvalues. By construction, the eigenvectors of $K$ are those of $H_0$ and applying \eqref{eq:logXiGSphiphi<} to them shows that the ratio between any two $\mu_\lambda$s is between $\ee^{-\ee^{-c_5\cD}}$ and $\ee^{\ee^{-c_5\cD}}$. Hence, for sufficiently large $N$,
\begin{align}
    \norm{\frac{K}{\tr{K}}-\frac{1}{\lambda_{\rm max}}\cP_\emptyset}_1
    &=\sum_{\lambda=1}^{\lambda_{\rm max}}
    \abs{\frac{\mu_\lambda}{\sum_{\lambda'}\mu_{\lambda'}}-\frac{1}{\lambda_{\rm max}}} \le \ee^{\ee^{-c_5\cD}}-1
    \le 2\ee^{-c_5\cD}. \label{eq:K-mixed<}
\end{align}
$K$ is related to $\rho^{\rm GS}$ by a unitary transformation $W$ \begin{equation}
    \rho^{\rm GS}=W\frac{K}{\tr{K}}W^\dagger,
\end{equation}
as one can verify by $K=A^\dagger A,\rho^{\rm GS}\propto AA^\dagger$ and the singular value decomposition of $A=\ee^{-\frac{\beta}{2}H}\cP_\emptyset$. \eqref{eq:K-mixed<} then gives
\begin{equation}\label{eq:rhoGS-mixed<}
    \norm{\rho^{\rm GS}-\frac{1}{\lambda_{\rm max}}W\cP_\emptyset W^\dagger}_1
    \le 2\ee^{-c_5\cD}
\end{equation}
where $W\cP_\emptyset W^\dagger$ is a rank-$\lambda_{\rm max}$ projector. 

Combining \eqref{eq:rhoGS-mixed<} with the first equation in \eqref{eq:rho-rhoGS<}, which we already established, yields \begin{equation}\label{eq:rho-mixed<}
    \norm{\rho-\frac{1}{\lambda_{\rm max}}W\cP_\emptyset W^\dagger}_1
    \le \ee^{-c_{\rm GS} \min(\cD,\beta)}+ 2\ee^{-c_5\cD} \le \ee^{-c'_{\rm GS} \min(\cD,\beta)}
\end{equation}
from the triangle inequality, where we have introduced a slightly smaller constant $c'_{\rm GS}>0$. This implies that $\rho$ is close to a maximally mixed state in a $\lambda_{\rm max}$-dimensional subspace, which is what we wanted: since $\rho^{\rm GS'}$ must be at least as close to $\rho$, \eqref{eq:rho-mixed<} then implies \eqref{eq:rho-rhoGS<} by relabeling the constant $c_{\rm GS}$.

We finally extract the gap at $\beta=\cD$, which satisfies \eqref{eq:beta>logN} as assumed in \eqref{eq:D>logN}. The fact that $\rho$ can be approximated by a rank-$\lambda_{\rm max}$ state \eqref{eq:rho-rhoGS<} implies
\begin{equation}\label{eq:plambda<}
    p_{\lambda_{\rm max}+1}\le \sum_{\lambda>\lambda_{\rm max}} p_\lambda
    =\min_{\rho'\ge 0:\,\mathrm{rank}(\rho')\le \lambda_{\rm max}}\norm{\rho-\rho'}_1
    \le\norm{\rho-\rho^{\rm GS}}_1
    \le \ee^{-c_{\rm GS}\beta}
\end{equation}
where $p_\lambda\propto \ee^{-\beta E_\lambda}$ is the $\lambda$-th largest eigenvalue of $\rho$.
On the other hand, since $\rho$ and $\rho^{\rm GS'}$ are diagonal in the same energy eigenbasis, \eqref{eq:rho-rhoGS<} gives
\begin{equation}\label{eq:plambdamax>}
    p_{\lambda_{\rm max}}
    \ge \frac{1}{\lambda_{\rm max}}-\norm{\rho-\rho^{\rm GS'}}_1
    \ge \frac{1}{\lambda_{\rm max}}-\ee^{-c_{\rm GS}\cD}
    \ge \frac{1}{2\lambda_{\rm max}},
\end{equation}
where the last inequality follows from \eqref{eq:D>logNlambda}.

Combining \eqref{eq:plambda<} with \eqref{eq:plambdamax>},
\begin{equation}
    \ee^{\beta\lr{E_{\lambda_{\rm max}+1}-E_{\lambda_{\rm max}}}}
    =\frac{p_{\lambda_{\rm max}}}{p_{\lambda_{\rm max}+1}}
    \ge \frac{1}{2\lambda_{\rm max}}\ee^{c_{\rm GS}\beta}
    \ge \ee^{\frac{1}{2}c_{\rm GS}\beta},
\end{equation}
using $\beta=\cD$ and \eqref{eq:D>logNlambda}. Taking the logarithm proves a spectral gap $\ge \frac{1}{2}c_{\rm GS}$.

\end{proof}

\subsection{Proof of a cancellation lemma}\label{sec:GS-cancel}

\begin{proof}[Proof of Lemma \ref{lem:GS-swap}]
    The proof is almost the same as that of Lemma \ref{lem:swap2copy}, so here we only sketch how that proof can be accommodated. 
    
    Like \eqref{eq:OO=tOO}, here it suffices to show \begin{equation}\label{eq:O=tO}
        \tr{\OO\rho_T\otimes\rho_{\widetilde T}} = \tr{\widetilde{\OO}\rho_{T'}\otimes\rho_{\widetilde{T}'}}
    \end{equation}
    which boils down to four quantities $\tr{\OO \rho_T},\tr{\rho_{\widetilde{T}}},\tr{\widetilde{\OO} \rho_{\widetilde{T}'}},\tr{\rho_{T'}}$; the $\OO\leftrightarrow \widetilde{\OO}$ version of \eqref{eq:O=tO} would then follow from the two-copy symmetry.
    
    First, similar to \eqref{eq:OAOC=} one can follow the computation steps in the proof of Theorem \ref{thm:stab} to show \begin{equation}\label{eq:OrhoT=}
        \tr{\OO \rho_T} = \mathsf{A}_{T_A;\OO} \cdot \mathsf{A}_{T_{\rm far}}
    \end{equation}
    where $\mathsf{A}_{T_A;\OO}$ ($\mathsf{A}_{T_{\rm far}}$) is determined by $T_A,\OO$ ($T_{\rm far}$) alone. The only difference comparing to the previous proofs is that here the support $A$ of $\OO$ is not included in $T$, so when moving Paulis (as in Section \ref{sec:move_pauli}) for a component touching $A$, we move them to the timeslice $A$ after which we do not immediately compute them into a scalar. Only when all other components are computed, we finally compute the whole remaining quantum insertion on $A$ including $\OO$ into a scalar determined by $T_A$ alone. This is possible because (\emph{1}) all other components are not logical by the hypothesis of Lemma \ref{lem:GS-swap} so are removable beforehand, (\emph{2}) there are no components wrapping around the time-axis because $\bm{T}_A$ does not wrap around, so error Paulis of all other components are moved without crossing layer $A$: The fact that the Paulis at layer $A$ are not removed as timely as in Section \ref{sec:stabilizer} then has no effect on the final computed scalar. This leads to \eqref{eq:OrhoT=}.

    Factorization of \eqref{eq:OrhoT=} into $T_A$ and $T_{\rm far}$ then generalizes to the other three quantities involved in \eqref{eq:O=tO} similar to \eqref{eq:3tr=}, where the same $\mathsf{A}_{T_A;\OO}$ for example appears as a factor in $\tr{\widetilde{\OO} \rho_{\widetilde{T}'}}$. Combining those factorization properties lead to \eqref{eq:O=tO}, and furthermore the cancellation identity in Lemma \ref{lem:GS-swap}.
\end{proof}

\section{Stable mixed-state phases}\label{sec:circuit}

In Sec.~\ref{sec:memory} we showed one notion of phase stability, i.e. that the state is robustly supported, up to some negligible corrections, in distinct, non-overlapping logical sectors (see Theorem \ref{thm:bottle_stab} in particular), which also implied, via the bottleneck theorem~\ref{thm:bottleneck}, that these systems function as a finite temperature passive classical / quantum memory that is robust to the perturbations we added to $H$. We now return to the other notions of thermal state stability foreshadowed in the introduction, namely the analyticity of the free energy and the possibility of connecting different states via two-way quasi-local quantum channels. We will show that both of these properties follow from the general cluster expansion result established in Theorem~\ref{thm:stab}, with certain additional assumptions in the latter case.

\subsection{Analyticity of the free energy}\label{sec:analyticity}

\begin{thm}[Analyticity of free energy]\label{cor:analytic}
    In the setting of Theorem \ref{thm:main} where we now allow $V$ to be non-Hermitian\footnote{It still has local norm \eqref{eq:V=eps} that is smaller than the constant $v_{\rm c}$ in Theorem \ref{thm:main}.}, the partition function cannot vanish: \begin{equation}\label{eq:zero_free}
        \abs{\mathrm{Re}\mlr{\log\tr{\ee^{-\beta H}}}} \le c_{\rm zero}\beta N+\log \lambda_{\rm max}
    \end{equation}
    where $c_{\rm zero}$ is a constant determined by the constants in Theorem \ref{thm:main}.
    
    Furthermore, consider a family of possibly non-Hermitian Hamiltonians $H(s)=H_0+V(s)$ satisfying the conditions in Theorem \ref{thm:main} (where the constants like $v_{\rm c}$ do not depend on $s$) parametrized by a complex number $s$ with $|s|< 1$, such that $H(0)$ is Hermitian and $H(s)$ is an operator-valued holomorphic function in the unit disk. Then there is a branch choice for the logarithm such that $\log \tr{\ee^{-\beta H(0)}}$ is real, and $\log \tr{\ee^{-\beta H(s)}}$ is an analytic function of $s$ in the unit disk.
    
\end{thm}

Since the system's Hilbert space is finite dimensional, an operator-valued holomorphic function $H(s)$ is simply a matrix whose matrix elements are all analytic in $s$. As an example of the analyticity result, consider  $H(s)=H_0+V+s V'$ where Hermitian $V,V'$ both have local norms $v_\kappa,v'_\kappa\le \frac{1}{2} v_{\rm c}$. Then $H(s)$ satisfies the conditions and the free energy is analytic at $s=0$ with convergence radius $\ge 1$. Crucially, the convergence radius is independent of $N$, so that complex zeros of the partition function (Lee-Yang zeros) cannot approach the real axis of $s$ by enlarging the system size. At constant $\beta$, choosing $V'=\alpha(H_0+V)$ for a small constant $\alpha$ also implies analyticity of the free energy with respect to inverse temperature $\beta$, excluding Fisher zeros. Thus, Theorem~\ref{cor:analytic} shows that within the low-temperature, weak-perturbation regime covered by Theorem~\ref{thm:stab}, there can be no phase transitions in the traditional sense of the free energy becoming non-analytic in the thermodynamic limit.  

\begin{proof}
The proof of Theorem \ref{thm:main} (and Theorem \ref{thm:stab}) does not rely on the Hermiticity of $V$, as one can verify in its proof, because $V$ only appears in $\lr{\ee^{bH_0}\ee^{-bH}}_R$ and we only used its norm bound \eqref{eq:eR<}, which we assume holds also for the non-Hermitian $V$ we consider. The convergent cluster expansion then defines $\log \Xi$ for one branch of the logarithm, and we can apply Corollary \ref{cor:CE} to get \begin{align}
    \abs{\log \Xi} \le \sum_{\text{cluster }\CC} \abs{\Psi_{\ge 0}(\CC)} &\le \sum_{\gamma \in \Gamma} \abs{w(\gamma)} \ee^{a|\gamma|} \nonumber\\
    &\le \sum_{x\in \Lambda_{\rm st}} \sum_{\gamma \in \Gamma: x\in\gamma} \epsilon^{\frac{1}{2}|\gamma|} \mytag{\text{Using \eqref{eq:weight<eps}}}\\
    &\le \frac{1}{2}\abs{\Lambda_{\rm st}} \le c_{\rm zero}\beta N \label{eq:logXi<}
\end{align}
with constant $c_{\rm zero}$, where we have used $\epsilon$ is sufficiently small as assumed in Theorem \ref{thm:main}. Since $\tr{\ee^{-\beta H}}=\lambda_{\rm max}\Xi$, \eqref{eq:logXi<} implies \eqref{eq:zero_free}, where the real part of $\log$ does not care about the branch of the logarithm. In particular, $\Xi$ does not vanish.

For the analyticity statement, first observe that the partition function $\mathcal{Z}(s):=\tr{\ee^{-\beta H(s)}}$ is analytic in the unit disk, because the Taylor expansion of $\ee^{-\beta H(s)}$ is uniformly convergent, and $H(s)$ is holomorphic. We then apply a standard result in complex analysis (see, e.g. Corollary 6.17 in \cite{Conway_complex}): If $\mathcal{Z}(s)$ is an analytic function in a simply connected region with no zeros, $\mathcal{Z}(s)\neq 0$, then there exists an analytic function $f(s)$ in the same region such that $\mathcal{Z}(s)=\ee^{f(s)}$, and that $f(s_0)=\log \mathcal{Z}(s_0)$ for any $s_0$ in the region and any chosen branch for $\log \mathcal{Z}(s_0)$. This directly implies the statement in Theorem \ref{cor:analytic} because the unit disk is simply connected and $\mathcal{Z}(s)$ is free of zeros as proven above; we then choose $s_0=0$ and the branch of $\log \mathcal{Z}(0)$ to be real.

\end{proof}

\subsection{Low-depth circuit connectivity in finite spatial dimensions}\label{sec:circuit_connect}
\begin{thm}[Channel-circuit connectivity within the phase]\label{cor:circuit}
    In the setting of Theorem \ref{thm:stab}, assume the following extra conditions: \begin{enumerate}
        \item The system graph $G$ is finite-dimensional in the sense that the qubits live on vertices of a $D$-dimensional square lattice, and all checks $Q_u$ act on a local region containing $\le d$ qubits. 
    \item \begin{equation}\label{eq:D>1.01}
        \cD \ge (\log N)^{2D+0.01}.
    \end{equation}
    \end{enumerate}  
    Then there exists a constant $c_{\rm cir}$ such that at sufficiently large $N$, for any inverse-polynomially small error $\epsilon_{\rm circ}>0$ with \begin{equation}
        \frac{1}{\epsilon_{\rm circ}} =\order(\poly{N}),
    \end{equation}
    there exists a $2\epsilon_{\rm circ}$-locally reversible channel circuit $\mathsf{C}$ with range \begin{equation}\label{eq:rangeC}
        \mathrm{rng}\mathsf{C} \le \lr{\log \frac{N}{\epsilon_{\rm circ}}}^{c_{\rm cir}}
    \end{equation}
    such that \begin{equation}\label{eq:rho-Crho0<}
        \norm{\rho - \mathsf{C}\mlr{\rho_0^{\rm GS}}}_1 \le \epsilon_{\rm circ}.
    \end{equation}
    Here $\rho_0^{\rm GS}:=\frac{1}{\lambda_{\rm max}} \cP_\emptyset$ is the maximally mixed state in the ground state subspace of $H_0$.
\end{thm}

The constant $0.01$ in \eqref{eq:D>1.01} is chosen for conventiance and could be changed to any constant $>0$.
We refer to \cite{thermal_circuit26} for the precise definition of locally reversible channel circuits. Roughly speaking, \eqref{eq:rangeC} means each gate in $\mathsf{C}$ acts on $\mathrm{polylog}(N)$ nearby qubits, and the circuit depth is $\mathrm{polylog}(N)$. $\mathsf{C}$ being locally reversible and \eqref{eq:rho-Crho0<} imply preparing states in the other direction is also true:
\begin{equation}\label{eq:rho0-Crho<}
    \norm{\rho_0^{\rm GS} - \widetilde{\mathsf{C}}[\rho]}_1 \le \widetilde{\epsilon}_{\rm cir}
\end{equation}
where $\widetilde{\mathsf{C}}$ is a different circuit with the same range as $\mathsf{C}$, and $\widetilde{\epsilon}_{\rm cir}$ is only slightly larger than $\epsilon_{\rm circ}$. Using $\rho_0^{\rm GS}$ as an intermediary state, \eqref{eq:rho-Crho0<}, \eqref{eq:rho0-Crho<} then implies that any two states $\rho,\rho'$ in the regime considered can be connected by a locally reversible low-depth channel circuit.

\begin{proof}
It suffices to prove the statement for not-too-low temperatures:
\begin{equation}\label{eq:rho-Crho0'<}
    \norm{\rho - \mathsf{C}\mlr{\rho_0}}_1 \le \frac{1}{2}\epsilon_{\rm circ}
\end{equation}
where $\rho_0\propto \ee^{-\beta_* H_0}$ and $\rho$ is restricted to the temperature range
\begin{equation}\label{eq:beta*=logN}
    \beta\le \beta_*=c_\beta''\cdot \log\frac{N}{\epsilon_{\rm circ}} = \order(\log N)
\end{equation}
for a sufficiently large constant $c_\beta''$.
The reason is that for a given Hamiltonian $H$, states at lower temperature $\beta'\ge \beta_*$ are almost the same; i.e. if we denote  $\rho'\propto \ee^{-\beta' H}$and $\rho_*\propto \ee^{-\beta_* H}$ then
\begin{equation}
    \norm{\rho_0-\rho_0^{\rm GS}}_1\le \frac{1}{8}\epsilon_{\rm circ},\qquad \norm{\rho'-\rho_*}_1\le \frac{1}{4}\epsilon_{\rm circ}
\end{equation}
using \eqref{eq:rho-rhoGS<} and $\beta_*\ge c_\beta'\log N$ together with $\beta<\beta_*<\cD$ from \eqref{eq:D>1.01}. Here we used $\norm{\rho'-\rho_*}_1\le\norm{\rho'-\rho^{\rm GS'}}_1+ \norm{\rho_*-\rho^{\rm GS'}}_1$ where $\rho^{\rm GS'}$ defined in \eqref{eq:rhoGS=} does not depend on temperature. \eqref{eq:rho-Crho0'<} at $\rho=\rho_*$ then implies \begin{equation}
    \norm{\rho' - \mathsf{C}\mlr{\rho_0^{\rm GS}}}_1 \le \norm{\rho' -\rho_*}_1 +\norm{\rho_*-\mathsf{C}\mlr{\rho_0}}_1 + \norm{\mathsf{C}\mlr{\rho_0}-\mathsf{C}\mlr{\rho_0^{\rm GS}}}_1\le \epsilon_{\rm circ}
\end{equation} 

from triangle and data-processing inequalities. So in the rest of the proof we focus on proving \eqref{eq:rho-Crho0'<} for range \eqref{eq:beta*=logN}.

Our approach is to follow the results established in \cite{thermal_circuit26}, which proves the existence of quasi-local channel circuits from a decay of correlations. We have already shown that correlations decay exponentially in Sec.~\ref{sec:corr}. However, we have deal with two complications: (\emph{1})
The Hamiltonian here is in general quasi-local (due to the perturbation $V$) while \cite{thermal_circuit26} only considers strictly local ones. (\emph{2}) Our correlation decay in Eq.~\eqref{eq:cor_decay} requires the distance of the two regions is large not only in absolute terms, but also relative to the size of the smaller region: $\mathrm{dist}(A,C)\gtrsim |A|$. We will now address each of these in turn.

The quasi-locality difference can be addressed by considering a truncated Hamiltonian $H_{\rm tr}=H-V_{>R}$ where
\begin{equation}
    V_{>R}:=\sum_{F:\,|F|> R}V_F,\qquad R=\log\frac{N}{\epsilon_{\rm circ}}
\end{equation}
so that the thermal state $\rho_{\rm tr}:=\frac{\ee^{-\beta H_{\rm tr}}}{\tr{\ee^{-\beta H_{\rm tr}}}}$ is almost unchanged: \begin{align}
    \norm{\rho - \rho_{\rm tr}}_1 &\le \int^1_0 \dd s \norm{\frac{\dd}{\dd s}\rho(s)}_1 \mytag{\rho(s):=\frac{\ee^{-\beta (H-sV_{>R})}}{\tr{\ee^{-\beta (H-sV_{>R})}}}}\\
    &\le \max_{s\in[0,1]}\norm{\int^1_0 \dd t\,\rho(s)^{1-t}\beta\mlr{ V_{>R}- \tr{V_{>R}\rho(s)}}\rho(s)^t}_1 \hspace{10em}\mytag{\text{Duhamel identity}} \\
    &\le \beta \max_{s,t\in[0,1]}\norm{\rho(s)^{1-t}}_{\frac{1}{1-t}} \norm{ V_{>R}- \tr{V_{>R}\rho(s)}}\norm{\rho(s)^t}_{\frac{1}{t}} \mytag{\text{H\"{o}lder's inequality}}\\
    &\le 2\beta \norm{V_{>R}} \mytag{\norm{\rho(s)^t}_{\frac{1}{t}}=\tr{\rho(s)}=1}\\
    &\le 2\beta_* |\Lambda| v_\kappa \ee^{-\kappa R} \mytag{\text{Using \eqref{eq:V=eps} and Markov's inequality}}\\
    &\le \frac{1}{8}\epsilon_{\rm circ} \label{eq:rho-rhotr}
\end{align}
using the sufficiently large constant $\kappa$. So without loss of generality, it suffices to prove \begin{equation}\label{eq:rho-Crho0''<}
    \norm{\rho - \mathsf{C}\mlr{\rho_0}}_1 \le \frac{3}{8}\epsilon_{\rm circ}
\end{equation}
 
where Hamiltonian $H$ is restricted to only contain terms with support $|F|\le R$. 

Using now the truncated, strictly finite-range Hamiltonian, along with finite dimensionality, there exist a set of $\le N$ diameter-$2R$ balls $\{\widetilde{A}_\mu\subset \Lambda\}$ such that each $H$-term is contained in at least one ball, and the set can be separated to $\order(l^D)$ groups where balls in each group are of distance at least $lR$ to each other. Here $l$ is a $\mathrm{polylog}(N)$ factor that we will choose shortly (in Eq. \eqref{eq:l=polylog} below). See Fig.~\ref{fig:circuit}(a) for an illustration of the geometry. 

We then follow the proof in \cite{thermal_circuit26} and point out how to accommodate the second difference on our weaker correlation decay mentioned above. The proof in \cite{thermal_circuit26} works by first constructing a channel circuit $\mathsf{C}_1$ approximately mapping $\rho_0\rightarrow \rho_1$, where $\rho_1$ is $\rho$ where only terms in $\beta H$ supported in the first group of $\widetilde{A}_\mu$ balls are updated . In other words, only $V_F$ supported in those balls are turned on, and the inverse-temperature coefficients in front of the $H_0$ terms in the balls are tuned from $\beta_*$ to $\beta$. One then finds a circuit $\mathsf{C}_2$ mapping $\rho_1\rightarrow \rho_2$ that further updates the second group of balls, and so on. The final circuit $\mathsf{C}=\cdots \circ \mathsf{C}_2\circ \mathsf{C}_1$ then has $\order(l^D)$ depth, and it suffices to focus on $\mathsf{C}_1$ at depth-$1$ because the other depths are constructed in the same way. In particular, the partially updated $\beta H$ during the procedure still satisfies the same conditions as in Theorem \ref{thm:stab}. Since the balls $\widetilde{A}_\mu$ in the first group are sufficiently far from each other, we first consider updating only one ball $\widetilde{A}$ that changes $\beta_* H_0$ to $\beta_* H_0+h_{\widetilde{A}}$. 

\begin{figure}
    \centering
    \includegraphics[width=0.8\linewidth]{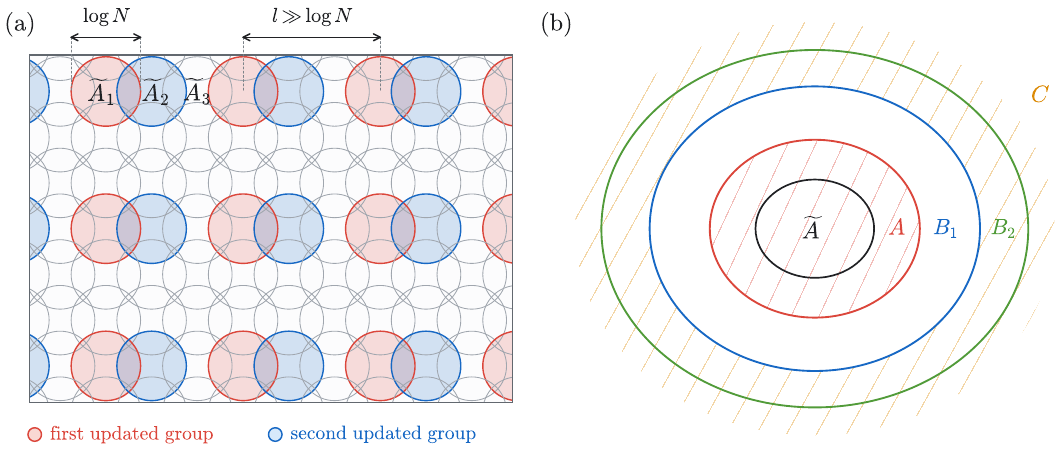}
    \caption{(a) We cover the system into a set of diameter-$2R$ balls and update their Hamiltonians terms in groups. (b) A channel acting on $AB_1B_2$ updates Hamiltonian terms in ball $\widetilde{A}$.}
    \label{fig:circuit}
\end{figure}

As in \cite{thermal_circuit26}, the proof needs several enlarged regions as shown in Fig.~\ref{fig:circuit}(b), where $A$ is everything within distance $\le l_A$ to $\widetilde{A}$ including $\widetilde{A}$ itself, $B_1$ is everything within distance $\le l_{B_1}$ to $A$ excluding $A$, $B_2$ is everything within distance $\le l_{B_2}$ to $B_1$ excluding $AB_1:=A\sqcup B_1$ (throughout the rest of this proof we use such shorthand notations to denote unions of sets), and $C$ is everything outside $B_1$ including $B_2$. Lemma 1 in \cite{thermal_circuit26} (adapted there from \cite{cor_LPPL25}) controls the change in the reduced density matrix in $C$ when turning on $V_{\widetilde{A}}$ (this property is known as ``local perturbation perturbs locally''): \begin{equation}\label{eq:LPPL}
    \norm{\rho_C(1)-\rho_C(0)}_1 \le \norm{h_{\widetilde{A}}} \lr{\max_{s\in[0,1]}\mathrm{Cov}_{\rho(s)}(A,C) + 6 \abs{\widetilde{A}} \ee^{-\frac{l_A}{c_{\rm LRB}\beta_*}} }
\end{equation}
where $\mathrm{Cov}_{\rho(s)}(A,C)$ denotes the left hand side of \eqref{eq:cor_decay} maximized over $\OO_A,\OO_C$ in the perturbation algebra with $\norm{\OO_A}=\norm{\OO_C}=1$, in the state $\rho(s)\propto \ee^{-\beta_* H_0-sh_{\widetilde{A}}}$, whose reduced density matrix is $\rho_C(s)$.   Here we have used the fact that the Lieb-Robinson velocity of the rescaled Hamiltonian $\beta H$ is bounded by $c_{\rm LRB}\beta_*$ for some constant $c_{\rm LRB}>0$ using \eqref{eq:beta*=logN}. To make \begin{equation}\label{eq:rhoC1-}
    \norm{\rho_C(1)-\rho_C(0)}_1 \le \frac{\epsilon_{\rm circ}}{8N}
\end{equation}
small, it suffices to choose \begin{equation}\label{eq:lAlB1=}
    l_A = c_A\lr{\log \frac{N}{\epsilon_{\rm circ}}}^2,\qquad l_{B_1} = c_{B_1} l_A^D
\end{equation}
for sufficiently large constants $c_A,c_{B_1}$. The reason is that (\emph{1}) $\norm{h_{\widetilde{A}}}\le \beta_* \order(R^D)=\order(\mathrm{polylog}N)$ and $\abs{\widetilde{A}}=\order(\mathrm{polylog}N)$ are subdominant in Eq.~\eqref{eq:LPPL}; (\emph{2}) $l_A/\beta_*$ is sufficiently large constant times $\log \frac{N}{\epsilon_{\rm circ}}$; (\emph{3}) The geometry and Eq.~\eqref{eq:D>1.01} satisfy the conditions in Theorem \ref{thm:cor}, so the $\mathrm{Cov}$ term in Eq.~\eqref{eq:LPPL} is exponentially small in $|A|=\Theta(l_A^D)$. The $l_{B_1}$ in \eqref{eq:lAlB1=} is the place where we use a slightly larger polylogarithmic length scale than \cite{thermal_circuit26} in order to satisfy the requirement of Theorem \ref{thm:cor}.

Following \cite{thermal_circuit26}, Eq.~\eqref{eq:LPPL} implies that to map $\rho(0)$ to $\rho(1)$, one can trace out $AB_1$ in $\rho(0)$ and apply a local recovery channel $B_2\rightarrow AB_1B_2$ for thermal state $\rho(1)$ based on its local Markov property proven in \cite{local_markov}. The resulting channel $\mathsf{C}_{\widetilde{A}}$ supported in $AB_1B_2$ satisfies \begin{equation}\label{eq:single_gate}
    \norm{\rho(1)-\mathsf{C}_{\widetilde{A}} \mlr{\rho(0)} }_1 \le \frac{\epsilon_{\rm circ}}{4N}
\end{equation}
where half of the error budget is from Eq.~\eqref{eq:rhoC1-}, and the other half comes from the local Markov property by setting \begin{equation}\label{eq:lB2=}
    l_{B_2} = c_{B_2}\beta_*^{c_{B_2}'} l_{B_1}^D
\end{equation}
for sufficiently large constants $c_{B_2},c_{B_2}'$, where the power of $\beta_*$ comes from the fact that the constants in the local Markov property tail bound can grow polynomially with inverse temperature \cite{local_markov}. The depth-$1$ circuit $\mathsf{C}_1$ is then a direct product of $\mathsf{C}_{\widetilde{A}}$ for the different balls in the first group, where two balls are of distance at least \begin{equation}\label{eq:l=polylog}
    lR=\lr{\log \frac{N}{\epsilon_{\rm circ}}}^{c'_{\rm cir}},
\end{equation}
with a sufficiently large constant $c'_{\rm cir}$, where the main contribution is from Eq.~\eqref{eq:lB2=} that is still $\mathrm{polylog}(N)$. By triangle inequality, the single-gate error in Eq.~\eqref{eq:single_gate} implies the whole circuit error of Eq.~\eqref{eq:rho-Crho0''<} because there are only $\le N$ gates for the $\le N$ balls. The range of the circuit is $lR\cdot l^D$ that leads to Eq.~\eqref{eq:rangeC} for a constant $c_{\rm cir}$. Furthermore, $\mathsf{C}$ is $2\epsilon_{\rm circ}$-locally reversible because each gate can be approximately reversed by exchanging the roles of the two states $\rho(0),\rho(1)$ \cite{thermal_circuit26}.  

This finishes the proof because adding back the truncated Hamiltonian terms only yields a mild increase in error from Eq.~\eqref{eq:rho-rhotr}, and we have shown low temperatures $\beta >\beta_*$ can be directly approximated by the state at $\beta_*$ at the beginning.
\end{proof}

\section{Outlook}\label{sec:outlook}

In conclusion, our work rigorously establishes sufficient conditions for
low-temperature quantum phases to remain stable under weak Hamiltonian
perturbations. Under these conditions, the free energy remains analytic,
bottlenecks remain stable giving rise to long-lived memories, and thermal states within the phase are connected
by locally reversible quantum channels.
These results apply to the four-dimensional toric code, while the analyticity and stable bottlenecks results also apply to a
class of quantum LDPC codes beyond finite spatial dimensions. By controlling
the quantum partition function through a spacetime path integral, our
cluster expansion technique also establishes stable correlation decay
properties and yields efficient classical algorithms for simulating the
system.

Several interesting examples fall outside our present framework. These
include the three-dimensional toric code and its fermionic
version~\cite{zhou2025finite}, whose finite-temperature states belong to a
different phase from their ground states. Our expansion around the ground
states therefore does not directly apply. Their low-temperature order
should instead be studied by expanding directly around the unperturbed
thermal state, in which point-like excitations proliferate. It would be
interesting to combine our spacetime path integral in the stabilizer basis
with recent developments in the stability theory of related classical
lattice gauge
models~\cite{3dgauge_slowmix26,3dgauge_averaging26,stab_gauge_watanabe,stab_gauge_watanabe1}.
Within our approach, a possible route for the ordinary toric code is to
separate the $X$- and $Z$-syndromes, integrate out the $X$-sector containing
point-like excitations, and seek a stable bottleneck in the remaining
$Z$-sector containing loop excitations.

Another important class consists of two-dimensional hypergraph-product quantum LDPC codes
constructed from suitable classical expander
codes~\cite{tillich2013quantum}. Comparing to four-dimensional hypergraph-product codes that satisfy our stability conditions, these two-dimensional hypergraph-products can exhibit confinement without
soundness: besides the ground states, their energy landscape contains
low-energy states, or ``fake codewords,'' that are far from the
ground-state manifold~\cite{hong2025quantum,placke2024topological}.
Nevertheless, the regions surrounding codewords and fake codewords are
separated by large free-energy barriers. This confinement property suggests that
their bottleneck structure should survive sufficiently weak local
perturbations, as has been proved for extensive energy
barriers~\cite{bottleneck24}. Our present proof treats the full partition
function, which sums over all these bottles, and uses local removability
of small syndrome components throughout. It therefore does not directly
establish stability within an individual bottle around a (fake) codeword. We nevertheless
expect that our framework and the syndrome-removability condition could be
generalized to support an expansion of \emph{part of} the partition function
restricted to a prescribed bottle. This would allow one to establish the
stability of selected bottlenecks.

Our results also do not directly cover the three-dimensional
self-correcting quantum memories introduced in \cite{3dqmemory_26}.
A central question for these models is how to replace syndrome
removability by a condition adapted to their multiscale excitation
structure. Different methods may be needed, as suggested by the ground-state
stability analysis in~\cite{stab_hayden26} and the multiscale cluster
expansion used to establish stability of a two-dimensional classical
counterpart in~\cite{3dqmemory_2dstab26}. It would be interesting to
understand how these methods relate to our approach.

Our method also provides a unified framework for ground-state and
low-temperature stability, generalizing the approach of
Ref.~\cite{yarotsky2006ground}, in which ground-state properties are
extracted from the thermal partition function. Intriguingly, a similar
philosophy is also used in \cite{haldane_gap26} to prove the Haldane
gap in one-dimensional quantum Heisenberg models. This approach to
ground-state stability differs from methods based on quasi-adiabatic
evolution and Schrieffer--Wolff
transformations~\cite{TQO10,michalakis2013stability,ldpc_gap,ldpc_gap1}. Combining
these approaches may shed light on the important open problem of
establishing stability of gapless phases~\cite{stab_gapless26}.

Although we have focused on stabilizer Hamiltonians, our general framework
applies to commuting models that satisfy $f$-factorization. It would be
interesting to identify local properties sufficient for $f$-factorization
in commuting models, which includes many interesting
examples~\cite{nonAbelTO_3dtopoSC13,solvable_ChenHsin23,nonAbel_memory25}.
Notably, local indistinguishability and consistency between local and
global ground spaces have natural generalizations beyond stabilizer
models in the form of local topological
order~\cite{TQO10,michalakis2013stability}, which provides sufficient
conditions for the stability of gapped frustration-free ground
states~\cite{michalakis2013stability}. It would be interesting to generalize
our theory of low-temperature stability to these more general
Hamiltonians.

Finally, our spacetime path-integral representation of the partition
function connects to quantum Monte Carlo methods \cite{qMonteCarlo_rmp01,qMonteCarlo_sandvik10rev,qMonteCarlo_signfree19}, especially where one expresses
the partition function as a sum over imaginary-time histories of
basis states. 
Choosing a basis adapted to the Hamiltonian is an established strategy
for alleviating the sign problem in such
methods~\cite{signprob_1d98,signprob_magnet16,signprob_easing20}.
In our proof, the chosen basis $\{\ket{z,\lambda}\}$ adapted for the unperturbed $H_0$, rather than the computational basis, is crucial for analyzing the systems that support topological order. It would be interesting to investigate
whether such generically quantum basis can guide Monte
Carlo or other practical algorithms for simulating quantum
thermal states.

\appendix

\section{Organizing the perturbation insertions in a time slice}\label{sec:one_time}

\begin{proof}[Proof of Lemma \ref{lem:factorize}]
    First consider \eqref{eq:eR_factorize} for the case of two components $R=R^{(1)}\sqcup R^{(2)}$. Since only interactions in $S\subset R$ contributes to $R$, we have \begin{equation}\label{eq:HR=VRR}
        \lr{\ee^{bH_0}\ee^{-bH}}_R = \lr{\ee^{bH_0}\ee^{-b(H_0+V_{R})}}_R,
    \end{equation}
    where $V_R=\sum_{F\subset R}V_F$ only contains those interactions. Since $V_R = V_{R^{(1)}}+V_{R^{(2)}}$ that mutually commute, \begin{align}\label{eq:eHeH=12}
        \ee^{bH_0}\ee^{-b(H_0+V_{R})} &= \ee^{bH_0}\ee^{-bH_0^{\rm out}}\ee^{-b(H_0^{(1)}+V_{R^{(1)}})} \ee^{-b(H_0^{(2)}+V_{R^{(2)}})} \nonumber\\
        &=\lr{\ee^{bH_0}\ee^{-b(H_0+V_{R^{(1)}})}}\lr{\ee^{bH_0}\ee^{-b(H_0+V_{R^{(2)}})}}
    \end{align}
    where $H_0^{(1)}=H_{0,R^{(1)}}$ ($H_0^{(2)}$ similar) is terms in $H_0$ whose support touches $R^{(1)}$ and $H_0^{\rm out}$ is the remaining terms. Here we have used the fact that no term touches both because $\overline{R^{(1)}}, \overline{R^{(2)}}$ do not overlap. $V_{R^{(1)}}$ can only fail to commute with terms in $H_0^{(1)}$. The second line of \eqref{eq:eHeH=12} follows from inserting $\ee^{-b(H_0^{(1)}+V_{R^{(1)}})}=\ee^{b\lr{H_0^{\rm out}+H_0^{(2)}}}\ee^{-b(H_0+V_{R^{(1)}})}=\ee^{-bH_0^{(1)}}\ee^{bH_0}\ee^{-b(H_0+V_{R^{(1)}})}$ (same for $R^{(2)}$) and moving terms around. Taylor expanding \eqref{eq:eHeH=12} in $V$, the $R=R^{(1)}\sqcup R^{(2)}$ contribution comes from the $R^{(1)}$ contribution of the first factor, times the $R^{(2)}$ contribution of the second, so \begin{align}
        \lr{\ee^{bH_0}\ee^{-bH}}_R = \lr{\ee^{bH_0}\ee^{-b(H_0+V_{R})}}_R &= \lr{\ee^{bH_0}\ee^{-b(H_0+V_{R^{(1)}})}}_{R^{(1)}}\lr{\ee^{bH_0}\ee^{-b(H_0+V_{R^{(2)}})}}_{R^{(2)}} \nonumber\\
        &= \lr{\ee^{bH_0}\ee^{-bH}}_{R^{(1)}} \otimes \lr{\ee^{bH_0}\ee^{-bH}}_{R^{(2)}},
    \end{align}
    using \eqref{eq:HR=VRR}. The two parts act on disjoint supports $\overline{R^{(1)}},\overline{R^{(2)}}$, because the imaginary-time evolved operator $\ee^{t H_0} V_{F_k}\ee^{-t H_0}$ in \eqref{eq:ebH=sumS} is supported in $\overline{F_k}$ as $H_0$ is commuting. We have thus established \eqref{eq:eR_factorize} for the two-component case. 
    
    Since the above arguments only rely on the two sets $\overline{R^{(1)}},\overline{R^{(2)}}$ being disjoint, we can first choose them to be $\overline{R^{(1)}}$ and $\overline{R^{(2)}}\sqcup \overline{R^{(3)}} \sqcup \cdots$ to factorize the contribution between these two groups, and further iterate the argument for the second group $\overline{R^{(2)}}\sqcup \overline{R^{(3)}} \sqcup \cdots$. This proves \eqref{eq:eR_factorize} in the general case. Moreover, $\lr{\ee^{bH_0}\ee^{-bH}}_{R^{(p)}}=\lr{\ee^{bH_0}\ee^{-b(H_0+V_{R^{(p)}})}}_{R^{(p)}}$ is supported in $\overline{R^{(p)}}$ and commutes with $Q_u$ ($u\notin R^{(p)}$) from expression \eqref{eq:ebH=}.

    We then turn to bound \eqref{eq:eR<}. \begin{align}
        &\norm{\lr{\ee^{bH_0}\ee^{-bH}}_R} \le \sum_{n=0}^\infty \frac{b^n}{n!}\sum_{F_1,\cdots,F_n:F_1\cup\cdots\cup F_n=R}\max_{0<t_n<\cdots<t_1<b} \norm{\ee^{t_1H_{0,R}}V_{F_1}\ee^{-(t_1-t_2)H_{0,R}}V_{F_2}\cdots \ee^{-t_nH_{0,R}}} \nonumber\\
        &\quad \le \sum_{n=0}^\infty \frac{b^n}{n!}\sum_{F_1,\cdots,F_n:F_1\cup\cdots\cup F_n=R} \norm{V_{F_1}}\cdots \norm{V_{F_n}} \max_{t_1<b}\ee^{(t_1+t_1-t_2+\cdots)\norm{H_{0,R}}} \hspace{20em} \mytag{\text{Submultiplicativity; } \norm{\ee^{tH_{0,R}}}\le \ee^{|t|\norm{H_{0,R}}} }\\
        &\quad \le \ee^{2b\norm{H_{0,R}}} \sum_{\{F_1,\cdots,F_k\}:F_1\cup\cdots\cup F_k=R} \sum_{n_1,\cdots,n_k=1}^\infty \frac{b^{n_1+\cdots+n_k}}{(n_1+\cdots+n_k)!}  \norm{V_{F_1}}^{n_1}\cdots \norm{V_{F_k}}^{n_k}\times \frac{(n_1+\cdots+n_k)!}{n_1!\cdots n_k!} \nonumber\\
        &\quad\le  \ee^{2b\norm{H_{0,R}}} \sum_{\{F_1,\cdots,F_k\}:F_1\cup\cdots\cup F_k=R} (2b)^k\norm{V_{F_1}}\cdots\norm{V_{F_k}} \mytag{\sum_{n\ge 1} \frac{x^n}{n!}=\ee^x-1\le 2x,\quad x\le 1 } \nonumber\\
        &\quad \le  \ee^{2b\norm{H_{0,R}}}\ee^{-\kappa|R|} \sum_{\{F_1,\cdots,F_k\}:F_1\cup\cdots\cup F_k=R} \prod_{k'=1}^k  2b\norm{V_{F_{k'}}}\ee^{\kappa |F_{k'}|} \mytag{\sum_{k'=1,\cdots, k}|F_{k'}| \ge |R| } \\ \label{eq:eR<sumS}
    \end{align}
    In the first line, we used \eqref{eq:ebH=sumS} and noticed that only $H_{0,R}$, i.e. terms in $H_0$ that touch $R$, contributes to the imaginary-time evolutions. For each $F_1,\cdots,F_n$ in the second line, it contains $S'_1$ $n_1$ times, $S'_2$ $n_2$ times etc, where $S'_1,S'_2,\cdots$ are distinct. The third line changes the sum to this distinct set (after relabeling $S'_1\rightarrow F_1$) with multiplicities, where the multinomial coefficient is the number of terms in the second line corresponding to a given distinct set with multiplicities. In the second to last line, we have used $b\norm{V_F}\le bv_\kappa \le 1$ from \eqref{eq:bv<1}. 

    We then generate the summand $\{F_1,\cdots,F_k\}$ in \eqref{eq:eR<sumS} by first enumerating all $F_1\subset R$, and then enumerating all $F_2\subset R$, and so on. Each summand is counted $k!$ times in this generation process, so \begin{align}
        \norm{\lr{\ee^{bH_0}\ee^{-bH}}_R} &\le \ee^{2b\norm{H_{0,R}}}\ee^{-\kappa|R|} \sum_{k=1}^\infty \frac{1}{k!} \prod_{k'=1}^k \sum_{F_{k'}\subset R} 2b\norm{V_{F_{k'}}}\ee^{\kappa |F_{k'}|} \nonumber\\
        &\le \ee^{2b\norm{H_{0,R}}}\ee^{-\kappa|R|} \sum_{k=1}^\infty \frac{1}{k!} \lr{\sum_{i\in R} \sum_{F\ni i} 2b\norm{V_{F}}\ee^{\kappa |F|} }^k \nonumber\\
        &\le \ee^{2b\norm{H_{0,R}}}\ee^{-\kappa|R|} \exp\lr{2bv_\kappa|R|} \nonumber\\
        &\le \ee^{(2+2b-\kappa)|R|}  \mytag{\text{Using \eqref{eq:H0R<R} and \eqref{eq:bv<1}}}.
    \end{align}

    Finally, \begin{equation}
        \lr{\ee^{bH_0}\ee^{-bH}}_{R^{(p)}}=\lr{\ee^{bH_{0,R^{(p)}}}\ee^{-b(H_{0,R^{(p)}}+V_{R^{(p)}})}}_{R^{(p)}}
    \end{equation}
    due to \eqref{eq:HR=VRR} and that terms of $H_0$ away from $R^{(p)}$ commute through and cancel.
\end{proof}

\section*{Acknowledgements}
C.Y. would like to thank Xun Gao and David Lin for useful discussions. We thank Wojciech De Roeck and Andrew Lucas for helpful discussions; their related work with Nathan Vandenbosch~\cite{stab_thermal_Roeck26}
was developed independently and is expected to appear in the same arXiv
announcement as the present paper. C.Y. and Y.L. were partially supported by the US Department of Energy, Office of Science under Award No. DE-SC0019380 and by the Stanford Q-FARM Bloch Postdoctoral Fellowship in Quantum Science and Engineering. V.K. acknowledges support from the Packard Fellowship in Science and Engineering and the Office of Naval Research Young Investigator Program (ONR YIP) under Award Number N00014-24-1-2098.
T.R. is supported by the EU’s Marie Sk{\l}odowska-Curie program under project ``QuantPhases'' (no. 101207688), the HUN-REN Welcome Home and Foreign Researcher Recruitment Programme 2023, and by the Supported Research Groups
Programme, HUN-REN-BME-BCE Quantum Technology Research Group (TKCS-2024/34)

\emph{AI Disclosure:} The authors conceived this project and formulated the key conditions and proof steps. ChatGPT was used to assist in developing the proofs and in writing the manuscript. The authors take full responsibility for the correctness of the paper.

\emph{Note Added:} A related work~\cite{stab_thermal_Roeck26} was developed independently and is expected to appear
in the same arXiv announcement as the present paper.  As we were completing this paper, we also became aware of the work \cite{stab_4dTC26}, posted recently, on related topics.

\bibliography{biblio}

\end{document}